\documentclass[a4paper,11pt]{article}
\usepackage{jheppub}

\usepackage{amsmath, amssymb, mathtools}
\usepackage{physics2}
\usephysicsmodule{ab, ab.legacy, braket, nabla.legacy, op.legacy}

\NewCommandCopy\SKorigket\ket
\RenewDocumentCommand{\ket}{s o m}{%
  \mkern2mu\IfBooleanTF{#1}{\SKorigket*{#3}}{\IfValueTF{#2}{\SKorigket[#2]{#3}}{\SKorigket{#3}}}}
\NewCommandCopy\SKorigbra\bra
\RenewDocumentCommand{\bra}{s o m}{%
  \mkern2mu\IfBooleanTF{#1}{\SKorigbra*{#3}}{\IfValueTF{#2}{\SKorigbra[#2]{#3}}{\SKorigbra{#3}}}}
\usepackage{euscript, mathrsfs, slashed, bbm, bm} 

\usepackage{tikz}
\usetikzlibrary{positioning, shapes.multipart, arrows.meta, decorations.pathreplacing, calligraphy,patterns,calc}
\usepackage[aligntableaux=center]{ytableau}
\usepackage{pict2e} 
\usepackage[dvipsnames]{xcolor}
\usepackage{caption}
\usepackage{subcaption}

\usepackage{comment}
\usepackage{extarrows}
\usepackage{adjustbox}
\usepackage{nicematrix}
\usepackage{IEEEtrantools}
\usepackage[shortlabels]{enumitem}
\usepackage{array,tabularx}
\usepackage{calc}
\usepackage{pdflscape}
\usepackage{etoolbox}

\usepackage[final]{showkeys} 
\ExplSyntaxOn
\NewDocumentCommand{\SKbreakable}{m}{\str_map_inline:nn{#1}{##1\discretionary{}{}{}}} 
\ExplSyntaxOff

\allowdisplaybreaks[1]

\usepackage{multirow}
\usepackage{tabularray}
\newcommand{\garnetbrace}[1]{%
    \smash{\left\{\vcenter{\hbox{\rule{0pt}{#1}}}\right.}%
}

\definecolor{MHRed}{rgb}{0.69,0.17,0.02}
\definecolor{dfill1}{rgb}{0.0, 0.45, 0.73}
\definecolor{dfill2}{rgb}{0.0, 0.19, 0.33}
\definecolor{dfill3}{rgb}{0.1, 0.1, 0.5}
\definecolor{garrow1}{rgb}{0.90,0.75,0.5}

\definecolor{softblue}{RGB}{6, 126, 243.5} 
\definecolor{softred}{RGB}{226.5, 21,101} 
\definecolor{softgreen}{RGB}{12, 183, 24}
\definecolor{softorange}{RGB}{246.5, 151  , 0}

\newcommand{\ncdots}{\mathinner{\hspace*{-0.3ex}{\cdot}\hspace{-0.05ex}{\cdot}\hspace{-0.05ex}{\cdot}\hspace*{-0.3ex}}}

\newcommand{\Ad}{\dot{A}}
\newcommand{\Bd}{\dot{B}}
\newcommand{\Cd}{\dot{C}}
\newcommand{\Dd}{\dot{D}}

\newcommand{\ad}{\dot{\alpha}}
\newcommand{\bd}{\dot{\beta}}

\newcommand{\alphad}{{\dot{\alpha}}}
\newcommand{\betad}{{\dot{\beta}}}

\newcommand{\chid}{\dot{\chi}}

\newcommand{\pld}{\dot{+}}
\renewcommand{\mid}{\dot{-}} 
\newcommand{\pmd}{\overset{\cdot}{\pm}}

\newcommand{\od}{\dot{1}}
\newcommand{\td}{\dot{2}}

\newcommand{\mt}{\tilde{m}}

\newcommand{\xt}{\tilde{x}}
\newcommand{\zt}{\tilde{z}}

\newcommand{\yt}{\tilde{y}}

\newcommand{\It}{\tilde{I}}
\newcommand{\Jt}{\tilde{J}}
\newcommand{\Kt}{\tilde{K}}
\newcommand{\St}{\tilde{S}}

\newcommand{\Vt}{{\tilde{V}}}
\newcommand{\htilde}{\tilde{h}}

\newcommand{\jt}{\tilde{\jmath}}
\newcommand{\cGt}{\tilde{\mathcal{G}}}

\newcommand{\chit}{\tilde{\chi}}

\newcommand{\psit}{{\tilde{\psi}}}
\newcommand{\etat}{\tilde{\eta}}

\newcommand{\Hh}{\widehat{H}}
\newcommand{\cEh}{\widehat{\mathcal{E}}}

\let\tj=\jt

\newcommand{\cD}{{\cal D}}
\newcommand{\cE}{{\cal E}}

\newcommand{\cG}{{\cal G}}
\newcommand{\cH}{{\cal H}}

\newcommand{\cM}{{\cal M}}
\newcommand{\cN}{{\cal N}}
\newcommand{\cO}{{\cal O}}
\newcommand{\cP}{{\cal P}}
\newcommand{\cQ}{{\cal Q}}
\newcommand{\cR}{{\cal R}}

\newcommand{\cZ}{{\cal Z}}

\newcommand{\bbC}{{\mathbb{C}}}

\newcommand{\bbZ}{{\mathbb{Z}}}

\newcommand{\lam}{\lambda}

\newcommand{\ep}{\epsilon}

\newcommand{\scrA}{\mathscr{A}}
\newcommand{\scrG}{\mathscr{G}}

\newcommand{\Phibf}{\boldsymbol{\Phi}}

\newcommand{\half}{\frac12}

\newcommand{\nrm}[1]{\lvert #1\rangle\!\rangle}
\newcommand{\pih}[2]{\hat{\pi}_{\!\scriptscriptstyle #1,#2}}
\newcommand{\pipre}[2]{\pi^{\rm pre}_{\!\scriptscriptstyle #1,#2}}

\DeclareMathOperator{\sgn}{sgn}
\DeclareMathOperator{\Aut}{Aut}

\DeclareMathOperator{\Sym}{Sym}

\newcommand{\YTnormalsize}{\ytableausetup{boxsize=1.25ex}}
\newcommand{\YTfootnotesize}{\ytableausetup{boxsize=0.95ex}}
\newcommand{\YTscriptsize}{\ytableausetup{boxsize=0.65ex}}

\newcommand{\YTsize}[1]{\ytableausetup{boxsize=#1}}

\newcommand{\YTcenter}{\ytableausetup{aligntableaux=center}}
\newcommand{\YTtop}{\ytableausetup{aligntableaux=top}}

\newsavebox\YDbox \newsavebox\YLbox \newlength\YDpad
\NewDocumentCommand{\YD}{O{} O{\scriptscriptstyle} m m}{%
    \sbox\YDbox{\ifx\relax#1\relax\else\color{#1}\fi\ydiagram{#3}}%
    \sbox\YLbox{$#2 #4$}%
    \setlength\YDpad{\dimexpr(\wd\YLbox-\wd\YDbox)/2\relax}%
    \ifdim\YDpad<0pt \setlength\YDpad{0pt}\fi
    \hspace{\YDpad}%
    \overbracket[0.3pt][0.35ex]{%
    \raisebox{0pt}[\dimexpr\ht\YDbox+0.2ex\relax]{\usebox\YDbox}%
    }^{\mathclap{#2 #4}}%
    \hspace{\YDpad}%
}

\NewDocumentCommand{\vtikz}{O{} m}{%
  \vcenter{\hbox{\begin{tikzpicture}[#1] #2\relax\end{tikzpicture}}}%
  }%

\newcommand{\ddiagdiam}[1]{%
  \draw[fill=dfill3!40, 
  fill opacity=0.5,draw opacity=0.6] #1 -- +(0.5,0.5) -- +(1,0) -- +(0.5,-0.5) -- cycle;%
}%

\NewDocumentCommand{\ddiag}{m O{} O{0.1}}{%
    \expandafter\ddiagaux#1\relax%
    \if\relax\detokenize{#2}\relax%
    \else%
      \fill[black] #2 circle (#3);%
    \fi%
  }%
\def\ddiagaux#1,#2\relax{%
  \foreach \i in {0,...,\the\numexpr#1-1\relax} {%
    \foreach \j in {0,...,\the\numexpr#2-1\relax} {%
      \ddiagdiam{(\i,\j)}}}}%

\newcommand{\diam}[3][0.5]{%
  \draw[fill=dfill3!40,  
  fill opacity=0.5,shift={(#2,#3)},draw opacity=0.6]
  (0,#1) -- (#1,0) -- (0,-#1) -- (-#1,0) -- cycle;
}%

\NewDocumentCommand{\nddiag}{m o o}{%
  \vtikz[scale=0.3]{%
    \IfNoValueTF{#2}
      {\ddiag{#1}}
      {\IfNoValueTF{#3}
        {\ddiag{#1}[#2]}
        {\ddiag{#1}[#2][#3]}}}}
\NewDocumentCommand{\sddiag}{m o o}{%
  \vtikz[scale=0.2]{%
    \IfNoValueTF{#2}
      {\ddiag{#1}}
      {\IfNoValueTF{#3}
        {\ddiag{#1}[#2]}
        {\ddiag{#1}[#2][#3]}}}}

\newcommand{\nydiagram}[1]{\YTnormalsize\ydiagram{#1}}
\newcommand{\sydiagram}[1]{\YTscriptsize\YTtop\ydiagram{#1}\YTnormalsize\YTcenter}
\let\nydiag\nydiagram
\let\sydiag\sydiagram

\newcommand{\ddlab}[3]{\overset{#1}{\overbrace{\nddiag{#2,#3}}}}

\NewDocumentCommand{\ddket}{m m m o o m o}{%
  \begingroup
  \def\ddketdiagram{%
    \vtikz[scale=0.3]{%
      \IfNoValueTF{#4}
        {\ddiag{#2,#3}}
        {%
          \IfBlankTF{#4}
            {\ddiag{#2,#3}}
            {\ddiag{#2,#3}[#4][0.15]}%
        }%
    }%
  }%
  \def\ddketprimes{%
    \IfNoValueTF{#5}{}{%
      \IfBlankTF{#5}{}{%
        \mathrlap{{}^{\foreach \ddketi in {1,...,#5}{\prime}}}%
      }%
    }%
  }%
  \def\ddketyoung{%
    \IfNoValueTF{#7}
      {\ydiagram{#6}}
      {%
        \IfBlankTF{#7}
          {\ydiagram{#6}}
          {{\color{#7}\ydiagram{#6}}}%
      }%
  }%
  \ket{%
    \vphantom{{\ddketdiagram}\ddketprimes}%
    \smash{%
      {
        {%
          \IfBlankTF{#1}{}{\overbrace}%
          {\ddketdiagram}%
          \IfBlankTF{#1}{}{^{\scriptstyle #1}}%
        }%
        \ddketprimes
      }%
      \IfBlankTF{#6}{}{_{\YTtop\YTscriptsize\ddketyoung\YTcenter}}%
    }%
  }%
  \endgroup
}

\NewDocumentCommand{\garnetbox}{O{} m m O{0pt}}{%
  \draw[rounded corners=6pt, thick, draw=garrow1!80!black, #1]
    ([xshift=-5pt,yshift=5pt+#4]#2.north west)
    rectangle ([xshift=5pt,yshift=-5pt]#2.east |- #3.south);%
}

\newsavebox\ydketDbox \newsavebox\ydketLbox \newlength\ydketPad
\NewDocumentCommand{\ydket}{O{} m m o}{%
  \sbox\ydketDbox{\IfBlankF{#1}{\color{#1}}\ydiagram{#3}}%
  \sbox\ydketLbox{$\scriptstyle #2$}%
  \setlength\ydketPad{\dimexpr(\wd\ydketLbox-\wd\ydketDbox)/2\relax}%
  \ifdim\ydketPad<0pt \setlength\ydketPad{0pt}\fi
  \ket{\,%
    \vphantom{\usebox\ydketDbox}%
    \IfBlankTF{#2}
      {\usebox\ydketDbox}
      {\hspace{\ydketPad}%
       \smash{%
         \overbracket[0.3pt][0.35ex]{%
           \raisebox{0pt}[\dimexpr\ht\ydketDbox+0.2ex\relax]{\usebox\ydketDbox}%
         }^{\mathclap{\scriptstyle #2}}%
       }%
       \hspace{\ydketPad}}%
    \IfNoValueF{#4}{\IfBlankF{#4}{%
      \mkern2mu{\vphantom{\usebox\ydketDbox}}^{\foreach \ydketi in {1,...,#4}{\prime}}%
    }}%
  \,}%
}

\makeatletter
\NewDocumentCommand{\softsmash}{O{2pt} O{2pt} m}{%
  \begingroup
  \def\softsmash@h{#1}%
  \def\softsmash@d{#2}%
  \ifmmode
    \mathpalette\softsmash@math{#3}%
  \else
    \leavevmode
    \softsmash@box{#3}%
  \fi
  \endgroup
}
\newcommand{\softsmash@math}[2]{%
  \softsmash@box{$\m@th#1#2$}%
}
\newcommand{\softsmash@box}[1]{%
  \setbox\z@\hbox{#1}%
  \ht\z@=\dimexpr\ht\z@-\softsmash@h\relax
  \dp\z@=\dimexpr\dp\z@-\softsmash@d\relax
  \box\z@
}
\makeatother

\newcommand{\rowstrut}{\vphantom{\overbrace{\vtikz[scale=0.3]{\ddiag{5,1}}}^{N}\ydiagram{3,2}}}

\newcommand{\topleftbraced}[3]{%
  \ifblank{#2#3}{#1}{
    \begin{tikzpicture}[baseline=(B.base)]
      \node[inner sep=0pt,outer sep=0pt] (B) {#1};
      \ifblank{#2}{}{%
        \draw[decorate,decoration={brace,amplitude=4pt,raise=2pt}]
          (B.north west) -- (B.north east)
          node[midway,above=5pt,font=\scriptsize] {#2};
      }%
      \ifblank{#3}{}{%
        \draw[decorate,decoration={brace,amplitude=4pt,raise=2pt}]
          (B.south west) -- (B.north west)
          node[midway,left=5pt,font=\scriptsize] {#3};
      }%
    \end{tikzpicture}%
  }%
}

 \makeatletter
 \g@addto@macro\bfseries{\boldmath}
 \makeatother

\makeatletter
\DeclareRobustCommand{\loplus}{\mathbin{\mathpalette\sdp@lsemi{+}}}
\DeclareRobustCommand{\lotimes}{\mathbin{\mathpalette\sdp@lsemi{\times}}}
\DeclareRobustCommand{\roplus}{\mathbin{\mathpalette\sdp@rsemi{+}}}
\DeclareRobustCommand{\rotimes}{\mathbin{\mathpalette\sdp@rsemi{\times}}}

\newcommand{\sdp@rsemi}[2]{\sdp@semi{#1}{#2}{-90,90}}
\newcommand{\sdp@lsemi}[2]{\sdp@semi{#1}{#2}{270,90}}
\newcommand{\sdp@semi}[3]{%
  \begingroup
  \sbox\z@{$\m@th#1#2$}%
  \setlength{\unitlength}{\dimexpr\ht\z@+\dp\z@\relax}%
  \makebox[\wd\z@]{\raisebox{-\dp\z@}{%
    \begin{picture}(1,1)
    \linethickness{\sdp@rule{#1}}
    \roundcap
    \put(0.5,0.5){\makebox(0,0){\raisebox{\dp\z@}{$\m@th#1#2$}}}
    \put(0.5,0.5){\arc[#3]{0.5}}
    \end{picture}%
  }}%
  \endgroup
}
\newcommand{\sdp@rule}[1]{%
  \fontdimen8  
  \ifx#1\displaystyle\textfont3\else
    \ifx#1\textstyle\textfont3\else
      \ifx#1\scriptstyle\scriptfont3\else
        \scriptscriptfont3\relax
  \fi\fi\fi
}
\makeatother

\makeatletter
\gdef\@fpheader{}
\makeatother

\preprint{YITP-26-187}

\title{Garnets are forever: explicitly following fortuity and monotonicity in the D1-D5 CFT}

\author[a]{Marcel R. R. Hughes,}
\author[a]{Daiki Matsumoto,}
\author[a]{Leon Miyahara,}
\author[a,b]{and Masaki Shigemori}
\affiliation[a]{
Department of Physics, Nagoya University\\
Furo-cho, Chikusa-ku, Nagoya 464-8602, Japan}
\affiliation[b]{
Center for Gravitational Physics,\\
Yukawa Institute for Theoretical Physics, Kyoto University\\
Kitashirakawa Oiwakecho, Sakyo-ku, Kyoto 606-8502, Japan
}
\emailAdd{hughes.mrr@eken.phys.nagoya-u.ac.jp}

\abstract{We study monotonicity and fortuity in the D1-D5 CFT for $T^4$ by following explicit states with conformal weight $h=1,\frac32,2$ as $N$ varies, where $c=6N$ is the central charge.
At the free symmetric orbifold point, states can be organized into sectors labeled by Young diagrams and `diamond diagrams'.  As $N$ is varied while fixing charges, we find that these sectors naturally form families and that both the family structure and the degeneracy of primary states within each family stabilize for $N\gtrsim 4h$. 
Under deformation, only states belonging to certain combinations of diamond diagrams can lift. This diagrammatic selection rule, together with conformal perturbation theory, allows us to systematically identify lifted and unlifted states as $N$ is varied.
In the stable regime $N\gtrsim 4h$, states in both unlifted (monotone) and lifted sequences are generally linear combinations of pure graviton, singleton, and stringy states.  We show that, in the large-$N$ limit, monotone sequences approach multi-graviton states, while lifted sequences retain stringy components.
As $N$ decreases below the stabilization threshold, $N\lesssim 4h$, families of diagrams begin to disappear, causing sequences to terminate. Monotone sequences terminate when the diamond diagrams needed to form the corresponding linear combinations disappear. The BPS state at the endpoint may have no graviton component, in which case it contributes to the known mismatch between CFT and supergraviton supersymmetry indices. We then show how BPS states can be produced when lifted sequences terminate: a diamond-diagrammatic mechanism for fortuity.
}

\begin{document}
\maketitle
\raggedbottom 

\noindent

\section{Introduction and summary}
\label{sec:intro}

Fortuity \cite{Chang:2024zqi} is a CFT criterion proposed in the context of holography for distinguishing typical from atypical microstates of BPS black holes.
The basic idea is to follow a BPS state as $N$, a parameter controlling the system's number of degrees of freedom, is varied.  For example, in $d=4$, $\cN=4$ super-Yang-Mills theory, $N$ is the rank of the gauge group, while in the D1-D5 system, $N=c/6$ where $c$ is the central charge.
A state is called monotone if it remains BPS for all $N>N_*$, for some $N_*$.  Monotone states are conjectured to be dual to supergravitons and smooth horizonless geometries, thought to be atypical black-hole microstates.  A state is called fortuitous if it is BPS only for a finite range of~$N$.  Such states are conjectured to be dual to typical black-hole microstates.
Fortuity has been studied for a wide range of theories in recent works~\cite{Chang:2024lxt, deMelloKoch:2024pcs, Chang:2013fba, Chang:2022mjp, Choi:2022caq, Choi:2023vdm, Chang:2023zqk, Choi:2023znd, Budzik:2023vtr, Chang:2025rqy, Chang:2025wgo, Kim:2025vup,Behan:2025hbx, Choi:2025pqr, Belin:2025hsg, Chen:2025sum, Kim:2026mch, Behan:2026her, deMelloKoch:2026sbd, Choi:2026faq, Giusto:2026rpl, deMelloKoch:2026cvn, Berkooz:2026dbd, Chryssanthacopoulos:2026mni}. 
Black holes are strongly chaotic systems \cite{Chen:2024oqv,Lin:2022zxd} and, as such, properties of their microstates are expected to depend sensitively on external parameters \cite{Chen:2026vml}.  Thus, it is natural to expect that the BPS property of microstates sensitively depends on the external parameter $N$.

Fortuity is, in principle, defined at finite coupling.   In practice, however, one often starts from a free theory and turns on a deformation to connect with the bulk gravitational description.  In this setting, fortuity is investigated by following free-theory BPS states as~$N$ is varied, testing whether they become lifted or remain BPS under deformation.

In this paper, we study fortuity in the D1-D5 CFT, dual to Type IIB string theory in AdS$_3\times S^3\times T^4$. At a special point in its moduli space, the CFT is described by a free symmetric orbifold theory. 
The lifting of free-theory BPS states under a deformation by twist operators has been studied perturbatively, for example in~\cite{Gava:2002xb, Hampton:2018ygz, Guo:2022ifr, Guo:2020gxm, Guo:2019pzk, Gaberdiel:2023lco, Gaberdiel:2025smz, Fabri:2025rok, Benjamin:2021zkn, Gaberdiel:2024nge, Bintanja:2026uwk, Hughes:2023apl, Hughes:2023fot} and also in relation to level spacing statistics in~\cite{Zhang:2026jnf, Benjamin:2026woz, Gaberdiel:2026uaw}.
Fortuity in this system has also been investigated, and examples of fortuitous states have been identified~\cite{Chang:2025wgo, Chang:2025rqy, Hughes:2025tdy, Hughes:2026par, Giusto:2026rpl}.
In~\cite{Hughes:2025oxu, Hughes:2026qqn}, a systematic framework for organizing the BPS states of the free theory and their lifting was developed.
This framework is well suited for studying fortuity in the D1-D5 system
and was applied in \cite{Hughes:2025tdy, Hughes:2026par} to
analyze monotone and fortuitous states at $N=2$ up to level $h=2$.
In this paper, we extend this analysis to general $N$, studying states up to $h=2$ in order to investigate general mechanisms which lead to monotonicity and fortuity.

The supersymmetry index of the D1-D5 system on $T^4$ (the modified elliptic genus) is known to be reproduced by counting bulk supergravitons below the ``de Boer bound'', $h<N/4$ \cite{deBoer:1998us, Maldacena:1999bp}.  One aim of our investigation is to better understand how changes in the pattern of lifting across the threshold $N=4h\equiv N_{\rm dB}$ account for this bound.

\subsubsection*{Summary of main results}

Below we give a brief summary of our findings in this paper.

First we quickly review the formulation for studying BPS states in the D1-D5 CFT developed in \cite{Hughes:2026qqn}.
At a special point in its moduli space, the D1-D5 CFT admits a free symmetric orbifold description, in which states are made of multiple `strands'.  In the 1/4-BPS sector, each strand can be arbitrarily excited in the left-moving sector while it must be in a chiral state in the right-moving sector.\footnote{We work in the NS sector of the CFT.}    For a fixed number $n$ $(\le N)$ of strands, these states can be organized into sectors labeled by irreducible representations of the symmetric group $S_n$ that permutes the strands.\footnote{More precisely, the total state must be invariant under $S_n$, but its left- and right-moving parts do not have to be separately $S_n$ invariant.  They may instead transform in the same non-trivial representation $\lambda$.} Each such representation is labeled by a Young diagram $\lambda$ with $n$ boxes 
and we refer to the corresponding sector as a $\lambda$-sector. The right-moving states in each $\lambda$-sector also furnish a $u(2|2)$ representation labeled by the same~$\lambda$.
Upon deformation away from the orbifold point, $u(2|2)$ is broken to a subalgebra called the $\scrA$-algebra. Correspondingly, each $u(2|2)$ representation decomposes into $\scrA$-representations labeled by `diamond diagrams'~$\mu$, such as $\mu=\nddiag{2,1}$. We give the precise definition of these diagrams later in the main body.
Focusing on the primary states with respect to the theory's left-moving superconformal algebra, we can study their spectrum in sectors labeled by $(\lambda,\mu)$. For simplicity, we will henceforth mostly focus on the $\mu$ part, labeled by diamond diagrams.

Once deformation is turned on, free-theory BPS states may combine and get lifted.  Lifting occurs at the level of diamond diagrams: an $\scrA$-multiplet of states represented by a diamond diagram either lifts as a whole or remains BPS as a whole.   Moreover, representation theory dictates that lifting happen among particular combinations of diamond diagrams.  Although this will be discussed in a more precise way in the main part, some examples of such \emph{liftable} combinations are:
\begin{align}
    \begin{array}{c}
        \nddiag{2,1} \\ \nddiag{1,1}
    \end{array}
    \quad ,\qquad
    \begin{array}{c}
        \nddiag{3,1} \\ \nddiag{2,1} \\ \nddiag{1,1}
    \end{array}
    \quad ,\qquad
    \begin{array}{c}
        \nddiag{4,1} \\ \nddiag{3,1} \\ \nddiag{2,1}
    \end{array}
    \quad ,\qquad \cdots\quad ,
    \label{eq:liftable_comb_intro}
\end{align}
where we either have two diamond diagrams of widths 2 and 1, or three diamond diagrams of widths $w+2$, $w+1$, and $w$ (where $w\ge 1$).
In reality liftable combinations may or may not lift, but they do contribute zero to supersymmetry indices, such as the modified elliptic genus~\cite{Maldacena:1999bp} or the resolved elliptic genus \cite{Hughes:2026qqn}.  In all examples studied in this paper, liftable combinations always lift---a lifted combination of diamond diagrams is called a garnet diagram.
By contrast, leftover diagrams that do not fit into such liftable patterns are necessarily unlifted and remain BPS, and they give non-vanishing contributions to indices.

Motivated by the idea of fortuity, we consider primary states with fixed charges $(h,j)$ and vary $N$, where $h$ is the left-moving conformal dimension and $j$ is a left-moving R-charge.  Specifically, in this paper we will study primary states with $(h,j)=(1,0),(\frac32,\frac12),(2,0)$.

As we vary $N$ at fixed $(h,j)$, we find that the $(\lambda,\mu)$ sectors fall into families. Within each family, the Young diagrams $\lambda$ differ only in the length of their first row, with the addition or removal of boxes corresponding to the addition or removal of vacuum strands. This family structure \emph{stabilizes} beyond a threshold $N_{\mathrm{th}}$:\footnote{The actual value of the threshold $N_{\rm th}$ is equal to or slightly above the de Boer bound $N_{\rm dB}=4h$.  For $(h,j)=(1,0)$,   the families of Young diagrams stabilize for $N> 4$, while the families of diamond diagrams stabilize for $N> 5$.
For $(h,j)=(\frac32,\frac12)$,   the families of Young diagrams stabilize for $N>7$, while the families of diamond diagrams stabilize for $N> 8$.
}
for $N>N_{\mathrm{th}}$, no new families appear, and the degeneracy of primaries with charges $(h,j)$ in each family is independent of $N$.

In the stable regime $N>N_{\mathrm{th}}$, all possible liftable combinations of diamond diagrams are present, together with the diagrams left over after these combinations are formed. Under deformation, the former generically get lifted, while the latter must remain unlifted. To illustrate this structure, consider the following four families of diamond diagrams:
\begin{align}
    \begin{array}{c}
        \overbrace{\nddiag{3,1}\ncdots\nddiag{1,1}}^{\scriptscriptstyle N-k} 
        \\[1ex]
        \overbrace{\nddiag{2,1}\ncdots\nddiag{1,1}}^{\scriptscriptstyle N-k-1} 
        \\[1ex]
       \overbrace{\nddiag{1,1}\ncdots\nddiag{1,1}}^{\scriptscriptstyle N-k-2} 
    \\[1ex]
        \overbrace{\nddiag{1,1}\ncdots\nddiag{1,1}}^{\scriptscriptstyle N-k-2}\rlap{$'$}
    \end{array}
\end{align}
where $k$ is a positive integer.\footnote{Here we consider these families only in the stable regime where $N-k-2>0$.} The widths indicated above the braces vary with $N$ within each family. According to~\eqref{eq:liftable_comb_intro}, the first three diagrams form a liftable combination, so one might expect them to lift while the fourth remains unlifted.  However, the last two diagrams have the same quantum numbers and can mix. 
In general, a linear combination of these two diagrams joins the first two in the lifted combination, while the orthogonal combination remains unlifted:
\begin{align}
\text{lifted}:~
\garnetbrace{40pt}
    \begin{array}{c}
        \nddiag{3,1}\ncdots\nddiag{1,1} \\[0.5ex] 
        \nddiag{2,1}\ncdots\nddiag{1,1} \\[0.5ex] 
        \alpha\,\nddiag{1,1}\ncdots\nddiag{1,1}+\beta\,\nddiag{,1}\ncdots\nddiag{1,1}'
    \end{array}
    \qquad,\qquad
\text{unlifted}:\quad
\beta\,\nddiag{1,1}\ncdots\nddiag{1,1}-\alpha\,\nddiag{1,1}\ncdots\nddiag{1,1}'
\quad,\label{eq:intro_example_lifted_unlifted}
\end{align}
where $\alpha$ and $\beta$ are coefficients determined by diagonalizing the lifting matrix and generally depend on $N$. As we vary $N$, we thus find a sequence of lifted states and a sequence of unlifted states. Although the family structure has stabilized, the linear combinations defining these states can still vary with $N$.

In the cases studied in the main body, we will find that the $N\to\infty$ limits of this type of unlifted states are multi-supergraviton states, whereas the $N\to\infty$ limits of the lifted ones contain stringy states.\footnote{These types of states are defined precisely in Section \ref{ssec:grav_mono}.}  This is consistent with the perturbative BPS spectrum of supergravity around empty AdS consisting of supergravitons and their multi-particle states.
At finite $N$ within the stable regime, the unlifted states generically contain stringy components in addition to naive multi-supergraviton components.  We interpret the corresponding sequences as \emph{monotone sequences} which incorporate finite-$N$ corrections to their large-$N$ interpretations.  Likewise, the lifted sequences at finite $N$ generally contain naive multi-supergraviton components in addition to stringy components.
In fact, for $N>N_{\rm dB}=4h$, the states in monotone sequences always retain a nonzero naive graviton-gas component in the examples we study.  Therefore, in this region, counting supergravitons and counting monotone states give the same result.  This explains the agreement between the naive supergraviton index and the CFT index for $N>N_{\rm dB}=4h$.

As we decrease $N$ below the threshold $N_{\rm th}$, some families of diamond diagrams disappear.  This leads to the following patterns of how BPS states arise in the cases that we study:
\begin{enumerate}[(i)]
\item \label{pattern1}
The diamond diagrams in a lifted sequence become narrower until only a single width-one diamond diagram remains; see Figure~\ref{fig:fortuitous_process} for a schematic explanation.
The corresponding states have no superpartners required for lifting and are therefore BPS\@.
This BPS endpoint represents fortuitous states, since the sequence is lifted at all larger $N$, and they contribute to the mismatch between the supergraviton-gas and CFT indices.  Furthermore, that fact that these BPS states are necessarily made of width-one diamond diagrams implies R-charge concentration.

\begin{figure}[tbh]
    \centering
    \vspace{5ex}

    \newsavebox{\fortDTwo}
    \newsavebox{\fortDThree}
    \newsavebox{\fortDFour}

    \sbox{\fortDTwo}{$\vtikz[scale=0.4]{\ddiag{2,1}}$}
    \sbox{\fortDThree}{$\vtikz[scale=0.4]{\ddiag{3,1}}$}
    \sbox{\fortDFour}{$\vtikz[scale=0.4]{\ddiag{4,1}}$}

    \edef\fortHalfTwo{\the\dimexpr\wd\fortDTwo/2+4pt\relax}
    \edef\fortHalfThree{\the\dimexpr\wd\fortDThree/2+4pt\relax}
    \edef\fortHalfFour{\the\dimexpr\wd\fortDFour/2+4pt\relax}

    $\begin{NiceArray}{@{}c@{}c@{}c@{}c@{}}
        %
        %
        \makebox[2.4cm]{$\vtikz[scale=0.4]{\ddiag{1,1}}$}
        &
        \makebox[2.4cm]{$\vtikz[scale=0.4]{\ddiag{2,1}}$}
        &
        \makebox[2.4cm]{$\vtikz[scale=0.4]{\ddiag{3,1}}$}
        &
        \makebox[2.4cm]{$\vtikz[scale=0.4]{\ddiag{4,1}}$}
        \\[6pt]
        %
        %
        &
        \vtikz[scale=0.4]{\ddiag{1,1}}
        &
        \vtikz[scale=0.4]{\ddiag{2,1}}
        &
        \vtikz[scale=0.4]{\ddiag{3,1}}
        \\[6pt]
        %
        %
        & &
        \vtikz[scale=0.4]{\ddiag{1,1}}
        &
        \vtikz[scale=0.4]{\ddiag{2,1}}
    \CodeAfter
    \tikz{
        \draw[gray,thick,dashed,rounded corners=3pt]
            ([xshift=-\fortHalfTwo,yshift=3pt]1-2.north)
            rectangle
            ([xshift=\fortHalfTwo,yshift=-3pt]2-2.south);

        \draw[gray,thick,dashed,rounded corners=3pt]
            ([xshift=-\fortHalfThree,yshift=3pt]1-3.north)
            rectangle
            ([xshift=\fortHalfThree,yshift=-3pt]3-3.south);

        \draw[gray,thick,dashed,rounded corners=3pt]
            ([xshift=-\fortHalfFour,yshift=3pt]1-4.north)
            rectangle
            ([xshift=\fortHalfFour,yshift=-3pt]3-4.south);

        \node[above=5pt,font=\footnotesize] at (1-1.north) {unliftable};
        \node[above=5pt,font=\footnotesize] at (1-2.north) {lifted};
        \node[above=5pt,font=\footnotesize] at (1-3.north) {lifted};
        \node[above=5pt,font=\footnotesize] at (1-4.north) {lifted};
    }
    \end{NiceArray}$

    \par 

    \begin{tikzpicture}[x=2.4cm,y=1cm]
        \path[use as bounding box]
            (-0.5,-0.6) rectangle (3.5,2);

        \draw[-{Stealth},thick]
            (-0.85,0) -- (3.4,0) node[right] {$N$};
        \draw[-{Stealth},thick]
            (-0.85,0) -- (-0.85,1.8) node[above] {$\delta E$};

        \node[left] at (-0.85,0) {$0$};

        \draw[thick,smooth,tension=0.8]
            plot coordinates {
                (0,0)
                (1,0.8)
                (2,1.1)
                (3,1.2)
                (3.3,1.22)
            };

        \fill (0,0) circle (2pt);
        \fill (1,0.8) circle (2pt);
        \fill (2,1.1) circle (2pt);
        \fill (3,1.2) circle (2pt);

    \end{tikzpicture}

    \caption{\sl A pattern of families of diamond diagrams that leads to fortuitous states.  As we decrease $N$ (from right to left), the diamond diagrams representing lifted states get narrower, until only one width-one diagram remains, which is unliftable and represents BPS states.  The corresponding anomalous dimension $\delta E=E-E_{\rm BPS}$ as a function of $N$ is shown schematically below.}
    \label{fig:fortuitous_process}
\end{figure}
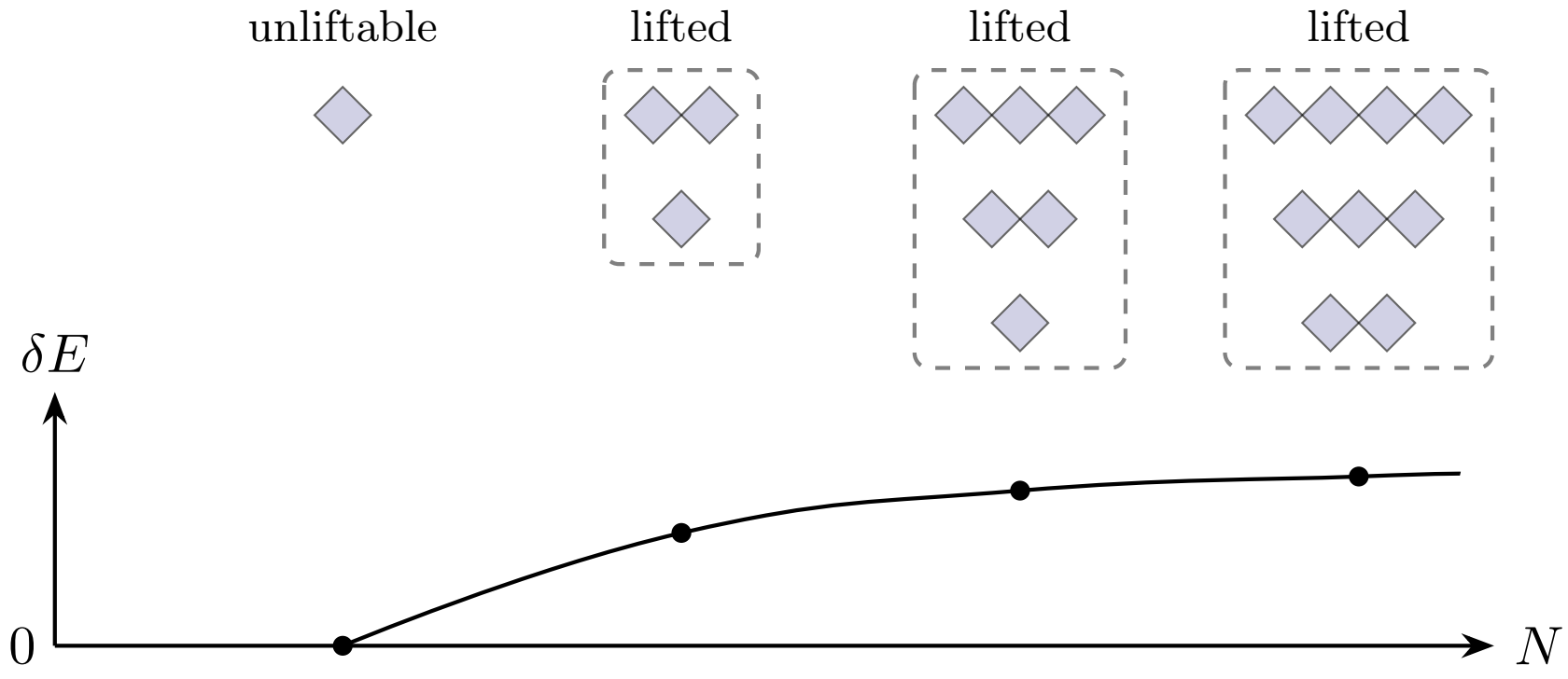

\item As we have seen in the example \eqref{eq:intro_example_lifted_unlifted}, leftover diamond diagrams forming monotone sequences are generally linear combinations of diamond diagrams, each of which gets narrower as $N$ decreases. 
At some point, we lose diamond diagrams out of which the linear combination was constructed, and hence the monotone sequence disappears.  
See Figure~\ref{fig:monotone_process} for a schematic explanation.  
We will find that, at the smallest value of $N$ for which a monotone sequence exists, the corresponding states can lose their multi-graviton component.  Such states are not captured by the supergraviton-gas index and therefore contribute to its mismatch with the CFT index.

In the examples we study, as we further decrease $N$, the lifted sequence which the orthogonal linear combination belongs to disappears without leaving a width-one diamond diagram, unlike in case \ref{pattern1}; see again Figure~\ref{fig:monotone_process}.

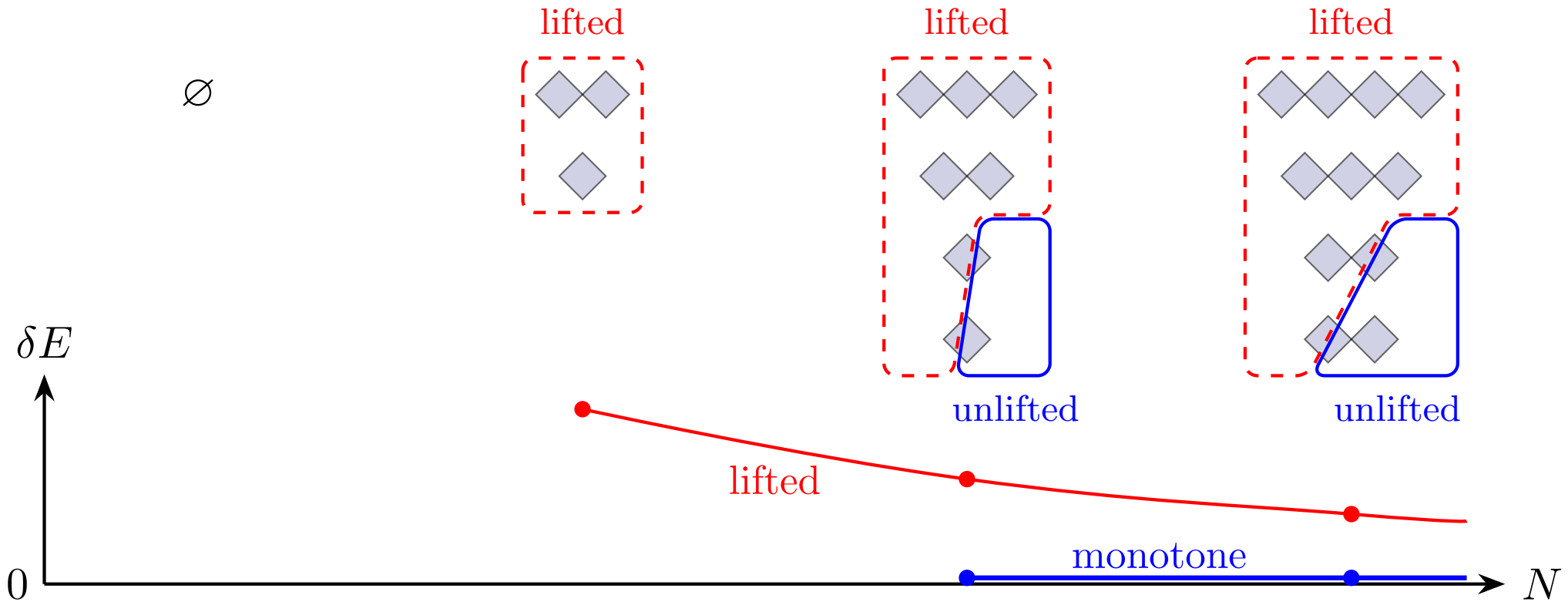
\begin{figure}[tbh]
    \centering

    \newsavebox{\monoDOne}
    \newsavebox{\monoDTwo}
    \newsavebox{\monoDThree}
    \newsavebox{\monoDFour}

    \sbox{\monoDOne}{$\vtikz[scale=0.4]{\ddiag{1,1}}$}
    \sbox{\monoDTwo}{$\vtikz[scale=0.4]{\ddiag{2,1}}$}
    \sbox{\monoDThree}{$\vtikz[scale=0.4]{\ddiag{3,1}}$}
    \sbox{\monoDFour}{$\vtikz[scale=0.4]{\ddiag{4,1}}$}

    \begin{tikzpicture}[x=3.3cm,y=1cm]
        \path[use as bounding box]
            (-0.5,-0.6) rectangle (3.5,4.6);

        \begin{scope}[every node/.style={inner sep=0pt,outer sep=0pt}]

            \node at (0,4.2) {$\varnothing$};

            \node (a1) at (1,4.2) {\usebox{\monoDTwo}};
            \node (a2) at (1,3.5) {\usebox{\monoDOne}};

            \node (b1) at (2,4.2) {\usebox{\monoDThree}};
            \node (b2) at (2,3.5) {\usebox{\monoDTwo}};
            \node (b3) at (2,2.8) {\usebox{\monoDOne}};
            \node (b4) at (2,2.1) {\usebox{\monoDOne}};

            \node (c1) at (3,4.2) {\usebox{\monoDFour}};
            \node (c2) at (3,3.5) {\usebox{\monoDThree}};
            \node (c3) at (3,2.8) {\usebox{\monoDTwo}};
            \node (c4) at (3,2.1) {\usebox{\monoDTwo}};

        \end{scope}

        \coordinate (aSE) at (a1.north east |- a2.south);
        \coordinate (bSE) at (b1.north east |- b3.south);
        \coordinate (cSE) at (c1.north east |- c3.south);

        \coordinate (b2b3) at ($(b2.south)!0.5!(b3.north)$);
        \coordinate (c2c3) at ($(c2.south)!0.5!(c3.north)$);
        
    
        \newcommand{\pad}{3pt} 
        \newcommand{\corners}{3pt} 
        \newcommand{\shift}{0.5pt} 
        \newcommand{\tiltone}{3pt}
        \newcommand{\tilttwo}{10pt}

        \draw[red,thick,dashed,rounded corners=\corners]
            ([xshift=-\pad,yshift=\pad]a1.north west)
            rectangle
            ([xshift=\pad,yshift=-\pad]aSE);
    
        \draw[red,thick,dashed,rounded corners=\corners]
            ([xshift=-\pad,yshift=\pad]b1.north west)
            -- ([xshift=\pad,yshift=\pad]b1.north east)
            -- ([xshift=\pad,yshift=\shift]b1.east |- b2b3)
            -- ([xshift={\tiltone-\shift},yshift=\shift]b2b3)
            -- ([xshift={-\tiltone-\shift},yshift=-\pad]b4.south)
            -- ([xshift=-\pad,yshift=-\pad]b1.west |- b4.south)
            -- cycle;

        \draw[red,thick,dashed,rounded corners=\corners]
            ([xshift=-\pad,yshift=\pad]c1.north west)
            -- ([xshift=\pad,yshift=\pad]c1.north east)
            -- ([xshift=\pad,yshift=\shift]c1.east |- c2c3)
            -- ([xshift={\tilttwo-\shift},yshift=\shift]c2c3)
            -- ([xshift={-\tilttwo-\shift},yshift=-\pad]c4.south)
            -- ([xshift=-\pad,yshift=-\pad]c1.west |- c4.south)
            -- cycle;

        \draw[blue,thick,rounded corners=\corners]
            ([xshift={\tiltone+\shift},yshift=-\shift]b2b3)
            -- ([xshift=\pad,yshift=-\shift]b1.east |- b2b3)
            -- ([xshift=\pad,yshift=-\pad]b1.east |- b4.south)
            -- ([xshift={-\tiltone+\shift},yshift=-\pad]b4.south)
            -- cycle;

        \draw[blue,thick,rounded corners=\corners]
            ([xshift={\tilttwo+\shift},yshift=-\shift]c2c3)
            -- ([xshift=\pad,yshift=-\shift]c1.east |- c2c3)
            -- ([xshift=\pad,yshift=-\pad]c1.east |- c4.south)
            -- ([xshift={-\tilttwo+\shift},yshift=-\pad]c4.south)
            -- cycle;

        \node[red,above=5pt,font=\footnotesize] at (a1.north) {lifted};
        \node[red,above=5pt,font=\footnotesize] at (b1.north) {lifted};
        \node[red,above=5pt,font=\footnotesize] at (c1.north) {lifted};
        
        \coordinate (bBlueL) at
            ([xshift={-\tiltone+\shift},yshift=-\pad]b4.south);
        \coordinate (bBlueR) at
            ([xshift=\pad,yshift=-\pad]b1.east |- b4.south);
        
        \coordinate (cBlueL) at
            ([xshift={-\tilttwo+\shift},yshift=-\pad]c4.south);
        \coordinate (cBlueR) at
            ([xshift=\pad,yshift=-\pad]c1.east |- c4.south);
        
        \node[blue,below=1pt,xshift=3pt,font=\footnotesize]
            at ($(bBlueL)!0.5!(bBlueR)$) {unlifted};
        
        \node[blue,below=1pt,xshift=3pt,font=\footnotesize]
            at ($(cBlueL)!0.5!(cBlueR)$) {unlifted};
            
        \draw[-{Stealth},thick]
            (-0.4,0) -- (3.4,0) node[right] {$N$};

        \draw[-{Stealth},thick]
            (-0.4,0) -- (-0.4,1.8) node[above] {$\delta E$};

        \node[left] at (-0.4,0) {$0$};

        \draw[red,thick,smooth,tension=0.8]
            plot coordinates {
                (1,1.5)
                (2,0.9)
                (3,0.6)
                (3.3,0.54)
            };

        \fill[red] (1,1.5) circle (2pt);
        \fill[red] (2,0.9) circle (2pt);
        \fill[red] (3,0.6) circle (2pt);

        \begin{scope}[yshift=1.5pt]
            \draw[blue,very thick] (2,0) -- (3.3,0);

            \fill[blue] (2,0) circle (2pt);
            \fill[blue] (3,0) circle (2pt);

            \node[red,below] at (1.5,1.1) {\small lifted};
            \node[blue,above] at (2.5,-0.05) {\small monotone};
        \end{scope}

    \end{tikzpicture}

    \caption{\sl A pattern of families of diamond diagrams that leads to monotone sequences.  Dashed red contours indicate sets of diamond diagrams that form lifted multiplets, and solid blue contours indicate unlifted diamond diagrams. The partial enclosure of diagrams schematically indicates that the actual lifted and unlifted states are linear combinations of the corresponding strand-basis states. For large enough $N$, there are lifted combinations of diamond diagrams and unlifted diamond diagrams, both generally made of linear combinations of strand-basis states.  As we decrease $N$ (from right to left), diamond diagrams get narrower and, at some point, the unlifted linear combination of diamond diagrams (monotone states) disappears.
    }
    \label{fig:monotone_process}
\end{figure}

\item 
There are also more trivial unlifted sequences which do not mix with one another and have only multi-graviton components.  They are naive multi-graviton states for all $N$.
\end{enumerate}

As we increase $N$, there are three kinds of sequences: ones that remain unlifted  throughout (diamond diagrams), ones that remain lifted throughout (garnet diagrams), and ones that begin unlifted (diamond diagrams) and subsequently lift (garnet diagrams).  
A diamond may therefore become a garnet, but a garnet remains a garnet forever.
Thus the title ``Garnets are forever''.

\bigskip
The plan of the rest of the paper is as follows.
In Section~\ref{sec:background}, we discuss background on the BPS states of the D1-D5 CFT\@.   In particular, we introduce diamond and garnet diagrams which play a crucial role in identifying liftable and unliftable states.
In Section~\ref{sec:genN_h=1_j=0}, we study the structure of lifting as $N$ is varied, focusing on primary states with $(h,j)=(1,0)$. We combine the diamond diagram techniques and conformal perturbation theory, to find that the eigenstates of the deformed Hamiltonian can be organized into lifted and monotone sequences in $N$.
In Section~\ref{sec:Fortuity}, we first study states with $(h,j)=(\frac32,\frac12)$ and find the same pattern as in Section \ref{sec:genN_h=1_j=0}.  Then we proceed to study states with $(h,j)=(2,0)$.  We find that, as we decrease~$N$ below a threshold, some lifted states become BPS due to the sudden absence of superpartner diagrams, giving a diamond diagrammatic origin of fortuity.
In Section~\ref{sec:conc}, we discuss our findings and make concluding remarks.
In the Appendices, we present details of the results given in the main body.
In particular, the last three appendices contain the explicit states with $(h,j)=(1,0)$, $(\frac32,\frac12)$, and $(2,0)$ that we used.

\bigskip
\noindent
{\it Note added:}  
As this paper was nearing completion, we were informed that Chi-Ming Chang and Haoyu Zhang independently had obtained results that partially overlap with and are complementary to ours \cite{Chang:2026oeo}.

\section{Background}
\label{sec:background}

\subsection{The D1-D5 CFT and its free point}
\label{ssec:D1D5CFT}

Here we briefly review the D1-D5 CFT and the structure of 1/4-BPS states, focusing on aspects directly relevant to the current paper.  
For more detail, see \cite{Hughes:2025tdy,Hughes:2026qqn}.\footnote{For an introduction to the D1-D5 CFT, see for example \cite{Avery:2010qw,David:2002wn}.}  Our conventions follow those in \cite{Hughes:2026qqn}.

The D1-D5 CFT on $T^4$ is a $d=2$, $\cN=(4,4)$ supersymmetric CFT, and at a point (the free point) in its moduli space it is a free symmetric orbifold ${\rm Sym}^N(T^4)$ theory.  The seed theory of the symmetric orbifold is the $T^4$ sigma model defined on a spatial $S^1$ and contains 4 free bosons $X^{\Ad A}$, 4 left-moving free fermions $\psi^{\alpha\Ad}$ and 4 right-moving free  fermions $\psit^{\alphad\Ad}$. The theory has $SU(2)_L\times SU(2)_R$ R-symmetry, for which $\alpha=\pm,\alphad=\dot{\pm}$  are doublet indices.  On the other hand, $A=1,2$ and $\Ad=\dot{1},\dot{2}$ are doublet indices for an ``internal'' $SU(2)_1^{int}\times SU(2)_2^{int}$, which is not exactly a symmetry of the theory\footnote{It is broken by compactification to $T^4$ due to states carrying non-trivial momentum and winding on the torus.   However, if we only consider states that have zero momentum and winding, which we do in the current paper, it can be regarded as a symmetry.  \label{ftnt:su(2)}} but can still be used to organize states.
We work in the NS sector in which fermions are anti-periodic on the~$S^1$.

The Hilbert space of the symmetric orbifold theory decomposes into twist sectors $H_\nu$ labeled by integer partitions $\nu=\{n_k\}$ of $N$ satisfying $\sum_{k=1}^N k n_k=N$ \cite{Dijkgraaf:1996xw,Chang:2025rqy}. In the twist sector~$\nu$, there are $n_k$ strands of length~$k=1,\dots,N$, the total number of strands being $n=\sum_{k=1}^N n_k$. The Hilbert space $H_{(k)}$ on a strand of length~$k$ is that of the seed theory on a $k$-times longer spatial $S^1$, with the constraint $L_0-\bar{L}_0\in\bbZ$. The decomposition of the full Hilbert space of the ${\rm Sym}^N(T^4)$ theory is
\begin{align}
H\big({\rm Sym}^N (T^4)\big)
=
\bigoplus_\nu \bigotimes_{k=1}^N
\Bigl(\,
\underbrace{H_{(k)}\otimes\cdots\otimes H_{(k)}}_{n_k}
\,\Bigr)_{\text{$S_{n_k}$-inv}}\, ,
\label{eq:H(Sym^N(T^4))}
\end{align}
where $(~)_{\text{$S_n$-inv}}$ means the $S_n$-invariant subspace of an $n$-fold tensor product space.

On the $I$-th strand of length $k_I$ ($I=1,\dots,n$), the expansion modes of the fields $\partial X^{\Ad A}$, $\psi^{\alpha \Ad}$, $\bar\partial X^{\Ad A}$, $\psit^{\alphad\Ad}$ are
\begin{align}
\alpha^{\Ad A[I]}_{s},\quad
\psi^{\alpha \Ad [I]}_{s},\quad
\tilde\alpha^{\Ad A[I]}_{s},\quad
\psit^{\alphad \Ad[I]}_{s},
\label{eq:alpha_psi}
\end{align}
where $s={r\over k_I}$ with $r\in\bbZ$ for bosonic modes
and $r\in\bbZ+\frac12$ for fermionic modes.
The CFT has a contracted large $\cN=(4,4)$ superconformal algebra, whose generators are the diagonal sums of (some of) the above generators over all strands, as well as other generators:
\begin{align}
\alpha^{\Ad A({\rm T})}_r,\quad
\psi^{\alpha \Ad ({\rm T})}_{r+\half},\quad
L_r^{({\rm T})},\quad
J_r^{a({\rm T})},\quad
G_{r+\half}^{\alpha A({\rm T})},
\label{eq:affine_gens}
\end{align}
where $r\in\bbZ$ and $a=\pm,3$.    Here (T) means `total'; total generators are a sum of strand-wise generators: $\cO_r^{(\rm T)}=\sum_{I=1}^n \cO_r^{[I]}$. We will refer to the generators \eqref{eq:affine_gens} as affine generators.  
There are also right-moving affine generators, which are denoted with a tilde.  For more detail about the algebra of the CFT, see Appendix \ref{app:A}.

In the free theory, the action of the aforementioned $SU(2)_2^{int}$ ``symmetry''\footnote{See footnote \ref{ftnt:su(2)}.} can be resolved into independent actions of
\begin{align}
 SU(2)_2^B\times SU(2)_2^F\times \widetilde{SU}(2)_2^B \times \widetilde{SU}(2)_2^F,
 \label{eq:SU(2)_2_decomposition}
\end{align}
which act on the $\Ad$ indices of $\alpha^{\Ad A}$, $\psi^{\alpha \Ad}$, $\tilde{\alpha}^{\Ad A}$, and $\psit^{\alphad \Ad}$, respectively. The fermionic factors $SU(2)_2^F$, $\widetilde{SU}(2)_2^F$
have separately conserved holomorphic and antiholomorphic currents.
On the other hand, the bosonic factors $SU(2)_2^B$, $\widetilde{SU}(2)_2^B$
do not separately have corresponding local chiral currents, but their diagonal subgroup has a conserved non-chiral Noether current in the free-field description.
In this paper, we restrict to states in which the right-moving bosonic oscillators are in their vacuum.  In this situation, $\widetilde{SU}(2)_2^B$ acts trivially, and the diagonal bosonic current measures the ${SU}(2)_2^B$ charge.
We denote by $K^a_2$ the sum of the diagonal bosonic current and the left-moving fermionic current, and by $\Kt^a_2$ the right-moving fermionic current.  Thus their conserved charges generate the following actions in the present situation:
\begin{align}
  K^a_2:~ (SU(2)_2^F\times SU(2)_2^B)_{\rm diag}\eqcolon SU(2)_2,\qquad
  \Kt^a_2:~ \widetilde{SU}(2)_2^F \eqcolon \widetilde{SU}(2)_2.\label{eq:def_K2,Kt2}
\end{align}
$SU(2)_2$ acts on the $\Ad$ indices of $\alpha^{\Ad A},\psi^{\alpha \Ad}$, while $\widetilde{SU}(2)_2$ acts on the $\Ad$ index of $\psit^{\alphad \Ad}$.
Likewise, the action of $SU(2)_1^{int}$ can be resolved into independent bosonic actions as
\begin{align}
 SU(2)_1^B\times \widetilde{SU}(2)_1^B,
 \label{eq:SU(2)_1_decomposition}
\end{align}
acting on the $A$ indices of $\alpha^{\Ad A}$ and $\tilde{\alpha}^{\Ad A}$, respectively.  We denote by $K^a_1$ the non-chiral conserved current for the diagonal rotation.  In the current situation, its conserved charge generates the following action:
\begin{align}
  K^a_1 :~ SU(2)_1^B \eqcolon SU(2)_1,
  \label{eq:alg_for_su(2)_1}
\end{align}
acting on the $A$ index of $\alpha^{\Ad A}$.

Left affine primary states are those annihilated by all positive left-moving affine modes and by $J^+_0$. Left chiral states are those saturating the unitarity bound $h=m=j$, where $h$ and $m$ are eigenvalues of $L_0$ and $J_0^3$ respectively, and $j$ is the $SU(2)_L$ spin.\footnote{A chiral state is not necessarily an affine primary state.  For example, among the single-strand chiral states
\eqref{eq:chiral_states}, only $\ket*{-}_k$ and $\ket*{\dot{-}}_k$ are affine primaries.} Right affine primary and right chiral states are similarly defined.  On a single strand of length $k$, chiral states are given by
\begin{subequations} \label{eq:chiral_states}
\begin{align}
\text{Left-moving:}\qquad
\ket{\pm}_k~:~h=j=m=\frac{k\pm 1}{2},\qquad \ket*{\Ad}_k: \quad h=j=\mt=\frac{k}{2},
 \label{eq:chiral_states_left}
 \\
\text{Right-moving:}\qquad
\ket*{\dot\pm}_k~:~ \htilde=\jt=\mt=\frac{k\pm 1}{2},\qquad
 \ket*{\Ad}_k:\quad  \htilde=\jt=\mt=\frac{k}{2}.
 \label{eq:chiral_states_right}
\end{align}
\end{subequations}
The left-moving chiral states $\ket*{\dot{1}}_k^{\rm left}$, $\ket*{\dot{2}}_k^{\rm left}$ also have $m_2=\frac12,-\frac12$, respectively, where $m_2$ is the $K^3_2$ charge. Likewise, $\ket*{\dot{1}}_k^{\rm right},\ket*{\dot{2}}_k^{\rm right}$ have $\mt_2=\frac12,-\frac12$, respectively, where $\mt_2$ is the $\Kt^3_2$ charge.
The unique NS vacuum with $h=j=\htilde=\jt=0$ is in the untwisted sector with $n_k=N\delta_{k,1}$ and is given by $\bigotimes_{I=1}^N \ket*{-\dot{-}}_1^{[I]}$, where $\ket*{-\dot{-}}_k\equiv \ket{-}_k\ket*{\dot{-}}_k$. The single-strand chiral states $\ket*{-\mid}_k$ are generated from vacuum strands $\ket*{-\mid}_1$ by the twist operators $\sigma_k^{+\pld}$.

In the $T^4$ theory, states factorize into left- and right-moving parts and we can therefore talk about left- and right-moving strands separately, as we are already doing above.  In our convention, the one-sided strands $\ket*{\alpha}_k,\ket*{\alphad}_k$ (where $\alpha=\pm,\alphad=\dot{\pm}$) are taken bosonic and $\ket*{\Ad}_k^{\rm left},\ket*{\Ad}_k^{\rm right}$ fermionic.  This is consistent with the statistics of the total left-right strand being always given by $(-1)^{2(m-\tilde{m})}$.

In this paper we focus on the 1/4-BPS sector of the CFT\@.
At the free symmetric orbifold point, the states in the BPS Hilbert space
\begin{align}
H_N \equiv \eval{H\big({\rm Sym}^N(T^4)\big)}_{\rm BPS} \ ,
\end{align}
are obtained by arbitrarily exciting each strand with the left-moving modes \eqref{eq:alpha_psi} while requiring the right-moving part to remain chiral.   
If we focus on one strand of length $k$, the space of BPS states on it is the direct product $V_k\otimes \Vt$,
where
\begin{align}
V_k={\rm span}\{\cO\ket{\alpha}_k, \cO\ket*{\Ad}_k\}_\cO \ ,
\end{align}
is the left-moving Hilbert space with $\cO$ representing arbitrary products of the oscillator modes \eqref{eq:alpha_psi}, while 
\begin{align}
\Vt={\rm span}\{\ket*{\alphad},\ket*{\Ad}\} \ ,
\label{eq:Vt_def}
\end{align}
is the space of right-moving chiral states. The free-theory BPS states of the full theory are obtained by tensoring BPS strands so that the total length is~$N$.
Some comments about $\Vt$ are in order:
We defined $\Vt$ without a strand-length label $k$.  The strand length is determined by the left-moving factor with which the right-moving state is paired. Consequently, the charges of the right-moving state depend on the value of $k$ carried by that left-moving factor, according to \eqref{eq:chiral_states_right}.
Note also that $\Vt$, spanned by 2 bosonic and 2 fermionic basis vectors, furnishes the fundamental representation of $u(2|2)$.

\begin{figure}
\begin{center}
\begin{tikzpicture}[scale=1.3]
\draw (0  ,0) rectangle +(1ex,1ex);
\draw (1ex,0) rectangle +(1ex,1ex);
\draw (2ex,0) rectangle +(1ex,1ex);
\draw (3ex,0) rectangle +(1ex,1ex);
\draw (4ex,0) rectangle +(1ex,1ex);
\draw (5ex,0) rectangle +(1ex,1ex);
\draw (6ex,0) rectangle +(1ex,1ex);
\draw (7ex,0) rectangle +(1ex,1ex);
\draw (8ex,0) rectangle +(1ex,1ex);
\draw (0  ,-1ex) rectangle +(1ex,1ex);
\draw (1ex,-1ex) rectangle +(1ex,1ex);
\draw (2ex,-1ex) rectangle +(1ex,1ex);
\draw (3ex,-1ex) rectangle +(1ex,1ex);
\draw (4ex,-1ex) rectangle +(1ex,1ex);
\draw (5ex,-1ex) rectangle +(1ex,1ex);

\draw (0,-2ex) rectangle +(1ex,1ex);
\draw (1ex,-2ex) rectangle +(1ex,1ex);
\draw (0,-3ex) rectangle +(1ex,1ex);
\draw (1ex,-3ex) rectangle +(1ex,1ex);
\draw (0,-4ex) rectangle +(1ex,1ex);
\draw (1ex,-4ex) rectangle +(1ex,1ex);
\draw (0,-5ex) rectangle +(1ex,1ex);

\draw[densely dashed] (0,1ex) -- +(12ex,0);
\draw[densely dashed] (0,-1ex) -- +(12ex,0);
\draw[densely dashed] (0,0) --   +(0,-8ex);
\draw[densely dashed] (2ex,0) -- +(0,-8ex);

\draw[latex-latex] (11ex,1ex) -- +(0,-2ex) node [midway,right] {$2$};
\draw[latex-latex] (0,-7ex) -- +(2ex,0) node [midway,below] {$2$};
\end{tikzpicture}
    \caption{\sl The form of a Young diagram $\lambda$ satisfying the $(2|2)$-hook condition in \eqref{eq:SW_decomp_N}.  In an equation, the condition is $\lambda_3\le 2$, where $\lambda_i$ is the length of the $i$th row.}
    \label{fig:(2|2)-hook_cond}
\end{center}
\end{figure}
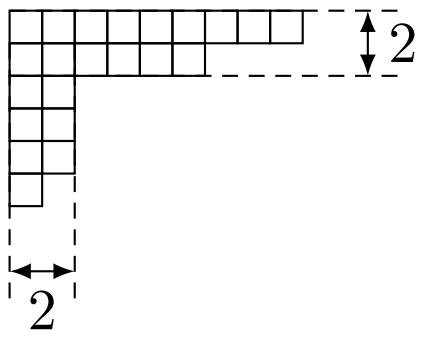

In \cite{Hughes:2026qqn, Hughes:2025oxu}, a framework to organize 1/4-BPS states of the $T^4$ symmetric orbifold theory based on the Schur-Weyl duality \cite{Fulton:1991} was developed.    For this, it is convenient to introduce the BPS `Fock space', obtained by summing over all possible values of~$N$:
\begin{align}
\cH=\bigoplus_{N=1}^\infty H_N.
\label{eq:Fock_space_1}
\end{align}
In this space, there are no constraints on either the number of strands or their lengths. Let us also introduce the single-strand left-moving Hilbert space obtained by summing over all possible strand lengths:
\begin{align}
V\equiv \bigoplus_{k=1}^\infty V_k
={\rm span}\{\cO\ket{\alpha}_k,\cO\ket*{\Ad}_k\}_{\cO,k}~.
\end{align}
%
In \cite{Hughes:2026qqn, Hughes:2025oxu}, the Fock space \eqref{eq:Fock_space_1} was written in the following alternative form, which we refer to as the ``Schur-Weyl decomposition'':
\begin{align}
\cH=\bigoplus_{\lambda\in H(2|2)} V_\lambda \otimes \Vt_\lambda~,
\label{eq:SW_decomp_N}
\end{align}
where $\lambda$ runs over all Young diagrams of the `$(2|2)$-hook' type, which we denote by $\lambda\in H(2|2)$; see Figure~\ref{fig:(2|2)-hook_cond}. The Young diagram $\lambda$ may have an arbitrary number $n$ of boxes, each of which corresponds to a strand. $V_\lambda$ is the subspace of $V^{\otimes n}$ transforming under $S_n$ permutations of the $n$ tensor factors according to the symmetry specified by $\lambda$, and likewise $\Vt_\lambda\subset \Vt^{\otimes n}$ denotes the corresponding subspace in the right-moving sector.  We refer to the spaces labeled by $\lambda$ as ``$\lambda$-sectors''.

%

The BPS Hilbert space $H_N$ for given $N$ can be obtained from \eqref{eq:SW_decomp_N} by projecting it to the space with total strand length $N$. This requires $\lambda$ to have $n\le N$ boxes.
For example, for $N=2$, we find the following decomposition of the Hilbert space:
\begin{align}
H_2
&=
\underbrace{(V_{\sydiagram{2}}\otimes \Vt_{\sydiagram{2}})
\oplus
(V_{\sydiagram{1,1}}\otimes \Vt_{\sydiagram{1,1}})}_{N=(1,1)}
\oplus
\underbrace{(V_{\sydiagram{1}}\otimes \Vt_{\sydiagram{1}})}_{N=(2)}.
\label{eq:H_N=2}
\end{align}
Then $V_{\sydiagram{2}}$  and  $V_{\sydiagram{1,1}}$ are symmetric and antisymmetric projections of $(V_1)^{\otimes 2}$, while
$V_{\sydiagram{1}}=V_2$. Likewise,
$\Vt_{\sydiagram{2}}$ and $\Vt_{\sydiagram{1,1}}$
are symmetric and antisymmetric projections of $(\Vt)^{\otimes 2}$, while
$\Vt_{\sydiagram{1}}=\Vt$.\footnote{Recall that the right-moving space $\Vt$ does not carry a strand-length index.} 
In the $N=2$ case, for given $\lambda$, the twist sector is uniquely determined, as indicated in \eqref{eq:H_N=2} by the labels $N=(1,1)$ and $N=(2)$ displayed below the corresponding expressions, which list the strand lengths.\footnote{This is a different parametrization of the integer partitions of $N$ from the one in terms of $\nu$ introduced in \eqref{eq:H(Sym^N(T^4))}.}
This is not more generally the case; for example, for $N=4$, the spaces $V_{\sydiagram{2}}$ and $V_{\sydiagram{1,1}}$ each include two twist sectors, $N=(3,1)$ and $N=(2,2)$, and therefore
\begin{align}\YTscriptsize
H_4
&\supset
(V_{\sydiagram{2}}\otimes \Vt_{\sydiagram{2}})
\oplus
(V_{\sydiagram{1,1}}\otimes \Vt_{\sydiagram{1,1}})
\notag\\
&
=
(V^{(3,1)}_{\sydiagram{2}}\otimes \Vt_{\sydiagram{2}})
\oplus
(V^{(2,2)}_{\sydiagram{2}}\otimes \Vt_{\sydiagram{2}})
\oplus
(V^{(3,1)}_{\sydiagram{1,1}}\otimes \Vt_{\sydiagram{1,1}})
\oplus
(V^{(2,2)}_{\sydiagram{1,1}}\otimes \Vt_{\sydiagram{1,1}}) \ .
\end{align}
The right-moving spaces do not need the twist sector labels, because $\Vt$ does not care about the strand length.

As another example, the decomposition for the $N=3$ case is
\begin{align}
H_3
&=
\YTscriptsize
\overbrace{(V_{\sydiagram{3}}\otimes \Vt_{\sydiagram{3}})
\oplus
(V_{\sydiagram{2,1}}\otimes \Vt_{\sydiagram{2,1}})_{\text{$S_3$-inv}}^{}
\oplus
(V_{\sydiagram{1,1,1}}\otimes \Vt_{\sydiagram{1,1,1}})}^{N=(1,1,1)}
\notag\\[0.5ex]
&\qquad\qquad
\oplus
\underbrace{(V_{\sydiagram{2}}\otimes \Vt_{\sydiagram{2}})
\oplus
(V_{\sydiagram{1,1}}\otimes \Vt_{\sydiagram{1,1}})}_{N=(2,1)}
\oplus
\underbrace{(V_{\sydiagram{1}}\otimes \Vt_{\sydiagram{1}})}_{N=(3)} \ .
\label{eq:H_N=3}
\end{align}
The meaning of $V_\lambda,\Vt_\lambda$ is similar to the $N=2$ case:
$V_{\sydiagram{3}},V_{\sydiagram{2,1}},V_{\sydiagram{1,1,1}}$ are subspaces of $(V_{(1)})^{\otimes 3}$ that furnish corresponding representations of $S_3$;
$V_{\sydiagram{2}},V_{\sydiagram{1,1}}$ are subspaces of $V_{(1)}\otimes V_{(2)}$ furnishing corresponding representations of $S_2$; and $V_{\sydiagram{1}}=V_{(3)}$. The right-moving version is similar. A new feature, however, is that the $\lambda=\YTnormalsize\ydiagram{2,1}$ representation of $S_3$ is two-dimensional and therefore $V_{\sydiagram{2,1}}$ means two subspaces of $(V_{(1)})^{\otimes 3}$ that furnish this $S_3$ representation.  This is why in \eqref{eq:H_N=3} we have to take the $S_3$-invariant part of the product of $V_{\sydiagram{2,1}}\otimes \Vt_{\sydiagram{2,1}}$ for overall $S_3$ invariance.  This point will be discussed in concrete examples later.

\subsection{Lifting}
\label{ssec:lifting}

While the $1/4$-BPS spectrum of the free theory $\Sym^N(T^4)$ is simple, it is not representative of the spectrum at a generic point in the moduli space. The D1-D5 CFT on $T^4$ has 20 exactly marginal operators which preserve its superconformal symmetry algebra. Deforming the free theory by a particular twist-2 exactly marginal operator -- one that is a singlet under all $SU(2)$s of the theory -- given by\footnote{We note that for us the deformation operator has norm $|D|0\rangle|^2=2$, for example, as used in \cite{Guo:2019ady,Guo:2020gxm}.}
\begin{equation} \label{eq:deform_op}
    D(z,\zt) = \frac14 \ep_{AB} \ep_{\alpha\beta}\ep_{\ad\bd}\, G^{\alpha A}_{-\frac12} \tilde{G}^{\ad B}_{-\frac12} \sigma^{\beta\bd}_2 (z,\zt) = \ep_{AB}\, G^{- A}_{-\frac12} \tilde{G}^{\mid B}_{-\frac12} \sigma^{+\pld}_2 (z,\zt) \ ,
\end{equation}
partially lifts the $1/4$-BPS spectrum. This lifting occurs due to the recombination of some short supersymmetry multiplets into long multiplets, whose states can develop anomalous dimensions and become non-BPS\@. In conformal perturbation theory the right-moving supercharges admit an expansion in the coupling $g$ associated with \eqref{eq:deform_op}
\begin{equation} \label{eq:Gt_expansion}
    \tilde{G}^{\ad A}(g) = \tilde{G}^{\ad A(0)} + g\tilde{G}^{\ad A(1)} + \cdots \ ,
\end{equation}
where $\tilde{G}^{\ad A(0)}$ are nothing but the free-theory supercharges which annihilate any states whose right-moving part is made up of chiral strands \eqref{eq:chiral_states_right}: i.e.~in the NS sector
\begin{equation} \label{eq:free_BPS_def}
    \tilde{G}^{\pmd A(0)}_{\mp \frac12} \ket*{\psi^{(0)}} = 0 \ .
\end{equation}
Lifting already occurs when considering the action of the first-order deformation of the supercharge $\tilde{G}^{\ad A(1)}$. Also taking into account the expansion of states under this deformation $\ket*{\psi(g)} = \ket*{\psi^{(0)}} + g\ket*{\psi^{(1)}} + \cdots$, we find that the effect of deforming the theory at first order in $g$ is captured by the action of the so-called Gava-Narain operator~\cite{Gava:2002xb} on the free-theory BPS spectrum:
\begin{equation} \label{eq:GN_psi_def}
    \cGt^{\ad A} \ket*{\psi^{(0)}} \equiv \tilde{G}^{\ad A(1)}\ket*{\psi^{(0)}} + \tilde{G}^{\ad A(0)}\ket*{\psi^{(1)}} \ ,
\end{equation}
where explicitly~\cite{Gava:2002xb,Guo:2019pzk}
\begin{equation} \label{eq:GN_def}
    \tilde{\cG}^{\ad A} =  \cP_{(\ad)} \big(G^{+A}_{-\frac12} \sigma_2^{-\alphad}\big)(z,\zt) = - \cP_{(\ad)} \big(G^{-A}_{-\frac12} \sigma_2^{+\ad}\big)(z,\zt) \ ,
\end{equation}
with $\cP_{\!(\pmd)}$ being a projection onto states with free-theory dimension $\tilde{h}\pm\frac12$ when $\tilde{\cG}^{\pmd A}$ acts on a state of free-theory dimension $\tilde{h}=\jt$.
It was shown in \cite{Guo:2019pzk} that the Gava-Narain operator \eqref{eq:GN_def} is responsible for generating lifted long supersymmetry multiplets from four short free-theory multiplets. Lifted BPS states of the free theory develop anomalous dimensions starting at second order in the deformation parameter: \textit{i.e.} $(h,\frac{N}{4}) \to (h+\delta h^{(2)},\frac{N}{4}+\delta \tilde{h}^{(2)})$, where $\delta h = \delta \tilde{h}$ since the spin $h-\tilde{h} \in \mathbb{Z}$ cannot vary continuously. This multiplet recombination will be discussed in more detail in Section~\ref{ssec:Diam_Garn} in conjunction with constraints coming from representation theory. 
For the set of free-theory BPS states $\{\ket*{\psi_{\mu}^{(0)}}\}$ with fixed quantum numbers $(h,j;\tilde{h}=\jt,\jt)$, the second-order lifting matrix~\cite{Hampton:2018ygz,Guo:2019pzk,Benjamin:2021zkn} is
\begin{align}
    E^{(2)}_{\mu\nu} &= \pi^2g^2\Bigg[\sum_{\substack{\phi:h_{\phi}=h\\\tilde{h}_{\phi}=\tilde{h}+1/2}} \!\!\big\langle\psi_{\mu}\big| \cGt^{\mid 1}(1,1) \big| \phi\big\rangle \big\langle \phi\big| \cGt^{\pld 2}(1,1) \big|\psi_{\nu}\big\rangle \nonumber\\[-3ex]
    &\hspace{3.5cm}+ \!\!\sum_{\substack{\phi:h_{\phi}=h\\\tilde{h}_{\phi}=\tilde{h}-1/2}} \!\!\big\langle\psi_{\mu}\big| \cGt^{\pld 2}(1,1) \big| \phi\big\rangle \big\langle \phi\big| \cGt^{\mid 1}(1,1) \big|\psi_{\nu}\big\rangle \Bigg] \ .\label{eq:lifting_matrix_def}
\end{align}
The eigenvalues of this lifting matrix are simply the second-order anomalous dimensions $\delta h^{(2)}_{\mu}$ of the eigenstates formed from the $\{\ket*{\psi_{\mu}^{(0)}}\}$. If $\delta h^{(2)}=0$ then the corresponding eigenstate is annihilated by the Gava-Narain operator and remains BPS in the deformed theory, while if $\delta h^{(2)}>0$ then the associated eigenstate is part of a lifted long multiplet generated by $\tilde{\cG}^{\ad A}$ and is therefore non-BPS in the deformed theory. It is always possible for a state that is unlifted at second order to become lifted at higher orders, though no example in this theory is known.\footnote{See \cite{Chang:2025mqp,Choi:2025bhi,Li:2026eub,Kim:2026rnx} for recent studies of higher-order lifting in $\cN=4$ SYM.}

The main technical challenges of calculating second-order anomalous dimensions and the associated eigenstates are due to both the exponentially growing (with level $h$) free-theory BPS spectrum and the fact that the 3-point functions in \eqref{eq:lifting_matrix_def} involve twist operators. The highly degenerate free-theory spectrum can be substantially mitigated by taking full advantage of the symmetries which govern the BPS spectrum at this order in conformal perturbation theory: this is the topic of Section~\ref{ssec:Diam_Garn}. Twist operator correlation functions in symmetric orbifold theories have been studied for many years and our calculations directly used the techniques and results of~\cite{Lunin:2000yv,Lunin:2001pw,Dei:2019osr,Fabri:2025rok,Burrington:2015mfa}. Clear explanations of the steps required for the computation of 3-point functions relevant to lifting calculations, i.e.~those in \eqref{eq:lifting_matrix_def}, can be found for example in~\cite{Bintanja:2026uwk,Fabri:2025rok} to which we refer the interested reader.

\subsection{Diamonds and garnets}
\label{ssec:Diam_Garn}

Here we review the representation theory of the $\scrA$- and $\scrG$-algebras relevant for the lifting.  Free-theory BPS states are unlifted and lifted at the level of $\scrA$-multiplets (``diamond diagrams'') and $\scrG$-multiplets (``garnet diagrams''), respectively.  This has been discussed in detail in \cite{Hughes:2026qqn} but here we also present explicit examples.

\subsubsection*{Diamonds}

The $(2|2)$-dimensional space $\Vt$ \eqref{eq:Vt_def} of the right-moving single-strand chiral states furnishes the fundamental representation of $u(2|2)$.
In the decomposition of the Hilbert space such as \eqref{eq:H_N=2} and  \eqref{eq:H_N=3}, the right-moving space $\Vt_\lambda$ furnishes the representation of $u(2|2)$ labeled by the Young diagram $\lambda$ (which follows from the Schur-Weyl duality).  For example, in \eqref{eq:H_N=2}, $\YTscriptsize\Vt_{\sydiagram{2}}$ and $\Vt_{\sydiagram{1,1}}$ furnish the $\YTnormalsize\nydiagram{2}$ and $\nydiagram{1,1}$ representations of $u(2|2)$.
Although this $u(2|2)$ is a symmetry algebra of the free theory within the BPS sector, the deformation breaks it into the ``$\scrA$-algebra''~\cite{Hughes:2026qqn,Hughes:2025oxu}, defined by\footnote{$h \loplus g $ means a semidirect sum with $g$ being the ideal (namely, the commutator $[h,g]\subset g$).}
\begin{align}
\scrA \equiv  (su(2)_R\oplus \widetilde{su}(2)_2) \loplus cl_4^{\psit} \ .
\label{eq:A-alg_def}
\end{align}
Here $su(2)_R$ is a part of the $R$-symmetry algebra generated by $\{\Jt^{+\rm (T)}_{-1},\Jt^{-\rm(T)}_1,\Jt^{3\rm(T)}_0\}$ and $cl^\psit_4$ is the $SO(4)$ Clifford algebra generated by $\{\psit^{\dot{+}\Ad\rm(T)}_{- \half},\psit^{\dot{-}\Ad\rm(T)}_{\half}\}$.  Note that most of these are non-zero modes; they are zero modes in the Ramond sector, spectral-flowed to the NS sector to have non-zero mode numbers.  We will often suppress the mode index and the (T) symbol of the $\scrA$-algebra generators as $\Jt^{\pm(\rm T)}_{\mp 1}\to \Jt^{\pm}$ when the meaning is clear from the context.  These algebras are parts of the superconformal algebra~\eqref{eq:affine_gens} and are symmetries everywhere in moduli space.  On the other hand, $\widetilde{su}(2)_2$ is the algebra of the $\widetilde{SU}(2)_2^F$ introduced in \eqref{eq:def_K2,Kt2}, with generators $\Kt_2^a$. The $\scrA$-algebra \eqref{eq:A-alg_def} is a symmetry algebra of the free-theory 1/4-BPS Hilbert space, and the Gava-Narain operator $\cGt^{\alphad A}$ respects it. This implies that lifting occurs at the level of the $\scrA$-algebra; namely, each $\scrA$-multiplet either lifts as a whole or remains BPS as a whole.

Irreducible representations of $\scrA$ can be described as follows.  The $\scrA$-algebra \eqref{eq:A-alg_def} can be rewritten as a direct sum
\begin{align}
\scrA \equiv  su(2)_R'\oplus \widetilde{su}(2)_2' \oplus cl_4^{\psit} \ ,
\label{eq:A-alg_2}
\end{align}
where $su(2)_R'$ and $\widetilde{su}(2)_2'$ are defined by
subtracting the diagonal (total) $\psit$ contributions from
$su(2)_R$ and $\widetilde{su}(2)_2$ respectively, as
discussed in Appendix \ref{app:A_and_G-alg}. 
The generators of $su(2)_R'$ and $\widetilde{su}(2)_2'$ are denoted by $\Jt'^a$ and $\Kt'^a_2$, respectively.
The irreducible representation of the $\scrA$-algebra -- denoted by $\cR^{\scrA}_{\jt,\jt_2}$ -- is then obtained by multiplying 
the spin $(\jt,\jt_2)$ representation of $su(2)_R'\oplus\widetilde{su}(2)_2'$ by the $cl_4^{\psit}$ Clifford quartet, where $\jt,\jt_2\in {1\over 2}\bbZ_{\ge 0}$.
Graphically, $\cR^{\scrA}_{\jt,\jt_2}$ can be depicted by a \emph{diamond diagram}, which is obtained by first putting points in the $(\mt,\mt_2)$ plane at\footnote{Note the shift in $\mt$ from the standard $su(2)$ algebra because $\Jt^{\pm}_{\mp 1}$ are non-zero modes; see Appendix~\ref{app:A_and_G-alg}.  Diamond diagrams in the R sector do not have this shift and are centered at $\mt=0$ \cite{Hughes:2026qqn}.}
\begin{align}
\mt={N\over 2}-\jt,\,{N\over 2}-\jt+1,\,\dots,\,{N\over 2}+\jt,\qquad
\mt_2=-\jt_2,-\jt_2+1,\dots,\jt_2,\label{eq:mR_mt2_eigenv}
\end{align}
and then replacing each point by a \emph{diamond} with vertices at $(\pm\half,0)$ and  $(0,\pm\half)$ relative to the point, representing the Clifford quartet.  The coordinates of the vertices of the diamonds, $(\mt,\mt_2)$, are the eigenvalues of $(\Jt^3,\Kt_2^3)$.  See Figure~\ref{fig:A-alg_reps_ex} for examples of diamond diagrams.
In a diamond diagram (or an $\scrA$-representation), the states at the leftmost vertices, i.e.~the vertices with the smallest value of $\mt$, are right affine primaries.  For example, in the diamond diagrams in Figure~\ref{fig:A-alg_reps_ex}, there are one in (a), one in (b), and two in~(c).

\begin{figure}[tb]
\centering
\subcaptionbox{$\cR^\scrA_{0,0}$~~~~}{
\begin{tikzpicture}[scale=0.8]
\draw[-latex] (-0.5,0) -- (3,0) node [right] {$\mt$};
\draw[-latex] (0,-1.5) -- (0,1.5) node [above] {$\mt_2$};
\ddiagdiam{(1,0)}
\node at (0,0) [above left] {O};
\end{tikzpicture}
}~~~~
\subcaptionbox{$\cR^\scrA_{1,0}$~~~~}{
\begin{tikzpicture}[scale=0.8]
\draw[-latex] (-0.5,0) -- (3.5,0) node [right] {$\mt$};
\draw[-latex] (0,-1.5) -- (0,1.5) node [above] {$\mt_2$};
\ddiagdiam{(0,0)}
\ddiagdiam{(1,0)}
\ddiagdiam{(2,0)}
\node at (0,0) [above left] {O};
\end{tikzpicture}
}~~~~
\subcaptionbox{$\cR^\scrA_{\frac12,\frac12}$~~~~}{
\begin{tikzpicture}[scale=0.8]
\draw[-latex] (-0.5,0) -- (3,0) node [right] {$\mt$};
\draw[-latex] (0,-1.5) -- (0,1.5) node [above] {$\mt_2$};
\ddiagdiam{(0.5,0.5)}
\ddiagdiam{(1.5,0.5)}
\ddiagdiam{(0.5,-0.5)}
\ddiagdiam{(1.5,-0.5)}
\node at (0,0) [above left] {O};
\end{tikzpicture}
}
\caption{\label{fig:A-alg_reps_ex} 
\sl Examples of diamond diagrams for various $\scrA$-representations for $N=3$. All diamond diagrams are centered at $(\mt,\mt_2)=({N\over 2},0)=({3\over 2},0).$}
\end{figure}

When we draw diamond diagrams, we often omit the axes because the diagrams are always centered at $(\mt,\mt_2)=({N\over 2},0)$.  Also, when we are talking about some particular state in an $\scrA$-representation, we put a dot at a point that corresponds to the charges of that state, as 
$\nddiag{2,1}[(0.1,0)][0.15]$.
Because there is one state at each vertex of a diamond, there can be two states at a point if two diamonds touch each other there. When this happens, we distinguish states by slightly shifting the position of the dot as
$\nddiag{2,1}[(0.8,0)][0.15]$ or
$\nddiag{2,1}[(1.2,0)][0.15]$, 
where, in the first (second) example, the state belongs to the left (right) diamond.
We can move within a diamond using the total $\psit^{\alphad \Ad(\rm T)}$.  Also, we can move between different diamonds by the action of $\Jt'^a,\Kt'^a_2$.  For example,
\begin{align}
\psit^{\dot{+}\dot{1}}~\nddiag{2,1}[(0.0,0)][0.15]=
\nddiag{2,1}[(0.5,0.5)][0.15]
~,\qquad\qquad
\Jt'^+~\nddiag{2,1}[(0.0,0)][0.15]=\nddiag{2,1}[(1.2,0)][0.15]
~.\label{jxmf11Nov26}
\end{align}
Diamond diagrams give a useful visualization of $\scrA$-algebra representations.  
We will use the terms ``diamond diagrams'' and ``$\scrA$-representations'' interchangeably.

\subsubsection*{Garnets}

Once the deformation is turned on, lifted states organize into a larger structure, called a garnet diagram, which consists of multiple diamond diagrams connected to one another by the deformed supercharge ($\cGt^{\alphad A}$). By contrast, unlifted states, on which the action of $\cGt^{\alphad A}$ vanishes, continue to form separate diamond diagrams (although they can be in a multiplet of $su(2)_1$).

In more detail, when the deformation is turned on, in the eigenspace of the lifting matrix \eqref{eq:lifting_matrix_def} with a fixed non-vanishing lifting, the relevant algebra is enlarged to the ``$\scrG$-algebra'' given by
\begin{align}
    \scrG=(su(2)_R\oplus su(2)_1 \oplus \widetilde{su}(2)_2)\loplus (cl_4^{\psit}\oplus cl_4^{\cGt}),
\end{align}
where $su(2)_1$ is the Lie algebra of the $SU(2)_1$ as described in \eqref{eq:alg_for_su(2)_1}, with generators $K^a_1$.  Just as for the $\scrA$-algebra, by subtracting the contribution to the generators of the $su(2)$s from $\psit^{\alphad \Ad}$ and $\cGt^{\alphad A}$, this can be rewritten as a direct sum
\begin{align} \label{eq:G_alg_def}
    \scrG=su(2)_R'\oplus su(2)_1' \oplus \widetilde{su}(2)_2'\oplus cl_4^{\psit}\oplus cl_4^{\cGt}.
\end{align}
The irreducible representation of the $\scrG$-algebra 
denoted by $\cR^{\scrG}_{\jt,j_1,\jt_2}$ is obtained by multiplying the spin $(\jt,j_1,\jt_2)$ representation of $su(2)_R'\oplus su(2)_1'\oplus\widetilde{su}(2)_2'$ by the $cl^{\psit}_4$ and $cl^{\cGt}_4$ quartets, where $\jt,j_1,\jt_2\in\half\bbZ_{\ge 0}$.  

We can visualize $\scrG$ representations as ``garnet diagrams''~\cite{Hughes:2026qqn},\footnote{They are called garnet diagrams because their basic unit -- the product of $cl^{\psit}_4$ and $cl^{\cGt}_4$ quartets -- forms a rhombic dodecahedron in the ($\mt,m_1,\mt_2$) space, the characteristic crystal shape of a type of garnet.} in the three-dimensional ($\mt,m_1,\mt_2$) space, just as diamond diagrams are in the two-dimensional $(\mt,\mt_2)$ space.  
However, we will now introduce an alternative way of depicting $\scrG$ representations.
First, note that the character of the $\scrG$-representation $\cR^{\scrG}_{\jt,j_1,\jt_2}$, denoted by
$\chi^{\scrG}_{\jt,j_1,\jt_2}(\yt,\eta_1,\etat_2)$,\footnote{It is defined by
$\chi^{\scrG}_{\jt,j_1,\jt_2}(\yt,\eta_1,\etat_2)=\tr_{\cR^{\scrG}_{\jt,j_1,\jt_2}}[(-1)^{2\Kt_2^3}\yt^{2\Jt^3}\eta_1^{2K_1^3}\etat_2^{2\Kt_2^3}]$. See \cite{Hughes:2026qqn} for the explicit expression.} decomposes into characters $\chi^{\scrA}_{\jt,\jt_2}(\yt,\etat_2)$ of $\scrA$-representations $\cR^{\scrA}_{\jt,\jt_2}$, as follows~\cite{Hughes:2026qqn}:
\begin{align}
    \chi^{\scrG}_{\jt,j_1,\jt_2}
    =
    \chi_{j_1}\!(\eta_1)\, \chi^{\scrA}_{\jt+\half,\jt_2}
    -\bigl[\chi_{j_1+\half}(\eta_1)+\chi_{j_1-\half}(\eta_1)\bigr]
    \chi^{\scrA}_{\jt,\jt_2}
    +\chi_{j_1}\!(\eta_1)\, \chi^{\scrA}_{\jt-\half,\jt_2},
\label{eq:decomp_G-char_into_A-char}
\end{align}
where $\chi_j(z)$ is the character of the spin-$j$ representation of $su(2)$ defined by
\begin{align}
\chi_j(z)=z^{-2j}+z^{-2j+1}+\cdots+z^{2j},\qquad j=0,\half,1,\dots,
\end{align}
and $\chi_{j<0}(z)\equiv 0$.
The decomposition \eqref{eq:decomp_G-char_into_A-char} implies that, for $\jt\ge \half$, we can depict the $\scrG$-representation $\cR^{\scrG}_{\jt,j_1,\jt_2}$ as the following set of diamond diagrams:
\begin{align}
\raisebox{-7pt}{$\cR^{\scrG}_{\jt,j_1,\jt_2}
~~~\garnetbrace{90pt}~~~~$}
    \begin{array}{c@{\qquad}c}
        \overbrace{\vtikz[scale=0.5]{\ddiag{3,1}}\cdots\vtikz[scale=0.5]{\ddiag{1,1}}}^{2\jt+2}
        & \chi_{j_1}(\eta_1) \\[0.6ex]
        \overbrace{\vtikz[scale=0.5]{\ddiag{2,1}}\cdots\vtikz[scale=0.5]{\ddiag{1,1}}}^{2\jt+1}
        & -\chi_{j_1+\half}(\eta_1)-\chi_{j_1-\half}(\eta_1) \\[0.6ex]
        \overbrace{\vtikz[scale=0.5]{\ddiag{1,1}}\cdots\vtikz[scale=0.5]{\ddiag{1,1}}}^{2\jt}
        & \chi_{j_1}(\eta_1)
    \end{array}
    \label{eq:garnet_alt_1}
\end{align}
where the $su(2)_1$ characters on the right represent multiplicity of the $\scrA$-representation in each line (when $j_1=0$, we have $-\chi_{\frac12}(\eta_1)$ in the second line).  
Here the diamond diagrams are drawn for the special case of $\jt_2=0$ (height one) for simplicity; for general $\jt_2$, all diamond diagrams have ``height'' $2\jt_2+1$.
The special case is $\jt=0$, for which we have a \emph{small} $\scrG$-representation in the sense that we have only two diamond diagrams:
\begin{align}
\cR^{\scrG}_{0,j_1,\jt_2}
~~~\garnetbrace{40pt}~~~~
\begin{array}{c@{\qquad}c}
\vtikz[scale=0.5]{\ddiag{2,1}}
& \chi_{j_1}(\eta_1)
\\[1.5ex]
\vtikz[scale=0.5]{\ddiag{1,1}}
& -\chi_{j_1+\half}(\eta_1)-\chi_{j_1-\half}(\eta_1)\\
\end{array}
\label{eq:garnet_alt_2}
\end{align}
Again, for general $\jt_2$, all diamond diagrams have ``height'' $2\jt_2+1$.
We will refer to each of the sets of diamond diagrams in 
\eqref{eq:garnet_alt_1} and \eqref{eq:garnet_alt_2} as a \emph{garnet diagram}.
We will use the terms ``garnet diagrams'' and ``$\scrG$-representations'' interchangeably.

\begin{figure}[tb]
\centering
\subcaptionbox{$\cR^{\scrG}_{0,0,0}$}[0.25\textwidth]{
\begin{tikzpicture}[scale=1]
%
\diam{-1/2}{0} \diam{1/2}{0}
\diam{0}{-1.5}
%
\draw[-latex,color=garrow1,very thick,font=\scriptsize] (-0.95,0) -- (-0.45,-1.5) node [midway,left,xshift=2] {$\cGt^{\dot{+}A}$};
\draw[-latex,color=garrow1,very thick,font=\scriptsize] (-0.45,-1.5) -- (0.05,0) node [midway,right,xshift=-1,yshift=0] {$\cGt^{\dot{+}B}$};
%
\fill[black] (-0.95,0) circle (0.05);
\fill[black] (0.05,0) circle (0.05);
\fill[black] (-0.45,-1.5) circle (0.05);
\node at (0.5,-1.15) {$^A$};
\node at (1.5,0) [font=\footnotesize] {$\cR^{\scrA}_{\half,0}$};
\node at (1,-1.75) [font=\footnotesize] {$\cR^{\scrA}_{0,0}$};
\fill[white] (0,-3) circle (0.01); 
\end{tikzpicture}}
\quad
\subcaptionbox{$\cR^{\scrG}_{0,0,\half}$}[0.25\textwidth]{
\begin{tikzpicture}[scale=1]
%
\diam{-1/2}{0} \diam{1/2}{0}
\diam{-1/2}{-1} \diam{1/2}{-1}
\diam{0}{-2.5}
\diam{0}{-3.5}
\draw[-latex,color=garrow1,very thick,font=\scriptsize] (-0.95,0) -- (-0.45,-2.5) node [midway,left,xshift=4,yshift=-12] {$\cGt^{\dot{+}A}$};
\draw[-latex,color=garrow1,very thick,font=\scriptsize] (-0.45,-2.5) -- (0.05,0) node [midway,right,xshift=-4,yshift=-12] {$\cGt^{\dot{+}B}$};
%
\fill[black] (-0.95,0) circle (0.05);
\fill[black] (0.05,0) circle (0.05);
\fill[black] (-0.45,-2.5) circle (0.05);
\node at (0.5,-2.15) {$^A$};
\node at (1.5,-0.5) [font=\footnotesize] {$\cR^{\scrA}_{\half,\half}$};
\node at (1,-3) [font=\footnotesize] {$\cR^{\scrA}_{0,\half}$};
\end{tikzpicture}}
\quad
\subcaptionbox{$\cR^{\scrG}_{\half,0,0}$}[0.25\textwidth]{
\begin{tikzpicture}[scale=1]
%
\diam{-1}{0} \diam{0}{0}  \diam{1}{0}
\diam{-1/2}{-1.5} \diam{1/2}{-1.5}
\diam{0}{-3}
\draw[-latex,color=garrow1,very thick,font=\scriptsize] (-1.45,0) -- (-0.95,-1.5) node [midway,left,xshift=2] {$\cGt^{\dot{+}A}$};
\draw[-latex,color=garrow1,very thick,font=\scriptsize] (-0.95,-1.5) -- (-0.45,0) node [midway,right,xshift=-1,yshift=0] {$\cGt^{\dot{+}B}$};
\draw[-latex,color=garrow1,very thick,font=\scriptsize] (-0.95,-1.5) -- (-0.45,-3) node [midway,left,xshift=2] {$\cGt^{\dot{+}B}$};
%
\fill[black] (-1.45,0) circle (0.05);
\fill[black] (-0.45,0) circle (0.05);
\fill[black] (-0.95,-1.5) circle (0.05);
\fill[black] (-0.45,-3) circle (0.05);
\node at (1,-1.15) {$^A$};
\node at (2,0) [font=\footnotesize] {$\cR^{\scrA}_{1,0}$};
\node at (1.5,-1.75) [font=\footnotesize] {$\cR^{\scrA}_{\half,0}$};
\node at (1,-3) [font=\footnotesize] {$\cR^{\scrA}_{0,0}$};
\node at (-1.5,0) [left,xshift=2] {$\ket{\phi}$};
\fill[white] (0,-3.75) circle (0.01); 
\end{tikzpicture}}
\caption{\label{fig:diam_gnts_ex} 
\sl Combinations of diamond diagrams that form $\scrG$-representations (or equivalently, garnet diagrams), and how some of the states in different diamond diagrams are connected by the action of the deformed supercharge $\cGt^{\alphad A}$, for $j_1=0$.  The superscript $A$ on a diamond diagram means that there is an $su(2)_1$ doublet of diamond diagrams with  $A=1,2$.  The yellowish arrows indicate how states are mapped into each other by $\cGt^{\alphad A}$, with $A\neq B$.  In~(c), the two arrows in the second step indicate that $\cGt^{\dot{+}B}$ maps the state in the middle row to a linear combination of the states in the upper and the lower rows; see \eqref{eq:genN_h=1_phi2->top} for an example.}
\end{figure}
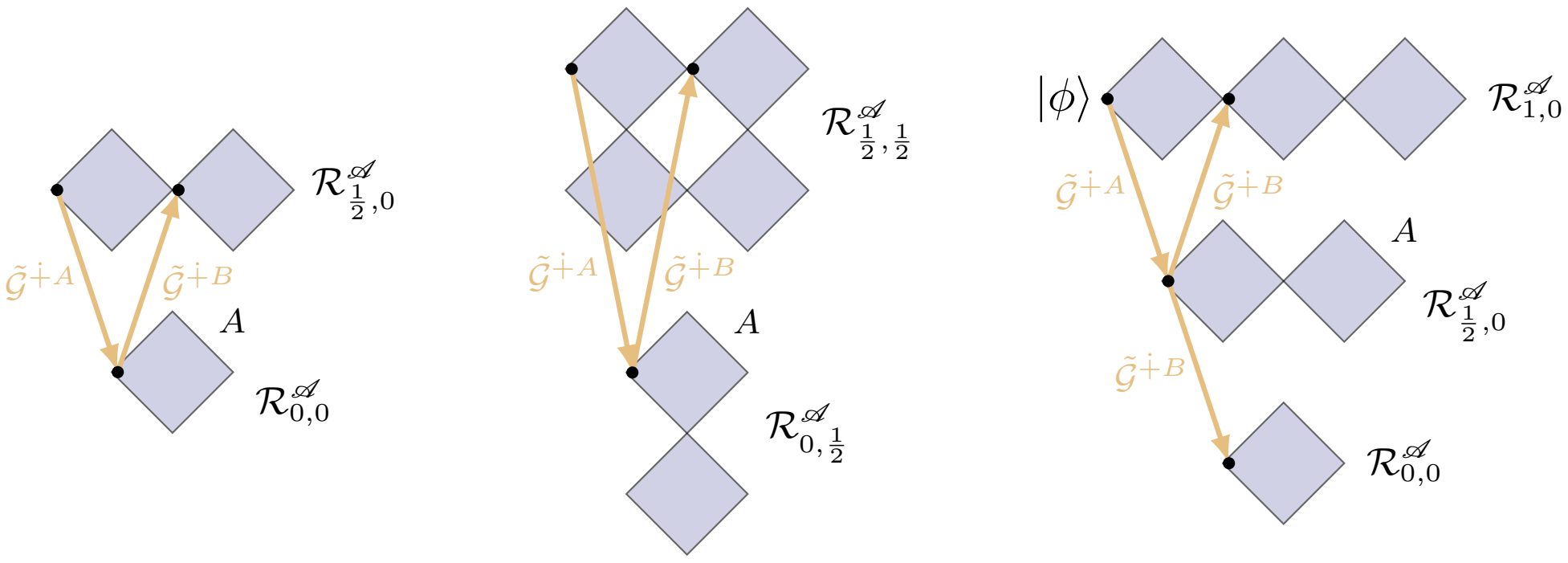

\subsubsection*{$\jt_2$-selection rule}

The decomposition \eqref{eq:decomp_G-char_into_A-char} also implies a \emph{$\jt_2$-selection rule} for lifting \cite{Hughes:2026qqn}: only $\scrA$-rep\-re\-sen\-ta\-tions with the same value of $\jt_2$ can combine into a $\scrG$-representation. Or diagrammatically, only diamond diagrams with the same height $2\jt_2+1$ can combine to form a garnet diagram. This selection rule is the key to the protection of the resolved elliptic genus reviewed in Section~\ref{ssec:SW_REG}.
Specifically, combinations of diamond diagrams that can combine and lift take the forms shown in \eqref{eq:garnet_alt_1} and \eqref{eq:garnet_alt_2}, generalized to arbitrary height. We call such combinations \emph{liftable} combinations.  
Liftable combinations contribute zero to supersymmetry indices. 
Note, however, that being liftable does not imply that a combination is actually lifted and forms a $\scrG$-representation.

\subsubsection*{Some explicit states of $\scrG$-representations}

Much as we can construct states in an $SU(2)$ representation by starting from a highest state and repeatedly acting on it with lowering operators, we can construct states of an $\scrA$-algebra representation starting from some state in the representation.  Let us see this for some simple case, which will be useful in the later analysis.

Consider a set of $\scrA$-representations corresponding to the diamond diagrams of Figure~\ref{fig:diam_gnts_ex}(c), assuming that they combine and lift when deformation is turned on -- namely, they span a $\scrG$ representation.  This means that, on all states in these diamonds, we have the Clifford algebra
\begin{align}
 \{\cGt^{\alphad A},\cGt^{\betad B}\}=-H\,
\epsilon^{\alphad\betad}\epsilon^{AB},
\qquad H = {\delta h\over \pi^2 g^2}>0.
\label{jttb11Nov26}
\end{align}
Let the leftmost state in the upper row (indicated by a black dot) be $\ket{\phi}$, assumed to be normalized: $\braket{\phi}{\phi}=1$.  This satisfies
\begin{align}
 \Jt^3\ket{\phi}=\left({N\over 2}-\jt-{1\over 2}\right)\ket{\phi},
 \label{fflf30Oct26}
\end{align}
where $\jt=1$ for the diagram shown in Figure~\ref{fig:diam_gnts_ex}(c) but this expression applies to the more general case where the upper row is $\cR^{\scrA}_{\jt,0}$ with general $\jt\in\half\bbZ_{\ge 0}$, made of a row of $2\jt+1$ diamonds.\footnote{In this general case, the middle row corresponds to two copies of $\cR^{\scrA}_{\jt-\half,0}$, and the lower row is $\cR^{\scrA}_{\jt-1,0}$, forming the $\scrG$-representation $\cR^{\scrG}_{\jt-\half,0,0}$ as a whole.}
Also, $\Jt^3$ in \eqref{fflf30Oct26} is the total mode but we are omitting the $(\rm  T)$ label.

Let us find the $\cGt$-Clifford quartet starting from $\ket{\phi}$ as the bottom component.\footnote{The state $\ket{\phi}$ is annihilated by $\cGt^{\dot{-}A}$, because there is no state whose R-charge is smaller than that of~$\ket{\phi}$.}    
The action of $\cGt^{\dot{+}A}$ gives:
\begin{align}
\begin{tikzpicture}[>=latex,baseline=(current bounding box.center)]
  \node (b) at (0,0) {$\ket{\phi}$};
  \node (m1) at (-2,-1.5) {$\cGt^{\dot{+}1}\ket{\phi}$};
  \node (m2) at ( 2,-1.5) {$\cGt^{\dot{+}2}\ket{\phi}$};
  \node (t) at (0,-3) {$\cGt^{\dot{+}1}\cGt^{\dot{+}2}\ket{\phi}\equiv\ket{\chi}$};
  \draw[->] (b) --  (m1);
  \draw[->] (m1) -- (t);
  \draw[->] (b) --  (m2);
  \draw[->] (m2) --  (t);
\end{tikzpicture}
\label{kikn11Nov26}
\end{align}
Here ``bottom'' and ``top'' refer  to
ordering within a $\cGt$-Clifford quartet under the action of $\cGt^{\dot{+}A}$, independently of vertical positions in the diagrams. 
We refer to the diamond diagrams such as \eqref{eq:garnet_alt_1} as the upper, middle, and lower diamond diagrams, from top to bottom.

As indicated by the arrows in Figure~\ref{fig:diam_gnts_ex}(c), the top component $\ket{\chi}$ is a linear combination of states in the upper and lower rows.  Namely, $\ket{\chi}$ can be written as a linear combination of the following states:
\begin{subequations} \label{jytn11Nov26}
 \begin{align}
 \ddket{}{3}{1}[(0.80,0)]{}_{\rm norm}
 &
 ={1\over N}\psit^{\dot{+}\dot{1}}\psit^{\dot{+}\dot{2}}\ket{\phi}, \label{jytn11Nov26_1}
 \\
 \ddket{}{3}{1}[(1.2,0)]{}_{\rm norm}
 &={1\over \sqrt{2\jt\,}}  \Jt'^+\ket{\phi}
 ={1\over \sqrt{2\jt\,}}
 \left(\Jt^+-{1\over N}\psit^{\dot{+}\dot{1}}\psit^{\dot{+}\dot{2}}\right)\ket{\phi}, \label{jytn11Nov26_2}
 \\
 \ddket{}{1}{1}[(0,0)]{}_{\rm norm}
&=
 {1\over H}\sqrt{2\jt\over 2\jt-1}\left[\cGt^{\dot{+}1}\cGt^{\dot{+}2}
 -{H\over 2\jt}
 \left(\Jt^+ - {1\over N}\psit^{\dot{+}\dot{1}}\psit^{\dot{+}\dot{2}}\right)
 \right]\ket{\phi}. \label{jytn11Nov26_3}
\end{align}
\end{subequations}
All these states are normalized, as can be checked by (anti)commutation relations such as \eqref{jttb11Nov26} and
\begin{align}
 \big\{\psit^{\alphad \Ad},\psit^{\betad \Bd}\big\}
 =
 -N\epsilon^{\alphad\betad}\epsilon^{\Ad\Bd}.
\end{align}
The first two states of \eqref{jytn11Nov26} are obtained just as in \eqref{jxmf11Nov26}: $\psit^{\alphad\Ad}$ moves states within a diamond, while $\Jt'^a$ moves states from a diamond to another, without changing the position in the diamonds.  The last one is obtained by requiring the state to be annihilated by $\psit^{\dot{-}\Ad}$ and $\Jt'^-$.
From the above, we find that $\ket{\chi}$ is written as the following linear combination:
\begin{align}
\ket{\chi}
&=
 H\biggl[
 {1\over\sqrt{2\jt\,}}
 \ddket{}{3}{1}[(1.2,0)]{}_{\rm norm}
 +\sqrt{2\jt-1\over 2\jt}\,
 \ddket{}{1}{1}[(0,0)]{}_{\rm norm}
 \biggr].
\label{fwwp29Jul26}
\end{align}
We see that the fraction of $\ket{\chi}$ living in the upper and lower rows is independent of the lifting $H$.  For $\jt=1/2$ (when there are two diamonds in the upper row), the lower-row component vanishes because there is no third row.  For $\jt=1$ (three diamonds in the upper row), $\ket{\chi}$ is equally split between the upper and lower rows. For larger $\jt$, $\ket{\chi}$ is more in the lower  row than in the upper row.  As $\jt\to \infty$, $\ket{\chi}$ purely lives in the lower row.

What we have just completed is the $\cGt$-quartet with $\ket{\phi}$ being the bottom component. The state orthogonal to the quartet's top component \eqref{fwwp29Jul26},
\begin{align}
 \sqrt{2\jt-1\over 2\jt}  \ddket{}{3}{1}[(1.2,0)]{}_{\rm norm}
 -{1\over\sqrt{2\jt\,}} \ddket{}{1}{1}[(0,0)]{}_{\rm norm},
\label{fvix30Jul26}
\end{align}
can be taken as the bottom component of another $\cGt$-quartet. Repeating this process, we can find all the states in the $\scrG$-representation.

\subsection{Partition function, MEG and REG}
\label{ssec:SW_REG}

Define the (signed) partition function over the BPS Fock space $\cH$ by
\begin{align}
\cZ(p,q,y,\yt)
\equiv \Tr_{\cH}\!\big[(-1)^{F} p^{\hat{k}}q^{L_0}y^{2J^3_0}\yt^{2\Jt^3_0}\big]
=\sum_{N=0}^\infty p^N Z_N(q,y,\yt),
\label{eq:PF_def}
\end{align}
where $\hat{k}$ is an operator counting the strand length and $F$ is the fermion number.  The BPS partition function for given $N$, denoted by $Z_N(q,y,\yt)$, can be found by expanding $\cZ(p,q,y,\yt)$ in~$p$ as has already been done in \eqref{eq:PF_def}.  We define $Z_0=1$.  These partition functions are not protected under the deformation.

The Schur-Weyl decomposition \eqref{eq:SW_decomp_N} of the Fock space leads  to a corresponding decomposition of the partition function \cite{Hughes:2026qqn} into $\lambda$-sectors:
\begin{align}
\cZ(p,q,y,\yt)=\sum_{\lambda\in H(2|2)} S_\lambda(p,q,y)\,\St_{\lambda}(\yt),
\label{eq:SW_PF}
\end{align}
where $S_\lambda(p,q,y)$ and $\St_\lambda(\yt)$ are the Schur functions associated with the single-strand partition functions of the left- and right-moving sectors, $z(p,q,y)=\Tr_V[(-1)^{F_L}p^{\hat{k}}q^{L_0}y^{2J^3_0}]$ and $\zt(\yt)=\Tr_\Vt[(-1)^{F_R}\yt^{2\Jt^3_0}]$, respectively. These single-strand partition functions are computed from the partition function of the seed theory; in particular, $\zt(\yt)=\yt+\yt^{-1}-2$. We will refer to
$S_\lambda(p,q,y)$ and $\St_\lambda(\yt)$ as the $\lambda$-sector left- and right-moving partition functions, respectively.

By expanding $S_\lambda(p,q,y)$ in $p$, we can get the $\lambda$-sector left-moving partition function for fixed $N$, denoted by $S_{\lambda,N}(q,y)$, in terms of which the partition function for given $N$ is expanded as
\begin{align}
Z_N(q,y,\yt)=\!\!\sum_{\substack{\lambda\in H(2|2)\\ |\lambda|\le N}} \!\! S_{\lambda,N}(q,y)\St_{\lambda}(\yt).
\label{eq:SW_PF_N}
\end{align}
The summation is over Young diagrams $\lambda$ with no more than $N$ boxes.
$S_{\lambda,N}(q,y)$ can be expanded into the short and long characters of the contracted large $\cN=4$ algebra with central charge $c=6N$, denoted by $\Phibf^{(s)}_{j;N}(q,y)$ and $\Phibf^{(\ell)}_{h,j;N}(q,y)$, as
\begin{align}
S_{\lambda,N}(q,y)
=\!\!\sum_{j=0,\half,\dots,{N-1\over 2}}\!\! c_{j;\lambda,N}^{(s)} \, \Phibf^{(s)}_{j;N}(q,y)
+\!\!\sum_{\substack{j=0,\half,\dots,{N-2\over 2}\\h> j}}\!\! c_{h,j;\lambda,N}^{(\ell)} \, \Phibf^{(\ell)}_{h,j;N}(q,y),
\label{eq:S_lam,N_char_expn}
\end{align}
where the coefficients $c^{(s)}_{j;\lambda,N},c^{(\ell)}_{h,j;\lambda,N}\in\bbZ$ give the degeneracy of the left affine primaries for given $N$ and $\lambda$-sector, and provide basic data for constructing protected indices.

In fact, it is useful to refine the partition function \eqref{eq:PF_def} by introducing fugacities $\eta_1$ and $\eta_2$ for the $SU(2)_1$ and $SU(2)_2$ of  \eqref{eq:alg_for_su(2)_1} and \eqref{eq:def_K2,Kt2}, respectively. Because we only consider states in which the right-moving $\tilde\alpha^{\Ad A}$ modes are in their vacuum, the fugacity $\eta_2$ records the $\Ad$ index of the left-moving bosons $\alpha^{\Ad A}$ and fermions~$\psi^{\alpha \Ad}$.
Then the affine characters\footnote{See \cite[Appendix B]{Hughes:2026par} for the explicit forms of the $\eta_1,\eta_2$-dependent characters, $\Phibf^{(s)}_{j;N}(q,y,\eta_1,\eta_2)$ and $\Phibf^{(\ell)}_{h,j;N}(q,y,\eta_1,\eta_2)$.} and the coefficients $c_{j;\lambda,N}^{(s)}$ and $c_{h,j;\lambda,N}^{(\ell)}$ depend on those fugacities. For example, $c^{(\ell)}_{h,j;\lambda,N}$ has the following $SU(2)_1\times SU(2)_2$ decomposition:
\begin{align}
c^{(\ell)}_{h,j;\lambda,N}(\eta_1,\eta_2)
=
\sum_{j_1,j_2} c^{(\ell)}_{h,j,j_1,j_2;\lambda,N}\,\chi_{j_1}\!(\eta_1)\,\chi_{j_2}\!(\eta_2).
\label{coeff_su21+su22_decomp}
\end{align}
As we will see below, the $SU(2)_1$-spin $j_1$ helps us identify the liftable combinations \eqref{eq:garnet_alt_1} and  \eqref{eq:garnet_alt_2}, while the $SU(2)_2$-spin $j_2$ gives a finer selection rule since the deformed supercharge preserves this spin and hence lifting occurs at the level of $SU(2)_2$-multiplets.

The modified elliptic genus (MEG) \cite{Maldacena:1999bp} is a supersymmetry index defined by\footnote{This is related to the MEG defined in the Ramond sector by spectral flow \cite{Maldacena:1999bp}.}
\begin{align}
\cE(p,q,y)\equiv\cD\cZ(p,q,y,\yt),\qquad \cD\equiv\half\eval{(\yt\partial_{\yt})^2}_{\yt=1} \ ,
\end{align}
which is protected under marginal deformations.
The modified elliptic genus for fixed $N$, denoted by $\cE_N(q,y)$, can be found by expansion in~$p$.
Using the expression \eqref{eq:SW_PF}, we find the Schur-Weyl decomposition of the MEG:
\begin{equation}
\begin{aligned}
\YTscriptsize
\cE(p,q,y)&=\sum_{\lambda\in H(2|2)} S_\lambda(p,q,y)\cD\St_{\lambda}\\
&= S_{\sydiagram{1}} +2(S_{\sydiagram{2}} -S_{\sydiagram{1,1}}) +3(S_{\sydiagram{3}} - S_{\sydiagram{2,1}} + S_{\sydiagram{1,1,1}}) +\cdots,
\label{eq:SW_MEG}
\end{aligned}
\end{equation}
where $\cD \St_\lambda=(-1)^{\rho_\lambda-1}n_\lambda$, with $\rho_\lambda$ and $n_\lambda$ being the number of rows and boxes of $\lambda$, respectively.

Taking into account the selection rule discussed in section \ref{ssec:Diam_Garn}, we can decompose the MEG \eqref{eq:SW_MEG} into contributions that are separately protected---the resolved elliptic genera (REG)---as follows.  As mentioned in section \ref{ssec:Diam_Garn}, $\Vt_{\lambda}$ furnishes the representation of $u(2|2)$ labeled by the Young diagram $\lambda$, which decomposes into multiple $\scrA$-representations labeled by diamond diagrams.   The general decomposition rule is \cite{Hughes:2026qqn}:
\begin{subequations}\label{YD2DDrule}
\begin{align}
\topleftbraced{$\nydiagram{4,1,1}$}{$n$}{$m$}
~&=
\topleftbraced{$\nddiag{4,3}$}{$n$}{$m$}
~\oplus~
\topleftbraced{$\nddiag{3,2}$}{$n\!-\!1$}{$m\!-\!1$}~,
\label{YD2DDrule1}
\\
\begin{tikzpicture}[baseline=(B.base)]
    \node[inner sep=0pt,outer sep=0pt] (arm1) {\color{white!80!black}\ydiagram{3,3}};
    \node[inner sep=0pt,outer sep=0pt,anchor=north east] (leg1) 
    at ([xshift=0.04em,yshift=0.04em]arm1.south west){\color{white!80!black}\ydiagram{2,2}};
    \node[inner sep=0pt,outer sep=0pt,anchor=north east] (B) at ([xshift=0.04em]arm1.north west) {\color{black}\ydiagram{2,2}};
    \node[inner sep=0pt,outer sep=0pt,anchor=north west] (arm2) at ([xshift=-0.04em]arm1.north east) {\ydiagram{2}};
    \node[inner sep=0pt,outer sep=0pt,anchor=north west] (leg2) at ([yshift=0.04em]leg1.south west) {\ydiagram{1,1}};
    \draw[decorate,decoration={brace,amplitude=4pt,raise=2pt}]
      (B.north west) -- (B.north east)
      node[midway,above=5pt,font=\scriptsize] {2};
    \draw[decorate,decoration={brace,amplitude=4pt,raise=2pt}]
      (arm2.north west) -- (arm2.north east)
      node[midway,above=5pt,font=\scriptsize] {$n\!-\!2$};
    \draw[decorate,decoration={brace,amplitude=4pt,raise=2pt}]
      (B.south west) -- (B.north west)
      node[midway,left=5pt,font=\scriptsize] {2};
    \draw[decorate,decoration={brace,amplitude=4pt,raise=2pt}]
      (leg2.south west) -- (leg2.north west)
      node[midway,left=5pt,font=\scriptsize] {$m\!-\!2$};
\end{tikzpicture}%
&=~
\topleftbraced{$\nddiag{4,3}$}{$n$}{$m\!-\!1$}
~\oplus~
\topleftbraced{$\nddiag{3,4}$}{$n\!-\!1$}{$m$}
~\oplus~
\topleftbraced{$\nddiag{3,2}$}{$n\!-\!1$}{$m\!-\!2$}
~\oplus~
\topleftbraced{$\nddiag{2,3}$}{$n\!-\!2$}{$m\!-\!1$}
~.\label{YD2DDrule2}
\end{align}
\end{subequations}%
When a diamond diagram on the right-hand side has width $\le 0$ or height $\le 0$, that diagram does not appear in the decomposition.
In \eqref{YD2DDrule2}, the gray arm and leg are each two boxes thick and can have arbitrary and independent lengths.  With the gray parts omitted, the Young diagram has width $n$ and height $m$.  
The gray arm does not affect the decomposition, just as adding or removing columns of height two of an $SU(2)$ Young diagram leaves the $SU(2)$ representation unchanged.  The gray leg not affecting the decomposition is a fermionic version of that statement.
For example, 
\begin{equation} \label{eq.lam_to_diamonds_ex}
\begin{aligned}
\YTnormalsize
    \ydiagram{1}     &= \nddiag{1,1} \ , &
    \ydiagram{2}     &= \nddiag{2,1} \ ,& 
    \ydiagram{1,1}   &= \nddiag{1,2} \ ,&\\
    \ydiagram{3}     &= \nddiag{3,1}\ ,\quad & 
    \ydiagram{2,1}   &= \nddiag{2,2} \oplus \nddiag{1,1} \ ,\quad & 
    \ydiagram{1,1,1} &= \nddiag{3,1} \ ,\quad&
    \ydiagram{2,2}   &= \nddiag{2,1} \oplus \nddiag{1,2} \ .
\end{aligned}
\end{equation}
Correspondingly, $\cD\St_\lambda$ in \eqref{eq:SW_MEG} can be written as a sum of contributions from $\scrA$-representations. The contribution from 
the $\scrA$-representation $\cR^{\scrA}_{\jt,\jt_2}$ is
\begin{equation}
\begin{aligned}
    \cD\chit^{\scrA}_{\jt,\jt_2}&=(-1)^{2\jt_2}(2\jt+1)(2\jt_2+1)\\
    &=(-1)^{\text{(height)}-1}\times (\text{number of diamonds}).\label{eq:REG_weight}
\end{aligned}
\end{equation}
For example,
\begin{equation} \label{eq.lam_to_diamonds_Char_ex}
\begin{aligned}
 \cD\chit^{\scrA}_{\sddiag{1,1}}&=1,\qquad&
 \cD\chit^{\scrA}_{\sddiag{2,1}}&=2,\qquad&
 \cD\chit^{\scrA}_{\sddiag{1,2}}&=-2,\\
 \cD\chit^{\scrA}_{\sddiag{3,1}}&=3,&
 \cD\chit^{\scrA}_{\sddiag{2,2}}&=-4,&
 \cD\chit^{\scrA}_{\sddiag{1,3}}&=3.
\end{aligned}
\end{equation}

The selection rule then suggests that we substitute the decomposition \eqref{YD2DDrule} into \eqref{eq:SW_MEG} and then collect terms corresponding to diamond diagrams with the same height, or the same value of $\jt_2$, to obtain separately protected quantities.  This leads to the decomposition of the MEG into the REG:
\begin{align}
\cE(p,q,y)&=\!\!\sum_{\jt_2=0,\half,1,\dots}\!\! \cE_{\jt_2}(p,q,y),\qquad
 \label{eq.REG1}
    \mathcal{E}_{\jt_2}(p,q,y) \equiv \!\!\sum_{\substack{\lambda\in H(2|2)\\\jt_2\subset\lam}}\sum_{\jt_{\lam}^{}} S_\lambda(p,q,y)\, \cD \chi^{\scrA}_{\jt_{\lam}^{},\jt_2^{}}~,
\end{align}
where the condition ``$\tj_2\subset \lambda$'' means that the $u(2|2)$-representation labeled by $\lam$ must contain $\scrA$-representations with $\widetilde{su}(2)_2$ charge $\tj_2$, and $\tj_\lambda$ runs over values of the $su(2)_R$ label $\tj$ that appear in the $u(2|2)$ representation $\lambda$.
We define the \emph{REG sector} labeled by $\jt_2$ to be the space of states
represented by the terms of $\cE_{\jt_2}$ in \eqref{eq.REG1}.
Explicitly, the first terms in \eqref{eq.REG1} are
\begin{align} \label{eq:REG_exp}
\begin{split}
\YTscriptsize
\cE_{\tj_2=0}&=S_{\sydiagram{1}}
+2S_{\sydiagram{2}}
+(3S_{\sydiagram{3}}
+S_{\sydiagram{2,1}})
+\cdots,\\
\cE_{\tj_2=\frac12}
&=-2S_{\sydiagram{1,1}}
-4S_{\sydiagram{2,1}}
+\cdots,\qquad\qquad
\cE_{\tj_2=1}=
3S_{\sydiagram{1,1,1}}
+\cdots.
\end{split}
\end{align}
By expanding $\cE_{\jt_2}(p,q,y)$ in $p$, we can get the REG for fixed $N$, denoted by $\cE_{N,\jt_2}(q,y)$.  A generating function that packages $\cE_{\jt_2}(p,q,y)$ for all $\jt_2$ is also known 
\cite{Hughes:2026qqn}.

The $\jt_2$-selection rule restricts lifting to states within the same REG sector.  This restriction can be sharpened by refining $S_\lambda(p,q,y)\to S_\lambda(p,q,y,\eta_1,\eta_2)$ where $\eta_{1,2}$ are $SU(2)_{1,2}$ fugacities, as mentioned around \eqref{coeff_su21+su22_decomp}. The dependence on $\eta_2$ resolves each REG sector into sub-sectors labeled by the $SU(2)_2$-spin $j_2$, with lifting restricted to occur within each sub-sector labeled by $(j_2,\jt_2)$.
The dependence on $\eta_1$ then identifies precisely which groups of terms in each sub-sector represent liftable combinations of $\scrA$-multiplets, according to the $\scrG$-multiplet structures in \eqref{eq:garnet_alt_1} and \eqref{eq:garnet_alt_2}.
An additional constraint comes from the twist-two operator in the Gava-Narain operator, which can only connect $\lambda$-sectors whose Young diagrams differ in their number of boxes by one.  Together, these constraints provide more information about the structure of lifting than can be inferred from supersymmetry indices alone.

\subsection{Strand basis versus garnet basis}
\label{ssec:strand_vs_garnet_bases}

As discussed above, the free-theory right-moving BPS Hilbert space admits decomposition into $u(2|2)$-representation spaces $\Vt_\lambda$, which in turn decompose into $\scrA$-representations $\cR^{\scrA}_{\jt,\jt_2}$.  Because the boxes in the Young diagram $\lambda$ correspond to strands, the representation $\cR^{\scrA}_{\jt,\jt_2}$ thus obtained is spanned by products of right-moving strands with symmetry dictated by~$\lambda$.  In this sense, for example, we can denote the $\scrA$-representation $\nddiag{1,1}$ obtained from $\lambda=\nydiagram{2,1}$ by
$\nddiag{1,1}_{\sydiagram{2,1}}$.  Namely, the second equation in the second line of \eqref{eq.lam_to_diamonds_ex} can be written as
\begin{equation}
\YTnormalsize
    \ydiagram{2,1}   ~= ~
    \nddiag{2,2} _{\sydiag{2,1}}
    ~\oplus~
    \nddiag{1,1} _{\sydiag{2,1}}~.
\end{equation}
We will refer to $\scrA$-representations  such as 
$\nddiag{1,1} _{\sydiag{2,1}}$
as \emph{strand-basis} representations.  They are spanned by states with a definite number of strands with symmetry $\lambda$.

A $\scrG$-algebra representation is obtained by connecting $\scrA$-algebra representations by the action of the deformed supercharge $\cGt^{\alphad A}$.  Because $\cGt^{\alphad A}$ contains the twist operator, it generally maps a state with $n$ strands into a superposition of states with $n-1$ and $n+1 $ strands.  Consequently, the $\scrA$-representations that constitute a given $\scrG$-representation are not generally strand-basis representations but rather linear superpositions of  strand-basis $\scrA$-representations with different strand numbers.

For example, the states in the $\scrA$-representations that constitute the $\scrG$-representation of Figure \ref{fig:diam_gnts_ex}(c) may be realized by states in strand-basis representations as follows:
\begin{align}
\begin{split}
\ddket{}{3}{1}{}&=\ddket{}{3}{1}{3}\\
\ddket{}{2}{1}{}&=\ddket{}{2}{1}{2}\\
\ddket{}{1}{1}{}&=\alpha\ddket{}{1}{1}{2,1}+\beta\ddket{}{1}{1}{1},
\end{split}
\YTcenter
\end{align}
where $\alpha,\beta$ are the coefficients for the linear combination, satisfying $|\alpha|^2+|\beta|^2=1$.  We refer to the basis of $\scrA$-representations on the left-hand side as the \emph{garnet basis}, because they diagonalize the lifting matrix.

The difference between the strand and garnet bases of diamond diagrams plays an important role in the following.

\subsection{Supergraviton states vs monotone states}
\label{ssec:grav_mono}

The BPS Hilbert space $H_N$ of the free CFT contains a subspace $H_N^{\text{gg}}$, which we call the ``naive BPS supergraviton-gas Hilbert space'', defined as follows.
At large $N$, the spectrum of single-strand (chiral,chiral) states in the free CFT given in \eqref{eq:chiral_states} agrees with the spectrum of 1/2-BPS single-particle supergravitons in the bulk \cite{Maldacena:1998bw, deBoer:1998us,Deger:1998nm,Larsen:1998xm}.  The protection of the 1/2-BPS spectrum allows this comparison between the free symmetric orbifold and supergravity regimes.
The action on a 1/2-BPS strand of the global generators $\{L_{-1},G_{-\half}^{\alpha A},J^a_0\}$, which correspond to (the left-moving half of) the super-isometries of the bulk AdS$_3\times S^3$ background, generates the 1/4-BPS strands dual to 1/4-BPS single-particle supergravitons in the bulk. 
The naive supergraviton-gas Hilbert space
\begin{align}
H_N^{\text{gg}}
\subset H_N
\label{eq:def_H_N^gg}
\end{align}
is defined as the space
spanned by appropriately symmetrized tensor products of these 1/4-BPS strands.\footnote{In \cite{Hughes:2026par}, $H_N^{\rm gg}$ was denoted by $H_0^{\rm graviton}$, and $\Hh_N^{\rm gg}$ (defined below) by $H_0^{\rm gravity}$.}
Thus, $H_N^{\rm gg}$ is a space constructed by extrapolating the large-$N$ single-particle correspondence to multi-particle states at finite $N$.  We call it ``naive'' because this construction does not incorporate possible finite-$N$ corrections to that correspondence.
Because $H_N^{\rm gg}$ is a subspace of the finite-$N$ CFT Hilbert space $H_N$, the total length of the supergraviton strands must be at most~$N$, which is nothing but the so-called stringy exclusion principle \cite{Maldacena:1998bw, deBoer:1998us}.

In \cite{Maldacena:1999bp}, it was shown that the ``naive supergraviton-gas'' MEG computed over $H_N^{\rm gg}$ reproduces the MEG computed over the full CFT Hilbert space $H_N$, below the de Boer bound, $h<{N/4}$. 
In \cite{Hughes:2025oxu,Hughes:2026qqn}, this agreement was extended to the REG; namely, when the indices were expanded in powers of $q$, it was found that
\begin{align}
  \cE^{\text{CFT}}_{N,\jt_2}(q,y)
  =\cE^{\text{gg}}_{N,\jt_2}(q,y)
  +O(q^{N\over 4}),
  \label{eq:CFT-graviton_matching}
\end{align}
for all $\jt_2$.  
In the language of section \ref{ssec:SW_REG}, the two indices $\cE^{\text{CFT}}_{N,\jt_2}(q,y)$ and $\cE^{\text{gg}}_{N,\jt_2}(q,y)$ differ in the choice of single-strand left-moving partition function $z(p,q,y)$ used to construct $S_\lambda(p,q,y)$ in \eqref{eq:SW_PF}.   For $\cE^{\text{CFT}}_{N,\jt_2}(q,y)$, one uses the full $T^4$ seed-CFT partition function $z^{\text{CFT}}(p,q,y)$, whereas for $\cE^{\text{gg}}_{N,\jt_2}(q,y)$ one uses $z^{\text{gg}}(p,q,y)$, restricted to the single-particle supergraviton states, to construct the $\lambda$-sector left-moving partition function $S_\lambda^{\rm gg}(p,q,y)$.
The relation \eqref{eq:CFT-graviton_matching} means that the naive supergraviton gas is sufficient to reproduce the number of unliftable states below the bound.  At and above the bound, however, the two indices differ from each other, and interpreting the difference requires distinguishing the naive supergraviton gas construction from the actual finite-$N$ BPS states.

A first relevant issue is the inclusion of singleton excitations.
Besides supergravitons, supergravity also contains boundary excitations associated with nontrivial asymptotic diffeomorphisms  and their supersymmetric extensions \cite{Brown:1986nw}, which we refer to as singletons.  In the CFT, these excitations are generated by the total affine generators of the contracted large $\cN=4$ algebra.  In the large-$N$ perturbative spectrum around empty AdS$_3\times S^3$, singletons are already included in the counting that led to \eqref{eq:CFT-graviton_matching} \cite{deBoer:1998ip}. At finite $N$,  however, $H_N^{\text{gg}}$ is not closed under the action of the total affine generators, and it is hence natural to extend it by including states generated by this algebra.  
Denoting the resulting affine completion by $\Hh_N^{\text{gg}}$, we have
\begin{align}
H_N^{\text{gg}}\subset \Hh_N^{\text{gg}}\subset H_N.
\label{eq:HggN,HhggN,HN}
\end{align}
A concrete procedure for constructing this space was developed in \cite{Hughes:2025tdy, Hughes:2026par}. The extended space $\Hh_N^{\text{gg}}$ decomposes into contracted large $\cN=4$ multiplets, and its associated index $\cEh^{\text{gg}}_{N,\jt_2}(q,y)$ consequently admits a decomposition into affine characters.   This structure \eqref{eq:HggN,HhggN,HN} allows us to classify the multiplets in the full space $H_N$ into three types: (a) \textcolor{softblue}{pure graviton multiplets}, whose primaries are contained in $H_N^{\rm gg}$,  (b) \textcolor{softgreen}{mixed graviton-singleton multiplets}, which are contained in $\Hh_N^{\rm gg}$ but whose primaries are not entirely contained in $H_N^{\rm gg}$, and (c) \textcolor{softred}{stringy multiplets}, which are in $H_N$ but not entirely in $\Hh_N^{\rm gg}$.
In what follows, we use \textcolor{softblue}{blue},
\textcolor{softgreen}{green}, and \textcolor{softred}{red}
for types (a), (b), and (c), respectively.
Furthermore, we use 
\textcolor{softorange}{orange} to indicate multiplets that are linear combinations of multiplets from two or more of these types. 

Note that these type names are only about the primary state of the affine multiplet; general states in any multiplet---even the pure graviton multiplet---involve singletons, by construction.  However, one feature of pure graviton multiplets is the following. At a large but finite $N$, consider a pure graviton multiplet whose primary has conformal dimension $h=O(1)$.  The primary takes the form $\ket{\Phi}=\ket{\phi}_k\ket{-}_1^{N-k}$ where $\ket{\phi}_k$ is a naive graviton-gas state generally made of multiple strands of total length $k=O(1)$. The descendants in the multiplet are obtained by the action of raising operators such as $J_{-2}^+$.  For example, acting with $J_{-2}^+$ on $\ket{\Phi}$, we find
\begin{align}
J_{-2}^+ \ket{\Phi}=
\big(J_{-2}^+\ket{\phi}\big)\ket{-}_1^{N-k}
+(N-k)\ket{\phi} \big(L_{-1}\ket{+}_1\big) (\ket{-}_1)^{N-k-1},
\end{align}
where we used the relation $J_{-2}^+\ket{-}_1=L_{-1}\ket{+}_1$.
Generally the first term is not a naive graviton-gas state. The second term, however, is a naive graviton-gas state and dominant at large $N$.  Even if we act with an $O(1)$ number of affine generators, we similarly get naive graviton-gas states at leading order.  Therefore, at leading order in $N$, a pure graviton multiplet contains only naive graviton-gas states, at level $h=O(1)$. If we go to level $h=O(N)$, for which we need to act with an $O(N)$ number of affine generators, we start to have non-graviton states at leading order.

Another issue in understanding the difference of the two indices in \eqref{eq:CFT-graviton_matching} is that the space $H_N^{\text{gg}}$ was constructed from tensor products of strands dual to bulk single-particle supergravitons at large $N$, but the actual finite-$N$ continuation of multi-supergraviton states after deformation need not remain within this naive subspace. 
The naive large-$N$ multi-supergraviton states get corrected at finite $N$ by mixing with states that lie outside $H_N^{\rm gg}$.  It is even possible for the corrected multi-supergraviton states to have no component in $H_N^{\rm gg}$ but lie completely inside the orthogonal complement $(H_N^{\rm gg})^\perp$ \cite{Giusto:2026rpl}.\footnote{Here the orthogonal complement is taken within the CFT BPS Hilbert space $H_N$; more explicitly, one could write it as $(H_N^{\rm gg})^\perp \cap H_N$.}
The distinction between the garnet and strand bases discussed in section \ref{ssec:strand_vs_garnet_bases} is relevant here, since the combinations selected by the BPS condition need not coincide with the states used in the naive strand construction, and their coefficients can depend on $N$.

We must therefore follow sequences of BPS multi-supergraviton states---namely, monotone sequences---as $N$ is varied, by identifying the BPS combination that remains after deformation. This is one of the main themes of the next sections.  For given finite $N$, these monotone states span the monotone Hilbert space $H_N^{\rm mon}$ and define an associated index $\cE^{\text{mon}}_{N,\jt_2}$.
A nonzero difference between the indices\footnote{We are suppressing the subscripts $N,\jt_2$ on the indices for readability.} $\cE^{\text{mon}}$ and $\cE^{\rm CFT}$ therefore gives the net index contribution from fortuitous states.  In contrast, the difference between  $\cE^{\text{gg}}$ and $\cE^{\rm CFT}$ in \eqref{eq:CFT-graviton_matching} involves not just the contribution from fortuitous states but also the difference between the naive large-$N$ index $\cE^{\text{gg}}$ and $\cE^{\text{mon}}$ which is more appropriate at finite $N$.

In \cite{Hughes:2026par}, the structure of the spaces $H_N^{\rm gg}$, $\Hh_N^{\rm gg}$, and $H_N$, as well as the lifting of their states, was studied at $N=2$.   Up to $h=2$, the naive graviton-gas space $H_2^{\rm gg}$ was found to contain only short multiplets with $(h,j)=(0,0),(\half,\half)$.
The extended space $\Hh_2^{\rm gg}$ was shown to contain graviton-singleton-mixture long multiplets with $(h,j)=(1,0),(2,0)$ in the $\lambda=\nydiag{2}$ sector which, upon deformation, combine and lift with the long multiplets in the stringy space $(\Hh_2^{\rm gg})^\perp \cap H_2$ in the $\lambda=\nydiag{1}$ sector.   The stringy space also contains unlifted long multiplets in the $\lambda=\nydiag{1}$ and $\lambda=\nydiag{1,1}$ sectors. Based on these, \cite{Hughes:2026par} conjectured that, up to $h=2$,  the only monotone states are the above short multiplets (with $(h,j)=(0,0),(\half,\half)$), and that the unlifted stringy states (with $(h,j)=(2,0)$) are fortuitous.
For $N=2$, the general de Boer bound guarantees index matching only at $h=0$. Once lifting was taken into account, however,  matching was found to get enhanced to $h=3/2$.  The $h=1,2$ states lie well above the bound, in a regime far from the large-$N$ limit.  
It is therefore not immediately obvious how the primary states described above fit into the picture of monotone sequences whose state
content is corrected by finite-$N$ effects, or how this
picture is related to the enhanced index matching.
Below, we will study $h=1,2$ states at general~$N$ to clarify this relation and interpret the findings in \cite{Hughes:2026par}.

\section{Monotonicity and garnet diagrams: $h=1,j=0$ for general $N$}
\label{sec:genN_h=1_j=0}

As we just discussed, the results of \cite{Hughes:2026par} indicate that the $N=2$ monotone Hilbert space $H_2^{\rm mon}$ for $h\le 2$ consists solely of short multiplets, even after the addition of singleton states to the finite-$N$ graviton-gas Hilbert space.  The main goal of the present section is to investigate which aspects of the $N=2$ monotone Hilbert space persist for general $N$. Here we investigate this by considering fixed left-moving quantum numbers of $(h,j)=(1,0)$ and varying $N$. In doing so we will be able to probe cases where the spectrum is, in a sense, stable and the CFT and graviton gas indices match ($N\geq5$), as well as cases where the two indices do not agree ($N=2,3,4$).

We will find that, at $(h,j)=(1,0)$ for general $N$, all unlifted multiplets should be considered monotone. However, a significant number of these monotone multiplets will be part of non-trivial sequences (in $N$), generically involving mixtures of graviton gas, singleton and fractional excitations, while being identified with multi-particle graviton gas states at large $N$. For special values of $N$ these monotone states can entirely lose their graviton-gas component, making their identification at fixed $N$ particularly non-trivial.  Each monotone sequence exists for all $N$ at or above its own threshold, and none are present at $N=2$.  This explains the observation in \cite{Hughes:2026par}.

\subsubsection*{Stabilization}
\label{ssec:stabilization}

As explained in Section~\ref{ssec:SW_REG}, the free-CFT BPS Hilbert space $H_N$ can be decomposed into $\lambda$-sectors labeled by Young diagrams $\lambda$ and, correspondingly, the partition function decomposes into $\lambda$-sectors as in \eqref{eq:SW_PF_N}, with left- and right-moving contributions~$S_{\lambda,N}$ and~$\St_{\lambda}$.  The left-moving partition function $S_{\lambda,N}$ contains information about the spectrum of the free-CFT BPS Hilbert space, while the right-moving partition function $\St_{\lambda,N}$ is more kinematical and gives appropriate weighting depending on whether we are computing the partition function or elliptic genera.

Explicit evaluation shows, for each $N$, the long affine character $\Phibf^{(\ell)}_{h,j}$  with fixed $(h,j)$ appears in $S_{\lambda,N}$ with a nonzero coefficient for only finitely many $\lambda$-sectors.\footnote{We are suppressing the index $N$ on the short and long affine characters $\Phibf^{(s)}_{j;N}$ and $\Phibf^{(\ell)}_{h,j;N}$.}
As $N$ varies, these $\lambda$-sectors can be organized into a finite number of families, each family consisting of a series of Young diagrams such as
\begin{align}
\YTcenter\YTnormalsize
\ydiagram{1,1}~,~~
\ydiagram{2,1}~,~~
\ydiagram{3,1}~,~~
\ydiagram{4,1}~,~~
\ydiagram{5,1}~,~~\cdots~,
\end{align}
obtained by appending boxes to the first row as $N$ increases.  Since each box represents a strand, this corresponds to appending the vacuum strands $\ket{-}_1$, which carry no charge.   Additional families appear as $N$ increases, but no new families appear beyond a certain threshold.  Thus, the set of families stabilizes at sufficiently large~$N$. However, the coefficient of $\Phibf^{(\ell)}_{h,j}$ within a given family need not be stable when the family first appears; it may stabilize only at a larger value of~$N$. We say that the spectrum has \emph{stabilized} once both the set of families and all the corresponding coefficients have stabilized.  

In the present case, we find that the spectrum of the $(h,j)=(1,0)$ primaries stabilizes for $N\ge 5$.
In Table~\ref{tab:genN_list}, we list the stable set of families of $\lambda$-sectors\footnote{Although the families of $\lambda$-sectors stabilize for $N\ge 5$, the families of diamond diagrams derived from them stabilize for $N\ge 6$, because some diamond diagrams have width $N-5$.} and the stable coefficient of $\Phibf^{(\ell)}_{h,j}$ of $S_{\lambda,N}$, as well as the $\scrA$-multiplets (depicted by diamond diagrams) which the right-moving states in each $\lam$-sector decompose into.
Moreover, we carried out the procedure in \cite{Hughes:2026par} to classify primary states into three types:
\textcolor{softblue}{pure graviton},
\textcolor{softgreen}{graviton-singleton mixture}, and
\textcolor{softred}{stringy}, as described in section \ref{ssec:grav_mono}, and wrote down their explicit forms in Appendix \ref{app:(h,j)=(1,0)}.

Below we examine the spectrum of the $(h,j)=(1,0)$ primaries separately for the stable $N\ge 5$ case and the pre-stabilization case $N<5$, and study the lifting pattern of multiplets as we vary $N$.

\begin{table}[htbp]
    \centering
    \YTsize{1.3ex}
    \renewcommand{\arraystretch}{1.2}
    \newcommand{\hlinep}{\noalign{\vskip 4pt}\hline\noalign{\vskip 4pt}}
    \begin{adjustbox}{max totalsize={\textwidth}{0.97\textheight},center}
    \begin{tabular}{c@{\qquad}l@{\qquad}ll}
        \hlinep
        \multicolumn{1}{c}{\hspace{-0.5cm}\textbf{$\lam$}} & \textbf{Diamond diagrams} & \textbf{Coefficient of $\Phibf^{(\ell)}_{1,0}$ in $S_{\lambda,N}$} &  \\
        \hlinep
        $\YD[][\scriptstyle]{6}{N}$ & $\ddlab{N}{6}{1}$ & $ {\color{softgreen}\bf\dot{\chi}_1} $ & $(N \ge 2)$ \\
        
        $\YD[][\scriptstyle]{5,1}{N-1}$ & $\ddlab{N-1}{5}{2} \,\oplus\, \ddlab{N-2}{4}{1}$ & $ {\color{softgreen}\bf\dot{\chi}_1} $ & $(N \ge 3)^*$ \\
        
        $\YD[][\scriptstyle]{4,2}{N-2}$ & $\ddlab{N-2}{4}{1} \,\oplus\, \ddlab{N-3}{3}{2} \,\oplus\, \ddlab{N-4}{2}{1}$ & $ {\color{softblue}\bf\dot{\chi}_1} $ & $(N \ge 4)$ \\
        
        $\YD[][\scriptstyle]{4,1,1}{N-2}$ & $\ddlab{N-2}{4}{3} \,\oplus\, \ddlab{N-3}{3}{2}$ & $ {\color{softblue}\bf1}$ & $(N \ge 3)$ \\
        \hlinep
        
        $\YD[][\scriptstyle]{5}{N-1}$ & $\ddlab{N-1}{5}{1}$ & $  - {\color{softgreen}\bf\dot{\chi}_{\frac{1}{2}}} - {\color{softred}\bf\chi_{\frac{1}{2}} \dot{\chi}_1} $ & $(N \ge 3)^*$ \\
        
        $\YD[][\scriptstyle]{4,1}{N-2}$ & $\ddlab{N-2}{4}{2} \,\oplus\, \ddlab{N-3}{3}{1}$ & $  - {\color{softblue}\bf\dot{\chi}_{\frac{1}{2}}} - {\color{softgreen}\bf\dot{\chi}_{\frac{1}{2}}} - {\color{softred}\bf\chi_{\frac{1}{2}} \dot{\chi}_1} $ & $(N \ge 4)^*$ \\
        
        $\YD[][\scriptstyle]{3,2}{N-3}$ & $\ddlab{N-3}{3}{1} \,\oplus\, \ddlab{N-4}{2}{2} \,\oplus\, \ddlab{N-5}{1}{1}$ & $ - {\color{softblue}\bf\dot{\chi}_{\frac{1}{2}}} $ & $(N \ge 5)$ \\
        
        $\YD[][\scriptstyle]{3,1,1}{N-3}$ & $\ddlab{N-3}{3}{3} \,\oplus\, \ddlab{N-4}{2}{2}$ & $ - {\color{softblue}\bf\dot{\chi}_{\frac{1}{2}}}$ & $(N \ge 4)$ \\
        \hlinep
        
        $\YD[][\scriptstyle]{4}{N-2}$ & $\ddlab{N-2}{4}{1}$ & $ {\color{softred}\bf\chi_{\frac{1}{2}} \dot{\chi}_{\frac{1}{2}}} + {\color{softred}\bf\dot{\chi}_1} $ & $(N \ge 3)$ \\
        
        $\YD[][\scriptstyle]{3,1}{N-3}$ & $\ddlab{N-3}{3}{2} \,\oplus\, \ddlab{N-4}{2}{1}$ & $ {\color{softblue}\bf1} + {\color{softred}\bf\chi_{\frac{1}{2}} \dot{\chi}_{\frac{1}{2}}} + {\color{softred}\bf\dot{\chi}_1}$ & $(N \ge 4)$ \\
        
        
        $\YD[][\scriptstyle]{2,1,1}{N-4}$ & $\ddlab{N-4}{3}{3} \,\oplus\, \ddlab{N-5}{2}{2}$ & ${\color{softblue}\bf1} $ & $(N \ge 5)$ \\
        \hlinep
        
        $\YD[][\scriptstyle]{3}{N-3}$ & $\ddlab{N-3}{3}{1}$ & $ -{\color{softred}\bf\dot{\chi}_{\frac{1}{2}}}$ & $(N \ge 4)$ \\
        
        $\YD[][\scriptstyle]{2,1}{N-4}$ & $\ddlab{N-4}{2}{2} \,\oplus\, \ddlab{N-5}{1}{1}$ & $-{\color{softred}\bf\dot{\chi}_{\frac{1}{2}}} $ & $(N \ge 5)$ \\
    \end{tabular}
    \end{adjustbox}
    \caption{\sl  All families of $\lambda$-sectors contributing affine primary states at $(h,j)=(1,0)$ in the stable regime $N\ge 5$, along with the $\scrA$-representations of the right-moving states. For each $\lambda$-sector, the coefficient of $\Phibf_{1,0}^{(\ell)}$ in the affine-character expansion of the left-moving BPS partition function $S_{\lam,N}$, refined by $SU(2)_{1,2}$ fugacities, is given. Colours indicate the type of states contributing the characters ({\color{softblue}pure graviton}, {\color{softgreen}graviton-singleton mixture}, {\color{softred}stringy}), determined by the procedure of~\cite{Hughes:2026par} applied to the current situation of $(h,j)=(1,0)$ and general $N$. The explicit left-moving primaries can be found in Appendix~\ref{app:(h,j)=(1,0)}\@. The rightmost column indicates the range of $N$ for which the given row is trustworthy, in the sense that the Young diagram exists and the coefficient is correct as written. 
    The asterisk indicates cases where the character expansions are not constant down to the minimal value of $N$ for which the Young diagram exists. 
    \label{tab:genN_list}}
\end{table}

\subsection{Stable $N\geq5$ spectrum}
\label{ssec:largeN_h=1_j=0}

As described in Sections~\ref{ssec:lifting} and~\ref{ssec:Diam_Garn}, the effect of the first-order deformed right-moving supercharge on the free-theory BPS spectrum is captured by the Gava-Narain operator \eqref{eq:GN_def}. At the level of representation theory, a state's ability to lift at second order in the coupling is determined by whether it fits into a multiplet of the $\scrG$ algebra \eqref{eq:G_alg_def}. Diagrammatically this condition is that the diamond diagram of the state's $\scrA$-multiplet forms a valid garnet diagram with two other diamond diagrams \eqref{eq:garnet_alt_1} (or one other in the case of small garnet diagrams \eqref{eq:garnet_alt_2}) in the same REG sector $\jt_2$.  As discussed at the end of section \ref{ssec:SW_REG}, keeping track of $SU(2)_1$ representations helps us identify liftable combinations (see the right columns of  \eqref{eq:garnet_alt_1} and \eqref{eq:garnet_alt_2}).  In addition, we can organize states into $SU(2)_2$ spin-$j_2$ multiplets, thus focusing on sub-sectors labeled by $(j_2,\jt_2)$.

We use the following shorthand notation for their characters:
\begin{align}
\chi_{j_1}\equiv\chi_{j_1}(\eta_1),\qquad
\chid_{j_2}\equiv\chi_{j_2}(\eta_2),
\label{su(2)_char_shorthand}
\end{align}
where $\eta_{1,2}$ are fugacities for $SU(2)_{1,2}$.

\subsubsection*{Analysis from representation theory: $(j_2,\jt_2)=(1,0)$ sub-sector}

Let us use the above selection rules to identify liftable combinations in Table~\ref{tab:genN_list}.
As an example, take the very first diamond diagram in the table and ask if there exists a liftable combination of diamond diagrams in which it is the upper member:\footnote{It can only be the upper member, being the widest diamond diagram.}
\begin{align}
\raisebox{-5pt}{$\cR^{\scrG}_{{N-2\over 2},0,0}\quad\garnetbrace{75pt}$}\qquad
    \begin{array}{c@{\qquad}c}
        \ddlab{N}{6}{1}    & \chid_1 \\[0.6ex]
        \ddlab{N-1}{5}{1}  & -\chi_{\frac12}\chid_1 \\[0.6ex]
        \ddlab{N-2}{4}{1}  & \chid_1
    \end{array}\label{eq:garnet_example_1}
\end{align}
Here on the left we indicated the $\scrG$-representation if this combination is indeed lifted, while on the right we listed the contribution to the coefficient of $\Phibf^{(\ell)}_{1,0}$ in $S_{N,\lambda}$ that we must have.  The character in the upper line is taken from the first row of Table~\ref{tab:genN_list}, which implies that the combination must form an $SU(2)_2$ spin-1 multiplet.   The diamond diagrams having height one means that we are in the $\jt_2=0$ REG sector. Thus, we are focusing on the $(j_2,\jt_2)=(1,0)$ sub-sector.
The characters in the middle and lower lines are fixed by the representation theory, \eqref{eq:garnet_alt_1}. From Table \ref{tab:genN_list}, we see that each of the upper and middle diamond diagrams can come from only one $\lambda$-sector, namely $\softsmash{\,\YTtop\YTfootnotesize\YD[softgreen][\scriptscriptstyle]{6}{N}\,}$ and 
${\,\YD[softred][\scriptscriptstyle]{5}{N-1}\,}$, respectively, with colors indicating the state types. On the other hand, the lower diamond diagram can come from three $\lambda$-sectors:
\begin{align}
\YTtop\YTnormalsize
     \YD[softgreen][\scriptstyle]{5,1}{N-1}~,~~
     \YD[softred][\scriptstyle]{4}{N-2}~,~~
     \YD[softblue][\scriptstyle]{4,2}{N-2}~.
     \YTcenter
     \label{eq:garnet_ex_3_lam-sectors}
\end{align}
This is due to the difference between the garnet and strand bases discussed in section \ref{ssec:strand_vs_garnet_bases}.  Namely, the $\lambda$-sector corresponding to the lower line of \eqref{eq:garnet_example_1} can be a linear combination of three $\lambda$-sectors, which we denote by
\begin{align}
\YTtop
     \Bigl(\,\YD[softgreen][\scriptstyle]{5,1}{N-1}\,,\,
     \YD[softred][\scriptstyle]{4}{N-2}\,,\,
     \YD[softblue][\scriptstyle]{4,2}{N-2}
     \,\Bigr)_1 \ .
     \YTcenter
     \label{eq:garnet_ex_LC1}
\end{align}
Note that these Young diagrams have $N$ or $N-2$ boxes, which can be connected by the Gava-Narain operator to 
${\,\YTfootnotesize\YD[softred][\scriptscriptstyle]{5}{N-1}\,}$.
If the liftable combination \eqref{eq:garnet_example_1} is indeed lifted, the coefficients of the linear combination can be computed from the action of the deformed supercharge on the second diamond diagram, but we leave them undetermined for the present.

There being three $\lambda$-sectors \eqref{eq:garnet_ex_3_lam-sectors}, there are two independent linear combinations orthogonal to \eqref{eq:garnet_ex_LC1}. We proceed to see if those orthogonal linear combinations can be the upper member of another liftable combination, still in the $(j_2,\jt_2)=(1,0)$ sub-sector:
\begin{align}
\raisebox{-5pt}{$\cR^{\scrG}_{{N-4\over 2},0,0}\quad\garnetbrace{75pt}$}\qquad
    \begin{array}{c@{\qquad}c}
        \ddlab{N-2}{4}{1}
        & \chid_1 \\[0.6ex]
        \ddlab{N-3}{3}{1}
        & -\chi_{\frac12}\chid_1 \\[0.6ex]
        \ddlab{N-4}{2}{1}
        & \chid_1
    \end{array}\label{eq:garnet_example_2}
\end{align}
From Table \ref{tab:genN_list}, we see that the middle line can come only from one $\lambda$-sector: $\softsmash{\YTtop\YTfootnotesize\YD[softred][\scriptscriptstyle]{4,1}{N-2}}$.  This means that there is in fact only one liftable combination and hence the upper member should be only one other linear combination orthogonal to \eqref{eq:garnet_ex_LC1}, which we denote by
\begin{align}
\YTtop\YTnormalsize
     \Bigl(\,\YD[softgreen][\scriptstyle]{5,1}{N-1}\,,\,
     \YD[softred][\scriptstyle]{4}{N-2}\,,\,
     \YD[softblue][\scriptstyle]{4,2}{N-2}
     \,\Bigr)_2.
     \YTcenter
     \label{eq:garnet_ex_LC2}
\end{align}
Furthermore, the lower diamond diagram of \eqref{eq:garnet_example_2} can come from two $\lambda$-sectors, $\softsmash{\YTtop\YTfootnotesize\YD[softblue][\scriptscriptstyle]{4,2}{N-2}}$ and $\softsmash{\YD[softred][\scriptscriptstyle]{3,1}{N-3}}$. We denote the linear combination corresponding to the lower diamond diagram in the liftable combination \eqref{eq:garnet_example_2} by
\begin{align}
\YTtop\YTnormalsize
     \Bigl(\,\YD[softblue][\scriptstyle]{4,2}{N-2}\,,\,
     \YD[softred][\scriptstyle]{3,1}{N-3}
     \,\Bigr)_1 \ .
     \YTcenter
     \label{eq:garnet_ex_LC3}
\end{align}

Thus, we have found two liftable combinations,
\begin{subequations}
\begin{align}\YTtop
\raisebox{-5pt}{$\cR^{\scrG}_{{N-2\over 2},0,0}~~\garnetbrace{75pt}$}\quad
    \begin{array}{c@{\qquad}c@{\qquad}c}
        \ddlab{N}{6}{1}
        & \YD[softgreen][\scriptstyle]{6}{N}
        & \color{softgreen}\chid_1 \\[0.6ex]
        \ddlab{N-1}{5}{1}
        & \YD[softred][\scriptstyle]{5}{N-1}
        & \color{softred}-\chi_{\frac12}\chid_1 \\[0.6ex]
        \ddlab{N-2}{4}{1}
 &    \Bigl(\,\YD[softgreen][\scriptstyle]{5,1}{N-1}\,,\,
     \YD[softred][\scriptstyle]{4}{N-2}\,,\,
     \YD[softblue][\scriptstyle]{4,2}{N-2}
     \,\Bigr)_1
        & \color{softorange}\chid_1
    \end{array}
    \label{eq:garnet_example_summary-1}\\
\intertext{and}
\raisebox{-5pt}{$\cR^{\scrG}_{{N-4\over 2},0,0}~~\garnetbrace{75pt}$}\quad
    \begin{array}{c@{\qquad}c@{\qquad}c}
        ~~\,\ddlab{N-2}{4}{1}~~\,
 &    \Bigl(\,\YD[softgreen][\scriptstyle]{5,1}{N-1}\,,\,
     \YD[softred][\scriptstyle]{4}{N-2}\,,\,
     \YD[softblue][\scriptstyle]{4,2}{N-2}
     \,\Bigr)_2
        & \color{softorange}\chid_1\\[0.6ex]
        \ddlab{N-3}{3}{1}
        & \YD[softred][\scriptstyle]{4,1}{N-2}
        & \color{softred}-\chi_{\frac12}\chid_1 \\[0.6ex]
        \ddlab{N-4}{2}{1}
     &\Bigl(\,\YD[softblue][\scriptstyle]{4,2}{N-2}\,,\,
     \YD[softred][\scriptstyle]{3,1}{N-3}
     \,\Bigr)_1
        & \color{softorange}\chid_1 
    \end{array}
    \label{eq:garnet_example_summary-2}
\end{align}\label{eq:garnet_example_summary}%
\end{subequations}%
where the second last column indicates the $\lambda$-sectors that the diamond diagrams come from.  The characters in \textcolor{orange}{orange} mean contributions from linear combinations of states of different types.  These liftable combinations are shown in the first two rows of Table~\ref{tab:genN_lifting} (where the diamond diagrams and $\lambda$-sectors are arranged horizontally rather than vertically).
\begin{table}[htbp]
    \centering
    \begin{tblr}
    {
        colspec = {cccc},
        rows = {valign=m},
        rowsep = 5pt,
        vline{2-4} = {solid},
        hline{2,4,6,8,10,12} = {1}{-}{solid},
        hline{2,4,6,8,10,12} = {2}{-}{solid},
        hline{3,5,7,9,11,13} = {2-4}{dashed},
        cell{2,4,6,8,10,12}{1} = {r=2}{c},
    }
    \YTsize{1.25ex}\YTtop 
        $(j_1, j_2; \jt, \jt_2)$ & Upper & Middle & Lower \\
        $(0, 1; \frac{N-2}{2}, 0)$
        & $\ddlab{N}{6}{1}$ & $\ddlab{N-1}{5}{1}$ & $\ddlab{N-2}{4}{1}$ \\
        & $\YD[softgreen]{6}{N}$ & $\YD[softred]{5}{N-1}$ & $\Bigl(\, \YD[softgreen]{5,1}{N-1}\,,\, \YD[softred]{4}{N-2} \,,\, \YD[softblue]{4,2}{N-2}\, \Bigr)_1$ \\
        $(0, 1; \frac{N-4}{2}, 0)$
        & $\ddlab{N-2}{4}{1}$ & $\ddlab{N-3}{3}{1}$ & $\ddlab{N-4}{2}{1}$ \\
        & $\Bigl(\, \YD[softgreen]{5,1}{N-1}\,,\, \YD[softred]{4}{N-2} \,,\, \YD[softblue]{4,2}{N-2}\, \Bigr)_2$ & $\YD[softred]{4,1}{N-2}$ & $\Bigl(\, \YD[softblue]{4,2}{N-2}\,,\,\YD[softred]{3,1}{N-3} \,\Bigr)_1$ \\
        $(0, \frac{1}{2}; \frac{N-3}{2}, 0)$
        & $\ddlab{N-1}{5}{1}$ & $\ddlab{N-2}{4}{1}$ & $\ddlab{N-3}{3}{1}$ \\
        & $\YD[softgreen]{5}{N-1}$ & $\YD[softred]{4}{N-2}$ & $\Bigl(\, \YD[softblue]{4,1}{N-2}\,,\, \YD[softgreen]{4,1}{N-2}\,,\,\YD[softblue]{3,2}{N-3} \,,\,\YD[softred]{3}{N-3} \,\Bigr)_1$ \\
        $(0, \frac{1}{2}; \frac{N-5}{2}, 0)$
        & $\ddlab{N-3}{3}{1}$ & $\ddlab{N-4}{2}{1}$ & $\ddlab{N-5}{1}{1}$ \\
        & $\Bigl(\, \YD[softblue]{4,1}{N-2}\,,\, \YD[softgreen]{4,1}{N-2}\,,\,\YD[softblue]{3,2}{N-3} \,,\,\YD[softred]{3}{N-3} \,\Bigr)_2$ & $\YD[softred]{3,1}{N-3}$ & $\Bigl( \,\YD[softblue]{3,2}{N-3} \,,\, \YD[softred]{2,1}{N-4} \,\Bigr)_1$ \\
        $(0, 1; \frac{N-3}{2}, \frac{1}{2})$
        & $\ddlab{N-1}{5}{2}$ & $\ddlab{N-2}{4}{2}$ & $\ddlab{N-3}{3}{2}$ \\
        & $\YD[softgreen]{5,1}{N-1}$ & $\YD[softred]{4,1}{N-2}$ & $\Bigl(\, \YD[softblue]{4,2}{N-2} \,,\, \YD[softred]{3,1}{N-3} \,\Bigr)_1$ \\
        $(0, \frac{1}{2}; \frac{N-4}{2}, \frac{1}{2})$
        & $\ddlab{N-2}{4}{2}$ & $\ddlab{N-3}{3}{2}$ & $\ddlab{N-4}{2}{2}$ \\
        & $\Bigl(\, \YD[softblue]{4,1}{N-2} \,,\, \YD[softgreen]{4,1}{N-2} \,\Bigr)_1$ & $\YD[softred]{3,1}{N-3}$ & $\Bigl( \,\YD[softblue]{3,2}{N-3} \,,\, \YD[softblue]{3,1,1}{N-3} \,,\, \YD[softred]{2,1}{N-4} \,\Bigr)_1$ \\
        \YTcenter
    \end{tblr}
    \caption{\sl All lifted multiplets allowed by representation theory at $h=1$, $j=0$ for general $N\geq5$, for which the spectrum has stabilised to that in Table~\ref{tab:genN_list}. In each row, labelled by the quantum numbers $(j_1,j_2;\jt,\jt_2)$, we group $\scrA$-multiplets into $\scrG$-multiplets whose representations $\cR^{\scrG}_{\jt,j_1,\jt_2}$ are also in spin-$j_2$ multiplets of $SU(2)_2$. We show the diamond diagrams forming the upper, middle and lower parts of each garnet diagram, along with the $\lam$-sectors which contribute those $\scrA$-multiplets. When multiple $\lam$-sectors contribute the same diamond diagram (and $SU(2)_2$ representation), the lifted states are generically linear combinations of them (see Section~\ref{ssec:strand_vs_garnet_bases}), denoted by $(\lam_1,\lam_2,\dots)_i$. Colours of Young diagrams here match the colours, and therefore interpretation, of characters in Table~\ref{tab:genN_list}.}
    \label{tab:genN_lifting}
\end{table}

Liftable combinations of states must contribute zero to indices.  Indeed, the contributions of the combinations \eqref{eq:garnet_example_summary} 
to the REG $\cE_{N\geq5,0}$ are
\begin{subequations} \label{eq:N=5_Lift_chars}
\begin{alignat}{2}
\YTnormalsize
    \cR^{\scrG}_{\frac{N-2}{2},0,0}
    &:\quad &
    \Big[N{\color{softgreen}\bf\dot{\chi}_1}
    + (N-1)\big({\color{softred}\bf-\chi_{\frac{1}{2}} \dot{\chi}_1}\big)
    + (N-2){\color{softorange}\bf\dot{\chi}_1}\Big]\Phibf^{(\ell)}_{1,0}
    &\ \xrightarrow{\eta_1=1}\, 0 \ ,
    \label{eq:N=5_Lift1}\\*[1.5ex]
    \cR^{\scrG}_{\frac{N-4}{2},0,0}
    &:\quad &
    \Big[(N-2){\color{softorange}\bf\dot{\chi}_{1}}
    + (N-3)\big({\color{softred}\bf-\chi_{\frac{1}{2}} \dot{\chi}_{1}}\big)
    + (N-4){\color{softorange}\bf\dot{\chi}_{1}}\Big]\Phibf^{(\ell)}_{1,0}
    &\ \xrightarrow{\eta_1=1} \,0 \ ,
    \label{eq:N=5_Lift2}
    %
\end{alignat}
\end{subequations}
where the $N$-dependent coefficient of each term (from left to right corresponding to the upper, middle and lower diamond diagrams in the garnet diagrams \eqref{eq:garnet_example_summary}) can be computed from \eqref{eq:REG_weight} and is related to the number of diamonds in each diamond diagram (see \eqref{eq:REG_weight}). 
Setting the fugacity $\eta_1=1$ allows us to see cancellation (indicative of lifting) between the characters in \eqref{eq:N=5_Lift_chars} in the index refined with $\eta_2$.

From \eqref{eq:garnet_example_summary}, we see that the third linear combination of the $\lambda$-sectors \eqref{eq:garnet_ex_3_lam-sectors} orthogonal to the two linear combinations \eqref{eq:garnet_ex_LC1} and \eqref{eq:garnet_ex_LC2} has no superpartner and must be unlifted.  Likewise, the linear combination orthogonal to \eqref{eq:garnet_ex_LC3} must also be unlifted. Thus we found the following unlifted diamond diagrams or $\scrA$-multiplets:
\begin{subequations}
\begin{align}\YTtop
        \ddlab{N-2}{4}{1} &\qquad
\Bigl(\,\YD[softgreen][\scriptstyle]{5,1}{N-1}\,,\,
     \YD[softred][\scriptstyle]{4}{N-2}\,,\,
     \YD[softblue][\scriptstyle]{4,2}{N-2}
     \,\Bigr)_3~,
     \label{eq:garnet_examples_unlifted-1}
     \\
        \ddlab{N-4}{2}{1}~~ &\qquad\qquad
\Bigl(\,\YD[softblue][\scriptstyle]{4,2}{N-2}\,,\,
     \YD[softred][\scriptstyle]{3,1}{N-3}
     \,\Bigr)_2~,
     \YTcenter
     \label{eq:garnet_examples_unlifted-2}
\end{align}\label{eq:garnet_examples_unlifted}%
     \end{subequations}%
where we also indicated the linear combination of the $\lambda$-sectors orthogonal to the ones in~\eqref{eq:garnet_example_summary}.  These are protected by representation theory and make non-vanishing contributions to the indices.

\subsubsection*{Analysis from representation theory: other sub-sectors}

The other diamond diagrams and $\lambda$-sectors in Table~\ref{tab:genN_list} can be similarly analyzed based on representation theory, and the resulting liftable combinations are listed in Table~\ref{tab:genN_lifting}.
We can check that all liftable combinations have cancellations of characters, analogous to
\eqref{eq:N=5_Lift_chars}.

Multiplets (or linear combinations\footnote{The unlifted linear combinations of $\lam$-sectors are simply those orthogonal to the linear combinations used in Table~\ref{tab:genN_lifting}, just as in \eqref{eq:garnet_examples_unlifted}.} thereof) from Table~\ref{tab:genN_list} that are not involved in any of the liftable combinations in Table~\ref{tab:genN_lifting} are then necessarily unlifted at second order in the coupling purely by dint of representation theory.
While it is logically possible that liftable combinations from Table~\ref{tab:genN_lifting} do not in fact lift once the dynamical lifting calculations are performed -- despite the existence of suitable multiplets to lift -- assuming that all liftable combinations do lift provides us with a lower bound on the number of unlifted states.

The contributions of this `minimal' spectrum of unlifted multiplets to the REG $\cE_{N,\jt_2}$ for $N\geq5$ are given by (we write just the coefficients of the long affine characters $\Phibf^{(\ell)}_{1,0}$ here)
\begin{subequations} \label{eq:genN_h=1_REG}
    \YTtop
    \begin{align}
    \YTsize{0.7ex}
        \cE_{N,0} &:\underbrace{(N-2)\,{\color{softorange}\bm{\dot\chi_{1}}}}_{\big( \YD[softgreen]{5,1}{N-1},\, \YD[softred]{4}{N-2},\, \YD[softblue]{4,2}{N-2} \big)_3}
        \!\!+\ \underbrace{(N-4)\,{\color{softorange}\bm{\dot\chi_{1}}}}_{\big( \YD[softblue]{4,2}{N-2},\, \YD[softred]{3,1}{N-3} \big)_2}
        \ + \underbrace{2\cdot(N-3)\big({\color{softorange}\bm{-\dot\chi_{\frac12}}}\big)}_{\big( \YD[softblue]{4,1}{N-2},\, \YD[softgreen]{4,1}{N-2},\, \YD[softblue]{3,2}{N-3},\, \YD[softred]{3}{N-3} \big)_{3,4}} 
        +\ \underbrace{(N-5)\big({\color{softorange}\bm{-\dot\chi_{\frac12}}}\big)}_{\big( \YD[softblue]{3,2}{N-3},\, \YD[softred]{2,1}{N-4} \big)_2}
        \notag\\*
        &        \qquad\quad  + \underbrace{(N-4)\big({\color{softblue}\bm{1}}\big)}_{\YD[softblue]{3,1}{N-3}}
        ~~\xrightarrow{\eta_1=1}~ \; 2(N-3)\chid_1 - (3N-11)\chid_{\frac12} \,, \label{eq:N=5_REG1}\\[3ex]
        \cE_{N,\frac12} &:\quad
        \underbrace{-2(N-3)\,{\color{softorange}\bm{\dot\chi_{1}}}}_{\big( \YD[softblue]{4,2}{N-2},\, \YD[softred]{3,1}{N-3} \big)_2}
        \ +\ \underbrace{(-2)(N-2)\big({\color{softorange}\bm{-\dot\chi_{\frac12}}}\big)}_{\big( \YD[softblue]{4,1}{N-2},\, \YD[softgreen]{4,1}{N-2} \big)_2}
        \ +\ \underbrace{2\cdot(-2)(N-4)\big({\color{softorange}\bm{-\dot\chi_{\frac12}}}\big)}_{\big( \YD[softblue]{3,2}{N-3},\, \YD[softblue]{3,1,1}{N-3},\, \YD[softred]{2,1}{N-4} \big)_{2,3}} 
        \notag\\*
        &\qquad\quad +\ \underbrace{(-2)(N-3)\big({\color{softblue}\bm{1}}\big)}_{\YD[softblue]{3,1}{N-3}}
        + \underbrace{(-2)(N-5)\big({\color{softblue}\bm{1}}\big)}_{\YD[softblue]{2,1,1}{N-4}}
        \ +\ \underbrace{(-2)(N-3)\big({\color{softblue}\bm{1}}\big)}_{\YD[softblue]{4,1,1}{N-2}}
        \notag\\*
        &\qquad 
        \xrightarrow{\eta_1=1}\; 2(N-3)\big(2\chid_{\frac12}-\chid_1\big) - 2(3N-11) \,, \label{eq:N=5_REG2}\\[3ex]
        \cE_{N,1} &:\quad
        \underbrace{3(N-2)\big({\color{softblue}\bm{1}}\big)}_{\YD[softblue]{4,1,1}{N-2}}
        \ +\ \underbrace{3(N-3)\big({\color{softblue}\bm{-\dot\chi_{\frac12}}}\big)}_{\YD[softblue]{3,1,1}{N-3}}
        \ +\ \underbrace{3(N-4)\big({\color{softblue}\bm{1}}\big)}_{\YD[softblue]{2,1,1}{N-4}}
        ~\xrightarrow{\eta_1=1}~ \;3(N-3)\big(2-\chid_{\frac12}\big) \ , \label{eq:N=5_REG3}
    \end{align}\YTcenter%
\end{subequations}%
with no multiplets contributing to REG $\cE_{N,\jt_2}$ with $\jt_2\geq\frac32$. In this particular case there were no unlifted multiplets in a non-trivial representation of $SU(2)_1$ and therefore the sums of their corresponding characters already constitute the REG refined by the fugacity $\eta_2$ of $SU(2)_2$, matching a numerical computation from \eqref{eq.REG1}. In general the refinement by the fugacity $\eta_1$ needs to be removed in order to match with the REG\@. We note that the REG contributions in \eqref{eq:N=5_REG2} and \eqref{eq:N=5_REG3} completely cancel when $\eta_2=1$; this cancellation is accidental and not indicative of lifting at second order in the coupling.

\subsubsection*{Minimal spectrum}

From the unlifted multiplets in~\eqref{eq:genN_h=1_REG} we can find minimal multiplicities of unlifted primaries.
They are left long primaries with left-moving charges $(h,j)=(1,0)$ and right short primaries with right-moving R-charge $\mt=0,\frac12,1,\dots$. 
Diagrammatically, this is a count of leftmost vertices among the diamond diagrams of unlifted multiplets, for each value of $\mt$. For example, a diamond diagram of length $N-2$ and height 2 would contribute a count of two primaries at $\mt=1$. We summarise this minimal spectrum count for the stabilised ($N\geq5$) spectrum in Table~\ref{tab:genN_HEG}. This minimal spectrum agrees exactly with the corresponding multiplicities in Eq.~(2.15) of~\cite{Benjamin:2017rnd}, computed at large-$N$ and strong coupling (a regime where the CFT is well described by supergravity) from the Hodge elliptic genus.\footnote{In the recent paper~\cite{Bintanja:2026uwk}, anomalous dimensions of states with $h=1$, $j=0$ and $\mt=0,\frac12,1$ were calculated for general $N$. In that paper it was stated that their results imply that not all operators that can lift do lift, due to finding the number of unlifted states with $\mt=1$ to be larger than a presumed minimal spectrum. While we agree with all values of anomalous dimensions from~\cite{Bintanja:2026uwk}, based on the agreement between our weak-coupling multiplicities in Table~\ref{tab:genN_HEG} and the supergravity regime counting of~\cite{Benjamin:2017rnd} for all $\mt$, we see no evidence for this claim once the more stringent selection rules of~\cite{Hughes:2026par} are used (at least in the sector considered).}
 This agreement supports the idea that each of the unlifted states in this $(h,j)=(1,0)$ sector should be considered as monotone.

 Since here we are working at values of $N$ such that $N>4h$, i.e.~within the black hole regime for $h=1$, the indices (MEG or REG) for the full CFT and for the naive supergraviton gas spectrum agree (in the sense of \eqref{eq:CFT-graviton_matching}). Indeed this is the case for the REG contributions in \eqref{eq:genN_h=1_REG}. While not all of the explicit states contributing to \eqref{eq:genN_h=1_REG} are purely of graviton-gas type, they do all include a graviton-gas component and so the agreement of the indices can be understood at the level of counting.

\begin{table}[htbp]
    \centering
    \renewcommand{\arraystretch}{1.5}
    \setlength{\tabcolsep}{12pt}
    \begin{tabular}{|c|ccccccc|}
        \hline
        $\mt$
        & $0$ & $\frac12$ & $1$ & $\frac32$ & $2$ & $\frac52$ & $\geq3$\\
        \hline
        Multiplicity
        & $0$ & $0$ & $10$ & $20$ & $15$ & $4$ & 0\\
        \hline
    \end{tabular}
    \caption{\sl Expected multiplicities of unlifted affine multiplets from purely representation theory considerations. Here we are counting states with $(h,j)=(1,0)$ that are affine primaries for both left- and right-moving algebras.  In the language of the $\scrA$-algebra that we are using, this corresponds to counting in the right-moving sector the lowest-weight states of $\scrA$-multiplets with respect to $SU(2)_R$, with third component $\mt$, irrespective of their $\widetilde{SU}(2)_2$ quantum number. Diagrammatically this counts the number of leftmost vertices of diamond diagrams of unlifted multiplets. We do this in order to compare with the literature.}
    \label{tab:genN_HEG}
\end{table}

\subsubsection*{Explicit analysis of the $(j_2,\jt_2)=(1,0)$ sub-sector}

We now turn to an explicit analysis of one particular sub-sector of $(h,j)=(1,0)$ multiplets from Table~\ref{tab:genN_list}, namely those contributing to the $\jt_2=0$ REG sector (diamond diagrams of height 1) in spin-1 multiplets of $SU(2)_2$.  This is the sub-sector that we have already looked at above, leading to the liftable combinations \eqref{eq:garnet_example_summary}, but now we examine it in more detail by studying the explicit form of the lifted and unlifted states, and the lifting matrix.

As we have seen, the states of this sub-sector group into two $\scrG$-multiplets, depicted diagrammatically in the first two rows of Table~\ref{tab:genN_lifting} and in \eqref{eq:garnet_example_summary}, as well as two unlifted $\scrA$-multiplets \eqref{eq:garnet_examples_unlifted}. The multiplet structure of this sub-sector can be described by the following diagram:
\begin{equation} \label{eq:genN_two_garnets}
    \begin{alignedat}{2}
    \YTnormalsize\YTtop
        \makebox[4cm]{}
        \cR^{\scrA}_{\frac{N-1}{2},0}
        &\quad & \ddlab{N}{6}{1}
        &:\quad \YD[softgreen][\scriptstyle]{6}{N}\\
        \makebox[4cm][r]{%
            \ensuremath{
                \cR^{\scrG}_{\frac{N-2}{2},0,0}
                \quad \garnetbrace{90pt}
            }\quad}
        \cR^{\scrA}_{\frac{N-2}{2},0}
        &\quad & \ddlab{N-1}{5}{1}~
        &:\quad \YD[softred][\scriptstyle]{5}{N-1}\\
        \makebox[4cm]{}
        \cR^{\scrA}_{\frac{N-3}{2},0}
        &\quad & \ddlab{N-2}{4}{1}~~
        &:\quad \YD[softred][\scriptstyle]{4}{N-2} \,,
        ~ \YD[softgreen][\scriptstyle]{5,1}{N-1} \,,
        ~ \YD[softblue][\scriptstyle]{4,2}{N-2}
        ~~ \longrightarrow ~ \text{1 unlifted LC}\\
        \makebox[4cm][r]{%
            \ensuremath{
                \cR^{\scrG}_{\frac{N-4}{2},0,0}
                \quad \garnetbrace{90pt}
            }\hspace{1.2cm}}
        \cR^{\scrA}_{\frac{N-4}{2},0}
        &\quad & \ddlab{N-3}{3}{1}~~~
        &:\quad \YD[softred][\scriptstyle]{4,1}{N-2}\\
        \makebox[4cm]{}
        \cR^{\scrA}_{\frac{N-5}{2},0}
        &\quad & \ddlab{N-4}{2}{1}~~~~
        &:\quad \YD[softblue][\scriptstyle]{4,2}{N-2} \,,
        ~ \YD[softred][\scriptstyle]{3,1}{N-3}
        ~~ \longrightarrow ~ \text{1 unlifted LC}
    \end{alignedat}
\end{equation}
where the Young diagram(s) on each row contribute states in the same $\scrA$-multiplet.
Since the number of $\lam$-sectors contributing $\cR^{\scrA}_{\frac{N-3}{2},0}$ and $\cR^{\scrA}_{\frac{N-5}{2},0}$ multiplets is in excess of those necessary for the two $\scrG$-multiplets, as explained generally in Section~\ref{ssec:strand_vs_garnet_bases} and more specifically in \eqref{eq:garnet_examples_unlifted},  there will be unlifted states that are orthogonal to the $\scrG$-multiplets.  This is indicated here by ``unlifted LC'' where LC stands for linear combination. The explicit forms of left-moving primary states of each $\lam$-sector in Table~\ref{tab:genN_list} are given in \eqref{eq:appB_eqs}. In the Schur-Weyl formalism (reviewed in Section~\ref{ssec:D1D5CFT}), while the left- and right-moving parts of states can transform in non-trivial $\lam$-sectors, they should be the same $\lam$-sector in order for the left-right tensor product to contain  an $S_n$-invariant component. In general, one must project the tensor product onto the $S_n$-invariant subspace. We discuss this process in Appendix~\ref{ssec:app:(h,j)=(1,0)_2}.

Starting from the unique state in \eqref{eq:genN_two_garnets} with $\mt=0$, i.e.~the leftmost vertex of the diamond diagram of the $\scrA$-multiplet $\softsmash{\cR^{\scrA}_{\frac{N-1}{2},0}}$, there is a unique state with the necessary quantum numbers to be its image under the Gava-Narain operator $\cGt^{\pld A}$. In terms of primary states, we find by explicit calculation\footnote{We can perform general-$N$ calculations such as this in two different ways, either by repeated calculation for increasing values of $N$ using Mathematica code and fitting, or by finding the $N$-dependence from combinatoric arguments and the remaining ingredients from an `$N=2$' calculation. The latter method works due to the twist-2 operator in $\cGt$ only acting on at most two strands at a time. In all cases checked using both methods our results agree.} that\footnote{All primary states relevant to this section's example are written explicitly in~\eqref{eq:genN_h=1_G1/2_states}.}\\
\begin{align} \label{eq:genN_h=1_phi1->phi2}
    \cGt^{\pld A} \ddket{N}{6}{1}[(0,0)]{6}_{1,0;N}^{(0,1)} = \frac{1}{\sqrt{2(N-1)}} \ddket{N-1}{5}{1}[(0,0)]{5}_{1,0;N}^{(\frac12,1)} \ ,
\end{align}
where we denote normalised primary states using the format 
\begin{align}
\ket{\text{DD}_{\hspace{0.1ex}\text{YD}}}_{h,j;N}^{(j_1,j_2)}~,
\end{align}
with `YD' being the Young diagram of the $\lam$-sector, `DD' being the diamond diagram for the $\scrA$-multiplet of the state's right-moving part, and a black dot on the diamond diagram will be used when it is necessary to specify one particular state in the $\scrA$-multiplet. As explained in Section~\ref{ssec:Diam_Garn}, the coefficient in \eqref{eq:genN_h=1_phi1->phi2} is proportional to the square root of the anomalous dimension of the states involved. In general, states are degenerate and anomalous dimensions have to be found by diagonalisation of the lifting matrix~\eqref{eq:lifting_matrix_def}. However, in this sub-sector the states with $(\mt,\mt_2)=(0,0)$ and $(\frac12,0)$ are unique and so we can already conclude from \eqref{eq:genN_h=1_phi1->phi2} that the $\scrA$-multiplets $\cR^{\scrA}_{\frac{N-1}{2},0}$ and $\cR^{\scrA}_{\frac{N-2}{2},0}$ in \eqref{eq:genN_two_garnets} are part of a lifted $\scrG$-multiplet (or pictorially, a garnet diagram) with anomalous dimension
\begin{equation} \label{eq:genN_h=1_G1_dh}
    \delta h\big[\cR^{\scrG}_{\frac{N-2}{2},0,0}\big] = \frac{g^2\pi^2}{2(N-1)} \ .
\end{equation}

In order to ascertain the full structure of this garnet diagram -- expected from representation theory to be of the type $\cR^{\scrG}_{\frac{N-2}{2},0,0}$ -- it is still necessary to consider states with higher $\mt$. From \eqref{eq:genN_two_garnets} we see that there are five states with $(\mt,\mt_2)=(1,0)$: we denote these by\\
\begin{equation} \label{eq:genN_h=1_mt=1_states}
    \begin{aligned}
        &\qquad\quad\ddket{N}{6}{1}[(0.8,0)]{6}_{1,0;N}^{(0,1)} \quad,\quad \ddket{N}{6}{1}[(1.2,0)]{6}_{1,0;N}^{(0,1)}   \ ,\\[4ex]
        &\ddket{N-2}{4}{1}[(0,0)]{4}_{1,0;N}^{(0,1)}\quad,\quad\ddket{N-2}{4}{1}[(0,0)]{5,1}_{1,0;N}^{(0,1)} \quad,\quad \ddket{N-2}{4}{1}[(0,0)]{4,2}_{1,0;N}^{(0,1)} \ ,
    \end{aligned}
\end{equation}
with the two states in the first line being $\scrA$-algebra descendants (though within different diamonds) of the unique $\mt=0$ state and three states on the second line all being in $\cR^{\scrA}_{\frac{N-3}{2},0}$ multiplets. These states are in the `strand basis' and, as explained in Section~\ref{ssec:strand_vs_garnet_bases}, the linear combinations forming the orthonormal `garnet basis' will make the garnet diagram structure depicted in \eqref{eq:genN_two_garnets} manifest. 
From the three $\cR^{\scrA}_{\frac{N-3}{2},0}$ multiplets in this sector, one linear combination (see \eqref{eq:garnet_ex_LC1}) provides the lower diamond diagram of the garnet diagram $\cR^{\scrG}_{\frac{N-2}{2},0,0}$, another (see \eqref{eq:garnet_ex_LC2}) provides the upper diamond diagram of the garnet diagram $\cR^{\scrG}_{\frac{N-4}{2},0,0}$, and lastly one (see \eqref{eq:garnet_examples_unlifted-1}) is then necessarily unlifted.
We can find these linear combinations by diagonalising the lifting matrix \eqref{eq:lifting_matrix_def} over $(\mt,\mt_2)=(1,0)$ states
\begin{align} \label{eq:genN_h=1_mt=1_Emat}
    {\setlength{\arraycolsep}{3pt}
    E^{(2)}_{\mu \nu} = \frac{g^2 \pi^2}{2(N-1)}
    \begin{pNiceArray}{w{c}{1.2em}w{c}{1.2em}ccc}[cell-space-limits=4pt]
        1 & 0 & 0 & 0 & 0 \\
        0 & 1 & 0 & 0 & 0 \\
        0 & 0 & \frac{5N-6}{6N} & \frac{\sqrt{N}}{2\sqrt{3(N-2)}} & \frac{\sqrt{2(N-3)(N-1)}}{N\sqrt{3(N-2)}} \\
        0 & 0 & \frac{\sqrt{N}}{2\sqrt{3(N-2)}} & \frac{1}{2} & 0 \\
        0 & 0 & \frac{\sqrt{2(N-3)(N-1)}}{N\sqrt{3(N-2)}} & 0 & \frac{1}{N}
    \end{pNiceArray} \ ,}
\end{align}
where $\mu,\nu$ run over the five states in \eqref{eq:genN_h=1_mt=1_states} in the order shown. The block diagonal form of this lifting matrix is due to the fact that the states in the first row of \eqref{eq:genN_h=1_mt=1_states} are in a different $\scrA$-representation from the states in the second row. The first two eigenvalues, being equal to \eqref{eq:genN_h=1_G1_dh}, are just checks on the anomalous dimension of the $\cR^{\scrG}_{\frac{N-2}{2},0,0}$ garnet diagram. The non-trivial $3\times3$ block of \eqref{eq:genN_h=1_mt=1_Emat} can then be diagonalised to give the eigenstates of the lifting (or the garnet-basis states)
\begin{subequations} \label{eq:genN_h=1_mt=1_Gbasis}
    \begin{align}
        \bigl|{\overbrace{\vtikz[scale=0.3]{\ddiag{4,1}[(0,0)][0.15]}}^{N-2}}_{\scrG_1}^{} \bigr>_{1,0;N}^{(0,1)} \ &:\qquad \delta h_{N} = \frac{g^2\pi^2}{2(N-1)} \ , \label{eq:genN_h=1_mt=1_Gbasis1}\\
        \bigl|{\overbrace{\vtikz[scale=0.3]{\ddiag{4,1}[(0,0)][0.15]}}^{N-2}}_{\scrG_2}^{} \bigr>_{1,0;N}^{(0,1)} \ &:\qquad \delta h_{N} = \frac{g^2\pi^2}{6(N-1)} \ , \label{eq:genN_h=1_mt=1_Gbasis2}\\
        \bigl|{\overbrace{\vtikz[scale=0.3]{\ddiag{4,1}[(0,0)][0.15]}}^{N-2}}_{\rm BPS}^{} \bigr>_{1,0;N}^{(0,1)} \ &:\qquad \delta h_{N} = 0 \ , \label{eq:genN_h=1_mt=1_Gbasis3}
    \end{align}
\end{subequations}
where \eqref{eq:genN_h=1_mt=1_Gbasis1} is part of the $\cR^{\scrG}_{\frac{N-2}{2},0,0}$ due to having the same anomalous dimension. Since \eqref{eq:genN_h=1_mt=1_Gbasis3} is unlifted, the state \eqref{eq:genN_h=1_mt=1_Gbasis2} is part of the $\cR^{\scrG}_{\frac{N-4}{2},0,0}$ garnet diagram, whose anomalous dimension is therefore
\begin{equation} \label{eq:genN_h=1_G2_dh}
    \delta h\big[\cR^{\scrG}_{\frac{N-4}{2},0,0}\big] = \frac{g^2\pi^2}{6(N-1)} \ .
\end{equation}
In terms of the three $\cR^{\scrA}_{\frac{N-3}{2},0}$ multiplets of the strand basis in \eqref{eq:genN_h=1_mt=1_states} the garnet-basis multiplets of the states \eqref{eq:genN_h=1_mt=1_Gbasis} are given by
\begin{subequations} \label{eq:genN_N-2_states}
    \begin{align}
        \bigl|{\overbrace{\vtikz[scale=0.3]{\ddiag{4,1}}}^{N-2}}_{\scrG_1}^{} \bigr>_{1,0;N}^{(0,1)}
        &= \sqrt{\tfrac{3(N-1)}{4N}} \ddket{N-2}{4}{1}[]{4}[softred]_{1,0;N}^{(0,1)}
        + \sqrt{\tfrac{N-1}{4(N-2)}} \ddket{N-2}{4}{1}[]{5,1}[softgreen]_{1,0;N}^{(0,1)} \nonumber\\*[1.8ex]
        &\quad + \sqrt{\tfrac{N-3}{2N(N-2)}} \ddket{N-2}{4}{1}[]{4,2}[softblue]_{1,0;N}^{(0,1)} \ ,
        \label{eq:genN_N-2_first_garnet}\\[1ex]
        \bigl|{\overbrace{\vtikz[scale=0.3]{\ddiag{4,1}}}^{N-2}}_{\scrG_2}^{} \bigr>_{1,0;N}^{(0,1)}
        &= \sqrt{\tfrac{N-3}{4N}} \ddket{N-2}{4}{1}[]{4}[softred]_{1,0;N}^{(0,1)}
        - \sqrt{\tfrac{3(N-3)}{4(N-2)}} \ddket{N-2}{4}{1}[]{5,1}[softgreen]_{1,0;N}^{(0,1)} \nonumber\\*[1.8ex]
        &\quad + \sqrt{\tfrac{3(N-1)}{2N(N-2)}} \ddket{N-2}{4}{1}[]{4,2}[softblue]_{1,0;N}^{(0,1)} \ ,
        \label{eq:genN_N-2_second_garnet}\\[1ex]
        \bigl|{\overbrace{\vtikz[scale=0.3]{\ddiag{4,1}}}^{N-2}}_{\rm BPS}^{} \bigr>_{1,0;N}^{(0,1)}
        &= -\sqrt{\tfrac{3}{2N}} \ddket{N-2}{4}{1}[]{4}[softred]_{1,0;N}^{(0,1)}
        + \sqrt{\tfrac{1}{2(N-2)}} \ddket{N-2}{4}{1}[]{5,1}[softgreen]_{1,0;N}^{(0,1)} \nonumber\\*[1.8ex]
        &\quad + \sqrt{\tfrac{(N-1)(N-3)}{N(N-2)}} \ddket{N-2}{4}{1}[]{4,2}[softblue]_{1,0;N}^{(0,1)} \ .
        \label{eq:genN_N-2_remaining}
    \end{align}
\end{subequations}
The linear combination \eqref{eq:genN_N-2_second_garnet} provides the upper diamond diagram in the $\cR^{\scrG}_{\frac{N-4}{2},0,0}$ garnet diagram.

In terms of the garnet-basis state \eqref{eq:genN_N-2_first_garnet}, we can then complete the supermultiplet of the unique $\mt=0$ state (started in \eqref{eq:genN_h=1_phi1->phi2}): the top member of this supermultiplet is
\begin{align} \label{eq:genN_h=1_phi2->top}
    \cN^{-1}\cGt^{\pld 2}\cGt^{\pld 1} \ddket{N}{6}{1}[(0,0)]{6}_{1,0;N}^{(0,1)} &= \tfrac{1}{\sqrt{N-1}} \ddket{N}{5}{1}[(1.15,0)]{5}_{1,0;N}^{(0,1)} + \sqrt{\tfrac{N-2}{N-1}}\;\bigl|{\overbrace{\vtikz[scale=0.3]{\ddiag{4,1}}}^{N-2}}_{\scrG_1} \bigr>_{1,0;N}^{(0,1)} \ ,
\end{align}
where 
$\softsmash{\cN=(g^2\pi^2)^{-1} {\delta h[\cR^{\scrG}_{\frac{N-2}{2},0,0}]}}$ is a normalization constant.
From \eqref{eq:genN_two_garnets} we see that there are also multiple $\lam$-sectors contributing $\cR^{\scrA}_{\frac{N-5}{2},0}$ multiplets; the garnet basis in this case can be found from diagonalising the lifting matrix over states with $(\mt,\mt_2)=(2,0)$, yielding
\begin{subequations} \label{eq:genN_N-4_states}
    \begin{align}
        \bigl|{\overbrace{\vtikz[scale=0.3]{\ddiag{2,1}}}^{N-4}}_{\scrG_2} \bigr>_{1,0;N}^{(0,1)} &=
        -\sqrt{\tfrac{3}{N}} \ddket{N-4}{2}{1}[]{4,2}[softblue]_{1,0;N}^{(0,1)}
        + \sqrt{\tfrac{N-3}{N}} \ddket{N-4}{2}{1}[]{3,1}[softred]_{1,0;N}^{(0,1)} \ ,
        \label{eq:genN_N-4_second_garnet}\\[0.5ex]
        \bigl|{\overbrace{\vtikz[scale=0.3]{\ddiag{2,1}}}^{N-4}}_{\rm BPS} \bigr>_{1,0;N}^{(0,1)} &=
        \sqrt{\tfrac{N-3}{N}} \ddket{N-4}{2}{1}[]{4,2}[softblue]_{1,0;N}^{(0,1)}
        + \sqrt{\tfrac{3}{N}} \ddket{N-4}{2}{1}[]{3,1}[softred]_{1,0;N}^{(0,1)} \ ,
        \label{eq:genN_N-4_remaining}
    \end{align}
\end{subequations}
with anomalous dimensions \eqref{eq:genN_h=1_G2_dh} and zero respectively, in line with expectations.
They correspond to \eqref{eq:garnet_ex_LC3} and \eqref{eq:garnet_examples_unlifted-2}, respectively.
These results confirm the picture depicted in \eqref{eq:genN_two_garnets}, that in this $(h,j,j_2,\jt_2)=(1,0,1,0)$ sub-sector there are two $\scrG$-representations that are lifted, while the two remaining $\scrA$-multiplets are unlifted at this order.

At finite\footnote{Finite but large enough $N$ for the stabilised spectrum in Table~\ref{tab:genN_list} to be valid.} $N$,  the lifted and unlifted garnet-basis states in \eqref{eq:genN_N-2_states} and \eqref{eq:genN_N-4_states} are linear combinations of graviton gas, singleton and stringy states. However, in the large-$N$ limit the two BPS families reduce to their multi-supergraviton components
\begin{equation}
    \begin{aligned}
        \bigl|{\overbrace{\vtikz[scale=0.3]{\ddiag{4,1}}}^{N-2}}_{\rm BPS} \bigr>_{1,0;N}^{(0,1)}
        &\xrightarrow{N\to\infty} \ddket{N-2}{4}{1}[]{4,2}[softblue]_{1,0;N\to\infty}^{(0,1)} \ ,\\
        \bigl|{\overbrace{\vtikz[scale=0.3]{\ddiag{2,1}}}^{N-4}}_{\rm BPS} \bigr>_{1,0;N}^{(0,1)}
        &\xrightarrow{N\to\infty} \ddket{N-4}{2}{1}[]{4,2}[softblue]_{1,0;N\to\infty}^{(0,1)} \ ,
        %
    \end{aligned}
\end{equation}
where the states on the right-hand sides are double-trace supergraviton states. By comparison, in the lifted combinations the stringy components survive to large $N$ while the multi-graviton components vanish, which is consistent with the expectation that stringy states must not exist in the low-energy excitation spectrum in supergravity.

Up to some subtleties at small $N$ which we discuss in the next section, the sequences \eqref{eq:genN_N-2_remaining} and \eqref{eq:genN_N-4_remaining} are unlifted for all $N$ and, coupled with their large-$N$ limits being in the naive supergraviton-gas Hilbert space $H^{\rm gg}_{N=\infty}$, we are motivated to interpret these unlifted sequences as \emph{monotone sequences}. Due to the $N$-dependent coefficients in these states, however, the simple projection map of \cite{Chang:2025mqp} does not map between members of these unlifted sequences at different~$N$. A similar non-trivial monotone sequence of states was found in \cite{Giusto:2026rpl} for the $K3$ symmetric orbifold. We will discuss suitable projection maps for these sequences in Section~\ref{ssec:proj_map}.
On the other hand, the two $\scrG$-multiplets with nonzero anomalous dimensions each define a sequence indexed by $N$, which we call a lifted sequence.

\bigskip
Lastly, we comment that the primary states in the $\cR^{\scrA}_{\frac{N-1}{2},0}$ multiplet (unique at $h=1$, $j=0$) are related to the currents $K_{F,2}^{a}$ of the fermionic internal symmetry $SU(2)^{int}_2$ in \eqref{eq:SU(2)_2_decomposition}. For general $N$, the $\mt=0$ member of its $\scrA$-multiplet (the leftmost vertex of its diamond diagram) is the current acting on the NS vacuum
\begin{equation} \label{eq:su(2)_2_current_st}
    \ket{K^a_{F,2}}_{s.t.} \equiv K^a_{F,2}(0) \bigotimes_{M=1}^{N}\ket*{-\mid}_1^{[M]} = \sigma_{\!\Ad\Bd}^a \sum_{I=1}^{N} \psi^{-\Ad[I]}_{-\frac12} \psi^{+\Bd[I]}_{-\frac12} \bigotimes_{M=1}^{N}\ket*{-\mid}_1^{[M]} \ ,
\end{equation}
where $s.t.$ means single-trace, in that the two $\psit$s are acting on the same strand.
While these $SU(2)^F_2$ currents do not define primary states, they do provide the leading large-$N$ single-trace piece of a primary state, with the subleading double-trace piece being
\begin{equation} \label{eq:su(2)_2_current_dt}
    \ket{K^a_{F,2}}_{d.t.} \equiv \sigma_{\!\Ad\Bd}^a \sum_{I<J}^{N} \psi^{-\Ad[I]}_{-\frac12} \psi^{+\Bd[J]}_{-\frac12} \bigotimes_{M=1}^{N}\ket*{-\mid}_1^{[M]} \ .
\end{equation}
The sum of \eqref{eq:su(2)_2_current_st} and \eqref{eq:su(2)_2_current_dt} is nothing but
\begin{equation}
    \frac{\sqrt{N-1}}{N}\Big[\ket{K^a_{F,2}}_{s.t.} - \frac{1}{N-1}\ket{K^a_{F,2}}_{d.t.}\Big] = \ddket{N}{6}{1}[(0,0)]{6}_{1,0;N}^{(0,1)} \ ,
\end{equation}
whose form is given in \eqref{eq:genN_h=1_G1/2_state1}. The states formed by completing these internal-symmetry currents into contracted large $\cN=4$ primaries were previously studied in~\cite{Gaberdiel:2015uca,Benjamin:2021zkn,Bintanja:2026uwk} and were known to lift.

\subsection{Pre-stabilization regime: $N<5$} \label{ssec:smallN_h=1_j=0}

When decreasing $N$ past the stabilization threshold, the stabilised spectrum for $(h,j)=(1,0)$ given in Table~\ref{tab:genN_list} can be modified in a number of ways. Firstly, entire $\lam$-sectors can vanish due to their Young diagrams becoming invalid\footnote{Young diagrams $\lam=\{\lam_1, \lam_2, \dots\}$ are valid only for $\lam_1\geq\lam_2\geq\cdots$.}. This occurs because for small enough~$N$ either the stringy exclusion principle forbids such a total strand length, or the strand symmetry implied by the Young diagram cannot be supported due to there being too few non-identical strands. Secondly, even if a particular $\lam$-sector is valid the number of $\scrA$-multiplets that it decomposes into, as per \eqref{YD2DDrule}, can decrease as $N$ is decreased. Lastly, it is possible for primary states in the same $\lam$-sector and $\scrA$-representation, which are linearly independent for large $N$, to become linearly dependent at small $N$. 

As discussed in Section~\ref{ssec:grav_mono}, by considering the de Boer bound for fixed quantum numbers $(h,j)=(h_*,j_*)$ there is a critical value of $N$, namely $N_*=4h_*$, such that for $N>N_*$ the CFT and naive supergraviton indices agree, while for $N\leq N_*$ they disagree. We are now motivated to ask what causes this disagreement of indices for $(h_*,j_*)=(1,0)$, studied for $N>N_*=4$ in the previous section.

In general, one mechanism that can lead to a mismatch of indices below the de Boer bound is the following. The reduction in the number of $\scrA$-multiplets from decreasing $N$ can have the effect of producing new unlifted states at low $N$ by removing $\scrA$-multiplets that were a necessary component of a particular lifted $\scrG$-multiplet at higher $N$. Any surviving $\scrA$-multiplets from this in the lower-$N$ theory then cannot form a complete lifted multiplet and so necessarily become unlifted. We do not see examples of this phenomenon here at $h=1$; however, in Section~\ref{sec:Fortuity} we will find explicit examples at $h=2$ and discuss the connection to fortuity.

Instead, at $h=1$ we find that the source of disagreement between CFT and naive graviton indices when decreasing $N$ below 5 appears to be monotone in nature in the sense we clarify. Below we present the explicit behaviour of one particular sub-sector at small values of $N$. From the full $(h,j)=(1,0)$ spectrum and the liftable combinations for $N=4,3,2$ (given in Appendix~\ref{ssec:appB_N<5}) this mechanism appears to be the only source of mismatch at this level.

\subsubsection*{The $(j_2,\jt_2)=(1,0)$ sub-sector}

Returning to the example of the $(j_2,\jt_2)=(1,0)$ sub-sector, detailed in the previous section for $N\geq5$, we can see explicitly at the level of primary states what happens when $N$ is decreased below the stabilization threshold $(N=5)$. Starting from the two $\scrG$-multiplets of this sub-sector, depicted in \eqref{eq:genN_two_garnets}, at $N=4$ the $\scrA$-representation $\smash{\cR^{\scrA}_{\frac{N-5}{2},0}}$ no longer exists in the decomposition of the two $\lam$-sectors 
$\softsmash{\YTtop\YTfootnotesize\YD[softblue][\scriptscriptstyle]{4,2}{N-2}}$ and $\softsmash{\YD[softred][\scriptscriptstyle]{3,1}{N-3}}$.
This has two consequences.  Firstly, the unlifted sequence of states \eqref{eq:genN_N-4_remaining}, residing in the last line of \eqref{eq:genN_two_garnets} for generic~$N$, has no member at $N=4$.  Namely, an unlifted sequence has disappeared. Secondly, the $\scrG$-multiplet $\cR^{\scrG}_{\frac{N-4}{2},0,0}$ becomes small, consisting only of the third and fourth lines of \eqref{eq:genN_two_garnets}.
This situation is depicted as follows:
\begin{equation} \label{eq:N=4_two_garnets}
\YTnormalsize
    \begin{alignedat}{2}
        \rule[-8pt]{0pt}{22pt}
        \makebox[4cm]{}
        \cR^{\scrA}_{\frac32,0}
        &\quad & \vtikz[scale=0.3]{\ddiag{4,1}}
        &:\quad {\color{softgreen}\ydiagram{4}}\\
        \rule[-8pt]{0pt}{22pt}
        \makebox[4cm][r]{%
            \ensuremath{
                \cR^{\scrG}_{1,0,0}
                \quad \garnetbrace{70pt}
            }\quad\,}
        \cR^{\scrA}_{1,0}
        &\quad & \vtikz[scale=0.3]{\ddiag{3,1}}~
        &:\quad {\color{softred}\ydiagram{3}}\\
        \rule[-8pt]{0pt}{22pt}
        \makebox[4cm]{}
        \cR^{\scrA}_{\frac12,0}
        &\quad & \vtikz[scale=0.3]{\ddiag{2,1}}~~
        &:\quad {\color{softred}\ydiagram{2}} \ ,
        ~ {\color{softgreen}\ydiagram{3,1}}\ ,
        ~ {\color{softblue}\ydiagram{2,2}}
        ~~ \longrightarrow ~ \text{1 unlifted LC}
        \\
        \rule[-8pt]{0pt}{22pt}
        \makebox[4cm][r]{%
            \raisebox{13.5pt}[0pt][0pt]{%
                \ensuremath{
                    \cR^{\scrG}_{0,0,0} ~\text{(small)}
                    \ \, \garnetbrace{45pt}
                }
            }\hspace{0.85cm}}
        \cR^{\scrA}_{0,0}
        &\quad & \vtikz[scale=0.3]{\ddiag{1,1}}~~~
        &:\quad {\color{softred}\ydiagram{2,1}}
    \end{alignedat}
\end{equation}
The mixing of strand basis states in the $\cR^{\scrA}_{\frac{N-3}{2},0}$ representation (the third line here), however, has not changed from the general $N\geq5$ case and therefore the linear combinations forming the garnet basis are still given by \eqref{eq:genN_N-2_states} setting $N=4$. The number of lifted $\scrG$-multiplets in this sub-sector is still the same,  although one of them has become small, and their anomalous dimensions are still given by \eqref{eq:genN_h=1_G1_dh} and \eqref{eq:genN_h=1_G2_dh} with $N=4$. Importantly for the matching of the CFT and naive supergraviton indices, the remaining BPS state in this sub-sector (\eqref{eq:genN_N-2_remaining} with $N=4$, residing in the third line of \eqref{eq:N=4_two_garnets}) is still in 1-to-1 correspondence with a graviton gas state. While there is disagreement between indices at $N=4$, it does not originate from this sub-sector.
In summary, in going from $N=5$ to $N=4$, one unlifted sequence terminates, while one unlifted and two lifted sequences continuously extend to $N=4$, with the same $N$-dependent expressions remaining valid.

As $N$ is further reduced to $N=3$, the $\scrA$-multiplet in the last line of \eqref{eq:N=4_two_garnets} is lost because the corresponding diamond diagram has zero width, and hence a second $\scrG$-multiplet can no longer be formed.   One might think that this would leave an isolated, and therefore unlifted, $\scrA$-multiplet which for larger $N$ had formed the upper component of the second $\scrG$-multiplet.\footnote{A new unlifted multiplet appearing like this at some particular value of $N$ would be termed fortuitous.}  However, this does not occur here: at $N=3$ the $\lam$-sector $\softsmash{\YTtop\YTfootnotesize\YD[softblue][\scriptscriptstyle]{4,2}{N-2}}$ disappears entirely, and so the space of ${\cR^{\scrA}_{\frac{N-3}{2},0}}$ multiplets (for $N=4$, the third line of \eqref{eq:N=4_two_garnets}) reduces in size from 3- to 2-dimensional. Thus the remaining multiplet structure is depicted as follows:
\begin{equation} \label{eq:N=3_garnets}
\YTnormalsize
    \begin{alignedat}{2}
        \rule[-8pt]{0pt}{22pt}
        \makebox[4cm]{}
        \cR^{\scrA}_{1,0}
        &\quad & \vtikz[scale=0.3]{\ddiag{3,1}}
        &:\quad {\color{softgreen}\ydiagram{3}}\\
        \rule[-8pt]{0pt}{22pt}
        \makebox[4cm][r]{%
            \ensuremath{
                \cR^{\scrG}_{\frac12,0,0}
                \quad \garnetbrace{70pt}
            }\quad}
        \cR^{\scrA}_{\frac12,0}
        &\quad & \vtikz[scale=0.3]{\ddiag{2,1}}~
        &:\quad {\color{softred}\ydiagram{2}}\\
        \rule[-8pt]{0pt}{22pt}
        \makebox[4cm]{}
        \cR^{\scrA}_{0,0}
        &\quad & \vtikz[scale=0.3]{\ddiag{1,1}}~~
        &:\quad {\color{softred}\ydiagram{1}} \ ,
        ~ {\color{softgreen}\ydiagram{2,1}}
        ~~ \longrightarrow ~ \text{1 unlifted LC}
    \end{alignedat}
\end{equation}
The claim is that the unlifted $\scrA$-multiplet in the last line is the $N=3$ continuation of the unlifted sequence.
Indeed, the explicit forms of the garnet basis states in the $\cR^{\scrA}_{0,0}$ sector, obtained by diagonalisation of the lifting matrix, are
\begin{subequations} \label{eq:N=3_N-2_states}
    \begin{align}
    \YTscriptsize
        \ket{\nddiag{1,1}_{\scrG_1}^{}}_{1,0}^{(0,1)}
        &= \frac{1}{\sqrt{2}} \ddket{}{1}{1}[]{1}[softred]_{1,0}^{(0,1)}
        + \frac{1}{\sqrt{2}} \ddket{}{1}{1}[]{2,1}[softgreen]_{1,0}^{(0,1)} \ ,
        \label{eq:N=3_N-2_first_garnet}\\[1ex]
        \ket{\nddiag{1,1}_{\rm BPS}^{}}_{1,0}^{(0,1)}
        &= -\frac{1}{\sqrt{2}} \ddket{}{1}{1}[]{1}[softred]_{1,0}^{(0,1)}
        + \frac{1}{\sqrt{2}} \ddket{}{1}{1}[]{2,1}[softgreen]_{1,0}^{(0,1)} \ ,
        \label{eq:N=3_N-2_remaining}
    \end{align}
\end{subequations}
which coincide with those obtained in \eqref{eq:genN_N-2_first_garnet} and \eqref{eq:genN_N-2_remaining} by setting $N=3$. Therefore, instead of the jump from $N=4$ to $N=3$ producing a fortuitous state, the entire second $\scrG$-multiplet vanishes and the remaining $\scrG$-multiplet and unlifted state are smoothly connected to their general-$N$ forms.   In other words, the second lifted sequence terminated at $N=4$, while the unlifted (monotone) sequence surviving at $N=4$ further extends to $N=3$.
A curious feature, however, of the unlifted state \eqref{eq:N=3_N-2_remaining} is that it does not contain the supergraviton-gas component to which it limits for large $N$. The interpretation of such a state at fixed~$N$, without knowledge of the smooth (in $N$) sequence of states that it is a part of, would therefore be difficult.\footnote{A very similar example was identified in the D1-D5 CFT for K3 in~\cite{Giusto:2026rpl}.}
This is the reason for the disagreement between the CFT index and the naive supergraviton-gas index in this sub-sector, because the latter only records naive supergraviton-gas states and not a state like \eqref{eq:N=3_N-2_remaining}.\footnote{Note however that this occurs at $N=3$, while the mismatch of indices starts at $N=4$.  A similar phenomenon in the $(j_2,\jt_2)=(\frac12,0)$ sub-sector is expected to be responsible for the mismatch at $N=4$. See below.}

Reducing further to $N=2$, there are no longer any unlifted states in this sub-sector and the remaining lifted $\scrG$-multiplet is small, i.e.~$\cR^{\scrG}_{0,0,0}$.  The multiplet structure is
\begin{equation} \label{eq:N=2_garnets}
\YTnormalsize
    \begin{alignedat}{2}
        \rule[-8pt]{0pt}{22pt}
        \makebox[4cm]{}
        \cR^{\scrA}_{\frac12,0}
        &\quad & \vtikz[scale=0.3]{\ddiag{2,1}}
        &:\quad {\color{softgreen}\ydiagram{2}}\\
        \rule[-8pt]{0pt}{22pt}
        \makebox[4cm][r]{%
        \raisebox{13.5pt}[0pt][0pt]{
            \ensuremath{
                \cR^{\scrG}_{0,0,0} ~\text{(small)}
                \quad \garnetbrace{45pt}
            }\quad}}
        \cR^{\scrA}_{0,0}
        &\quad & \vtikz[scale=0.3]{\ddiag{1,1}}~
        &:\quad {\color{softred}\ydiagram{1}}
    \end{alignedat}
\end{equation}
Namely, we have lost the monotone sequence and are left only with a lifted sequence.
This is in line with the expectation~\cite{Guo:2019ady,Hughes:2026par,Chang:2025wgo} from the index, as well as direct lifting calculations, that for $N=2$ there are no unlifted long multiplets at $h=1$.  

Decreasing to  $N=1$ we lose all states, in line with the fact that the only primary at $N=1$ is the vacuum with $h=j=0$.

\begin{figure}[htb]
    \centering
    \includegraphics[width=0.75\linewidth]{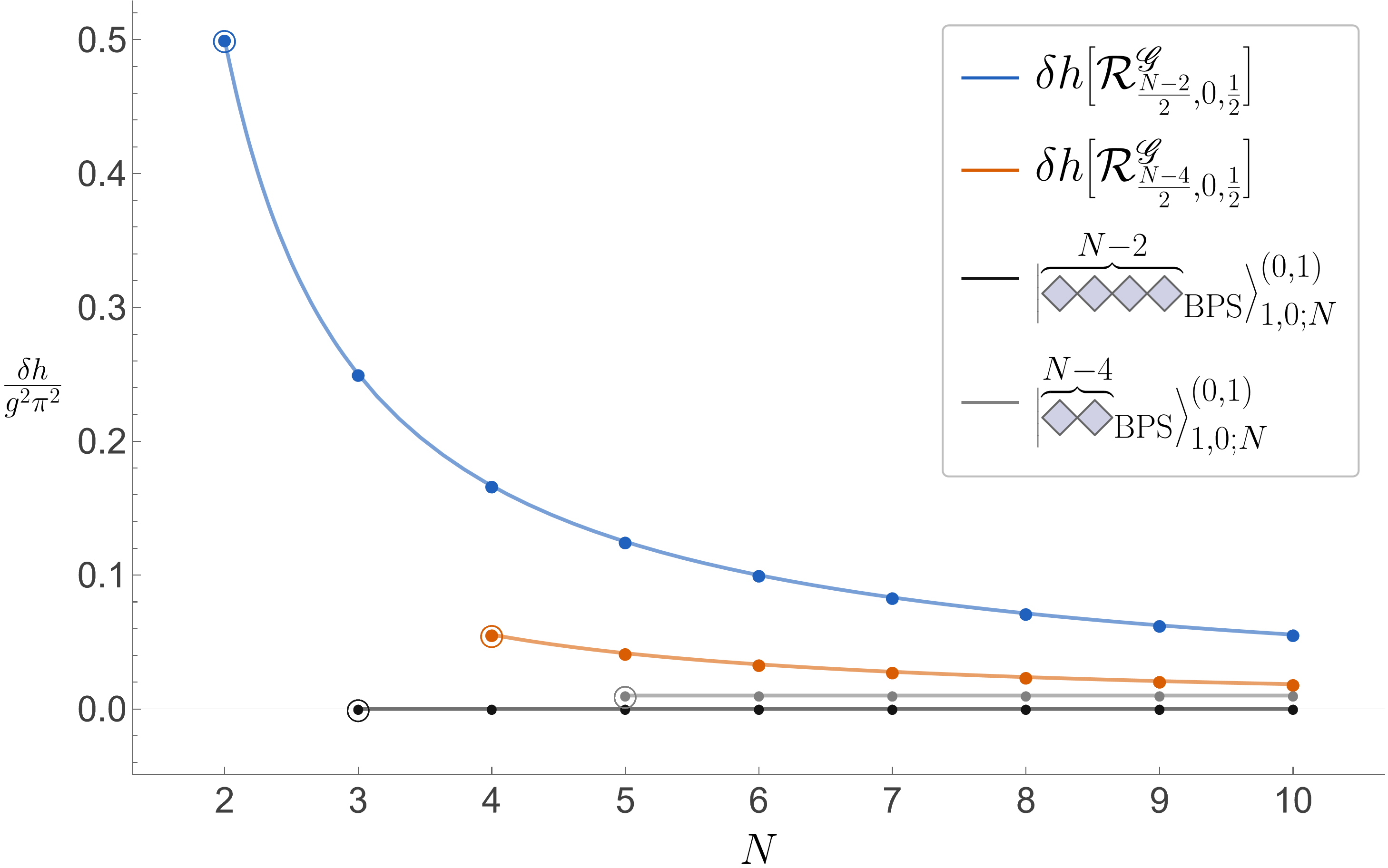}
    \caption{\sl The anomalous dimensions of the two lifted $\scrG$-multiplets of the $(h,j,j_2,\jt_2)=(1,0,1,0)$ sub-sector, as well as of the two unlifted sequences which come from linear combinations of $\lam$-sectors orthogonal to the lifted states.}
    \label{fig:h=1_lift_plot}
\end{figure}

In Figure~\ref{fig:h=1_lift_plot}, we summarize the structure of the lifted and monotone multiplets for the $(j_2,\jt_2)=(1,0)$ sub-sector, by plotting their anomalous dimensions as functions of $N$.

\subsubsection*{Other sub-sectors}

At the level of representation theory, all the other sub-sectors with $(h,j)=(1,0)$ follow the same pattern as the $(j_2,\jt_2)=(1,0)$ sub-sector studied above; it is straightforward to identify liftable and unliftable diamond diagrams, and the eigenstates of the lifting matrix are generally expected to be linear combinations of strand-basis states.  As $N$ is varied in the stable regime, these eigenstates form lifted and unlifted (monotone) sequences, whose pure-graviton, singleton, and stringy components can depend on $N$.

As $N$ is decreased below the stabilization threshold ($N<5$), diamond diagrams disappear, causing sequences to terminate. In every case, the pattern of  disappearance is consistent with monotone sequences simply ending as in Figure \ref{fig:monotone_process}, without the associated lifted sequences having BPS endpoints as in Figure \ref{fig:fortuitous_process}.  
All monotone sequences and all but one lifted sequence (the exception being the one in the $(j_2,\jt_2)=(1,0)$ sector shown in \eqref{eq:N=2_garnets}) terminate at values of $N$ greater than $2$. This is consistent with the findings of \cite{Hughes:2026par}.

Below the stabilization threshold ($N<5$), as we have already seen, some monotone sequences lose their pure graviton components. This occurs at $N=3$ in the $(j_2,\jt_2)=(1,0),(\half,\half)$  sub-sectors and at $N=4$ in the $(j_2,\jt_2)=(\half,\half)$ sub-sector.  Thus, this is the reason for the de Boer bound ($N>4$) in this sub-sector.

On the other hand, sub-sectors $(j_2,\jt_2)=(0,\half),(\half,1),(0,1)$ are particularly simple: they include no liftable combinations of diamond diagrams and all their primaries are of pure-graviton type.   The form of the BPS states in these sub-sectors is obtained by a simple truncation of infinite-$N$ multi-supergravitons, i.e.~they are within $H^{\rm gg}_{N}$.
Primaries in some of these sub-sectors appear only for $N\ge 6$, but this does not spoil the agreement between CFT and naive graviton-gas indices, because such states are included in the indices on both sides.

\subsection{Non-trivial projection maps for monotone sequences}
\label{ssec:proj_map}

In the previous sections we identified two families of states in the $(j_2,\jt_2)=(1,0)$ sector, \eqref{eq:genN_N-2_remaining} and \eqref{eq:genN_N-4_remaining}, that are unlifted at each value of $N$ for which they exist and which connect to multi-supergraviton states at large $N$. We are therefore strongly inclined to describe these as sequences of monotone states, but we now wish to phrase them in the language of \cite{Chang:2025rqy} by defining a suitable projection map $\pi_{\!\scriptscriptstyle N+1,N}: [H]_{N+1}\to [H]_{N}$, where $[H]_N$ is the space of $\cGt^{\pld A}$-cohomology classes\footnote{Ideally the cohomology with respect to the right-moving supercharge $\tilde{G}$ deformed at a generic point in moduli space would be considered. However, here we work with the first-order deformed supercharge and therefore modestly consider the cohomology of the Gava-Narain operator $\cGt^{\ad A}$.} at central charge $6N$. 

The simplest choice for such a projection map $\pi^{\rm pre}$, termed `preliminary', is loosely defined as acting trivially on all states without a vacuum strand (an unexcited strand of length 1) and removing a vacuum strand from those containing one. The action of $\pi^{\rm pre}$, as used in \cite{Giusto:2026rpl,Chang:2025mqp}, is naturally defined on unnormalised states written with explicit sums over copy indices -- different from the `strand picture' we use in this paper. Such an $S_N$-invariant state in the `copy picture' containing $p$ occupied (non-vacuum) strands of lengths $k_1,\dots,k_p$, with a total of $m=\sum_i k_i$ involved copies, is of the form
\begin{equation}\label{eq:copysumdef}
    \nrm\phi_N = \sum_{\substack{r_{i,j}\in\{1,\dots,N\}\\\text{distinct}}} \ket{c_1}_{(r_{1,1}\cdots\, r_{1,k_1})}\,\ket{c_2}_{(r_{2,1}\cdots\, r_{2,k_2})}\cdots\ket{c_p}_{(r_{p,1}\cdots\, r_{p,k_p})} \prod_{u\notin\{r_{i,j}\}} \ket*{-\mid}_1^{(u)} \ ,
\end{equation}
where the sum is over distinct copy labels, i.e.\ satisfying $r_{1,1}\neq r_{1,2}\neq\cdots$, and the product of $\ket*{-\mid}_1^{(u)}$ is a list of vacuum strands using the remaining $N-m$ copy labels. The (normalised) occupied strands $\ket{c_i}$ here take the form
\begin{equation} \label{eq:strandstate}
    \begin{aligned}
        \ket{c_i}_{(r_{i,1}\cdots\, r_{i,k_i})} &= \cO_i\,\ket*{-\mid}_{(r_{i,1}\cdots\, r_{i,k_i})} \quad,\quad  {}_{(r_{i,1}\cdots\, r_{i,k_i})}\braket{c_i}{c_i}_{(r_{i,1}\cdots\, r_{i,k_i})} = 1 \ ,\\
        \ket*{-\mid}_{(r_{i,1}\cdots\, r_{i,k_i})} &\equiv \sigma^{+\pld}_{(r_{i,1}\cdots\, r_{i,k_i})}(0)\,\ket*{-\mid}_1^{(r_{i,1})} \otimes\cdots\otimes\ket*{-\mid}_1^{(r_{i,k_i})} \ ,
    \end{aligned}
\end{equation}
with $\cO_i$ being a sequence of excitation modes and $\sigma^{+\pld}_{(1\cdots k)}$ being the chiral primary twist operator on copies $1,\dots,k$. Note that for a strand of length $k>1$, $\cO$ can be the identity operator. On a state of the form \eqref{eq:copysumdef} the action of $\pi^{\rm pre}$ is to remove a vacuum strand and also reduce the range of the various copy label sums: therefore
\begin{equation} \label{eq:pipre_def_copy}
    \pipre{N+1}{N} \nrm\phi_{N+1} = \nrm\phi_{N} \ .
\end{equation}
In order to connect to the normalised primary states used throughout this paper, first note that the number of terms in the copy label sums of \eqref{eq:copysumdef} is $N!/(N-m)!$. However, different terms can lead to the same physical state due to cyclic reordering of copies within a strand and permutations of identical strands.\footnote{Identical strands are those with equal lengths and equal excitations.} It is useful here to consider a `configuration' $\ket{\phi_\tau}$ of a state $\nrm\phi$ to be a particular choice of ordering for the occupied strands $\{k_1,\dots,k_p\}$, labelled by a permutation $\tau\in S_{p}$, along with an assignment of the $\{\cO_i\}$ among strands.\footnote{Each configuration $\ket{\phi_\tau}$ is normalised since both the excitations $\cO_i$ and the strands are defined to be individually normalised.} The way that we write explicit states in this paper is in terms of sums of inequivalent configurations.

A normalised state $\ket{\phi}_N$ can then be written in two ways as
\begin{equation} \label{eq:copy_state_norm}
    \ket{\phi}_N = \sqrt{\frac{(N-m)!}{N!\,M_{\phi}}}\, \nrm\phi_N  = \sqrt{\frac{(N-m)!\,M_{\phi}}{N!}}\, \sum_{\tau} \ket{\phi_{\tau}}_N  \ ,
\end{equation}
where $M_{\phi} = |\!\Aut \phi|\prod_i k_i$ is the over-counting from different terms in the copy label sum giving the same physical states, with $\Aut \phi\subset S_p$ being permutations of identical strands.

From \eqref{eq:pipre_def_copy}, $\pi^{\rm pre}$ then acts on normalised states as
\begin{equation}
    \pipre{N+1}{N} \ket{\phi}_{N+1} = \sqrt{\frac{N-m+1}{N+1}}\, \ket{\phi}_N \ ,
\end{equation}
where $N-m+1$ is just the number of vacuum strands in the initial state $\ket{\phi}_{N+1}$. Note that some primary states contain terms with different numbers of occupied strands, and therefore different numbers of vacuum strands (see, for example, \eqref{eq:genN_h=1_G1/2_state1}). On such states $\pi^{\rm pre}$ will not act in a simple way.

It will also be useful below to define a version of the Gava-Narain operator as a simple sum over copy labels
\begin{align}
    \cQ^{A} \equiv \sum_{r<s} \cQ^{A}_{(rs)} = \sqrt{\frac{N(N-1)}{2}}\;\cGt^{\pld A}  \ ,
\end{align}
where $\cGt^{\ad A}$ is the normalised conjugacy class sum form given in \eqref{eq:GN_def}.
\medskip

Focusing now on the $(h,j,j_2,\jt_2)=(1,0,1,0)$ sub-sector from Sections~\ref{ssec:largeN_h=1_j=0} and \ref{ssec:smallN_h=1_j=0}, we find that the preliminary projection map $\pi^{\rm pre}$ has two\footnote{This projection map also does not commute with the total mode generators $\psit^{\pmd \Ad}_{\mp\frac12}$ of the Clifford quartets $cl_4^{\psit}$. As explained in \cite{Chang:2025mqp}, it is possible to dress $\pi^{\rm pre}$ in a simple way such that the projection map does preserve this quartet structure.} undesirable properties: non-commutativity with the Gava-Narain operator, and not mapping between the $\cGt$-cohomology classes of the two unlifted families.\footnote{On the subset of `trivial' monotone states, consisting solely of states of the supergraviton type (i.e.~in $H^{gg}_N$) the $\pi^{\rm pre}$ map is sufficient.}

For example, acting on the $\mt=\frac12$ state (whose explicit form is \eqref{eq:genN_h=1_G1/2_state2}) in the $\cR^{\scrA}_{\frac{N-2}{2},0}$ multiplet from \eqref{eq:genN_two_garnets} gives
\begin{equation} \label{eq:[pipre,Q]_1}
    \begin{aligned}
        \big[\pipre{N+1}{N}, \cQ^{A}\big] \ddket{N}{4}{1}[(0,0)]{4}_{1,0;N+1}^{(\frac12,1)} &= \frac{\ep^{AB}}{4\sqrt{N+1}}\, \ket{\text{extra}}_{1,0;N}^{(0,1)} \ , \\
        \ket{\text{extra}}_{1,0;N}^{(0,1)} &\equiv \frac{\sigma^a_{\!\Ad\Bd}}{2\sqrt{N}} \sum_{I=1}^{N} \psi^{-\Ad[I]}_{-\frac12} \psi^{+\Bd[I]}_{-\frac12} \psit^{+\od[I]}_{-\frac12} \psit^{+\td[I]}_{-\frac12} \ket*{-\mid}_1^{\otimes N} \ ,
    \end{aligned}
\end{equation}
where the state $\ket{\text{extra}}_{1,0;N}^{(0,1)}$ is a mixture of primaries and singletons. As argued in \cite{Giusto:2026rpl}, this commutator vanishes unless it acts on a state with a multi-wound strand which can be split by the Gava-Narain operator to produce a vacuum strand in the final state.\footnote{The possible actions of the $\sigma_2$ in the Gava-Narain operator are to join two occupied strands into a new occupied strand, join one occupied and one vacuum strand into an occupied one, split a strand into two occupied strands, and split a strand into one occupied and one vacuum strand. It is only this last case which changes the number of occupied copies and therefore yields $N$-dependent coefficients when $\cQ$ acts on states of the form \eqref{eq:copy_state_norm}.} As a consequence, the commutator vanishes on any untwisted-sector state.

Likewise, acting with $\pi^{\rm pre}$ on the unlifted family of states \eqref{eq:genN_N-2_remaining} we find
\begin{align} \label{eq:pipre_BPS1}
    \pipre{N+1}{N} \rowstrut\ket{\smash{{\overbrace{\vtikz[scale=0.3]{\ddiag{3,1}[(0,0)][0.15]}}^{N-1}}_{\text{BPS}}}}_{1,0;N+1}^{(0,1)} &= \frac{\sqrt{N-2}(2N^2+2N-1)}{2N^{3/2}(N+1)} \rowstrut\ket{\smash{{\overbrace{\vtikz[scale=0.3]{\ddiag{3,1}[(0,0)][0.15]}}^{N-2}}_{\text{BPS}}}}_{1,0;N}^{(0,1)} \nonumber\\
    &\quad+ \frac{3}{2\sqrt{2N}(N+1)} \ket{\rm top}_{1,0;N}^{(0,1)} - \frac{\sqrt{N-2}}{2\sqrt{2}N^{3/2}(N+1)} \ket{\rm bottom}_{1,0;N}^{(0,1)} \nonumber\\
    &\quad + \frac{\sqrt{3(N-2)(N-3)}}{2\sqrt{2}N^{3/2}(N+1)} \rowstrut\ket{\smash{{\overbrace{\vtikz[scale=0.3]{\ddiag{3,1}[(0,0)][0.15]}}^{N-2}}_{\scrG_2}}}_{1,0;N}^{(0,1)} + \text{singletons} \ ,
\end{align}
where $\ket{\rm top}_{1,0;N}^{(0,1)}$ represents the state defined in \eqref{eq:genN_h=1_phi2->top}, the top member of a $\cGt$-quartet (and therefore is $\cGt$-exact), $\ket{\rm bottom}_{1,0;N}^{(0,1)}$ is the orthogonal state to $\ket{\rm top}_{1,0;N}^{(0,1)}$ that is the bottom member of a $\cGt$-quartet, and $\rowstrut\ket{\smash{{\overbrace{\vtikz[scale=0.3]{\ddiag{3,1}[(0,0)][0.15]}}^{N-2}}_{\scrG_2}}}_{1,0;N}^{(0,1)}$ is defined in \eqref{eq:genN_N-2_second_garnet} (and is also not $\cGt$-exact). Schematically defining the $\cGt$-cohomology classes of the BPS family of states \eqref{eq:genN_N-2_remaining} as $[\mathrm{BPS}_1]_N$, since the right-hand side of \eqref{eq:pipre_BPS1} includes lifted, non-exact states, it is clear that $\pipre{N+1}{N}$ does not map from $[\mathrm{BPS}_1]_{N+1}$ to $[\mathrm{BPS}_1]_N$.

Following \cite{Giusto:2026rpl}, in order to find a projection map with the desired properties for this particular sub-sector, we can modify its action just on states containing a strand of length~3, by demanding that the commutator of this modified map with the Gava-Narain operator vanish. We find that the unique choice of such a modified map, denoted as $\pih{N+1}{N}$, has the action\footnote{We note that if unnormalised states are used then this modified projection map takes a simpler form that is reminiscent of Eq.~(4.6) of~\cite{Giusto:2026rpl}:\\[1pt]
\begin{align} \label{eq:pihat_def2}
    \pih{N+1}{N}\, \ddket{N-1}{3}{1}[(0,0)]{3}\!\rangle_{1,0;N+1}^{(0,1)} = \ddket{N-2}{3}{1}[(0,0)]{3}\!\rangle_{1,0;N}^{(0,1)} - \ket{\text{extra}}\!\rangle_{1,0;N}^{(0,1)} \ .
\end{align}}
\begin{align} \label{eq:pihat_def1}
    \pih{N+1}{N} \ddket{N-1}{3}{1}[(0,0)]{3}_{1,0;N+1}^{(0,1)} &= \sqrt{\frac{N-2}{N+1}}\,\ddket{N-2}{3}{1}[(0,0)]{3}_{1,0;N}^{(0,1)} - \frac{1}{\sqrt{3(N-1)(N+1)}} \ket{\text{extra}}_{1,0;N}^{(0,1)} \ ,
    %
\end{align}
with $\ket{\rm extra}^{(0,1)}_{1,0;N}$ defined in \eqref{eq:[pipre,Q]_1}. On untwisted-sector states the map is simply $\hat{\pi}=\pi^{\rm pre}$.
With this modified projection map we find that not only does the commutator $[\hat{\pi},\cQ]$ vanish on the state in \eqref{eq:[pipre,Q]_1} (by construction), but it also vanishes on all states in this sub-sector. Acting on the unlifted family \eqref{eq:pipre_BPS1} we now find
\begin{align} \label{eq:pihat_BPS}
    \pih{N+1}{N}\rowstrut\ket{\smash{{\overbrace{\vtikz[scale=0.3]{\ddiag{3,1}[(0,0)][0.15]}}^{N-1}}_{\text{BPS}}}}_{1,0;N+1}^{(0,1)} &= \sqrt{\frac{N-2}{N}} \,\rowstrut\ket{\smash{{\overbrace{\vtikz[scale=0.3]{\ddiag{3,1}[(0,0)][0.15]}}^{N-1}}_{\text{BPS}}}}_{1,0;N}^{(0,1)} + \frac{\sqrt{2}}{\sqrt{N}(N+1)} \ket{\rm top}_{1,0;N}^{(0,1)} \nonumber\\
    &\qquad+ \text{singletons}\ ,
\end{align}
where the right-hand side is now BPS up to $\cGt$-exact terms. The singletons here are affine descendants of $1/2$-BPS primaries, which are the BPS representatives of their own $\cGt$-cohomology classes. We therefore cannot find a map which maps just from $[\mathrm{BPS}_1]_{N+1}$ to $[\mathrm{BPS}_1]_N$, something that was possible in the $K3$ theory at $h=1$ in~\cite{Giusto:2026rpl} due to singletons appearing from $h=\frac32$. It is possible to rewrite \eqref{eq:pihat_BPS} schematically as $[\mathrm{BPS}_1]_N = \sum_i\pih{N+1}{N}[\mathrm{BPS}_i]_{N+1}$, which can be iterated for any $N'>N$, making it clear that the cohomology class $[\mathrm{BPS}_1]_N$ comes from a projection of classes at higher $N$ and should therefore be thought of as monotone~\cite{Chang:2025rqy}.

Analogously for the second unlifted family of states in this sub-sector~\eqref{eq:genN_N-4_remaining}, using the same modification as in~\eqref{eq:pihat_def1} on strands of length 3 leads to\footnote{The state relevant to this second BPS family, on which the action of $\pi^{\rm pre}$ needs to be modified, is the $\YD{2,1}{N-3}$ sector state (whose explicit form is \eqref{eq:genN_h=1_G1/2_state8}) in a $\cR^{\scrA}_{\frac{N-5}{2},0}$ multiplet from \eqref{eq:genN_two_garnets}. The left-moving part of this state involves the same excitation on the strand of length 3 as \eqref{eq:genN_h=1_G1/2_state3}, but with a different right-moving part. The modified map \eqref{eq:pihat_def1} then implies
\begin{align}
    \vphantom{\ddket{N-3}{1}{1}[(0,0)]{2,1}_{1,0;N+1}^{(0,1)}} \pih{N+1}{N} \ddket{N-3}{1}{1}[(0,0)]{2,1}_{1,0;N+1}^{(0,1)} &= \tfrac{\sqrt{(N-4)(N+1)}}{N} \ddket{N-4}{1}{1}[(0,0)]{2,1}_{1,0;N}^{(0,1)} - \tfrac{1}{N\sqrt{N+1}} \ddket{N-2}{3}{1}[(1.15,0)]{3}_{1,0;N}^{(0,1)} \nonumber\\*[1ex]
    &\qquad - \tfrac{1}{\sqrt{3N(N+1)(N-1)(N-2)(N-3)}}\, \Jt'^{+}\ket{\rm extra}_{1,0;N}^{(0,1)} + \text{singletons} \ ,
\end{align}
with the third term being from the correction to $\pi^{\rm pre}$: simply the $\tilde{J}'^{+}$ image of the second term in~\eqref{eq:pihat_def1}.}
\begin{align}
    \pih{N+1}{N} \rowstrut\ket{\smash{{\overbrace{\vtikz[scale=0.3]{\ddiag{1,1}[(0,0)][0.15]}}^{N-3}}_{\!\!\mathrm{BPS}}}}_{1,0;N+1}^{(0,1)} &= \frac{(N+1)\sqrt{N-4}}{N^{3/2}} \rowstrut\ket{\smash{{\overbrace{\vtikz[scale=0.3]{\ddiag{1,1}[(0,0)][0.15]}}^{N-4}}_{\!\!\mathrm{BPS}}}}_{1,0;N}^{(0,1)} - \frac{\sqrt{3}}{N^{3/2}} \ket{{\rm top}_{\scrG_2}}_{1,0;N}^{(0,1)} \nonumber\\*[0.7ex]
    &\quad - \frac{N-1}{N^{3/2}(N+1)\sqrt{N-3}} \Big(\frac{1}{\sqrt{N-2}}\Jt'^{+} \ket{\rm top}_{1,0;N}^{(0,1)}\Big) + \text{singletons} \ ,
\end{align}
where the right-hand side is again in the cohomology class of BPS states at $N$.

\section{Fortuity and garnet diagrams}
\label{sec:Fortuity}

In the previous section we found that at general $N$, unlifted multiplets whose primary states have the quantum numbers $(h,j)=(1,0)$ fall into two categories: those whose primaries are made only of naive supergraviton gas states (i.e.~wholly in $H^{\rm gg}_{N}$), and those consisting of linear combinations of supergraviton gas, singleton, and stringy states. The first type appeared as isolated multiplets which did not fit into $\scrG$-representations at any value of~$N$ and therefore could not lift. The origin of the latter type was from families of lifted $\scrG$-multiplets where excess $\lambda$-sectors led to linear combinations that are orthogonal to the lifted states.

In this section we consider the deformed BPS spectrum at higher levels and identify additional patterns of both lifted and unlifted multiplets, showing their relevance to the fortuity and monotonicity phenomena. The results of~\cite{Chang:2025wgo,Hughes:2026par} suggested that the first fortuitous states for $N=2$ appear at $h=2$; however, neither analysis was complete. In~\cite{Chang:2025wgo} only the longest cochain complex (the $\jt_2=0$ REG sector) was considered, while~\cite{Hughes:2026par} instead constructed the related affine completion $\Hh^{\rm gg}_{N}$ of the naive graviton gas Hilbert space $H^{\rm gg}_{N}$ rather than directly using the definitions of~\cite{Chang:2025rqy}. In particular,~\cite{Hughes:2026par} found that the first unlifted states in the complement of $\Hh^{\rm gg}_{N=2}$ occurred at $h=2$ and proposed\footnote{Note that monotone states involving mixtures of $\Hh^{\rm gg}_{N}$ and $(\Hh^{\rm gg}_{N})^\perp\cap H_N$, as identified in Section~\ref{sec:genN_h=1_j=0}, are not present at $N=2$.} that they correspond to the lowest-level fortuitous multiplets. This conclusion was aided by the fact that some of these states overlapped with fortuitous states identified in~\cite{Chang:2025wgo} using the projection operator.

\subsection{$N=3$, $(h,j)=(\frac32,\frac12)$}
\label{ssec:h=3/2}

To further test the expectation of $h=2$ being the first level containing fortuitous states in this theory, before jumping to $h=2$ we consider the case of $\Sym^3(T^4)$ at $(h,j)=(\frac32,\frac12)$, completely analysing lifting in this sector along similar lines to Section~\ref{sec:genN_h=1_j=0}. We will conclude that all unlifted states at $N=3$, $h=\frac32$ appear to be monotone in nature.

We give the multiplet structure and character decompositions of the left-moving $\lambda$-sector BPS (refined) partition functions $S_{\lam,N}(q,y,\eta_1,\eta_2)$ in Table~\ref{tab:N=3_exp_hj} (including at $(h,j)=(2,0)$ for future reference).\footnote{Here we are not giving the state types of the primaries as we did for $(h,j)=(1,0)$ in Table~\ref{tab:genN_list}.}
\begin{table}[tbh]
    \centering
    \begingroup
    \YTsize{1.5ex}
    \renewcommand{\arraystretch}{1.8}
    \renewcommand{\tabularxcolumn}[1]{m{#1}}
    \begin{tabularx}{\textwidth}{@{}c@{\quad}c@{\quad}l@{\quad}>{\raggedright\arraybackslash}X@{}}
        $\lam$ & $\scrA\text{-irreps}$ & $\Phibf^{(\ell)}_{\!\frac32,\frac12}$ in $S_{\lam,3}$ & $\Phibf^{(\ell)}_{2,0}$ in $S_{\lam,3}$ \\
        \noalign{\vskip 0.3ex}
        \hline
        $\vcenter{\hbox{$\ydiagram{3}$}}$ &
        $\vcenter{\hbox{$\vtikz[scale=0.35]{\ddiag{3,1}}$}}$ &
        $-\chid_{\frac12}$ &
        $2 + \chi_{\frac12}\chid_{\frac32} + \chid_2$ \\ \noalign{\vskip 1.5ex}
        $\vcenter{\hbox{$\ydiagram{2,1}$}}$ &
        $\vcenter{\hbox{$\vtikz[scale=0.35]{\ddiag{2,2}} \oplus \vtikz[scale=0.35]{\ddiag{1,1}}$}}$ &
        $-\chid_{\frac12} - \chid_{\frac32}$ &
        $2 + \chi_{\frac12}\chid_{\frac12} + \chid_1 + \chi_{\frac12}\chid_{\frac32}$ \\ \noalign{\vskip 1.5ex}
        $\vcenter{\hbox{$\ydiagram{1,1,1}$}}$ &
        $\vcenter{\hbox{$\vtikz[scale=0.35]{\ddiag{1,3}}$}}$ &
        $-\chid_{\frac12}$ &
        $\chid_1 + \chi_{\frac12}\chid_{\frac32}$ \\ \noalign{\vskip 1.5ex}
        $\vcenter{\hbox{$\ydiagram{2}$}}$ &
        $\vcenter{\hbox{$\vtikz[scale=0.35]{\ddiag{2,1}}$}}$ &
        $1 + \chi_{\frac12}\chid_{\frac12} + \chid_1 + \chi_{\frac12}\chid_{\frac32}$ &
        \adjustbox{valign=t}{$\begin{aligned}
            - &2\chi_{\frac12} - \big(3 + \chi_1\big)\chid_{\frac12} - 3\chi_{\frac12}\chid_{1} \\
            &- \big(1 + \chi_1\big)\chid_{\frac32} - \big(\chi_{\frac12} - \chi_{\frac32}\big)\chid_{2}
        \end{aligned}$} \\ \noalign{\vskip 1.5ex}
        $\vcenter{\hbox{$\ydiagram{1,1}$}}$ &
        $\vcenter{\hbox{$\vtikz[scale=0.35]{\ddiag{1,2}}$}}$ &
        $1 + \chi_{\frac12}\chid_{\frac12} + \chid_1 + \chi_{\frac12}\chid_{\frac32}$ &
        \adjustbox{valign=t}{$\begin{aligned}
            - &2\chi_{\frac12} - \big(3 + \chi_1\big)\chid_{\frac12} - 3\chi_{\frac12}\chid_{1} \\
            &- \big(1 + \chi_1\big)\chid_{\frac32} - \big(\chi_{\frac12} - \chi_{\frac32}\big)\chid_{2}
        \end{aligned}$} \\ \noalign{\vskip 1.5ex}
        $\vcenter{\hbox{$\ydiagram{1}$}}$ &
        $\vcenter{\hbox{$\vtikz[scale=0.35]{\ddiag{1,1}}$}}$ &
        $\begin{aligned}
            - &\chi_{\frac12} - \chid_{\frac12} - \chi_{\frac12}\chid_{1} - \chi_1 \chid_{\frac32}
        \end{aligned}$ &
        \adjustbox{valign=t}{$\begin{aligned}
            3 &+ \big(4\chi_{\frac12} + \chi_{\frac32}\big)\chid_{\frac12} + \big(2 + 3\chi_{1}\big)\chid_{1} \\
            &+ \big(2\chi_{\frac12} + \chi_{\frac32}\big)\chid_{\frac32} + \big(1 + \chi_{1} + \chi_{2}\big)\chid_{2} \\
            &+ \chi_{\frac32}\chid_{\frac52}
        \end{aligned}$}
    \end{tabularx}
    \endgroup
    \caption{\sl The contribution of long characters $\Phibf^{(\ell)}_{\frac32,\frac12}$ and $\Phibf^{(\ell)}_{2,0}$ contained in the $N=3$ left-moving $\lam$-sector partition functions $S_{\lam,3}$, as well as the $\scrA$-multiplet content (denoted by the associated diamond diagram) of each $\lam$ sector. We have refined by $SU(2)_1$ and $SU(2)_2$ fugacities, where their characters $\chi_{j_1}$ and $\chid_{j_2}$ are as in \eqref{su(2)_char_shorthand}.}\label{tab:N=3_exp_hj}
\end{table}
The structure of lifted multiplets at $(h,j)= (\frac32,\frac12)$ follows a similar pattern to that at $(h,j)= (1,0)$. From the long multiplets with highest-weight states at $(h,j)=(\frac32,\frac12)$, i.e.~the characters $\Phibf^{(\ell)}_{\frac32,\frac12}$ in Table~\ref{tab:N=3_exp_hj}, the possible contributions to the REG which can cancel (and therefore can form $\scrG$-multiplets) are shown in Table~\ref{tab:N=3_h=3/2_lifting}.
\begin{table}[htbp]
    \centering
    \YTsize{1ex}
    \begin{tblr}
    {
        colspec = {ccccc},
        rows = {valign=m},
        rowsep = 5pt,
        vline{2-5} = {solid},
        hline{2,4,6,8,10,12} = {1}{-}{solid},
        hline{2,4,6,8,10,12} = {2}{-}{solid},
        hline{3,5,7,9,11,13} = {2-4}{dashed},
        cell{2,4,6,8,10,12}{1,5} = {r=2}{c},
    }
        $(j_1, j_2; \jt, \jt_2)$ & Upper & Middle & Lower & $\delta h/(g^2\pi^2)$ \\
        $(0, 0; 0, 0)$ & $\vtikz[scale=0.3]{\ddiag{2,1}}$ & $\vtikz[scale=0.3]{\ddiag{1,1}}$ & --- & $\frac{5}{36}$ \\
        & $\ydiagram{2}$ & $\ydiagram{1}$ & --- & \\
        $(0, 1; 0, 0)$ & $\vtikz[scale=0.3]{\ddiag{2,1}}$ & $\vtikz[scale=0.3]{\ddiag{1,1}}$ & --- & $\frac14$ \\
        & $\ydiagram{2}$ & $\ydiagram{1}$ & --- & \\
        $(\frac{1}{2}, \frac32; 0, 0)$ & $\vtikz[scale=0.3]{\ddiag{2,1}}$ & $\vtikz[scale=0.3]{\ddiag{1,1}}$ & --- & $\frac14$ \\
        & $\ydiagram{2}$ & $\ydiagram{2,1} + \ydiagram{1}$ & --- & \\
        $(0, \frac12; \frac{1}{2}, 0)$ & $\vtikz[scale=0.3]{\ddiag{3,1}}$ & $\vtikz[scale=0.3]{\ddiag{2,1}}$ & $\vtikz[scale=0.3]{\ddiag{1,1}}$ & $\frac3{16}$ \\
        & $\ydiagram{3}$ & $\ydiagram{2}$ & $\bigl( \,\ydiagram{2,1} \,,\, \ydiagram{1}\, \bigr)_1$ & \\
        $(0, \frac{1}{2}; 0, \frac{1}{2})$ & $\vtikz[scale=0.3]{\ddiag{2,2}}$ & $\vtikz[scale=0.3]{\ddiag{1,2}}$ & --- & $\frac{5}{32}$ \\
        & \ydiagram{2,1} & \ydiagram{1,1} & --- & \\
        $(0, \frac32; 0, \frac12)$ & $\vtikz[scale=0.3]{\ddiag{2,2}}$ & $\vtikz[scale=0.3]{\ddiag{1,2}}$ & --- & $\frac{1}{4}$ \\
        & \ydiagram{2,1} & \ydiagram{1,1} & --- & \\
    \end{tblr}
    \caption{\sl Liftable combinations of $\scrA$-multiplets, denoted by their diamond diagrams, for $N=3$ at $(h,j)=(\frac32,\frac12)$. We include the values of the associated anomalous dimensions computed from the explicit states given in Appendix~\ref{app:(h,j)=(3/2,1/2)}.}
    \label{tab:N=3_h=3/2_lifting}
\end{table}

After taking into account these liftable combinations of $\scrA$-multiplets, the surviving (unlifted) multiplets contribute to the REG as
\begin{subequations} \label{eq:N=3_h=3/2_REG}
    \begin{align}
    \YTsize{0.7ex}
        \mathcal{E}_{3,0}^{\mathrm{CFT}}&:\quad \underbrace{-\chid_{\frac12}\Phibf^{(\ell)}_{\frac32,\frac12}}_{(\,\ydiagram{2,1}\,,\,\ydiagram{1}\,)_2} \ ,\label{eq:N=3_h=3/2_REG1}\\
        \mathcal{E}_{3,\frac12}^{\mathrm{CFT}}&:\quad \underbrace{-2(1+\chid_1)\Phibf^{(\ell)}_{\frac32,\frac12}}_{\ydiagram{1,1}} \ ,\label{eq:N=3_h=3/2_REG2}\\
        \mathcal{E}_{3,1}^{\mathrm{CFT}}&:\quad \underbrace{3(-\chid_{\frac12})\Phibf^{(\ell)}_{\frac32,\frac12}}_{\ydiagram{1,1,1}} \ ,\label{eq:N=3_h=3/2_REG3}
    \end{align}
\end{subequations}
where the linear combination of $\lam$-sectors involved in~\eqref{eq:N=3_h=3/2_REG1} is orthogonal to that involved in the fourth row of Table~\ref{tab:N=3_h=3/2_lifting}. The contributions of $\Phibf^{(\ell)}_{\frac32,\frac12}$ long multiplets in~\eqref{eq:N=3_h=3/2_REG} can be checked to agree with direct calculation of the index from the formula~\eqref{eq.REG1} (when refined by $\eta_1,\eta_2$ fugacities).

In fact, the above expectations from representation theory are precisely what we find from the direct construction and anomalous dimension calculations of the primary states for $N=3$ at level $h=\frac32$. We relegate the explicit form of all states to Appendix~\ref{app:(h,j)=(3/2,1/2)} and include the values of anomalous dimensions in Table~\ref{tab:N=3_h=3/2_lifting}.

\subsubsection*{The $(j_2,\jt_2)=(\frac12,0)$ sub-sector}

We now give more detail for the $(j_2,\jt_2)=(\frac12,0)$ sub-sector, as an example that contains unlifted multiplets (see \eqref{eq:N=3_h=3/2_REG1}).

The primary states involved in the lifting implied by the liftable combinations of $\scrA$-multiplets in the fourth row of Table~\ref{tab:N=3_h=3/2_lifting} are (explicit representative states given in~\eqref{eq:N=3_h=3/2_REG1_Lifting}):
\begin{equation} \label{eq:N=3_h=3/2_Q4_basis}
    \Big\{ \ket{\vtikz[scale=0.3]{\ddiag{3,1}}}_{\frac32,\frac12}^{(0,\frac12)} \ \ ,\ \ \ket{\vtikz[scale=0.3]{\ddiag{2,1}}}_{\frac32,\frac12}^{(\frac12,\frac12)}\ \ ,\ \ \ddket{}{1}{1}[]{1}_{\frac32,\frac12}^{(0,\frac12)} \ \ ,\ \ \ddket{}{1}{1}[]{2,1}_{\frac32,\frac12}^{(0,\frac12)} \Big\} \ ,
\end{equation}
where each ket here represents a full $\scrA$-algebra representation of states. These states form a $\cR^{\scrG}_{\frac12,0,0}$ representation and, similarly to the example $(h,j)=(1,0)$ sub-sector discussed in Section~\ref{ssec:largeN_h=1_j=0}, there is an excess of $\lam$-sectors in the $\cR^{\scrA}_{0,0}$ component. Exactly as in the $h=1$ example, the degeneracy from the states $\ddket{}{1}{1}[(0,0)]{1}_{\frac32,\frac12}^{(0,\frac12)}$ and $\ddket{}{1}{1}[(0,0)]{2,1}_{\frac32,\frac12}^{(0,\frac12)}$ leads to one linear combination not being involved in the lifted multiplet and remaining BPS.

We can find these linear combinations by diagonalising the lifting matrix \eqref{eq:lifting_matrix_def} over states in \eqref{eq:N=3_h=3/2_Q4_basis} with right-moving quantum numbers $(\mt,\mt_2)=(1,0)$, namely the states
\begin{equation} \label{eq:N=3_h=3/2_Q4_states}
    \ket{\vtikz[scale=0.3]{\ddiag{3,1}[(0.80,0)][0.15]}}_{\frac32,\frac12}^{(0,\frac12)} \quad,\quad \ket{\vtikz[scale=0.3]{\ddiag{3,1}[(1.2,0)][0.15]}}_{\frac32,\frac12}^{(0,\frac12)} \quad,\quad \ddket{}{1}{1}[(0,0)]{1}_{\frac32,\frac12}^{(0,\frac12)} \quad,\quad \ddket{}{1}{1}[(0,0)]{2,1}_{\frac32,\frac12}^{(0,\frac12)} \ .
\end{equation}
The lifting matrix is then found to be
\begin{align} \label{eq:N=3_h=3/2_Q4_Mat}
    E^{(2)}_{\mu\nu} = g^2\pi^2 {\setlength{\arraycolsep}{5pt}
    \begin{pNiceMatrix}[margin, columns-width=auto, cell-space-limits=2pt]
         \frac{3}{16} & 0 & 0 & 0 \\
         0 & \frac{3}{16} & 0 & 0 \\
         0 & 0 & \frac{1}{32} & \frac{\sqrt{5}}{32} \\
         0 & 0 & \frac{\sqrt{5}}{32} & \frac{5}{32} \\
    \end{pNiceMatrix}} \ ,
\end{align}
where $\mu,\nu$ run over the set of states \eqref{eq:N=3_h=3/2_Q4_states}, and has a triply degenerate eigenvalue $g^2\pi^2\frac{3}{16}$ and one zero eigenvalue. As expected, and corroborated by the form of the lifting matrix, the state $\ket{\vtikz[scale=0.3]{\ddiag{3,1}[(0.80,0)][0.15]}}_{\frac32,\frac12}^{(0,\frac12)}$ does not mix with the other three states due to being in a different Clifford quartet (a different diamond). Diagonalising the lifting matrix provides the unlifted state (associated with the single zero eigenvalue of \eqref{eq:N=3_h=3/2_Q4_Mat})
\begin{align} \label{eq:N=3_h=3/2_Q4_UL}
\YTscriptsize
    \ket{\vtikz[scale=0.3]{\ddiag{1,1}}_{\rm BPS}}_{\frac32,\frac12}^{(0,\frac12)} = \frac1{\sqrt{6}} \Big( \ddket{}{1}{1}[]{2,1}_{\frac32,\frac12}^{(0,\frac12)} - \sqrt{5} \ddket{}{1}{1}[]{1}_{\frac32,\frac12}^{(0,\frac12)} \Big) \ ,
\end{align}
where we have not included dots in the diamond diagrams to indicate that there is a full Clifford quartet of such unlifted states.

The unlifted states \eqref{eq:N=3_h=3/2_Q4_UL} are responsible for the contribution to the REG given in \eqref{eq:N=3_h=3/2_REG1}, while the orthogonal linear combination of $\lam$-sectors provides the lower $\scrA$-multiplet of the lifted $\scrG$-multiplet. In particular, the lifted states with quantum numbers $\mt=1$, $\mt_2=0$ are the combinations
\begin{align}
    \ket{\rm top}_{\frac32,\frac12}^{(0,\frac12)} &= \frac1{\sqrt{2}} \bigg[ \ket{\vtikz[scale=0.3]{\ddiag{3,1}[(1.15,0)][0.15]}}_{\frac32,\frac12}^{(0,\frac12)} + \frac1{\sqrt{6}}\Big(\sqrt{5}\ddket{}{1}{1}[(0,0)]{2,1}_{\frac32,\frac12}^{(0,\frac12)} + \ddket{}{1}{1}[(0,0)]{1}_{\frac32,\frac12}^{(0,\frac12)}\Big)\bigg] \ , \label{eq:N=3_h=3/2_Q4_lifted1}\\
     \ket{\rm bottom}_{\frac32,\frac12}^{(0,\frac12)} &= \frac1{\sqrt{2}} \bigg[ \ket{\vtikz[scale=0.3]{\ddiag{3,1}[(1.15,0)][0.15]}}_{\frac32,\frac12}^{(0,\frac12)} - \frac1{\sqrt{6}}\Big(\sqrt{5}\ddket{}{1}{1}[(0,0)]{2,1}_{\frac32,\frac12}^{(0,\frac12)} + \ddket{}{1}{1}[(0,0)]{1}_{\frac32,\frac12}^{(0,\frac12)}\Big)\bigg] \ ,\label{eq:N=3_h=3/2_Q4_lifted2}
\end{align}
which are top and bottom members respectively of $\cGt$ quartets, i.e.~they satisfy
\begin{equation}
    \begin{aligned}
        \cGt^{\pld A} \ket{\rm top}_{\frac32,\frac12}^{(0,\frac12)} &= 0 \quad ,\quad \cGt^{\mid A} \ket{\rm top}_{\frac32,\frac12}^{(0,\frac12)} = \frac{\sqrt{3}}{4} \ket{\vtikz[scale=0.3]{\ddiag{2,1}[(0,0)][0.15]}}_{\frac32,\frac12}^{(\frac12,\frac12)} \ ,\\
        \cGt^{\mid A} \ket{\rm bottom}_{\frac32,\frac12}^{(0,\frac12)} &= 0 \quad ,\quad  \cGt^{\pld A} \ket{\rm bottom}_{\frac32,\frac12}^{(0,\frac12)} = -\frac{\sqrt{3}}{4} \ket{\vtikz[scale=0.3]{\ddiag{2,1}[(1.20,0)][0.15]}}_{\frac32,\frac12}^{(\frac12,\frac12)} \ .
    \end{aligned}
\end{equation}
From the three non-zero eigenvalues of the lifting matrix~\eqref{eq:N=3_h=3/2_Q4_Mat} the anomalous dimension of the $\cR^{\scrG}_{\frac12,0,0}$ multiplet is $\delta h = g^2\pi^2 \frac{3}{16}$. Looking at the two components of the unlifted state \eqref{eq:N=3_h=3/2_Q4_UL}, it is not clear what its physical interpretation should be. While it does contain some stringy excitations (in \eqref{eq:N=3_h=3/2_REG1_Lifting_7}), it arises through a mechanism very similar to the one that gave rise to the unlifted state~\eqref{eq:genN_N-2_remaining} at $h=1$. In that case $N=3$ was a special value for which the graviton-gas component of the state was not present despite it being the dominant contribution at large~$N$. This suggests that we should consider the general-$N$ version of \eqref{eq:N=3_h=3/2_Q4_UL} before drawing conclusions about its bulk interpretation.

Considering the $(h,j,j_2,\jt_2)=(\frac32,\frac12,\frac12,0)$ sub-sector at general $N$, the states with $(\mt,\mt_2)=(0,0)$ and $(\frac12,0)$ both have unique embeddings\footnote{This statement can be checked from the character decomposition of the $\lambda$-sector partition functions $S_{\lam,N}$.} in the $\lam=\softsmash{\YTnormalsize\YD{5}{N}}$ and $\softsmash{\YD{4}{N-1}}$ sectors respectively. Their $\scrA$-multiplets provide the upper and middle components respectively of a lifted $\scrG$-multiplet of the type $\cR^{\scrG}_{\frac{N-2}{2},0,0}$ and therefore we can consider this lifted multiplet for larger values of $N$. From the action of the Gava-Narain operator the anomalous dimension of this $\scrG$-multiplet can be computed to be
\begin{equation} \label{eq:genN_h=3/2_j2=1/2_jt2=0}
    \delta h\big[\cR^{\scrG}_{\frac{N-2}{2},0,0}\big] = g^2\pi^2 \frac{3}{8(N-1)} \ .
\end{equation}
Analogously to the example at $h=1$ depicted in \eqref{eq:genN_two_garnets}, the lower ($\cR^{\scrA}_{\frac{N-3}{2},0}$) component of this $\scrG$-multiplet is now a linear combination of three $\lam$-sectors for general $N>3$, namely $\softsmash{\YD{3}{N-2}}$, $\softsmash{\YD{4,1}{N-1}}$ and $\softsmash{\YD{3,2}{N-2}}$. There is an orthogonal linear combination of these three $\lam$-sectors which is unlifted for general $N$ and which reduces to \eqref{eq:N=3_h=3/2_Q4_UL} at $N=3$. It is our expectation that this monotone sequence of states has all of the same properties as \eqref{eq:genN_N-2_remaining}, namely that at large $N$ the dominant term is a multi-supergraviton from the $\lam$-sector $\YTtop\YD{3,2}{N-2}\YTcenter$, which for the particular value of $N=3$ is not present.
\medskip

\subsubsection*{The $(j_2,\jt_2)=(0,\frac12)$ sub-sector}
\label{sssec:j2=0_jt2=1/2}

From the full $N=3$ spectrum at $(h,j)=(\frac32,\frac12)$, depicted in terms of characters in Table~\ref{tab:N=3_exp_hj}, the remaining states which are not involved in the lifted $\scrG$-multiplets of Table~\ref{tab:N=3_h=3/2_lifting} are isolated $\scrA$-multiplets and therefore trivially do not lift at this order in conformal perturbation theory. These correspond to the three characters contributing to the REG \eqref{eq:N=3_h=3/2_REG2} and \eqref{eq:N=3_h=3/2_REG3}, and the explicit form of the primary states of these multiplets can be found in~\eqref{eq:N=3_h=3/2_UL}. 
While we do not make a full analysis of states in these sub-sectors using the approach of \cite{Hughes:2026par} (i.e.~as explained in Section~\ref{ssec:grav_mono}, into supergraviton, singleton and stringy states), among the three unlifted states \eqref{eq:N=3_h=3/2_UL}, two are clearly in $\Hh^{\rm gg}_{N=3}$ (mixtures of supergraviton-gas and singleton states) and so are monotone. 
By contrast, the interpretation of the state~\eqref{eq:N=3_h=3/2_UL_2}, corresponding to the first term in \eqref{eq:N=3_h=3/2_REG2},
is less clear since it involves fractional mode excitations.
We now describe this case in detail.

For clarity we reproduce the primary of this multiplet here
\begin{align} \label{eq:N=3_h=3/2_UL_3v2}
    \ket{\vtikz[scale=0.3]{\ddiag{1,2}[(0,0)][0.15]}}_{\!\frac32,\frac12}^{\!(0,0)} &= \frac{\ep_{\Ad\Bd}}{4\sqrt{15}} \bigg[ \epsilon_{AB}\, \alpha^{\Ad A[1]}_{-\frac12}\,\alpha^{\Bd B[1]}_{-\frac12} + \psi^{+\Ad[1]}_{-1}\psi^{-\Bd[1]}_{0} -\frac13 \psi^{+\Ad[12]_2}_{-\frac12} \psi^{-\Bd[12]_2}_{-\frac12} \nonumber\\
    &\qquad\qquad\ -\frac1{12} \ep_{\Cd\Dd} \psi^{+\Ad[12]_2}_{-\frac12} \psi^{+\Bd[12]_2}_{-\frac12} \psi^{-\Cd[1]}_{0}\psi^{-\Dd[1]}_{0}  \bigg] \psit^{\pld\td[12]_2}_{-\frac12} \ket*{-\mid}_2^{[1]}\ket*{-\mid}_1^{[2]} \ ,
\end{align}
where here $X^{[IJ]_2}= X^{[1]}-2X^{[2]}$. We now investigate the nature of this state at general~$N$.
In relation to the embedding of the state \eqref{eq:N=3_h=3/2_UL_3v2} into the $N=4$ theory, the only relevant $\lambda$-sector with both an extra box in its Young diagram (signifying an extra strand) and containing an $\scrA$-algebra representation with the same $\jt_2$ is $\,\YTnormalsize\ydiagram{2,1}$. For general $N\geq4$, the relevant $\lam$-sector is the standard representation $\YTtop\YD{3,1}{N-2}=\{N-2,1\}$ of $S_{N-1}$ which contains the $\scrA$-representation $\cR^{\scrA}_{\frac{N-3}{2},\frac12}$. From the character decomposition of the left-moving partition function for this $\lam$-sector, $S_{\{N-2,1\},N}$, we see that there are four $(j_1,j_2)=(0,0)$ multiplets at $N=4$ and five for $N\geq5$.

For $N\geq5$ a convenient (non-orthonormal) set of five $(j_1,j_2)=(0,0)$ primary states is $\{S_{i;N}\}$ for $i=1,\dots,5$ which we write explicitly in \eqref{eq:genN_h=3/2_states}. At $N=4$ the basis state $S_{5;N=4}$ vanishes, while at $N=3$ only $S_{1,N=3}$ survives and is proportional to \eqref{eq:N=3_h=3/2_UL_3v2}. The reduction in dimension of this degenerate sector for $N=4$ and 3 can equally be seen from the Gram matrix
{\small
\begin{equation} \label{eq:genN_h=3/2_Gram}
  \big\langle S_i\big|S_j\big\rangle = \frac{8N}{N-2}\;
  {\setlength{\arraycolsep}{3pt}%
  \begin{pNiceMatrix}
    10 & 4(N-3) & 0 & 0 & 0 \\
    4(N-3) & 2(N-3)(2N-3) & 0 & 0 & 0 \\
    0 & 0 & 3(N-3) & 0 & 0 \\
    0 & 0 & 0 & (N-3) & 0 \\
    0 & 0 & 0 & 0 & \frac{3(N-3)(N-4)}{4N}
  \end{pNiceMatrix}} \ .
\end{equation}}
In this $(j_2,\jt_2)=(0,\frac12)$ sub-sector, for general $N\geq5$ there are three lifted $\scrG$-multiplets of the type $\cR^{\scrG}_{\frac{N-4}{2},0,\frac12}$ where the three dimensional space of $\cR^{\scrA}_{\frac{N-4}{2},\frac12}$ (middle $\scrA$-multiplets in the sense of \eqref{eq:garnet_alt_1}) primaries is spanned by states $\{P_{i;N}\}$ for $i=1,2,3$ whose explicit forms are written in \eqref{eq:genN_h=3/2_Ps}.
At $N=4$ the state $P_{3;N=4}$ vanishes and the number of lifted $\scrG$-multiplets reduces to 2, further reducing to zero at $N=3$ since the states $P_{i;N=3}$ all vanish. While in general there will also be complicated lower ($\cR^{\scrA}_{\frac{N-5}{2},\frac12}$) components to these $\scrG$-multiplets, the states $\{S_{i;N}\}$ and $\{P_{i;N}\}$ are sufficient for our current purposes of understanding the fate of the state \eqref{eq:N=3_h=3/2_UL_3v2} at general $N$.

\begin{figure}[tb]
    \centering
    \includegraphics[width=0.8\textwidth]{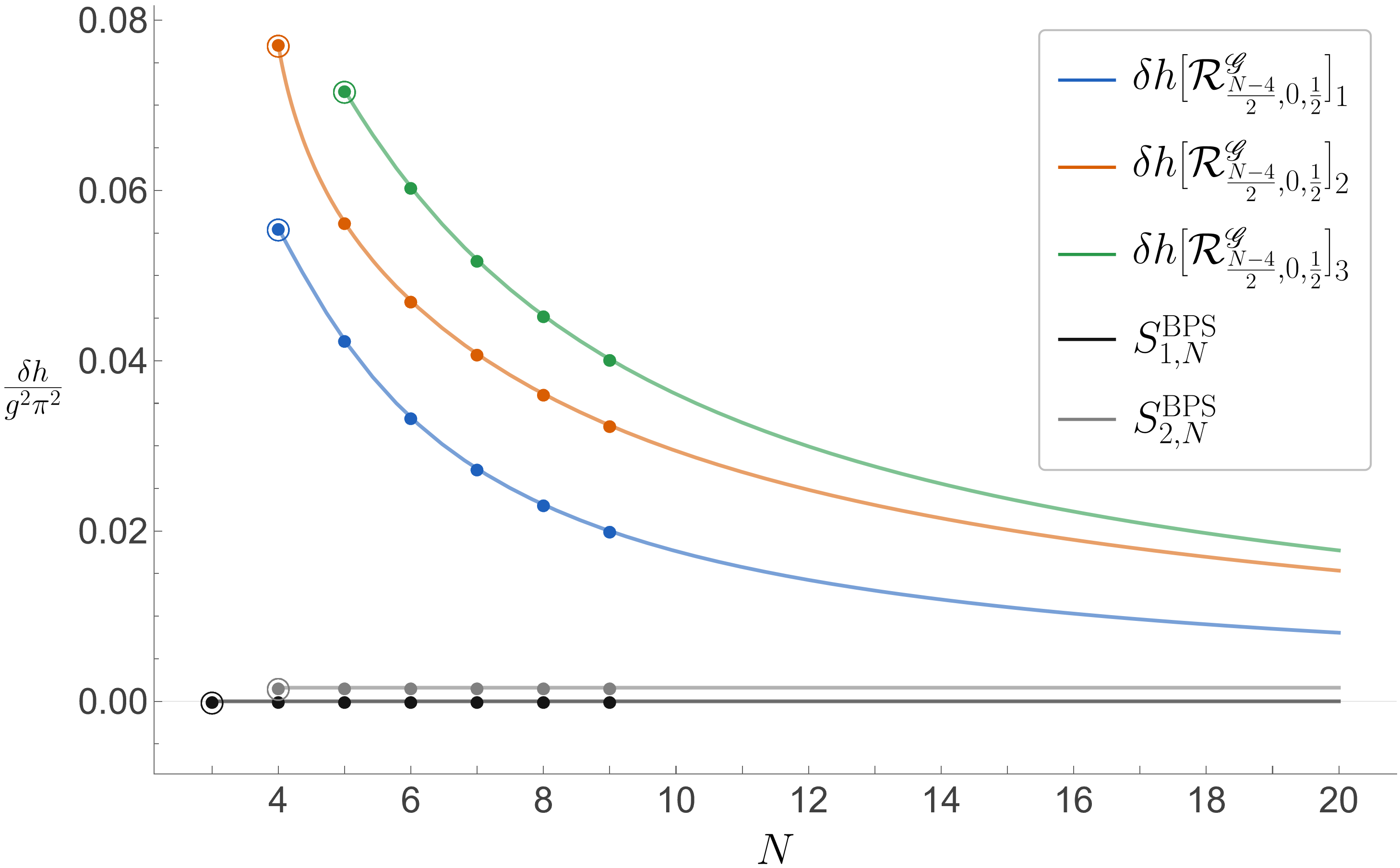}
    \caption{\sl Plot of the anomalous dimensions for states with $(h,j)=(\frac32,\frac12)$, $(j_1,j_2)=(0,0)$, and $\jt_2=\frac12$. The expressions for lifted sequences are given in \eqref{eq:genN_h=3/2_dh_i}.  Dots represent values of $N$ for which the explicit calculations were performed. The $N$-dependence can be found from simple combinatoric arguments and checked against the calculated data points. Rings highlight the final value of $N$ for which the associated state exists. For large $N$ the anomalous dimensions become $\delta h_1\to g^2\pi^2 \frac{4}{27N}$ and $\delta h_2, \delta h_3 \to g^2\pi^2 \frac{1}{3N}$.}\label{fig:h=3/2_lift_plot}
\end{figure}

From the lifting matrix \eqref{eq:lifting_matrix_def} over the 5-dimensional space $\{S_{i;N}\}$, the three $\scrG$-multiplets in this sector have anomalous dimensions
\begin{equation} \label{eq:genN_h=3/2_dh_i}
    \begin{aligned}
        \delta h\big[\cR^{\scrG}_{\frac{N-4}{2},0,\frac12}\big]_i &= g^2\pi^2 \frac{y_i}{54N(N-1)} \ ,\\ 
        y_i^3-4(11N-9)\,y_i^2+18(34N^2&-51N+18)\,y_i-324N(2N-3)(4N-1)=0 \ ,
    \end{aligned}
\end{equation}
where $y_i$ are the roots of the above cubic polynomial and we have chosen $y_1\leq y_2\leq y_3$ for all $N$. For $N=4$ it is only the first two roots $y_1,y_2$ which yield anomalous dimensions of the two remaining $\scrG$-multiplets.
There are then two unlifted states in this sector for $N\geq5$ which, in the basis of $\{S_{i;N}\}$, are given by
\begin{subequations} \label{eq:genN_h=3/2_UL1,2}
    \begin{align}
        S^{\rm BPS}_{1;N} &= \frac{(6-N)S_{1;N} + 4S_{2;N} - (N+6)S_3+3(N-2)S_{4;N} + 8N\,S_{5;N}}{\sqrt{240N(N-2)(2N-3)}} \ ,\label{eq:genN_h=3/2_UL1}\\[0.7ex]
        S^{\rm BPS}_{2;N} &= \frac1{\sqrt{240N(N-2)(N-3)(2N-1)(4N-1)}}\Big[6(N-1)(N-3)S_{1;N} - 3(3N-4)S_{2;N} \nonumber\\*
        &\quad-2(2N-1)(N-4)S_{3;N} + 6(2N-1)(N-2)S_{4;N} - 4N(2N-1)S_{5;N}\Big] \ .\label{eq:genN_h=3/2_UL2}
    \end{align}
\end{subequations}
For $N=3$ the state \eqref{eq:genN_h=3/2_UL2} vanishes, while $S^{\rm BPS}_{1;3}\sim S_{1;3}$ which is nothing but the state \eqref{eq:N=3_h=3/2_UL_3v2}. In the large-$N$ limit the BPS sequences belong to the space of supergravitons/singletons, i.e.~$S^{\rm BPS}_{1;\infty},S^{\rm BPS}_{2;\infty} \in H^{\rm gg}_{\infty}$. We therefore conclude that the state \eqref{eq:N=3_h=3/2_UL_3v2} is part of the monotone sequence \eqref{eq:genN_h=3/2_UL1}, utilising a non-trivial embedding, which exists for $N\geq3$. While at $N=3$ this state is trivially unlifted, i.e.~dictated solely by representation theory, for $N\geq4$ it is part of a degenerate space of multiplets which includes an additional monotone sequence. 
The anomalous dimensions of this sub-sector as functions of $N$ are plotted in Figure~\ref{fig:h=3/2_lift_plot}.

While it is possible to perform an exhaustive analysis of lifting at $(h,j)=(\frac32,\frac12)$ for general $N$ (in the vein of Section~\ref{sec:genN_h=1_j=0}) for other sub-sectors to verify whether there are only monotone states, we instead now jump to $h=2$ where fortuitous states are known to exist even at $N=2$.

\subsection{Fortuitous states at $(h,j)=(2,0)$}
\label{ssec:N=2_fort}

We investigate the explicit embedding of the $N=2$, $(h,j)=(2,0)$ fortuitous multiplets of~\cite{Chang:2025wgo,Hughes:2026par} to compare them with the monotone cases of the previous sections. For some of these $N=2$ fortuitous multiplets we show how they can be `followed' to general $N$, how different fortuitous multiplets can be connected, and how this leads to the identification of a general mechanism for fortuity in terms of $\scrA$- and $\scrG$-multiplets. We also identify some example $N=3$ fortuitous states by explicitly checking their embedding into the $N=4$ spectrum.

In \cite{Hughes:2026par} the space of graviton-gas and singleton multiplets $\Hh^{\rm gg}_{N}$ was explicitly constructed for $N=2$ up to level $h=2$. The lowest-lying unlifted states not contained in $\Hh^{\rm gg}_{2}$ were found to be the following normalised primaries at $(h,j)=(2,0)$:
    \begin{subequations} \label{eq:N=2_h=2_UL}
    \begin{align}
        \ket{\vtikz[scale=0.3]{\ddiag{1,1}[(0,0)][0.15]}}_{2,0;2}^{(\frac32,2)} &= \frac{1}{2\sqrt{3}}\frac1{3!4!}\sum_{g\in S_3}\sum_{h\in S_4} \alpha_{-\frac12}^{\Ad_{h(1)} A_{g(1)}} \alpha_{-\frac12}^{\Ad_{h(2)} A_{g(2)}} \alpha_{-\frac12}^{\Ad_{h(3)} A_{g(3)}} \psi^{-\Ad_{h(4)}}_{0} \ket*{-\mid}_2 \ ,\label{eq:N=2_h=2_UL_1}\\[1ex]
        \ket{\vtikz[scale=0.3]{\ddiag{1,1}[(0,0)][0.15]}}_{2,0;2}^{(\frac12,1)} &= \frac{\sqrt{3}}{4\sqrt{2}}\frac{1}{2!}\!\! \sum_{g\in S_2}\bigg[ \psi^{-\Ad_{g(1)}}_{-1} \alpha_{-\frac12}^{\Ad_{g(2)} A} + \frac13 \psi^{-\Ad_{g(1)}}_{0} \alpha_{-\frac32}^{\Ad_{g(2)} A} - \frac{\ep_{\Bd\Cd}}{2}\, \psi^{-\Bd}_{0} \psi^{+\Cd}_{-1} \psi^{-\Ad_{g(1)}}_{0} \alpha_{-\frac12}^{\Ad_{g(2)} A} \nonumber\\
        &\hspace{2.7cm}  - \frac{\ep_{BC} \ep_{\Bd\Cd}}{2}\, \psi^{-\Ad_{g(1)}}_{0} \alpha_{-\frac12}^{\Ad_{g(2)} A} \alpha_{-\frac12}^{\Bd B} \alpha_{-\frac12}^{\Cd C} \bigg] \ket*{-\mid}_2 \ , \label{eq:N=2_h=2_UL_2}\\[1ex]
        \ket{\vtikz[scale=0.3]{\ddiag{1,2}[(0,0)][0.15]}}_{\!2,0;2}^{\!(\frac12,\frac32)} &= \frac{1}{8}\frac{1}{3!}\sum_{g\in S_3} \ep_{\alpha\beta}\, \psi_{-\frac12}^{\alpha\Ad_{g(1)}[12]_1} \psi_{-\frac12}^{\beta\Ad_{g(2)}[12]_1} \alpha_{-1}^{\Ad_{g(3)} A[12]_1} \psit^{\pld\td[12]_1}_{-\frac12} \ket*{-\mid}_1^{[1]}\ket*{-\mid}_1^{[2]} \ , \label{eq:N=2_h=2_UL_3}
    \end{align}
\end{subequations}
where the strand-anti-symmetric modes, orthogonal to total modes, are of the form $X^{[12]_1} = X^{[1]}-X^{[2]}$. Here we include the value of $N$ as a label for later clarity as $\ket{\,\cdot\,}^{(j_1,j_2)}_{h,j;N}$. The states \eqref{eq:N=2_h=2_UL_1} and \eqref{eq:N=2_h=2_UL_2} exactly match the set of fortuitous primary states in the longest cochain complex (the $\jt_2=0$ REG sector) identified in~\cite{Chang:2025wgo}. However, \eqref{eq:N=2_h=2_UL_3} contributes to the second longest cochain complex (the $\jt_2=\frac12$ REG sector) and therefore was beyond the scope of~\cite{Chang:2025wgo}.

Focusing for now on the states \eqref{eq:N=2_h=2_UL_1} and \eqref{eq:N=2_h=2_UL_2}, the reason that they are unlifted at $N=2$ is simply that there exist no multiplets in the necessary $SU(2)_1\times SU(2)_2$ representations and in suitable $\lam$-sectors; these are isolated $\scrA$-multiplets. For example, the state \eqref{eq:N=2_h=2_UL_1} is in the $\lambda=\nydiag{1}$ sector and in a spin-$(\frac32,2)$ representation of $SU(2)_1\times SU(2)_2$, as well as being part of a $\cR^{\scrA}_{0,0}=\nddiag{1,1}$ representation. To lift, as discussed in Section~\ref{ssec:Diam_Garn}, it would require multiplets of suitable $(j_1,j_2)$ in $\cR^{\scrA}_{\frac12,0}=\nddiag{2,1}$ representations to form a small $\scrG$-multiplet of the type $\smash{\cR^{\scrG}_{0,j_1,0}}$, as depicted in \eqref{eq:garnet_alt_2}. For $N=2$ this $\scrA$-representation can only come from the $\lambda=\ydiagram{2}$ sector, in which there are no such multiplets at this level.\footnote{This can, for example, be seen from the character decomposition of $S_{\YTscriptsize\ydiagram{2},2}$ according to \eqref{eq:S_lam,N_char_expn}.} Once embedded in the $\lambda=\YTnormalsize\ydiagram{2}$ sector of the $N=3$ spectrum, as part of a $\cR^{\scrA}_{\frac12,0}=\nddiag{2,1}$ representation, the states \eqref{eq:N=2_h=2_UL_1} and \eqref{eq:N=2_h=2_UL_2} are able to lift as part of $\smash{\cR^{\scrG}_{0,j_1,0}}$ multiplets involving states in $\cR^{\scrA}_{0,0}=\nddiag{1,1}$ representations. At $N=3$ these `single-diamond' multiplets can come from both the $\lambda=\ydiagram{1}$ and $\lambda=\ydiagram{2,1}$ sectors. The case of \eqref{eq:N=2_h=2_UL_3} works similarly, though in the $\jt_2=\frac12$ REG sector. For larger values of $N$ these lifted multiplets continue to exist and the states continue to be lifted; however, we postpone a discussion of the general~$N$ situation to Section~\ref{ssec:Follow_Fortuity}.

For now, as an example, we demonstrate this mechanism explicitly for the case of \eqref{eq:N=2_h=2_UL_2}. Due to the fact that all of the modes in \eqref{eq:N=2_h=2_UL_2} are fractional (on its strand of length 2), its embedding into $N=3$ simply consists of appending a vacuum strand as\footnote{In the strand-picture formulation of \cite{Hughes:2026qqn}, strictly speaking, even strands of different lengths such as the ones in \eqref{eq:N=3_h=2_Q2_1} should be symmetrized, as the formal sum 
${1\over\sqrt{2}}(
\cO^{[1]}\ket*{-\dot{-}}_2^{[1]}\ket*{-\dot{-}}_1^{[2]}
+\ket*{-\dot{-}}_1^{[1]}\cO^{[2]}\ket*{-\dot{-}}_2^{[2]}
)$.  However, for simplicity, we do not carry out such symmetrization in this paper. \label{ftnt:strand_pict_symmn}
}
\begin{align}
\YTscriptsize
    \ddket{}{2}{1}[(0,0)]{2}_{2,0;3}^{(\frac12,1)} &= \frac{\sqrt{3}}{4\sqrt{2}}\frac{1}{2!} \sum_{g\in S_2}\bigg[ \psi^{-\Ad_{g(1)}[1]}_{-1} \alpha_{-\frac12}^{\Ad_{g(2)} A[1]} + \frac13 \psi^{-\Ad_{g(1)}[1]}_{0} \alpha_{-\frac32}^{\Ad_{g(2)} A[1]} \nonumber\\*
    &\hspace{1.5cm} - \frac{\ep_{\Bd\Cd}}{2}\, \psi^{-\Bd[1]}_{0} \psi^{+\Cd[1]}_{-1} \psi^{-\Ad_{g(1)}[1]}_{0} \alpha_{-\frac12}^{\Ad_{g(2)} A[1]} \nonumber\\*
    &\hspace{1.5cm} - \frac{\ep_{BC} \ep_{\Bd\Cd}}{2}\, \psi^{-\Ad_{g(1)}[1]}_{0} \alpha_{-\frac12}^{\Ad_{g(2)} A[1]} \alpha_{-\frac12}^{\Bd B[1]} \alpha_{-\frac12}^{\Cd C[1]} \bigg] \ket*{-\mid}_2^{[1]}\ket*{-\mid}_1^{[2]} \ . \label{eq:N=3_h=2_Q2_1}
\end{align}
From the character decomposition of $S_{\YTscriptsize\ydiagram{2},3}$ in Table~\ref{tab:N=3_exp_hj}, it can be seen that there are actually three $(j_1,j_2)=(\frac12,1)$ primaries, of which \eqref{eq:N=3_h=2_Q2_1} is one. The primaries of the other two multiplets we call $\ddket{}{2}{1}[(0,0)][1]{2}_{2,0;3}^{(\frac12,1)}$ and $\ddket{}{2}{1}[(0,0)][2]{2}_{2,0;3}^{(\frac12,1)}$, and their explicit forms are given in \eqref{eq:N=3_h=2_Q2_2} and \eqref{eq:N=3_h=2_Q2_3} respectively.
These three multiplets form a degenerate space and their states can mix. Due to these states being in spin-$\frac12$ representations of $su(2)_1$ they will have superpartners with spin-0 and spin-1 in $\cR^{\scrA}_{0,0}=\nddiag{1,1}$ multiplets (see \eqref{eq:garnet_alt_2}, with $j_1=\frac12$).  From Table~\ref{tab:N=3_exp_hj} there are two spin-0 and three spin-1 multiplets in the $\lambda=\nydiagram{1}$ sector, as well as one spin-0 multiplet in the $\lambda=\nydiagram{2,1}$ sector, given explicitly in \eqref{eq:N=3_h=2_Q2_4}--\eqref{eq:N=3_h=2_Q2_9}.  Schematically, the structure can be described by the following:
\begin{equation} \label{eq:h=2,N=2_garnet_1-1}
\renewcommand{\arraystretch}{1.2}
\begin{array}{c@{\quad}|@{\quad}c}
N=2 & N=3\\
\hline
\cR^{\scrA}_{0,0} \quad \nddiag{1,1} \quad \chi_{\frac12}\chid_1
&
3\cR^{\scrG}_{0,\frac12,0}~
\garnetbrace{35pt}
\begin{array}{c@{\quad}ccc@{\quad}c}
3\cR^{\scrA}_{\frac12,0} & \ \nddiag{2,1}&\nddiag{2,1}&\nddiag{2,1} &\ -3\chi_{\frac12}\chid_1 \\[0.5ex]
3\cR^{\scrA}_{0,0}       & \ \nddiag{1,1}&\nddiag{1,1} &\nddiag{1,1} &\ 3(\chi_0+\chi_1)\chid_1\\
\end{array}
\end{array}
\end{equation}
where we also wrote down the relevant coefficients of $\Phibf^{(\ell)}_{2,0}$ in $S_{\lambda,N}$.
In total, these $N=3$ states form three lifted $\softsmash{\cR^{\scrG}_{0,\frac12,0}}$ multiplets, for which the anomalous dimensions can be computed from the lifting matrix \eqref{eq:lifting_matrix_def} over the set of states
\begin{equation}
    \Big\{\YTscriptsize \ddket{}{2}{1}[(0,0)]{2}_{2,0;3}^{(\frac12,1)}\, ,\ \ddket{}{2}{1}[(0,0)][1]{2}_{2,0;3}^{(\frac12,1)}\, ,\ \ddket{}{2}{1}[(0,0)][2]{2}_{2,0;3}^{(\frac12,1)}\Big\} \ ,
\end{equation}
yielding
\begin{align} \label{eq:N=3_h=2_Q2_Mat}
    E^{(2)}_{\mu\nu} = g^2\pi^2 
    {\renewcommand{\arraystretch}{1.4}\setlength{\arraycolsep}{5pt}
    \begin{pNiceMatrix}[margin, columns-width=auto]
        \frac{22}{243} & \frac{4\sqrt{2}}{81\sqrt{15}} & -\frac{1}{9\sqrt{5}} \\
        \frac{4\sqrt{2}}{81\sqrt{15}} & \frac{53}{405} & -\frac{\sqrt{2}}{15\sqrt{3}} \\
        -\frac{1}{9\sqrt{5}} & -\frac{\sqrt{2}}{15\sqrt{3}} & \frac{2}{5} \\
    \end{pNiceMatrix}} \ .
\end{align}
The anomalous dimensions of the three lifted multiplets, from the eigenvalues of \eqref{eq:N=3_h=2_Q2_Mat}, are irrational and given by\footnote{These irrational values come from the roots of the characteristic polynomial $243y^3 - 151y^2 +23y-1$.}
\begin{equation}
    \begin{aligned}
        \delta h\big[\cR^{\scrG}_{0,\frac12,0}\big]_1 &= (0.4189024458\dots) g^2\pi^2 \ ,\\
        \delta h\big[\cR^{\scrG}_{0,\frac12,0}\big]_2 &= (0.1219220618\dots) g^2\pi^2 \ ,\\
        \delta h\big[\cR^{\scrG}_{0,\frac12,0}\big]_3 &= (0.08057466938\dots) g^2\pi^2 \ ,
    \end{aligned}
\end{equation}
which, being all non-zero, validate the fortuitous nature of the $N=2$ state \eqref{eq:N=2_h=2_UL_2} at second order in conformal perturbation theory. The eigenstates of this lifting matrix, and therefore the garnet-basis states of the $\cR^{\scrA}_{\frac12,0}$ components of the three $\cR^{\scrG}_{0,\frac12,0}$ multiplets, are linear combinations of the three degenerate states.
\medskip

In an analogous manner we can identify an $N=3$ fortuitous state at this level. From the character expansion of $S_{\YTscriptsize\ydiagram{1},3}$ in Table~\ref{tab:N=3_exp_hj} we see that the unique multiplet represented by the characters $\chi_{\frac32}\chid_{\frac52}\Phibf^{(\ell)}_{2,0}$, with $(j_1,j_2)=(\frac32,\frac52)$, cannot be part of a $\scrG$-multiplet. The highest-weight state of this multiplet is given by
\begin{equation} \label{eq:N=3_h=2_UL_1}
    \ddket{}{1}{1}[(0,0)]{1}_{2,0;3}^{(\frac32,\frac52)} = \frac{1}{3\sqrt{6}}\frac{1}{3!5!} \sum_{g\in S_3}\sum_{h\in S_5} \alpha^{\dot A_{h(1)} A_{g(1)}}_{-\frac13}\,\alpha^{\dot A_{h(2)} A_{g(2)}}_{-\frac13}\,\alpha^{\dot A_{h(3)} A_{g(3)}}_{-\frac13}\,\psi^{-\dot A_{h(4)}}_{-\frac16}\,\psi^{-\dot A_{h(5)}}_{\frac16} \ket*{-\dot{-}}_3 \ .
\end{equation}
Since this state is in the maximally-twisted sector of $N=3$ with only fractional mode excitations, the natural embedding in the $N=4$ spectrum is via a trivial embedding, i.e.~by the addition of a vacuum strand
\begin{align} \label{eq:N=4_h=2_Q1_1}
    \ddket{}{2}{1}[(0,0)]{2}_{2,0;4}^{(\frac32,\frac52)} = \frac{1}{3\sqrt{6}}\frac{1}{3!5!} \sum_{g\in S_3}\sum_{h\in S_5} &\alpha^{\dot A_{h(1)} A_{g(1)}[1]}_{-\frac13}\,\alpha^{\dot A_{h(2)} A_{g(2)}[1]}_{-\frac13}\,\alpha^{\dot A_{h(3)} A_{g(3)}[1]}_{-\frac13} \nonumber\\
    &\qquad\times\psi^{-\dot A_{h(4)}[1]}_{-\frac16}\,\psi^{-\dot A_{h(5)}[1]}_{\frac16}\ket*{-\dot{-}}_3^{[1]} \ket*{-\mid}_1^{[2]} \ .
\end{align}
At $N=4$ the $\lambda=\YTnormalsize\ydiagram{1}$ and $\lambda=\ydiagram{2,1}$ sectors are the only ones which contribute $\cR^{\scrA}_{0,0}$ multiplets (as seen from \eqref{eq:decomp_G-char_into_A-char}); however, it is only the maximally-twisted sector that contains the necessary $j_2=\frac52$ multiplets to lift the state \eqref{eq:N=4_h=2_Q1_1}. From the partition function we see $S_{\YTscriptsize\ydiagram{1},4} \supset -(\chi_1+\chi_2)\chid_{\frac52}\Phibf^{(\ell)}_{2,0}$, suitable to form a multiplet of the type $\cR^{\scrG}_{0,\frac32,0}$ with \eqref{eq:N=4_h=2_Q1_1}'s $\scrA$-multiplet, whose highest-weight states are given by
\begin{equation} \label{eq:N=4_h=2_Q1_2}
    \begin{aligned}
        \ddket{}{1}{1}[(0,0)]{1}_{2,0;4}^{(1,\frac52)} &= \frac1{8\sqrt{2}}\frac1{2!5!} \sum_{g\in S_2}\sum_{h\in S_5} \alpha^{\dot A_{h(1)} A_{g(1)}}_{-\frac14}\,\alpha^{\dot A_{h(2)} A_{g(2)}}_{-\frac14}\,\psi^{-\dot A_{h(3)}}_{-\frac14}\\
        &\hspace{7cm}\times\psi^{-\dot A_{h(4)}}_{0}\,\psi^{-\dot A_{h(5)}}_{\frac14} \ket*{-\dot{-}}_4 \ ,\\
        \ddket{}{1}{1}[(0,0)]{1}_{2,0;4}^{(2,\frac52)} &= \frac1{16\sqrt{6}}\frac1{4!5!} \sum_{g\in S_4}\sum_{h\in S_5} \alpha^{\dot A_{h(1)} A_{g(1)}}_{-\frac14}\,\alpha^{\dot A_{h(2)} A_{g(2)}}_{-\frac14}\,\alpha^{\dot A_{h(3)} A_{g(3)}}_{-\frac14}\,\alpha^{\dot A_{h(4)} A_{g(4)}}_{-\frac14} \\
        &\hspace{7cm}\times\psi^{-\dot A_{h(5)}}_{0}\,\psi^{-\dot1}_{\frac14}\,\psi^{-\dot2}_{\frac14} \ket*{-\dot{-}}_4 \ .
    \end{aligned}
\end{equation}
Schematically, the structure of the multiplets can be described by the following:
\begin{equation} \label{eq:h=2,N=3_garnet_1-1}
\renewcommand{\arraystretch}{1.2}
\begin{array}{c@{\quad}|@{\quad}c}
N=3 & N=4\\
\hline
\cR^{\scrA}_{0,0} \quad \nddiag{1,1} \quad \chi_{\frac32}\chid_{\frac52}
&
3\cR^{\scrG}_{0,\frac32,0}~
\garnetbrace{35pt}~
\begin{array}{c@{\quad}c@{\quad}c}
3\cR^{\scrA}_{\frac12,0} &\ \nddiag{2,1} &\ \chi_{\frac32}\chid_{\frac52}\\[0.5ex]
3\cR^{\scrA}_{0,0}       &\ \nddiag{1,1} &\ -(\chi_1+\chi_2)\chid_{\frac52}\\
\end{array}
\end{array}
\end{equation}
Using \eqref{eq:lifting_matrix_def} we find that this $\scrG$-multiplet has a second-order anomalous dimension of $\delta h = g^2 \frac{\pi^2}{18}$ and so conclude that the state \eqref{eq:N=3_h=2_UL_1} is indeed fortuitous.

In fact, \eqref{eq:N=3_h=2_UL_1} is an example of the type of fortuitous states described in Conjecture~1 of~\cite{Chang:2025wgo}, i.e.~that at a given level the multiplets transforming in the largest-dimension $SU(2)_1\times SU(2)_2$ representation will be fortuitous. While $N=2$ at $(h,j)=(1,0)$ is a clear counterexample to this conjecture -- since in this sector there are no unlifted states apart from $1/2$-BPS descendants~\cite{Guo:2019ady,Guo:2020gxm,Hughes:2026par} and therefore no fortuitous states -- the states \eqref{eq:N=2_h=2_UL_1} and \eqref{eq:N=3_h=2_UL_1} do support its validity at generic values of $N$ and $h$.

\subsection{Following fortuitous states to large $N$}
\label{ssec:Follow_Fortuity}

The two fortuitous examples given in Section~\ref{ssec:N=2_fort} are both lifted by forming `small' $\scrG$ multiplets (of the form \eqref{eq:garnet_alt_2}) once embedded in the theory with $N$ being one larger. Since these examples were for particularly low values of $N$, namely $N=2$ and $N=3$, it is unclear how general these features are. In this section we turn to a general-$N$ discussion of fortuitous states, using the $N=2$ states \eqref{eq:N=2_h=2_UL_1} and \eqref{eq:N=2_h=2_UL_3} as starting points and case studies.

\subsubsection*{The $(j_2,\jt_2)=(\frac32,\frac12)$ sub-sector}

Starting from the $N=2$ state \eqref{eq:N=2_h=2_UL_3}, it is trivially unlifted due to being in the totally-anti-symmetric $\lambda=\YTnormalsize\ydiagram{1,1}$ sector, which is the sole contributor to the $\jt_2=\frac12$ REG sector for $N=2$ (and therefore has no other $\lam$-sectors to pair with). This state has a natural embedding into the theory at general $N$ which keeps fixed $\jt_2$ and maintains the anti-symmetry between a pair of strands, namely an embedding into the standard representation of $S_N$.
While the $\lambda=\YTnormalsize\ydiagram{1,1}$ sector of $N=2$ decomposes into a single $\scrA$-multiplet, namely $\cR^{\scrA}_{0,\frac12}=\nddiag{1,2}$, the standard representation decomposes into two $\scrA$-multiplets at general $N$: diagrammatically\\
\begin{equation}
    \YTnormalsize
    \YD{3,1}{N-1} \ =\ \overbrace{\vtikz[scale=0.3]{\ddiag{3,2}}}^{N-1} \ \oplus\ \overbrace{\vtikz[scale=0.3]{\ddiag{2,1}}}^{N-2} \ .
\end{equation}
Since we choose to embed states in a way that preserves $\jt_2$, the $\scrA$-representation of the state at general $N$ is $\cR^{\scrA}_{\frac{N-2}{2},\frac12}$ and we can define
\begin{align} \label{eq:genN_h=2_Fort}
\YTscriptsize
    \ddket{N-1}{3}{2}[(0,0)]{3,1}_{\!2,0;N}^{\!(\frac12,\frac32)} = \frac{1}{2\cdot 3!\sqrt{N(N-1)(N+6)}} &\sum_{1\leq I\leq J}^{N} \sum_{g\in S_3} \ep_{\alpha\beta}\,\psi^{\alpha\Ad_{g(1)}[IJ]_1}_{-\frac12} \psi^{\beta\Ad_{g(2)}[IJ]_1}_{-\frac12} \nonumber\\
    &\times\alpha^{\Ad_{g(3)}A[IJ]_1}_{-1}\psit^{\dot+\dot2[IJ]_1}_{-\frac12} \bigotimes_{K=1}^{N} \ket*{-\mid}_1^{[K]} \ ,
\end{align}
where $X^{[IJ]_1}=X^{[I]}-X^{[J]}$ are an overcomplete basis of modes on the standard representation. In \cite{Hughes:2026par} it was shown that the state \eqref{eq:N=2_h=2_UL_3} is not in the graviton plus singleton Hilbert space $\Hh^{\rm gg}_{N=2}$ and here we assume that its general $N$ embedding is also not in $\Hh^{\rm gg}_{N}$.

At $N=3$ the state \eqref{eq:genN_h=2_Fort} is the primary of the unique $(j_1,j_2)=(\frac12,\frac32)$ multiplet in the $\lambda=\nydiag{2,1}$ sector and it finds suitable superpartners in the unique $(j_1,j_2)=(0,\frac32)$ and $(1,\frac32)$ multiplets in the $\lambda=\nydiag{1,1}$ sector (this counting can be seen from the character decomposition in the second row of Table~\ref{tab:N=3_exp_hj}). The explicit form of the primaries of these two partner $\cR^{\scrA}_{0,\frac12}=\nddiag{1,2}$ multiplets can be found in \eqref{eq:N=3_h=2_Q3_12}. Together, these three $\scrA$-multiplets form a small $\scrG$-multiplet of the type $\cR^{\scrG}_{0,\frac12,\frac12}$ and using \eqref{eq:lifting_matrix_def} the second order anomalous dimension can be computed to be $\delta h = g^2\pi^2\frac{25}{1296}$.

\begin{figure}[tbh]
    \centering
    \includegraphics[width=0.6\textwidth]{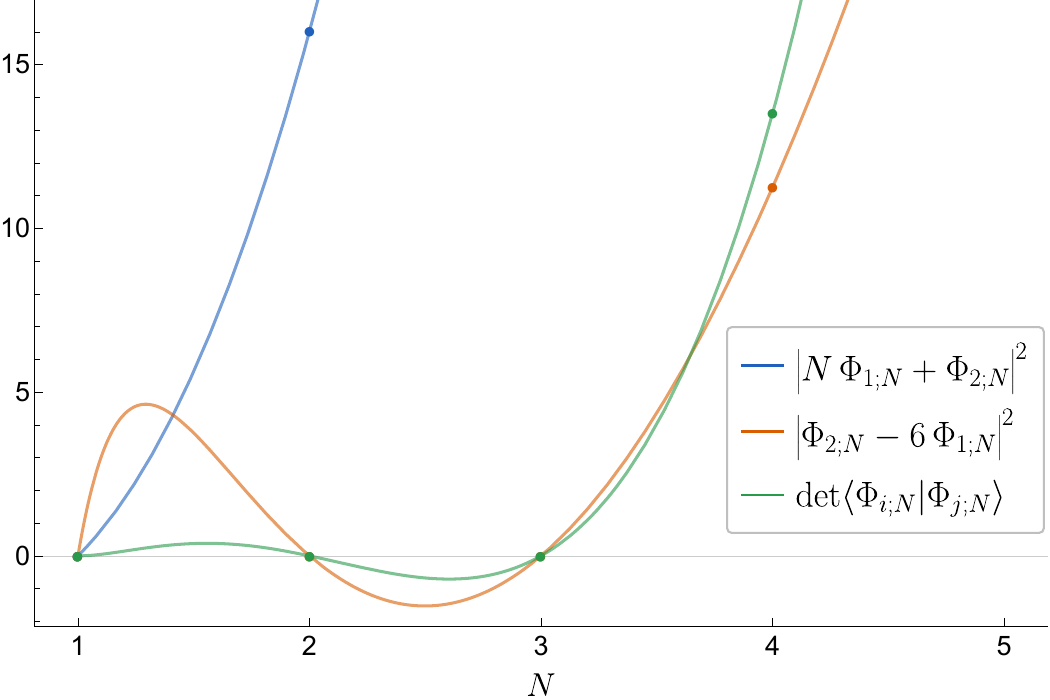}
    \caption{\sl A plot of the norms of the states $N\,\Phi_{1;N} + \Phi_{2;N}$ and $\Phi_{2;N} -6 \Phi_{1;N}$ as functions of $N$, as well as the determinant of the Gram matrix \eqref{eq:genN_h=2_Gram_mat}. The two basis states $\Phi_{i;N}$ become linearly dependent at $N=2$ and 3, as seen from the vanishing of the Gram matrix determinant. At each of these values of $N$ it is the combination \eqref{eq:genN_h=2_Fort2_v2}, whose norm is represented by the orange curve, that becomes null.}
    \label{fig:genN_h=2_Gram}
\end{figure}

At the level of this first embedding from $N=2\to3$ everything works as expected from the examples of Section~\ref{ssec:N=2_fort}; however, from $N=4$ onwards the space of $(j_1,j_2)=(\frac12,\frac32)$ multiplets in the standard representation is 2-dimensional. For general $N$ there is a natural (non-normalised) basis on this 2-dimensional sector, whose $SU(2)_1\times SU(2)_2$ highest weight states are
\begin{subequations} \label{eq:h=2_Phi_Ns}
    \begin{align}
        \Phi_{1;N} &= \sum_{I=1}^N \delta\alpha^{\dot11[I]}_{-1}\,\delta\psi^{+\dot1[I]}_{-\frac12}\,\delta\psi^{-\dot1[I]}_{-\frac12}\,\delta\psit^{\dot+\dot2[I]}_{-\frac12} \bigotimes_{K=1}^{N} \ket*{-\mid}_1^{[K]} \ ,\label{eq:h=2_Phi_N_1}\\
        \Phi_{2;N} &= \sum_{I,J=1}^{N} \Big(\delta\alpha^{\dot11[I]}_{-1}\delta\psi^{+\dot1[I]}_{-\frac12}\delta\psi^{-\dot1[J]}_{-\frac12} + \delta\alpha^{\dot11[J]}_{-1}\delta\psi^{+\dot1[I]}_{-\frac12}\delta\psi^{-\dot1[I]}_{-\frac12} \nonumber\\
        &\hspace{1.6cm}+ \delta\alpha^{\dot11[I]}_{-1} \delta\psi^{+\dot1[J]}_{-\frac12} \delta\psi^{-\dot1[I]}_{-\frac12}\Big) \delta\psit^{\dot+\dot2[J]}_{-\frac12} \bigotimes_{K=1}^{N} \ket*{-\mid}_1^{[K]} \ , \label{eq:h=2_Phi_N_2}
    \end{align}
\end{subequations}
where the modes $\delta X^{[I]} = X^{[I]} - \frac1{N} \sum_{J=1}^{N} X^{[J]}$ form another\footnote{This set of basis modes are related to the $X^{[IJ]_1}$ via the relations $X^{[IJ]_1} = \delta X^{[I]} - \delta X^{[J]}$, or equivalently $\delta X^{[I]} = \frac1{N}\sum_{J} X^{[IJ]_1}$.} overcomplete basis on the standard representation of $S_N$.
In terms of the basis states \eqref{eq:h=2_Phi_Ns} the embedded state \eqref{eq:genN_h=2_Fort} and its orthogonal complement are\\
\begin{subequations} \label{eq:genN_h=2_Fort_v2}
    \begin{align}
    \YTscriptsize
        \ddket{N-1}{3}{2}[(0,0)]{3,1}_{\!2,0;N}^{\!(\frac12,\frac32)} &= \frac{N\,\Phi_{1;N} + \Phi_{2;N}}{\sqrt{N(N-1)(N+6)}} \ , \label{eq:genN_h=2_Fort1_v2} \\[2ex]
        \ddket{N-1}{3}{2}[(0,0)][1]{3,1}_{\!2,0;N}^{\!(\frac12,\frac32)} &= \frac{N\big(\Phi_{2;N} - 6\,\Phi_{1;N}\big)}{\sqrt{3(N-1)(N-2)(N-3)(N+6)}} \ ,\label{eq:genN_h=2_Fort2_v2}
    \end{align}
\end{subequations}
with the state \eqref{eq:genN_h=2_Fort2_v2} becoming null at $N=2,3$. From the rank of the Gram matrix of the states \eqref{eq:h=2_Phi_Ns}
\begin{equation} \label{eq:genN_h=2_Gram_mat}
    \langle \Phi_{i;N}|\Phi_{j;N}\rangle =
    \begin{pNiceMatrix}[cell-space-limits=3pt]
        \dfrac{(N-1)(N^2-3N+3)}{N^2} & \dfrac{3(N-1)^2}{N}\\
        \dfrac{3(N-1)^2}{N} & 3(N-1)(N+1)
    \end{pNiceMatrix} \ ,
\end{equation}
it can also be seen that $\Phi_{1;N}$ and $\Phi_{2;N}$ become linearly dependent at $N=2$ and 3. Figure~\ref{fig:genN_h=2_Gram} shows the dependence on $N$ of the states' norms, as well as the determinant of \eqref{eq:genN_h=2_Gram_mat}.
For general $N\geq4$ the $\scrA$-multiplets of the states \eqref{eq:genN_h=2_Fort_v2} span the degenerate space of $\cR^{\scrA}_{\frac{N-2}{2},\frac12}$ and are involved in the upper components of two lifted $\cR^{\scrG}_{\frac{N-2}{2},\frac12,\frac12}$ multiplets. The middle components of these $\scrG$-multiplets are $\scrA$-multiplets of the type $\cR^{\scrA}_{\frac{N-3}{2},\frac12}$ with $(j_1,j_2)= (0,\frac32)$ and $(1,\frac32)$ coming solely from the $\lam=\YTnormalsize\YD{2,1}{N-2}$ sector and whose explicit forms are given in \eqref{eq:q3P}.

From \eqref{eq:lifting_matrix_def} the lifting matrix over the states $\{\eqref{eq:genN_h=2_Fort1_v2},\eqref{eq:genN_h=2_Fort2_v2}\}$ takes the form
\begin{equation} \label{eq:q3M}
    E^{(2)}_{\mu\nu} = \frac{g^2\pi^2}{(N+6)}
    \begin{pmatrix}
        \dfrac{(N-2)(9N-2)}{24N(N-1)} & -\dfrac{4}{3}\sqrt{\dfrac{(N-2)(N-3)}{3N^3}} \\[12pt]
        -\dfrac{4}{3}\sqrt{\dfrac{(N-2)(N-3)}{3N^3}}\ & \dfrac{(N-2)(N^2+40N-48)}{18N^2(N-1)}
    \end{pmatrix}\ ,
\end{equation}
with eigenvalues
\begin{equation} \label{eq:q3lift}
    \begin{aligned}
        \delta h\big[\cR^{\scrG}_{\frac{N-2}{2},\frac12,\frac12}\big]_{\pm} &= g^2\pi^2\,\frac{(N-2)(31N-32)\pm\sqrt{\Delta_N}}{144\,N^2(N-1)} \ ,\\ 
        \Delta_N &= (N-2)(529N^3-2754N^2+4224N-2048) \ ,
    \end{aligned}
\end{equation}
where $4\Delta_N$ is the discriminant of the characteristic polynomial of \eqref{eq:q3M}.
The eigenstates of \eqref{eq:q3M} are\\
\begin{equation} \label{eq:q3states}
    \begin{aligned}
        \YTscriptsize
        \ket{\psi_{\pm}}_{N} &= \sqrt{\frac{1\pm a_N}{2}}\, \ddket{N-1}{3}{2}[(0,0)]{3,1}_{2,0;N}^{(\frac12,\frac32)} \mp \sqrt{\frac{1\mp a_N}{2}}\, \ddket{N-1}{3}{2}[(0,0)][1]{3,1}_{2,0;N}^{(\frac12,\frac32)} \ ,\\[1ex]
        a_N &= \frac{(N-2)(23N^2-166N+192)}{(N+6)\sqrt{\Delta_N}} \ ,
    \end{aligned}
\end{equation}
and whose large-$N$ limits are (using $a_N\to 1$ as $N\to\infty$)\\
\begin{equation}
    \begin{aligned}
        \ket{\psi_{+}}_{N} &\to \ddket{N-1}{3}{2}[(0,0)]{3,1}_{\!2,0;N}^{\!(\frac12,\frac32)} \quad,\quad \delta h\big[\cR^{\scrG}_{\frac{N-2}{2},\frac12,\frac12}\big]_{+} \to g^2\pi^2 \frac{3}{8N} \ ,\\[3ex]
        \ket{\psi_{-}}_{N} &\to \ddket{N-1}{3}{2}[(0,0)][1]{3,1}_{\!2,0;N}^{\!(\frac12,\frac32)} \quad,\quad \delta h\big[\cR^{\scrG}_{\frac{N-2}{2},\frac12,\frac12}\big]_{-} \to g^2\pi^2 \frac{1}{18N} \ .
    \end{aligned}
\end{equation}
The general picture in this example is that for general $N\geq4$ there exist two lifted $\scrG$-multiplets in this sub-sector, whose large-$N$ limits are the embedding \eqref{eq:genN_h=2_Fort} (of the unlifted $N=2$ state) and its complement. At $N=3$ one of these lifted $\scrG$-multiplets is not present since the eigenstates \eqref{eq:q3states} become (using $a_3=-1$)\\
\begin{equation}
    \begin{aligned}
        \ket{\psi_{+}}_{N=3} &= - \ddket{N-1}{3}{2}[(0,0)][1]{3,1}_{\!2,0;N=3}^{\!(\frac12,\frac32)} = 0 \ ,\\[3ex]
        \ket{\psi_{-}}_{N=3} &= \ddket{N-1}{3}{2}[(0,0)]{3,1}_{\!2,0;N=3}^{\!(\frac12,\frac32)} \ ,
    \end{aligned}
\end{equation}
leaving the lifted small $\scrG$-multiplet of $\ket{\psi_-}_3$. This then becomes an isolated, and therefore unlifted, $\cR^{\scrA}_{0,\frac12}$ multiplet at $N=2$. We note that the anomalous dimensions \eqref{eq:q3lift} become a complex conjugate pair (due to the discriminant $\Delta_N$ becoming negative) at $N\approx 2.93$ and then again real for $N\leq2$ (though $\delta h_{\pm}=0$ at $N=2$). This transition to complex anomalous dimensions when $N$ is analytically continued to real values may be an alternative indicator of a decrease in the number of $\scrG$-multiplets (see also \cite{Budzik:2023vtr,Chang:2026oeo}).

\begin{figure}
    \centering
    \includegraphics[width=0.65\textwidth]{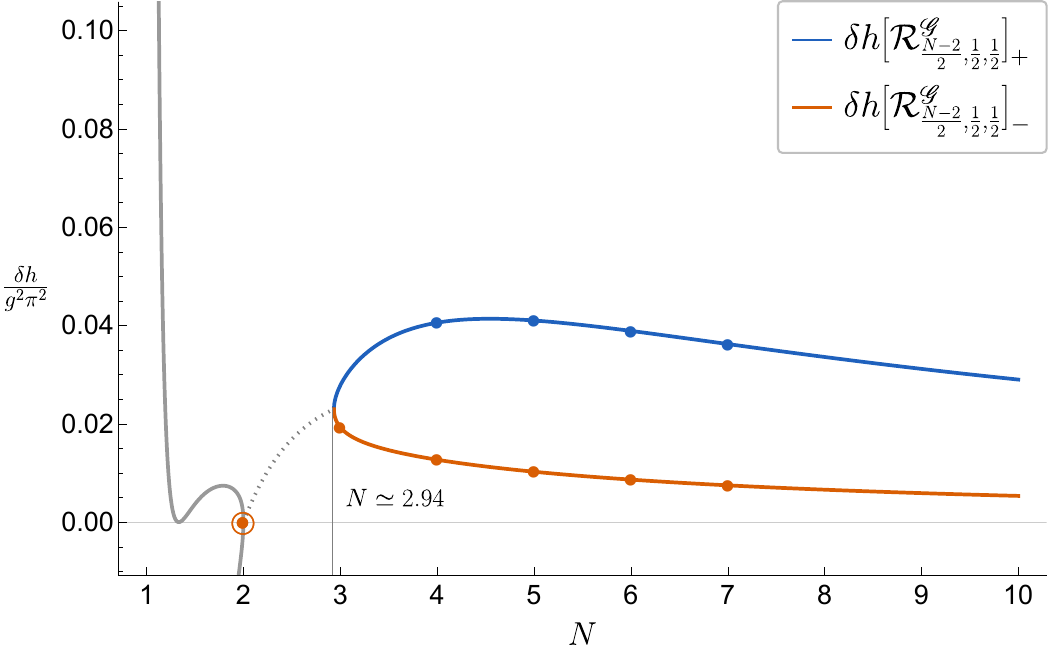}
    \caption{\sl A plot of the anomalous dimensions in \eqref{eq:q3lift} with dots at the integer values of $N$ for which we performed explicit calculations. For $N\geq4$ these correspond to the physical eigenstates $\ket{\psi_{\pm}}_N$. At $N=3$ there is only one non-vanishing state ($\ket{\psi_-}$) despite there being two real eigenvalues of the lifting matrix. The eigenvalues become complex conjugate for $2<N\lesssim 2.94$, for which we show the real part with a dotted line, and equal to zero at $N=2$. While the functions \eqref{eq:q3lift} are also real for $N<2$, they do not represent physical states so we grey out this part.}
    \label{fig:genN_h=2_dh2}
\end{figure}

\subsubsection*{The $(j_2,\jt_2)=(2,0)$ sub-sector}
\label{sssec:j2=2_jt2=0}

We now turn to the third and final $N=2$ unlifted multiplet at $h=2$, $j=0$, found\footnote{This state was also identified as fortuitous in \cite{Chang:2025wgo}.} in \cite{Hughes:2026par} not to be part of the graviton plus singleton Hilbert space $\Hh^{\rm gg}_{N=2}$. The explicit form of the primary of this $N=2$ multiplet is given in \eqref{eq:N=2_h=2_UL_1}; consisting of a single strand of length~2 and only fractionally excited modes, this state has a natural embedding into the general~$N$ theory by the simple addition of empty vacuum strands. Such a multiplet with the matching charges $(h,j,j_1,j_2,\jt_2)=(2,0,\frac32,2,0)$ can be uniquely found in the $\lam=\YTnormalsize\YD{5}{N-1}$ sector with primary state
\begin{align}
    \YTscriptsize
    \vspace{1pt}
    &\ddket{N-1}{5}{1}[(0,0)]{5}_{2,0;N}^{(\frac32,2)} = \frac1{2\sqrt{3}}\frac{1}{3!4!} \notag\\
    &\qquad \times \sum_{\substack{g\in S_3\\h\in S_4}} \alpha^{\Ad_{h(1)} A_{g(1)}[1]}_{-\frac12} \alpha^{\Ad_{h(2)} A_{g(2)}[1]}_{-\frac12} \alpha^{\Ad_{h(3)} A_{g(3)}[1]}_{-\frac12} \psi^{-\Ad_{h(4)}[1]}_{0} \ket*{-\mid}_2^{[1]} \bigotimes_{I=2}^{N-2}\ket*{-\mid}_1^{[I]} \ .\label{eq:Fort1_genN_h=2_state_1}
\end{align}
At $N=3$ this state's $\scrA$-multiplet is found to form a lifted small $\scrG$-multiplet of the type $\cR^{\scrG}_{0,\frac32,0}$ with an anomalous dimension of $\delta h = g^2\pi^2\frac{1}{9}$ and therefore the $N=2$ unlifted state \eqref{eq:N=2_h=2_UL_1} is considered to be fortuitous. The superpartners of \eqref{eq:Fort1_genN_h=2_state_1} at $N=3$ are in the $\lam=\YTnormalsize\ydiagram{1}$ sector with $(j_1,j_2)=(1,2)$ and $(2,2)$ (in the sense of \eqref{eq:garnet_alt_2}). The explicit form of the primaries $\YTscriptsize\ddket{}{1}{1}[(0,0)]{1}_{2,0;3}^{(1,2)}$ and $\ddket{}{1}{1}[(0,0)]{1}_{2,0;3}^{(2,2)}$ for these superpartner multiplets can be found in \eqref{eq:Fort1_genN_h=2_state_2} and \eqref{eq:Fort1_genN_h=2_state_3} respectively, setting $N=3$.

At $N=4$ the state \eqref{eq:Fort1_genN_h=2_state_1} is part of a $\cR^{\scrA}_{1,0}=\nddiag{3,1}$ multiplet which provides the upper diamond diagram in a $\cR^{\scrG}_{\frac12,\frac32,0}$ multiplet (in the sense of \eqref{eq:garnet_alt_1}). The $\lam$-sectors which contribute multiplets relevant to this $\scrG$-multiplet and the associated characters are as follows:
\begin{equation} \label{eq:N=4_h=2_ydiagrams}
    \YTnormalsize
    \renewcommand{\arraystretch}{1.8}
    \begin{array}{c@{\qquad}c@{\qquad}l}
        \lam & \scrA\text{-irrep} & \text{Relevant contributions to } S_{\lam,N=4} \\
        \hline
        \ydiagram{3}   & \vtikz[scale=0.3]{\ddiag{3,1}} & -\chi_{\frac32}\,\chid_{2}\, \Phibf^{(\ell)}_{2,0} \\
        \ydiagram{2}   & \vtikz[scale=0.3]{\ddiag{2,1}} & (2\chi_{1}+\chi_{2})\,\chid_{2}\, \Phibf^{(\ell)}_{2,0} \\
        \ydiagram{1}   & \vtikz[scale=0.3]{\ddiag{1,1}} & -2\chi_{\frac32}\,\chid_{2}\, \Phibf^{(\ell)}_{2,0} \\
        \ydiagram{2,1} & \vtikz[scale=0.3]{\ddiag{1,1}} & -\chi_{\frac32}\,\chid_{2}\, \Phibf^{(\ell)}_{2,0}
    \end{array}
\end{equation}
The middle $\scrA$-multiplet of this $\scrG$-multiplet is provided solely by the embedding of \eqref{eq:Fort1_genN_h=2_state_1}'s $N=3$ superpartners (by the addition of a vacuum strand) $\YTscriptsize\ddket{}{2}{1}[(0,0)]{2}_{2,0;4}^{(1,2)}$ and $\ddket{}{2}{1}[(0,0)]{2}_{2,0;4}^{(2,2)}$. While for $N\geq4$ there is another primary with $(j_1,j_2)=(1,2)$ degenerate with $\ddket{}{2}{1}[(0,0)]{2}_{2,0;N}^{(1,2)}$, as seen from the character expansion of $S_{\YTscriptsize\ydiagram{2},4}^{}$ in \eqref{eq:N=4_h=2_ydiagrams}, it is not involved in the lifting of the state \eqref{eq:Fort1_genN_h=2_state_1}. In fact, this additional state (and its appropriate embedding) is lifted for all $N\geq4$ as part of a $\scrG$-multiplet of the type $\cR^{\scrG}_{\frac{N-3}{2},\frac12,0}$, as described in \eqref{eq:Fort1_genN_h=2_G2}.

The existence of three suitable $\cR^{\scrA}_{0,0}=\nddiag{1,1}$ multiplets at $N=4$ from the $\lam=\YTnormalsize\ydiagram{1}$ and $\ydiagram{2,1}$ sectors, denoted by (explicit general-$N$ expressions can be found in \eqref{eq:Fort1_genN_h=2_state_5}--\eqref{eq:Fort1_genN_h=2_state_7})
\begin{equation}
\YTscriptsize
    \ddket{}{1}{1}[]{1}_{2,0;4}^{(\frac32,2)} \quad,\quad \ddket{}{1}{1}[][1]{1}_{2,0;4}^{(\frac32,2)} \quad,\quad \ddket{}{1}{1}[]{2,1}_{2,0;4}^{(\frac32,2)} \ ,
\end{equation}
means that one linear combination provides the lower $\scrA$-multiplet of the $\scrG$-multiplet of $\YTscriptsize\ddket{}{3}{1}[]{3}_{2,0;4}^{(\frac32,2)}$, while the remaining two we find to be unlifted. This structure of lifting for the state \eqref{eq:Fort1_genN_h=2_state_1} at $N=4$ is now the generic one. Specifically, \eqref{eq:Fort1_genN_h=2_state_1} lifts for general $N$ as the upper diamond diagram of a $\cR^{\scrG}_{\frac{N-3}{2},\frac32,0}$, with the middle and lower diamond diagrams being from the simple embeddings of the states involved at $N=4$ (no new relevant multiplets appear at larger $N$). This is depicted as\footnote{The anomalous dimension of this multiplet was checked up to $N=8$ and the linear combination forming the lower diamond diagram was checked up to $N=7$. Given knowledge of the states involved, the $N$ dependence of the anomalous dimension can also be found from combinatoric considerations of the strand structures. The entire free-theory BPS spectrum at $h=2$ is fixed, at the level of representations, for $N\geq9$ (see Section~\ref{ssec:stabilization}) and so lifting calculations up to this value of $N$ are sufficient.}
\begin{equation} \label{eq:Fort1_genN_h=2_G1}
\YTscriptsize
    \begin{array}{c}
        \cR^{\scrG}_{\frac{N-3}{2},\frac32,0} \\[4ex]
        \delta h_1 = g^2\pi^2 \frac{2(N-2)}{3N(N-1)}
    \end{array}
    \quad\garnetbrace{90pt}
    \begin{array}{c}
        \ddket{N-1}{5}{1}[]{5}_{2,0;N}^{(\frac32,2)} \\[4ex]
        \ddket{N-2}{4}{1}[]{4}_{2,0;N}^{(1,2)} \ ,\qquad \ddket{N-2}{4}{1}[]{4}_{2,0;N}^{(2,2)} \\[4ex]
        \frac{\sqrt{2}}{3}\ddket{N-3}{3}{1}[]{3}_{2,0;N}^{(\frac32,2)} - \frac{\sqrt{6}}{3} \ddket{N-3}{3}{1}[][1]{3}_{2,0;N}^{(\frac32,2)} + \frac13 \ddket{N-3}{3}{1}[]{4,1}_{2,0;N}^{(\frac32,2)}
    \end{array} \ .
\end{equation}
We now point out some noteworthy features of this $\scrG$-multiplet. Firstly, this $\cR^{\scrG}_{\frac{N-3}{2},\frac32,0}$ multiplet is generically of the form depicted in \eqref{eq:garnet_alt_1}, i.e.~containing three $\scrA$-multiplets, where decreasing $N$ by one has the effect of removing a diamond from each diamond diagram. At $N=3$ the lower diamond diagram is lost and $\cR^{\scrG}_{\frac{N-3}{2},\frac32,0}$ becomes a small multiplet containing only two $\scrA$-multiplets, as depicted in \eqref{eq:garnet_alt_2}. At $N=2$ only the diamond diagram corresponding to the multiplet of the state \eqref{eq:Fort1_genN_h=2_state_1} remains and since this is an isolated $\scrA$-multiplet it is unlifted. The fact that $N=2$ is special for this fortuitous $\scrG$-multiplet can also be seen from the factor of $N-2$ in the anomalous dimension.
Secondly, the linear combination of $\cR^{\scrA}_{\frac{N-4}{2},0}$ multiplets providing the lower diamond diagram of the $\scrG$-multiplet \eqref{eq:Fort1_genN_h=2_G1} turns out to involve coefficients that do not depend on $N$. In the monotone examples of Section~\ref{ssec:largeN_h=1_j=0} the states involving linear combinations of $\lam$-sectors have $N$-dependent coefficients, leading to a lot of the non-trivial behaviour of those states.

The two linear combinations of $\cR^{\scrA}_{\frac{N-4}{2},0}$ multiplets orthogonal to the $\scrG$-multiplet \eqref{eq:Fort1_genN_h=2_G1} for general $N$ are
\begin{equation} \label{eq:Fort1_genN_h=2_orth1,2}
    \begin{aligned}
\YTscriptsize
    \bigl|{\overbrace{\vtikz[scale=0.3]{\ddiag{3,1}}}^{N-3}}_{\scrG_2} \bigr>_{2,0;N}^{(\frac32,2)} &= \frac{\sqrt{3}}{2}\ddket{N-3}{3}{1}[]{3}_{2,0;N}^{(\frac32,2)} + \frac12 \ddket{N-3}{3}{1}[][1]{3}_{2,0;N}^{(\frac32,2)} \ ,\\[2ex]
    \bigl|{\overbrace{\vtikz[scale=0.3]{\ddiag{3,1}}}^{N-3}}_{\scrG_3} \bigr>_{2,0;N}^{(\frac32,2)} &= \frac16 \ddket{N-3}{3}{1}[]{3}_{2,0;N}^{(\frac32,2)} - \frac{\sqrt{3}}{6} \ddket{N-3}{3}{1}[][1]{3}_{2,0;N}^{(\frac32,2)} + \frac{2\sqrt{2}}{3} \ddket{N-3}{3}{1}[]{4,1}_{2,0;N}^{(\frac32,2)} \ ,
\end{aligned}
\end{equation}
again with coefficients not depending on $N$. While at $N=4$ the states \eqref{eq:Fort1_genN_h=2_orth1,2} have no available superpartners, and are therefore unlifted, for general $N\geq5$ there are many $\lam$-sectors which can contribute relevant multiplets (we list the multiplet content of all $\lam$-sectors relevant to this section's examples in Table~\ref{tab:Fort1_genN_diagrams}). We find that the states in \eqref{eq:Fort1_genN_h=2_orth1,2} provide the upper diamond diagrams for two lifted $\scrG$-multiplets (and are therefore fortuitous) whose forms are
\begin{equation} \label{eq:Fort1_genN_h=2_G3}
    \YTscriptsize
    \raisebox{-5pt}{$
    \begin{array}{c}
        \cR^{\scrG}_{\frac{N-5}{2},\frac32,0} \\[4ex]
        \delta h_2 = g^2\pi^2 \frac{3(N-4)}{5N(N-1)}
    \end{array}
    \quad\garnetbrace{95pt}
    $}
    \begin{array}{c}
        \bigl|{\overbrace{\vtikz[scale=0.3]{\ddiag{3,1}}}^{N-3}}_{\scrG_2} \bigr>_{2,0;N}^{(\frac32,2)} \\[4ex]
        \ddket{N-4}{4}{1}[]{4}_{2,0;N}^{(1,2)} \ ,\qquad \ddket{N-4}{4}{1}[]{4}_{2,0;N}^{(2,2)} \\[4ex]
        \frac{2\sqrt{6}}{5} \ddket{N-5}{3}{1}[]{3}_{2,0;N}^{(\frac32,2)} + \frac15 \ddket{N-5}{3}{1}[]{4,1}_{2,0;N}^{(\frac32,2)}
    \end{array} \ ,
\end{equation}
and\\
\begin{equation} \label{eq:Fort1_genN_h=2_G4}
    \YTscriptsize
    \raisebox{-5pt}{$
    \begin{array}{c}
        \cR^{\scrG}_{\frac{N-5}{2},\frac32,0} \\[4ex]
        \delta h_3 = g^2\pi^2 \frac{N-4}{3N(N-1)}
    \end{array}
    \quad\garnetbrace{90pt}
    $}
    \begin{array}{c}
        \bigl|{\overbrace{\vtikz[scale=0.3]{\ddiag{3,1}}}^{N-3}}_{\scrG_3} \bigr>_{2,0;N}^{(\frac32,2)} \\[4ex]
        \ddket{N-4}{4}{1}[]{5,1}_{2,0;N}^{(1,2)} \ ,\qquad \ddket{N-4}{4}{1}[]{5,1}_{2,0;N}^{(2,2)} \\[4ex]
        \ddket{N-5}{3}{1}[][1]{4,1}_{2,0;N}^{(\frac32,2)}
    \end{array} \ ,
\end{equation}
with explicit states given in \eqref{eq:Fort1_genN_h=2_states}. In this charge sector there are three $\cR^{\scrA}_{\frac{N-6}{2},0}$ multiplets (see Table~\ref{tab:Fort1_genN_diagrams}), two linear combinations of which provide the lower diamond diagrams of the $\scrG$-multiplets \eqref{eq:Fort1_genN_h=2_G3} and \eqref{eq:Fort1_genN_h=2_G4}, while a third orthogonal combination
is unlifted at $N=6$ but then is the upper member of the following lifted $\scrG$-multiplet for $N\geq7$ (and so is fortuitous)\\
\begin{equation} \label{eq:Fort1_genN_h=2_G5}
    \YTscriptsize
    \begin{array}{c}
        \cR^{\scrG}_{\frac{N-7}{2},\frac32,0} \\[4ex]
        \delta h_4 = g^2\pi^2 \frac{2(N-6)}{5N(N-1)}
    \end{array}
    \quad\garnetbrace{90pt}
    \begin{array}{c}
        \frac15 \ddket{N-5}{3}{1}[]{3}_{2,0;N}^{(\frac32,2)} -\frac{2\sqrt{6}}{5} \ddket{N-5}{3}{1}[]{4,1}_{2,0;N}^{(\frac32,2)} \\[4ex]
        \ddket{N-6}{2}{1}[]{3,1}_{2,0;N}^{(1,2)} \ ,\ \ \ddket{N-6}{2}{1}[]{3,1}_{2,0;N}^{(2,2)} \\[4ex]
        \ddket{N-7}{1}{1}[]{2,1}_{2,0;N}^{(\frac32,2)}
    \end{array} \ .
\end{equation}
As seen from Table~\ref{tab:Fort1_genN_diagrams}, in this charge sector there is a unique multiplet of the type $\cR^{\scrA}_{\frac{N-8}{2},0}$ which is the lower member of \eqref{eq:Fort1_genN_h=2_G5} and so there is no further continuation of this chain of $\scrG$-multiplets containing fortuitous upper members.

\begin{figure}[tbh]
    \centering
    \includegraphics[width=0.8\textwidth]{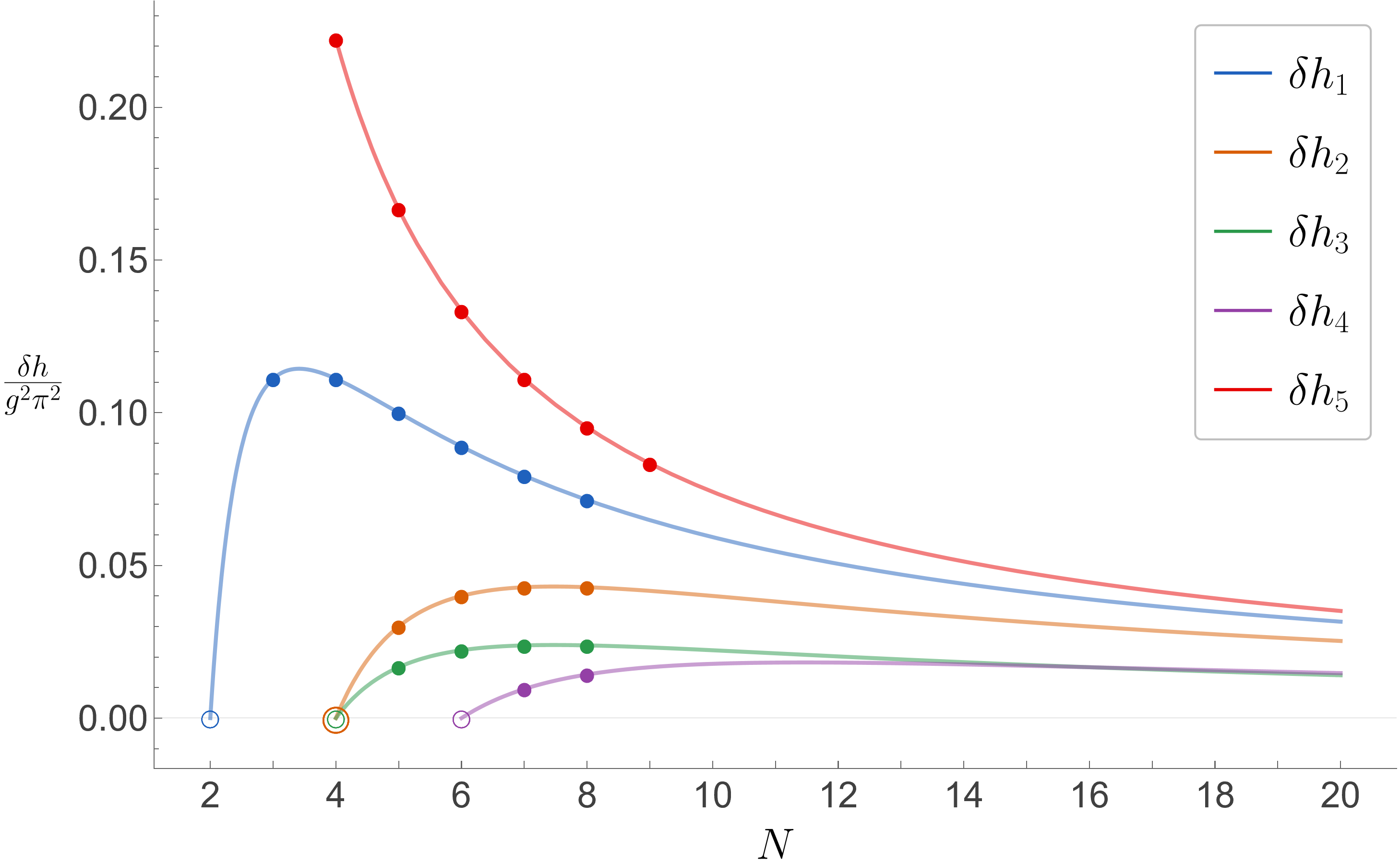}
    \caption{\sl The anomalous dimensions of the four $\scrG$-multiplets \eqref{eq:Fort1_genN_h=2_G1}, \eqref{eq:Fort1_genN_h=2_G3}, \eqref{eq:Fort1_genN_h=2_G4}, \eqref{eq:Fort1_genN_h=2_G5} which contain fortuitous states, as well as the always-lifted $\scrG$-multiplet \eqref{eq:Fort1_genN_h=2_G2}. Data points which have been explicitly computed are denoted by a dot and values of $N$ for which the associated state is unlifted instead have a ring. Note that the green and purple curves cross at $N=16$.}
    \label{fig:genN_h=2_Fort}
\end{figure}

In Table~\ref{tab:Fort1_genN_diagrams} there are a number of additional $\scrA$-multiplets (as shown in \eqref{eq:Fort1_genN_extra}) which were not involved in the $\scrG$-multiplets above. These turn out to all lift at the first value of $N$ for which they exist, forming $\scrG$-multiplets with other states not in the charge sectors displayed in Table~\ref{tab:Fort1_genN_diagrams}. Notably, these additional $\scrG$-multiplets do not give rise to any fortuitous states. In \eqref{eq:Fort1_genN_h=2_G2} we detail one of these additional `always-lifted' multiplets for general $N$ and plot its anomalous dimension as a function of $N$, along with those of the above four $\scrG$-multiplets, in Figure~\ref{fig:genN_h=2_Fort}.

\section{Discussion}
\label{sec:conc}

In this paper we have explored monotonicity and fortuity~\cite{Chang:2024zqi} in the D1-D5 CFT for $T^4$ at the level of explicit states for conformal weights $h=1,\frac32,2$. In particular, in the Schur-Weyl formalism~\cite{Hughes:2026qqn} of the free orbifold theory $\Sym^N(T^4)$ in which states are grouped into sectors labelled by Young diagrams $\lam$, there is a natural notion of embedding states from $N$ to $N'>N$ in terms of increasing the number of boxes in $\lam$. Coupled with an observed stabilisation of the free-theory BPS spectrum for large enough\footnote{By `large enough' here we mean $N\gtrsim 4h$ for fixed dimension $h$. This is purely an observation from the character decompositions of the indices at this stage, though some kind of stabilisation is expected in order to reproduce the large-$N$ supergraviton spectrum.} $N$, this embedding allows us to track lifted states which group into multiplets of the $\scrG$-algebra across theories with different values of $N$.

We find three sources of unlifted states: pure supergraviton-gas states which form isolated $\scrA$-multiplets at every $N$ and are therefore trivially unlifted at every $N$; mixtures of $\lam$-sectors orthogonal to those in lifted $\scrG$-multiplets which at large $N$ are multi-supergraviton states, but at finite $N$ are linear combinations involving stringy states; and lastly states which are part of lifted $\scrG$-multiplets for generic $N$, but become an isolated $\scrA$-multiplet, and therefore unlifted, at one particular value of $N$. We have given explicit examples and demonstrated the underlying mechanisms of all three types of unlifted states, with the first two types being considered monotone, while the third is considered fortuitous.

From the initial discussion of fortuity in the D1-D5 CFT~\cite{Chang:2025rqy} it was expected that monotone states would be sequences of multi-supergraviton states defined by a simple projection (the stringy exclusion principle) of the infinite-$N$ spectrum. The authors of~\cite{Giusto:2026rpl}, however, found an example monotone sequence in the D1-D5 CFT for $K3$ which involves non-trivial mixtures with stringy states and requires a non-trivial projection map. We have shown that this non-trivial type of monotone sequence is generic in the $T^4$ theory and in fact is a source of mismatch between the CFT and naive supergraviton indices for special low values of $N$ for which the graviton gas component can be missing.

While a modified projection map can be defined for our examples which restores commutativity with the first-order deformed supercharge, it does not map cleanly between the cohomology classes of one particular monotone sequence (which was the case in \cite{Giusto:2026rpl}), instead mapping between the spaces of monotone cohomologies at different values of $N$. This is caused by singleton contributions~\cite{Hughes:2025tdy} in our case, which were not present at the level considered by~\cite{Giusto:2026rpl}. It is therefore currently not clear whether this is a complication of the $T^4$ theory or something more general.

In studies of fortuity in $4d$ $\cN=4$ SYM it has been found that some states that are unlifted by the classical deformed supercharge can become lifted at the quantum level~\cite{Chang:2025mqp,Choi:2025bhi,Li:2026eub,Kim:2026rnx}, in particular leading to an overestimation of the number of fortuitous cohomologies from the classical level. While it is not known whether something similar occurs in the D1-D5 CFT, we point out that the first-order deformed supercharge here~\eqref{eq:GN_def} already shares a number of properties with the \emph{quantum} deformed supercharge of $\cN=4$ SYM. Namely, it does not satisfy a Leibniz rule over the strand/trace structure and it breaks commutativity with the stringy exclusion principle projection map. We also note that in the D1-D5 CFT it appears that fortuitous states start existing at conformal dimensions $\Delta\sim c$, rather than $\Delta\sim c^{1/2}$ as is the case in $\cN=4$ SYM, and so it is possible that the connection to black holes is easier to make in this setting.

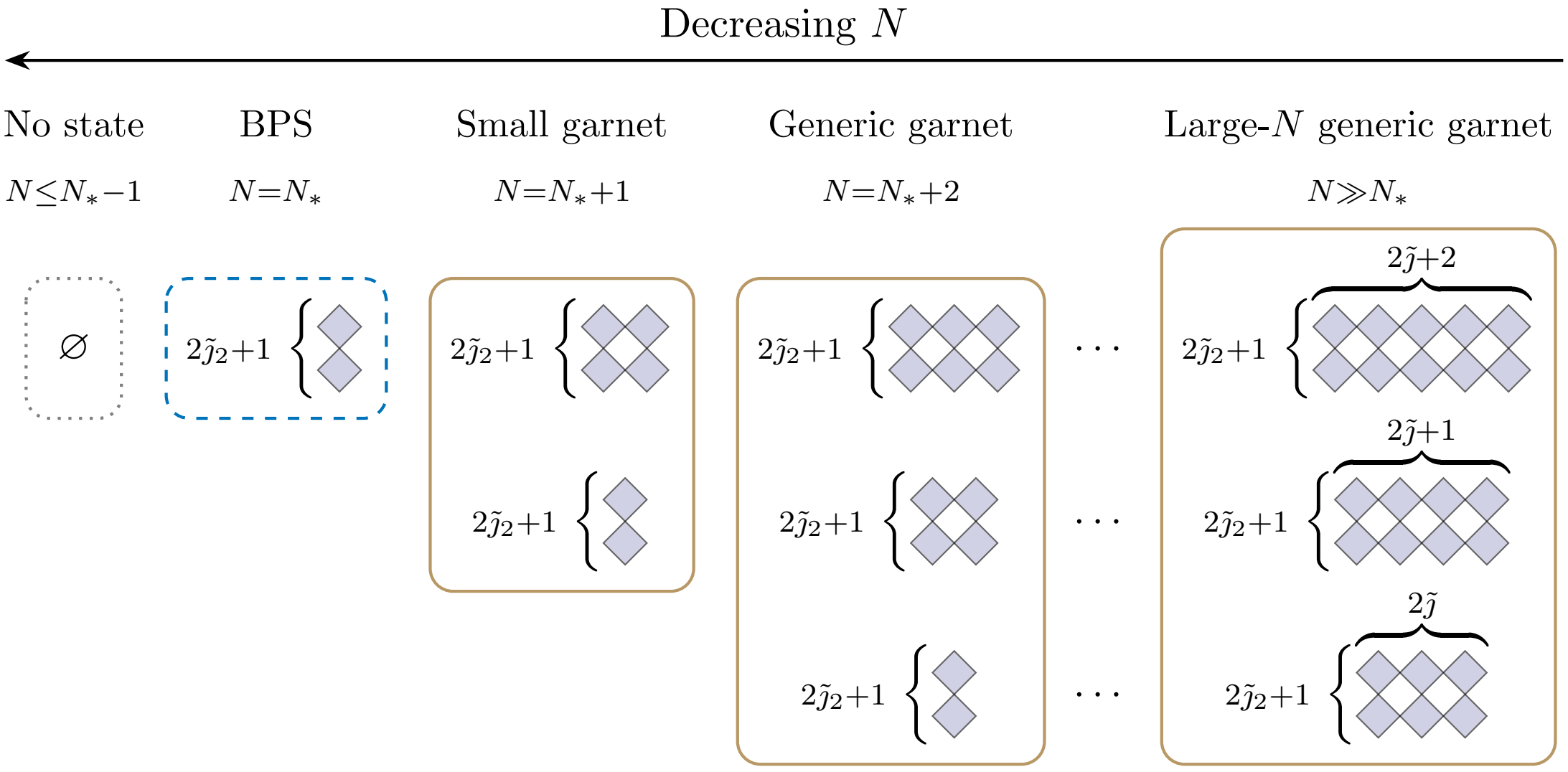
\begin{figure}[tbh]
    \begin{tikzpicture}
        \draw[{Stealth}-,thick] (0,0) -- (0.95\linewidth,0)
            node[midway,above] {Decreasing $N$};
    \end{tikzpicture}\\[6pt]
    $\begin{NiceArray}{c@{\quad}c@{\qquad}c@{\qquad}c@{\quad}c@{\quad}c}
        \text{\small No state}
        & \text{\small BPS}
        & \text{\small Small garnet}
        & \text{\small Generic garnet}
        &
        & \text{\small Large-$N$ generic garnet}\\[2pt]
        {\scriptstyle N\le N_*-1}
        & {\scriptstyle N=N_*}
        & {\scriptstyle N=N_*+1}
        & {\scriptstyle N=N_*+2}
        &
        & {\scriptstyle N\gg N_*}\\[21pt]
        %
        %
        \vphantom{{\scriptstyle 2\jt_2+1}\,
        \left\{
            \vtikz[scale=0.4]{\ddiag{1,2}}
        \right.}
        \;\varnothing\;
        &
        {\scriptstyle 2\jt_2+1}\,
        \left\{
            \vtikz[scale=0.4]{\ddiag{1,2}}
        \right.
        &
        {\scriptstyle 2\jt_2+1}\,
        \left\{
            \vtikz[scale=0.4]{\ddiag{2,2}}
        \right.
        &
        {\scriptstyle 2\jt_2+1}\,
        \left\{
            \vtikz[scale=0.4]{\ddiag{3,2}}
        \right.
        &
        \,\cdots
        &
        {\scriptstyle 2\jt_2+1}\,
        \left\{
            \vphantom{\vtikz[scale=0.4]{\ddiag{5,2}}}
            \smash[t]{
                \overbrace{
                    \vtikz[scale=0.4]{\ddiag{5,2}}
                }^{\scriptstyle 2\jt+2}
            }
        \right.\\[25pt]
        %
        %
        & &
        {\scriptstyle 2\jt_2+1}\,
        \left\{
            \vtikz[scale=0.4]{\ddiag{1,2}}
        \right.
        &
        {\scriptstyle 2\jt_2+1}\,
        \left\{
            \vtikz[scale=0.4]{\ddiag{2,2}}
        \right.
        &
        \,\cdots
        &
        {\scriptstyle 2\jt_2+1}\,
        \left\{
            \vphantom{\vtikz[scale=0.4]{\ddiag{4,2}}}
            \smash[t]{
                \overbrace{
                    \vtikz[scale=0.4]{\ddiag{4,2}}
                }^{\scriptstyle 2\jt+1}
            }
        \right.\\[25pt]
        %
        %
        & & &
        {\scriptstyle 2\jt_2+1}\,
        \left\{
            \vtikz[scale=0.4]{\ddiag{1,2}}
        \right.
        &
        \,\cdots
        &
        {\scriptstyle 2\jt_2+1}\,
        \left\{
            \vphantom{\vtikz[scale=0.4]{\ddiag{3,2}}}
            \smash[t]{
                \overbrace{
                    \vtikz[scale=0.4]{\ddiag{3,2}}
                }^{\scriptstyle 2\jt}
            }
        \right.
    \CodeAfter
        \tikz{
            \garnetbox[dotted, draw=gray]{3-1}{3-1}
            \garnetbox[dashed, draw=dfill1]{3-2}{3-2}
            \garnetbox{3-3}{4-3}
            \garnetbox{3-4}{5-4}
            \garnetbox{3-6}{5-6}[13pt]
        }
    \end{NiceArray}$
    \caption{\sl The fortuity mechanism. Diamond diagrams grouped in a box form a lifted garnet diagram. As $N$ decreases each diamond diagram loses a column of diamonds, until two diamond diagrams form a small garnet, and finally at $N=N_*$ a single isolated diamond diagram remains, which is BPS.}
    \label{fig:garnet_decrease}
\end{figure}

Lastly, we comment on the fact that in this paper all of the fortuitous states emerge from the same mechanism at the level of $\scrG$-algebra multiplets which we depict in Figure~\ref{fig:garnet_decrease}. Each time $N$ decreases, the number of columns of all diamond diagrams in the lifted garnet diagram decreases by one until only a single isolated diamond diagram is left and therefore the associated states become unlifted at some $N=N_*$. At the step before, for $N=N_*+1$, the lifted garnet diagram is a small diagram (containing only two diamond diagrams). From this mechanism fortuitous states are guaranteed to satisfy R-charge concentration, which in this language requires BPS states to be part of diamond diagrams of width 1. It is possible that there are also other mechanisms which yield fortuitous states; however, those that we have encountered here are of the above type and therefore satisfy R-charge concentration. More generally, more work is needed in order to understand the precise connection between fortuitous states and black hole microstates, as well as to exploring possible extensions to the non-BPS spectrum and connections to the language of invariants in matrix models~\cite{deMelloKoch:2026utx,deMelloKoch:2026plq}.

\acknowledgments

We would like to thank Kohei Jin for collaboration in the early stages of this project. We would like to thank Rodolfo Russo and Haoyu Zhang for fruitful discussions, and the organizers of the Entanglement, Large N and Black Hole 2026 workshop at KIAS, where some of this work was presented, for a stimulating environment.
This work was supported in part by MEXT KAKENHI Grant Numbers 21H05184, 24K00626, and 26KF0240.
MRRH is supported by a JSPS Postdoctoral Fellowship for Research in Japan.
The work of LM was supported in part by JST SPRING, Grant Number JPMJSP2125 through the ``THERS Make New Standards Program for the Next Generation Researchers.''

\noindent\textit{Statement on the use of AI}\@. 
The ideas, arguments and writing of this paper are due to the authors. ChatGPT for Academic Researchers was used as a writing aid. Claude Opus 5.5 was used to improve our code and assist with aspects of the analysis. The authors take full responsibility for all results in this paper.

\appendix

\section{Conventions}
\label{app:A}

\subsection{CFT}
\label{app:alg}

Our conventions for the contracted large $d=2$, $\mathcal{N}=4$ superconformal algebra of central charge $c$ are given by
\begin{subequations} \label{eq.commutators}
    \begin{align}
        \big[L_m,L_n\big] &= (m-n)L_{m+n} + \frac{c}{12}m(m^2-1)\delta_{m+n,0} \ , \label{eq.[L,L]}\\
        \big[J^a_{m},J^b_{n}\big] &= \frac{c}{12}m\,\delta^{ab}\delta_{m+n,0} +  i\epsilon^{ab}_{\ \ c}\,J^c_{m+n} \ ,\label{eq.[J,J]}\\
        \big\{ G^{\alpha A}_{r} , G^{\beta B}_{s} \big\} &= \epsilon^{AB} \bigg[\epsilon^{\alpha\beta}\frac{c}{6}\Big(\frac14-r^2\Big)\delta_{r+s,0} + \big(\sigma^{a}\big)^{\alpha}{}_{\gamma}\:\epsilon^{\beta\gamma}(r-s)J^a_{r+s} - \epsilon^{\alpha\beta}L_{r+s} \bigg] \ ,\label{eq.[G,G]}\\
        \big[J^a_{m},G^{\alpha A}_{r}\big] &= \frac12 \big(\sigma^{a}\big)^{\!\alpha}{}_{\beta}\, G^{\beta A}_{m+r} \ ,\label{eq.[J,G]}\\
        \big[L_{m},G^{\alpha A}_{r}\big] &= \Big(\frac{m}{2}  -r\Big)G^{\alpha A}_{m+r} \ ,\label{eq.[L,G]}\\
        \big[L_{m},J^a_n\big] &= -nJ^a_{m+n} \ , \label{eq.[L,J]}\\
        \big[ \alpha^{\dot{A}A}_{n} ,  \alpha^{\dot{B}B}_{m}\big] &= n \frac{c}{6} \ep^{AB}\ep^{\dot{A}\dot{B}} \delta_{n+m,0} \ , \label{eq.[al,al]}\\
        \big\{ \psi^{\alpha \dot{A}}_{r}, \psi^{\beta \dot{B}}_{s}\big\} &= -\frac{c}{6}\ep^{\alpha\beta}\ep^{\dot{A}\dot{B}} \delta_{r+s,0} \ , \label{eq.[psi,psi]}\\
        \big[ L_n, \alpha^{\dot{A}A}_{m} \big] &= -m\, \alpha^{\dot{A}A}_{n+m} \ ,\label{eq.[L,al]} \\
        \big[ L_n, \psi^{\alpha\dot{A}}_{r} \big] &= -\big(\tfrac{n}{2} + r\big) \psi^{\alpha\dot{A}}_{n+r} \ , \label{eq.[L,psi]}\\
        \big[ J^a_n, \alpha^{\dot{A}A}_{m} \big] &= 0 \ , \label{eq.[J,al]}\\
        \big[ J^a_n, \psi^{\alpha\dot{A}}_{r} \big] &= \tfrac12 \big(\sigma^{a}\big)^{\alpha}{}_{\beta}\, \psi^{\beta\dot{A}}_{n+r} \ , \label{eq.[J,psi]}\\
        \big[G^{\alpha A}_{r} , \alpha^{\dot{B}B}_{m}\big] &= -m \ep^{AB}\psi^{\alpha\dot{B}}_{r+m} \ , \label{eq.[G,al]}\\
        \big\{G^{\alpha A}_{r} , \psi^{\beta\dot{A}}_{s} \big\} &= \ep^{\alpha\beta} \alpha^{\dot{A}A}_{r+s} \ .\label{eq.[G,psi]}
    \end{align}
\end{subequations}
We often use a different basis for the $SU(2)_L$ currents, where instead of the $J^a_n$ we have $J^{\pm,3}_n$ defined as
\begin{equation}
    J^{\pm}_n \equiv J^1_n \pm i J^2_n \ ,
\end{equation}
with non-zero commutation relations
\begin{subequations} \label{eq.commcurrentsJpm}
    \begin{align}
        \big[J^+_n, J^-_m \big] &= n\frac{c}{6}\delta_{n+m,0} + 2J^3_{n+m} \ , \label{eq.[Jp,Jm]}\\
        \big[J^3_n,J^{\pm}_m\big] &= \pm J^{\pm}_{n+m} \ , \label{eq.[J3,Jpm]}\\
        \big[L_n,J^{\pm}_m\big] &= -m J^{\pm}_{n+m} \ , \label{eq.[L,Jpm]}\\
        \big[J^{\pm}_{n}, G^{\mp A}_{r}] &= G^{\pm A}_{n+r} \ , \label{eq.[Jpm,G]}\\
        \big[J^{\pm}_{n}, \psi^{\mp \Ad}_{r}] &= \psi^{\pm \Ad}_{n+r} \ .\label{eq.[Jpm,psi]}
    \end{align}
\end{subequations}
Modes on the $i$th copy of the $T^4$ orbifold theory ($i=1,\dots,N$) are defined on the Euclidean cylinder $w=\tau + i\sigma$ as
\begin{equation} \label{eq.copy_mode_def}
    \cO_m^{[I]} \equiv \frac1{2\pi i} \int_{\sigma=0}^{2\pi } dw\ e^{mw}\, \cO^{[I]}(w) \ ,
\end{equation}
where $\cO_m^{[I]}$ represents one of the modes in the above contracted large algebra and $\cO^{[I]}(w)$ the associated current. The central charge appearing in the algebra for these individual copy modes is that of the seed theory, \textit{i.e.}\ $c=c_0=6$.

On the $I$th strand, containing $k_I$ copies twisted together, the modes in our conventions are similarly defined as 
\begin{equation} \label{eq.strand_mode_def}
    \cO_m^{[I]} \equiv \frac1{2\pi i} \int_{\sigma=0}^{2\pi k_I}\!dw\ e^{mw}\, \cO(w) \ ,
\end{equation}
which satisfy the algebra \eqref{eq.commutators} with central charge $c=6k_I$.

The symmetry mode algebra of $\mathrm{Sym}^N(T^4)$ is the diagonal contracted large $\mathcal{N}=4$ algebra, for which the modes are the `total' modes
\begin{equation} \label{eq.total_mode_def}
    \cO_m^{({\rm T})} \equiv \sum_{i=1}^{N} \cO_m^{[I]} = \sum_{I=1}^{n} \cO_m^{[I]} \ ,
\end{equation}
where $n$ is the number of strands in a particular sector of the theory, which satisfy $\sum_{I=1}^n k_I = N$. Total modes satisfy \eqref{eq.commutators} with a central charge of $c=6N$.

Our conventions for hermitian conjugation of modes are
\begin{subequations}
    \begin{align}
        (G^{\alpha A})^\dagger&=-\epsilon_{\alpha\beta}\epsilon_{AB}G^{\beta B} = -G_{\alpha A} \ ,\\
        (\psi^{\alpha \Ad})^\dagger&=-\epsilon_{\alpha\beta}\epsilon_{\Ad\Bd}\psi^{\beta\Bd} = -\psi_{\alpha \Ad}\ ,\\
        (\alpha^{\Ad A})^\dagger&=\epsilon_{\Ad\Bd}\epsilon_{AB}\alpha^{\Bd B} = \alpha_{\Ad A} \ .
    \end{align}
\end{subequations}

\subsection{$\scrA$ and $\scrG$ algebras}
\label{app:A_and_G-alg}

The $\scrA$ algebra \eqref{eq:A-alg_def} includes the $su(2)_R$ algebra
\begin{align}
    [\Jt^+_{-1},\Jt^-_1]=2\Jt^3_0-N,
    \qquad [\Jt^3_0,\Jt^\pm_{\mp 1}]=\pm \Jt^{\pm}_{\mp 1}
    \label{eq:su(2)R_alg}
\end{align}
where we are omitting the total (T) label.
Because of the shift on the right-hand side of the first equation, for a spin $\jt$ representation, the possible eigenvalues of $\Jt^3_0$ are $\mt={N\over 2}-\jt, {N\over 2}-\jt+1,\dots, {N\over 2}+\jt$.

Define the contribution from the total (diagonal) $\psit$ modes as
\begin{align}
\Jt^a_{(\psit)}  =-{1\over 4N}(\sigma^a)_{\alphad}{}^{\betad}\psit^{\alphad \Ad}\psit_{\alphad \Ad} \ .
\end{align}
Here, we are omitting the level for $\psit^{\dot\pm \Ad}_{\mp \half}$, because it is known from the $su(2)_R$ charge. Explicitly displaying the level, we have, for example,
\begin{align}
    \left(\Jt^+_{(\psit)}\right)_{-1}=-{1\over 2N}\psit^{\dot{+}\Ad}_{-\half}\left(\psit^+{}_{\Ad}\right)_{-\half}.
\end{align}
Subtracting from $\Jt^a$ the contribution from $\psit$, define
\begin{align}
    \Jt'^a=\Jt^a-\Jt^a_{(\psit)}.
\end{align}
$\Jt'^a$ satisfy the $su(2)'_R$ algebra of the same form as \eqref{eq:su(2)R_alg} and commute with $\psit^{\alphad \Ad}$.

The $\scrA$-algebra also contains the $\widetilde{su}(2)$ subalgebra generated by $\Kt^a_2$.  By subtracting the contribution from the total $\psit$ as $\Kt'^a_2=\Kt^a_2-\Kt^a_{2(\psit)}$, we obtain $\widetilde{su}(2)'$ which commutes with $cl_4^{\psit}$, and find the direct-sum decomposition \eqref{eq:A-alg_2}.  For more detail, see \cite[\S4]{Hughes:2026qqn}.

\section{Details of states for $h=1$, $j=0$}
 \label{app:(h,j)=(1,0)}

In this appendix we provide the explicit forms of contracted large $\cN=4$ primary states at $(h,j)=(1,0)$ for general $N$ relevant to Section~\ref{sec:genN_h=1_j=0}.
All states are written as the tensor product of the left- and right-moving parts each labeled by the same Young diagram, but here we only focus on the left-moving part. Here we use bases that, in general, differ from the bases in Section~\ref{sec:genN_h=1_j=0}.

We first explain some general properties of the symmetric group, and then write down conventions and the explicit forms of the states.  For  more mathematical aspects of the representation theory of the symmetric group, see textbooks such as \cite{Fulton:1991}.

\subsection{Symmetric group and Young diagrams} \label{ssec:app:(h,j)=(1,0)_1}

Here we describe how to construct $S_n$ representations such as
\begin{equation}
    \begin{aligned}
        \lambda&=\YTnormalsize\YD{7}{n}\,,~ \YD{6,1}{n-1}\,,~\YD{5,2}{n-2}\,,~\YD{5,1,1}{n-2}
        \\
        &=\{n\},~\{n-1,1\},~\{n-2,2\},~\{n-2,1,1\} \ ,
    \end{aligned}
\end{equation}
from the \emph{natural permutation representation}.  The natural permutation representation $M$, which has ${\rm dim}(M)=n$, is spanned by 
$n$ basis vectors $\ket{I}$ with $I=1,2,\dots,n$, transforming under $g\in S_n$ as
\begin{align} \label{eq:appB_rep1}
    g \cdot \ket{I}=\ket{g (I)} \ .
\end{align}
The basis $\{\ket{I}\}$ is called the permutation basis. 

The natural permutation representation is reducible and can be decomposed into a direct sum of irreducible representations $M_\lambda$ as follows:
\begin{align} \label{eq:appB_rep2}
    M \cong M_{\{n\}} \oplus M_{\{n-1,1\}} \ .
\end{align}
The irreducible representations on the right-hand side can be constructed as 
\begin{subequations}
    \begin{align}
    M_{\{n\}} &\cong {\rm span} \bigg\{ \sum_{I=1}^n \ket{I}\bigg\} \ , \label{eq:appB_rep3} \\
    M_{\{n-1,1\}} &\cong {\rm span} \bigg\{ \sum_{I=1}^n z_I \ket{I} \  \Big| \  \sum_{I=1}^n z_I=0 \bigg\} \ ,\label{eq:appB_rep4}
\end{align}
\end{subequations}
where $z_I\in \bbC$. It is easy to see that these subspaces have dimensions
\begin{align}
   \dim M_{\{n\}}=1,\qquad \dim M_{\{n-1,1\}} =n-1,
   \label{eq:dim_Sn_reps-1}
\end{align}
consistent with the hook-length formula \cite{Fulton:1991}.  The representation $M_{\{n-1,1\}}$ is called the \emph{standard representation}.

Next, consider the tensor product of two natural permutation representations, $M^{\otimes 2}$, where $\text{dim}(M^{\otimes 2})=n^2$. The basis vectors $\ket{IJ}$ transform as
\begin{align} \label{eq:appB_rep5}
    g \cdot \ket{IJ} = \ket{g(I) g(J)} \ .
\end{align}
This vector space is also reducible and decomposed into irreducible representations $M_\lambda$ as follows:
\begin{gather} \label{eq:appB_rep6}
    M^{\otimes 2} \cong 2 M_{\{n\}} \oplus 3 M_{\{n-1,1\}} \oplus M_{\{n-2,2\}} \oplus M_{\{n-2,1,1\}} \ .
\end{gather}
(See exercise 4.51 of \cite{Fulton:1991}). Each irreducible representation is constructed as
\begin{subequations}\label{eq:V*V_irreps}
    \begin{align}
    2M_{\{n\}} &\cong {\rm span} \bigg\{ \sum_{I=1}^n\ket{II} \bigg\} \oplus {\rm span} \bigg\{ \sum_{I\ne J}^n\ket{IJ} \bigg\} \ , \label{eq:appB_rep11}\\
    3M_{\{n-1,1\}} &\cong {\rm span} \bigg\{ \sum_{I=1}^n z_{I} \ket{II}\bigg\} \oplus {\rm span} \bigg\{ \sum_{I\ne J}^n (z_I+z_J) \ket{IJ}  \bigg\} \oplus {\rm span} \bigg\{ \sum_{I\ne J}^n (z_I-z_J) \ket{IJ}\bigg\} \ , \label{eq:appB_rep12}\\
    M_{\{n-2,2\}} &\cong {\rm span} \bigg\{ \sum_{I,J=1}^n z_{IJ} \ket{IJ} \  \bigg| \  z_{IJ}=z_{JI} \ , \ z_{II}=0 \ , \ \sum_{J=1}^n z_{IJ}=0 \quad \forall I \bigg\} \ , \label{eq:appB_rep13}\\
    M_{\{n-2,1,1\}} &\cong {\rm span} \bigg\{ \sum_{I,J=1}^n y_{IJ} \ket{IJ} \  \bigg|  \ y_{IJ}=-y_{JI} \ , \  \sum_{J=1}^n y_{IJ}=0 \quad \forall I \bigg\}\ , \label{eq:appB_rep14}
\end{align}
\end{subequations}
where $z_I,z_{IJ},y_{IJ}\in\mathbb{C}$ and $\sum_{I=1}^n z_I=0$. 
The dimensions of these subspaces are
\begin{align}
   \dim M_{\{n-2,2\}}=\frac12 n(n-3),\qquad \dim M_{\{n-2,1,1\}} =\frac12 (n-1)(n-2).
   \label{eq:dim_Sn_reps-2}
\end{align}
Examples of choices for the parameters $z_I,z_{IJ},y_{IJ}$ that satisfy the constraints in \eqref{eq:V*V_irreps} are%
\begin{subequations}%
\begin{align}
z_I:\quad & z_i=1~~(i=1,2, \dots, n-1), ~~  z_{n}=-(n-1), \\
z_{IJ}:\quad & z_{ij}= 1,~~ z_{i,n-1} = z_{i,n} = -\frac{1}{2}(n-3)
~~ (i,j= 1,2, \dots, n-2),\notag\\
& z_{n-1,n} = \frac{1}{2} (n-2)(n-3),
        \\
y_{IJ}:\quad &
y_{ij}= 0 ,~~ y_{i,n-1} = -y_{i,n} = 1, ~~
            y_{n-1,n} = n-2 ~~(i,j= 1,2, \dots, n-2).
\end{align}
\end{subequations}

\subsection{Explicit general-$N$ left-moving primaries at $h=1, j=0$} \label{ssec:app:(h,j)=(1,0)_2}

Here we write down the explicit form of the left-moving primary states with $(h,j)=(1,0)$ in all $\lambda$-sectors in Table~\ref{tab:genN_list}.  The states are not normalized.  If there is more than one primary state or basis state in the same $\lambda$-sector, we use $'$ (primes) to distinguish them. We display the quantum numbers of the states as $\ket{\lambda}^{(j_1,j_2)}_{h,j}$.  We also indicate the type of the primaries by the colors: \textcolor{softblue}{pure graviton}, 
\textcolor{softgreen}{mixed graviton-singleton}, 
\textcolor{softred}{stringy}.  This type classification was obtained by the procedure laid out in \cite{Hughes:2026par}, applied to the current situation of $(h,j)=(1,0)$ and general $N$.  See section \ref{ssec:grav_mono}.

These states are written in terms of bases of states $\ket{\phi_i}_I^{\dots}$ or $\ket{\phi_i}_{IJ}^{\dots}$ with $I,J=1,\dots,n$ where $n$ is the number of boxes of  the Young diagram $\lambda$. For each $i$, the states $\ket{\phi_i}_I^{\dots}$ form a basis of the natural permutation representation $M$, and the states $\ket{\phi_i}_{IJ}^{\dots}$ form a basis of $M^{\otimes 2}$.
Then, from the discussion in section \ref{ssec:app:(h,j)=(1,0)_1}, it is guaranteed that the states $\ket{\lambda}_{h,j}^{(j_1,j_2)}$ below furnish the $S_n$ representation labeled by $\lambda$.

\YTcenter
\begin{subequations} \label{eq:appB_eqs}
\begin{align}
    \ydket[softgreen]{N}{7}^{(0,1)}_{1,0}
    &= \sum_{I=1}^N \ket{\phi_1}_I^a \ ,\notag \\
    \ket{\phi_1}_I^a  &= \sigma^a_{\!\dot{A} \dot{B}} 
    \bigg[ 2(N-1) \psi_{-\frac{1}{2}}^{-\dot{A}[I]} \psi_{-\frac{1}{2}}^{+\dot{B}[I]}
    + \epsilon_{\alpha \beta} \sum_{J(\ne I)}^N \psi_{-\frac{1}{2}}^{\alpha \dot{A}[I]} \psi_{-\frac{1}{2}}^{\beta \dot{B}[J]}\bigg]  \bigotimes^N_{K=1}\ket{-}^{[K]}_1 \ . \label{eq:appB_eq5} \\
    \ydket[softgreen]{N-1}{6,1}^{(0,1)}_{1,0}
    &=  \sum_{I=1}^N z_I \ket{\phi_2}_I^a \ , \notag \\
    \ket{\phi_2}_I^a &= \sigma^a_{\!\dot{A} \dot{B}} 
    \bigg[ (N-2) \psi_{-\frac{1}{2}}^{-\dot{A}[I]} \psi_{-\frac{1}{2}}^{+\dot{B}[I]}
    + \epsilon_{\alpha \beta} \sum_{J(\ne I)}^N \psi_{-\frac{1}{2}}^{\alpha \dot{A}[I]} \psi_{-\frac{1}{2}}^{\beta \dot{B}[J]}\bigg]
    \bigotimes^N_{K=1}\ket{-}^{[K]}_1 \ . \label{eq:appB_eq6} \\
    \ydket[softblue]{N-2}{5,2}^{(0,1)}_{1,0}
    &=   \frac{1}{2} \sum_{I \ne J}^N z_{IJ} \ket{\phi_3}_{IJ}^a  \ , \notag \\
    \ket{\phi_3}_{IJ}^a &= \sigma_{\!\dot{A}\dot{B}}^a \epsilon_{\alpha \beta} \,
    \psi_{-\frac{1}{2}}^{\alpha \dot{A}[I]} \psi_{-\frac{1}{2}}^{\beta \dot{A}[J]} \bigotimes^N_{K=1}\ket{-}^{[K]}_1 \ . \label{eq:appB_eq16} \\[4ex]
    \ydket[softblue]{N-2}{5,1,1}^{(0,0)}_{1,0}
    &=   \frac{1}{2} \sum_{I \ne J}^N y_{IJ} \ket{\phi_4}_{IJ}  \ , \notag \\
    \ket{\phi_4}_{IJ} &= \epsilon_{\dot{A}\dot{B}} \epsilon_{\alpha \beta}\,
    \psi_{-\frac{1}{2}}^{\alpha \dot{A}[I]} \psi_{-\frac{1}{2}}^{\beta \dot{B}[J]} \bigotimes^N_{K=1}\ket{-}^{[K]}_1 \ .  \label{eq:appB_eq17} \\[4ex]
    \ydket[softgreen]{N-1}{6}^{(0,\frac{1}{2})}_{1,0}
    &=  \sum_{I=1}^{N-1} \ket{\phi_5}_I^{\dot{A}} \ , \notag \\
    \ket{\phi_5}_I^{\dot{A}}
    &=\bigg[ (N-2) \Big( \psi_{-\frac{1}{2}}^{+\dot{A}[I]} J_0^{-[I]} - \psi_{-\frac{1}{2}}^{-\dot{A}[I]}\Big) \notag \\*
    &\quad  -2 \sum_{J(\ne I)}^{N-1} \Big( J_0^{-[I]} \psi_{-\frac{1}{2}}^{+\dot{A}[J]} 
    - \psi_{-\frac{1}{2}}^{-\dot{A}[J]} \Big) \bigg]
    \big(\ket{-}_1^{[1]} \cdots \ket{-}_2^{[I]} \cdots \ket{-}_1^{[N-1]}\big) \ . \label{eq:appB_eq7} \\
    \ydket[softred]{N-1}{6}^{(\frac{1}{2},1)}_{1,0}
    &=  \sum_{I=1}^{N-1} \ket{\phi_6}_I^{a, A} \ , \notag \\
    \ket{\phi_6}_I^{a, A} &= \sigma^a_{\!\dot{A}\dot{B}}\, \alpha_{-\frac{1} {2}}^{\dot{A}A[I]} \psi_0^{-\dot{B}[I]}
    \big(\ket{-}_1^{[1]} \cdots \ket{-}_2^{[I]} \cdots \ket{-}_1^{[N-1]}\big) \ . \label{eq:appB_eq23} \\[4ex]
    \ydket[softblue]{N-2}{5,1}^{(0,\frac{1}{2})}_{1,0}
    &=  \sum_{I=1}^{N-1} z_I \ket{\phi_7}_I^{\dot{A}} \ , \notag \\
    \ket{\phi_7}_I^{\dot{A}}
    &= \sum_{J(\ne I)}^{N-1} \left[ \Big( \psi_{-\frac{1}{2}}^{-\dot{A}[J]} 
    - \psi_{-\frac{1}{2}}^{+\dot{A}[J]} J_0^{-[I]} \Big)
    \big(\ket{-}_1^{[1]} \cdots \ket{-}_2^{[I]} \cdots \ket{-}_1^{[N-1]}\big) \right. \notag \\
    &\left. \quad \quad + (N-2) \Big( \psi_{-\frac{1}{2}}^{-\dot{A}[I]} 
    - \psi_{-\frac{1}{2}}^{+\dot{A}[I]} J_0^{-[J]} \Big)
    \big(\ket{-}_1^{[1]} \cdots \ket{-}_2^{[J]} \cdots \ket{-}_1^{[N-1]}\big) \right] \ . \label{eq:appB_eq8} \\
    \ydket[softgreen]{N-2}{5,1}^{(0,\frac{1}{2})}_{1,0}
    &=\sum_{I=1}^{N-1}z_I\ket{\phi_8}_I^{\dot{A}} \ , \notag \\
    \ket{\phi_8}_I^{\dot A}&=\sum_{J(\neq I)}^{N-1}
    \bigg[N\Big(\psi^{-\dot A[I]}_{-\frac12}-\psi^{+\dot A[I]}_{-\frac12}J_0^{-[J]}\Big)\big(\ket{-}_1^{[1]}\cdots\ket{-}_2^{[J]}\cdots\ket{-}_1^{[N-1]}\big) \notag \\
    &\hspace{5.5em}-\Big(\psi^{-\dot A[J]}_{-\frac12}-\psi^{+\dot A[J]}_{-\frac12}J_0^{-[I]}\Big)\big(\ket{-}_1^{[1]}\cdots\ket{-}_2^{[I]}\cdots\ket{-}_1^{[N-1]}\big)\bigg] \ . \label{eq:appB_eq9} \\
    \ydket[softred]{N-2}{5,1}^{(\frac{1}{2},1)}_{1,0}
    &= \sum_{I=1}^{N-1} z_I \ket{\phi_6}_I^{a, A} \ .
    \label{eq:appB_eq10} \\[4ex]
    \ydket[softblue]{N-3}{4,2}^{(0,\frac{1}{2})}_{1,0}
    &=  \frac{1}{2} \sum_{I \ne J}^{N-1} z_{IJ} \ket{\phi_9}_{IJ}^{\dot{A}}  \ , \notag \\
    \ket{\phi_9}_{IJ}^{\dot{A}}
    &= \Big( \psi_{-\frac{1}{2}}^{-\dot{A}[I]} - \psi_{-\frac{1}{2}}^{+\dot{A}[I]} J_0^{-[J]} \Big)
    \big(\ket{-}_1^{[1]} \cdots \ket{-}_2^{[J]} \cdots \ket{-}_1^{[N-1]}\big) \notag \\*
    &\qquad + \Big( \psi_{-\frac{1}{2}}^{-\dot{A}[J]} - \psi_{-\frac{1}{2}}^{+\dot{A}[J]} J_0^{-[I]} \Big)
    \big(\ket{-}_1^{[1]} \cdots \ket{-}_2^{[I]} \cdots \ket{-}_1^{[N-1]}\big) \ .  \label{eq:appB_eq18} \\
    \ydket[softblue]{N-3}{4,1,1}^{(0,\frac{1}{2})}_{1,0}
    &=  \frac{1}{2} \sum_{I \ne J}^{N-1} y_{IJ} \ket{\phi_{10}}_{IJ}^{\dot{A}}  \ , \notag \\
    \ket{\phi_{10}}_{IJ}^{\dot{A}}
    &= \Big( \psi_{-\frac{1}{2}}^{-\dot{A}[I]} - \psi_{-\frac{1}{2}}^{+\dot{A}[I]} J_0^{-[J]} \Big)
    \big(\ket{-}_1^{[1]} \cdots \ket{-}_2^{[J]} \cdots \ket{-}_1^{[N-1]}\big) \notag \\*
    &\qquad - \Big( \psi_{-\frac{1}{2}}^{-\dot{A}[J]} - \psi_{-\frac{1}{2}}^{+\dot{A}[J]} J_0^{-[I]} \Big)
    \big(\ket{-}_1^{[1]} \cdots \ket{-}_2^{[I]} \cdots \ket{-}_1^{[N-1]}\big) \ . \label{eq:appB_eq19} \\
\ydket[softred]{N-2}{5}^{(\frac{1}{2},\frac{1}{2})}_{1,0}
    &=  \sum_{I=1}^{N-2} \ket{\phi_{11}}_I^{\dot{A}A} \ , \notag \\
    \ket{\phi_{11}}_I^{\dot{A}A}
    &= \epsilon_{\dot{B} \dot{C}}\, \psi_{\frac{1}{6}}^{-\dot{B}[I]} \psi_{\frac{1}{6}}^{-\dot{C}[I]}
    \alpha_{-\frac{1}{3}}^{\dot{A}A[I]}
    \big(\ket{-}_1^{[1]} \cdots \ket{-}_3^{[I]} \cdots \ket{-}_1^{[N-2]}\big) \ . \label{eq:appB_eq11} \\[4ex]
    \ydket[softred]{N-2}{5}[1]^{(0,1)}_{1,0}
    &=  \sum_{I=1}^{N-2} \ket{\phi_{11}'}_I^a \ , \notag \\
    \ket{\phi_{11}'}_I^a &= \sigma_{\!\dot{A}\dot{B}}^a \,\psi_{\frac{1}{6}}^{-\dot{A}[I]} \psi_{-\frac{1}{6}}^{-\dot{B}[I]}
    \big(\ket{-}_1^{[1]} \cdots \ket{-}_3^{[I]} \cdots \ket{-}_1^{[N-2]}\big) \ . \label{eq:appB_eq12} \\[4ex]
    \ydket[softblue]{N-3}{4,1}^{(0,0)}_{1,0}
    &=  \sum_{I=1}^{N-2} z_I \ket{\phi_{12}}_I \ ,  \notag \\
    \ket{\phi_{12}}_I&=\sum_{J(\ne I)}^{N-2} \left( J_0^{-[I]} - J_0^{-[J]} \right)
    \big(\ket{-}_1^{[1]} \cdots \ket{-}_2^{[I]} \cdots \ket{-}_2^{[J]} \cdots \ket{-}_1^{[N-2]}\big) \ . \label{eq:appB_eq13} \\[4ex]
    \ydket[softred]{N-3}{4,1}^{(\frac{1}{2},\frac{1}{2})}_{1,0}
    &=  \sum_{I=1}^{N-2} z_I \ket{\phi_{13}}_I^{\dot{A}A} \ , \notag \\
    \ket{\phi_{13}}_I^{\dot{A}A} &= \epsilon_{\dot{B}\dot{C}} \,\psi_{\frac{1}{6}}^{-\dot{B}[I]} \psi_{\frac{1}{6}}^{-\dot{C}[I]} \alpha_{-\frac{1}{3}}^{\dot{A}A [I]}
    \big(\ket{-}_1^{[1]} \cdots \ket{-}_3^{[I]} \cdots \ket{-}_1^{[N-2]}\big) \ . \label{eq:appB_eq14} \\[4ex]
    \ydket[softred]{N-3}{4,1}[1]^{(0,1)}_{1,0}
    &=  \sum_{I=1}^{N-2} z_I \ket{\phi_{11}'}_I^a \ ,
    \label{eq:appB_eq15} \\[4ex]
    \ydket[softblue]{N-4}{3,1,1}^{(0,0)}_{1,0}
    &=   \frac{1}{2} \sum_{I \ne J}^{N-2} y_{IJ} \ket{\phi_{14}}_{IJ}  \ , \notag \\
    \ket{\phi_{14}}_{IJ} &= \left( J_0^{-[J]} - J_0^{-[I]} \right)
    \big(\ket{-}_1^{[1]} \cdots \ket{-}_2^{[I]} \cdots \ket{-}_2^{[J]} \cdots \ket{-}_1^{[N-2]}\big) \ .  \label{eq:appB_eq20} \qquad \\[4ex]
    \ydket[softred]{N-3}{4}^{(0,\frac{1}{2})}_{1,0}
    &=  \sum_{I=1}^{N-3} \ket{\phi_{15}}_I^{\dot{A}} \ , \notag \\
    \ket{\phi_{15}}_I^{\dot{A}} &= \epsilon_{\dot{B}\dot{C}}\,
    \psi_{0}^{-\dot{A}[I]} \psi_{\frac{1}{4}}^{-\dot{B}[I]} \psi_{\frac{1}{4}}^{-\dot{C}[I]}
    \big(\ket{-}_1^{[1]} \cdots \ket{-}_4^{[I]} \cdots \ket{-}_1^{[N-3]}\big) \ . \label{eq:appB_eq21} \\[4ex]
    \ydket[softred]{N-4}{3,1}^{(0,\frac{1}{2})}_{1,0}
    &=  \sum_{I=1}^{N-3} z_I \ket{\phi_{16}}_I^{\dot{A}} \ , \notag \\
    \ket{\phi_{16}}_I^{\dot{A}} &= \epsilon_{\dot{B}\dot{C}}\,
    \psi_{0}^{-\dot{A}[I]} \psi_{\frac{1}{4}}^{-\dot{B}[I]} \psi_{\frac{1}{4}}^{-\dot{C}[I]}
    \big(\ket{-}_1^{[1]} \cdots \ket{-}_4^{[I]} \cdots \ket{-}_1^{[N-3]}\big) \ . \label{eq:appB_eq22}
\end{align}
\end{subequations}

\subsection{Constructing $S_n$-invariant states}
\label{eq:left/right_states}

As discussed in Section~\ref{ssec:D1D5CFT}, the Schur-Weyl duality decomposes each of the left- and right-moving state spaces into sectors labelled by Young diagrams $\lambda$. Imposing invariance under the diagonal action of the symmetric group $S_n$ (acting on strands) then demands that the left- and right-moving sectors are in the same $\lambda$-sector. On top of this, a projection to the invariant sub-space is necessary.

The permutation basis provides a convenient basis to construct the $S_n$-invariant combination of the left- and right-moving parts. 
If $\{\ket{I}\}$  and $\{\ket*{\It}\}$ are permutation bases for the left- and right-moving parts respectively, the combination $\sum_{I=1}^n \ket{I}\ket*{\It}=\ket{1}\ket*{\tilde{1}}+\cdots+\ket{n}\ket{\tilde{n}}$ is then $S_n$ invariant.\footnote{Here $\It$ denotes the right-moving basis label corresponding to $I$; it is not an independent summation index.} However, the natural permutation representation $M$ contains two irreducible representations---the trivial and standard representations---as in \eqref{eq:appB_rep2}.  If we want to construct the $S_n$-invariant state from the product of left- and right-moving sectors each in the standard representation, $\lambda=\{n-1,1\}$, then we first need to project the basis vectors $\ket{I},\ket*{\It}$ onto an overcomplete basis of $M_{\{n-1,1\}}$ as
\begin{equation} 
            \ket{I}'_i = \ket{I}_i - \frac{1}{n} \sum_{J=1}^n \ket{J}_i\,,\qquad
            \ket*{\It}'_i = \ket*{\It}_i - \frac{1}{n} \sum_{J=1}^n \ket*{\Jt}_i \ ,
\end{equation}
then construct the invariant combination:
\begin{align}
    \sum_{I} \ket{I}'\ket*{\It}'
    \sim
    \sum_{I} \ket{I}\ket*{\It}
    -{1\over n-1}\sum_{I\neq J}\ket{I}\ket*{\Jt}. \label{eq:appB_standard_inv}
\end{align}

This construction generalizes to other choices of irreducible representations.
Let $\cM$ be a representation space constructed from the natural permutation representation and its basis vectors be $\ket{x}$, $x=1,\dots,\dim\cM$.  For $\cM=M$ we take $\ket{x}=\ket{I}$, and for $\cM=M^{\otimes 2}$ we take $\ket{x}=\ket{IJ}$.  The representation
$\cM$ contains multiple irreducible representations $M_\lambda$.  Let the projection of $\ket{x}$ onto $M_\lambda$ be $\ket{x}'$.  These projected vectors form an overcomplete basis of $M_\lambda$.   Given left and right copies of $M_\lambda$, the invariant combination is
\begin{align}
    \sum_x \ket{x}' \ket*{\xt}'.
\end{align}
Below we list some examples of projected states $\ket{x}'$ for various choices of $\lam$.
\begin{itemize}
    \item $\lambda=\YD{7}{n}$\,:
    \begin{equation} \label{eq:appB_projected_eq1}
        \begin{gathered}
            \ket{\mathbf{1}}'_i = \frac{1}{n} \sum_{J=1}^n \ket{J}_i\ .
        \end{gathered}
    \end{equation}
    Here, $\mathbf{1}$ denotes the $S_n$-invariant singlet.
    \item $\lambda=\YD{6,1}{n-1}$\,:
    \begin{equation} \label{eq:appB_projected_eq2}
        \begin{gathered}
            \ket{I}'_i = \ket{I}_i - \frac{1}{n} \sum_{J=1}^n \ket{J}_i \ .
        \end{gathered}
    \end{equation}
    \item $\lambda=\YD{5,2}{n-2}$\,:
    \begin{equation}\label{eq:appB_projected_eq3}
    \begin{aligned}
        &\begin{aligned}
            \ket{IJ}^{'(+)}_i = \ket{IJ}^{(+)}_i
            &- \frac{1}{n-2} \bigg( \sum_{K(\ne I)}^n \ket{IK}^{(+)}_i
            + \sum_{K(\ne J)}^n \ket{KJ}^{(+)}_i \bigg) \\
            &+ \frac{1}{(n-1)(n-2)} \sum_{K \ne L}^n \ket{KL}^{(+)}_i \ ,
        \end{aligned}\\
        &\text{where } \ket{IJ}^{(+)}_i
        = \frac{1}{2} \left( \ket{IJ}_i + \ket{JI}_i \right).
    \end{aligned}
    \end{equation}
    \item $\lambda=\YD{5,1,1}{n-2}$\,:
    \begin{equation} \label{eq:appB_projected_eq4}
        \begin{aligned}
            &\ket{IJ}^{'(-)}_i = \ket{IJ}^{(-)}_i - \frac{1}{n} \bigg( \sum_{K(\ne I)}^n \ket{IK}^{(-)}_i + \sum_{K (\ne J)}^n \ket{KJ}^{(-)}_i \bigg)\ ,\\
            &\text{where } \ket{IJ}^{(-)}_i = \frac{1}{2} \left( \ket{IJ} - \ket{JI} \right).
        \end{aligned}
    \end{equation}
\end{itemize}

The construction above gives an $S_n$-invariant combination of the left- and right-moving factors. In the Schur-Weyl formalism described in Section~\ref{ssec:SW_REG}, the right-moving state space for given $\lambda$ is $\Vt_\lambda\otimes \tilde{M}_\lambda$, where $\Vt_\lambda$ and $\tilde{M}_\lambda$ are irreducible representations of $gl(2|2)$ and $S_n$, respectively. We can then further decompose $\Vt_\lambda$ into irreducible representations of the $\scrA$-algebra, as described in Section~\ref{ssec:Diam_Garn}, depicted by diamond diagrams. To specify the right-moving part of an $S_n$-invariant state, we choose one of these $\scrA$-representations.

We illustrate this procedure for $\lambda=\{N-1,1\}$. For the left-moving part, we use \eqref{eq:appB_eq6} to obtain the projected states
\begin{align}
    \ket*{\phi_2}^{'a}_I = \ket*{\phi_2}^{a}_I - \frac{1}{N} \sum_{J=1}^N \ket*{\phi_2}^{a}_J \ .
\end{align}
For the right-moving part, the decomposition into irreducible representations of the $\scrA$-algebra is shown below, with the Young diagram on the left labeling $\Vt_\lambda$.
\begin{align}
    \YTnormalsize
    \YD{6,1}{N-1}
    \ =\
    \overbrace{\vtikz[scale=0.3]{\ddiag{6,2}}}^{N-1}
    \ \oplus\
    \overbrace{\vtikz[scale=0.3]{\ddiag{5,1}}}^{N-2} \ .
\end{align}
Here we choose the second diamond diagram in the decomposition above and then select the state indicated by its leftmost dot: 
$\nddiag{5,1}[(0,0)][0.15]$.
The corresponding right-moving permutation states are given by
\begin{align}
    \ket*{\tilde{\phi}_2}_I = (N-2) \psit_{-\frac{1}{2}}^{+ \dot{1}[I]} \psit_{-\frac{1}{2}}^{+ \dot{2}[I]} + \sum_{K \ne L(\ne I)}^N \psit_{-\frac{1}{2}}^{+ \dot{1}[K]} \psit_{-\frac{1}{2}}^{+ \dot{2}[L]} \ .
\end{align}
The projected states are then given by
\begin{equation}
    \ket*{\tilde{\phi}_2}'_I
    = \ket*{\tilde{\phi}_2}_I
    - \frac{1}{N}\sum_{J=1}^N \ket*{\tilde{\phi}_2}_J \ .
\end{equation}
Summing the product of the left- and right-moving projected states over $I$, as in \eqref{eq:appB_standard_inv}, gives the $S_N$-invariant state whose right-moving part corresponds to the selected dot:
\begin{align}
    \ddket{N-2}{5}{1}[(0,0)]{6,1}_{1,0;N}^{(0,1)}
    \sim
    \sum_{I=1}^N \ket*{\phi_2}^{'a}_I \ket*{\tilde{\phi}_2}'_I \ ,
\end{align}
where the specific state in the $\scrA$-multiplet is indicated by the dot in its diamond diagram.
The explicit form of the corresponding normalised state is given in \eqref{eq:genN_h=1_G1/2_state4}.

\subsubsection*{Explicit primaries with $(h,j,j_2,\jt_2)=(1,0,1,0)$}

Here we list the explicit forms of all general-$N$ affine primaries involved in the example sector of Section~\ref{ssec:largeN_h=1_j=0}. The normalised primary states (also lowest-weight with respect to the $\scrA$ algebra, as denoted by the dots) for general $N$ are:\footnote{See footnote \ref{ftnt:strand_pict_symmn}.}
\begin{subequations} \label{eq:genN_h=1_G1/2_states}
    \begin{align}
        \hspace*{-5ex}\ddket{N}{7}{1}[(0,0)]{7}_{1,0;N}^{(0,1)} &= \frac{1}{N\sqrt{N-1}}\Bigg[(N-1)\sum_{I=1}^{N}\psi^{-\od\,[I]}_{-\frac12}\,\psi^{+\od\,[I]}_{-\frac12} \nonumber\\
        &\hspace{3.3cm}- \sum_{\substack{I,J=1\\ I\neq J}}^{N}\psi^{-\od\,[I]}_{-\frac12}\,\psi^{+\od\,[J]}_{-\frac12} \Bigg]\;\bigotimes_{I=1}^{N}\ket*{-\mid}_1^{[I]} \ ,\label{eq:genN_h=1_G1/2_state1}\\
        \ddket{N-1}{6}{1}[(0,0)]{6}_{1,0;N}^{(\frac12,1)} &= \frac{1}{\sqrt{2}}\; \alpha^{\od A\,[1]}_{-\frac12}\,\psi^{-\od\,[1]}_{0} \ket*{-\mid}_2^{[1]}\,\bigotimes_{I=2}^{N-1}\ket*{-\mid}_1^{[I]} \ ,\label{eq:genN_h=1_G1/2_state2}\\
        \ddket{N-2}{5}{1}[(0,0)]{5}_{1,0;N}^{(0,1)} &= \frac{1}{3}\; \psi^{-\od\,[1]}_{\frac16}\,\psi^{-\od\,[1]}_{-\frac16}\; \ket*{-\mid}_3^{[1]}\,\bigotimes_{I=2}^{N-2}\ket*{-\mid}_1^{[I]} \ ,\label{eq:genN_h=1_G1/2_state3}\\
        \ddket{N-2}{5}{1}[(0,0)]{6,1}_{1,0;N}^{(0,1)} &= \frac{1}{N^2(N-2)\sqrt{N-1}}\Bigg[ (N-1)\sum_{I=1}^{N} \cO_{\{N-1,1\}}^{I}\,\tilde{\cO}_{\{N-1,1\}}^{I} \nonumber\\
        &\hspace{4cm} - \sum_{\substack{I,J=1\\ I\neq J}}^{N} \cO_{\{N-1,1\}}^{I} \,\tilde{\cO}_{\{N-1,1\}}^{J} \Bigg] \bigotimes_{L=1}^{N}\ket*{-\mid}_1^{[L]}  \ ,\label{eq:genN_h=1_G1/2_state4}\\
        \ddket{N-2}{5}{1}[(0,0)]{5,2}_{1,0;N}^{(0,1)} &= \frac{(N-3)^{3/2}}{2\sqrt{2N}(N-1)^2} \sum_{\substack{I,J=1\\ I\neq J}}^{N} \cO^{IJ}_{\{N-2,2\}}\;\tilde{\cO}^{IJ}_{\{N-2,2\}} \bigotimes_{M=1}^{N}\ket*{-\mid}_1^{[M]}  \ ,\label{eq:genN_h=1_G1/2_state5}\\
        \ddket{N-3}{4}{1}[(0,0)]{5,1}_{1,0;N}^{(\frac12,1)} &= \frac{1}{N\sqrt{2(N-2)(N-3)}}\Bigg[ \frac{N-3}{2}\sum_{J=2}^{N-1} \alpha^{\od A\,[1]}_{-\frac12}\,\psi^{-\od\,[1]}_{0}\, \psit^{\pld\od[1J]_2}_{-\frac12}\,\psit^{\pld\td[1J]_2}_{-\frac12} \nonumber\\*[1ex]
        &\quad -3\sum_{2\le I<J\le N-1} \alpha^{\od A\,[1]}_{-\frac12}\,\psi^{-\od\,[1]}_{0}\, \psit^{\pld\od[IJ]_1}_{-\frac12}\,\psit^{\pld\td[IJ]_1}_{-\frac12} \Bigg] \ket*{-\mid}_2^{[1]}\,\bigotimes_{M=2}^{N-1}\ket*{-\mid}_1^{[M]} \ ,\label{eq:genN_h=1_G1/2_state6}\\
        \ddket{N-4}{3}{1}[(0,0)]{5,2}_{1,0;N}^{(0,1)} &= \frac{\sqrt{(N-2)(N-4)}}{2N\sqrt{N(N-1)}} \sum_{\substack{I,J=1\\ I\neq J}}^{N} \cO^{IJ}_{\{N-2,2\}}\;\tilde{\cO}'^{IJ}_{\{N-2,2\}}\; \bigotimes_{P=1}^{N}\ket*{-\mid}_1^{[P]} \ ,\label{eq:genN_h=1_G1/2_state7}\\[1ex]
        \ddket{N-4}{3}{1}[(0,0)]{4,1}_{1,0;N}^{(0,1)} &= \frac{1}{9N\sqrt{(N-3)(N-4)}}\, \psi^{-\od\,[1]}_{-\frac16}\,\psi^{-\od\,[1]}_{\frac16} \Bigg[ (N-4)\sum_{J=2}^{N-2} \psit^{\pld\od[1J]_3}_{-\frac12}\,\psit^{\pld\td[1J]_3}_{-\frac12} \nonumber\\
        &\quad - 12\sum_{2\le I<J\le N-2} \psit^{\pld\od[IJ]_1}_{-\frac12}\,\psit^{\pld\td[IJ]_1}_{-\frac12}\Bigg] \ket*{-\mid}_3^{[1]}\,\bigotimes_{M=2}^{N-2}\ket*{-\mid}_1^{[M]} \ ,\label{eq:genN_h=1_G1/2_state8}
    \end{align}
\end{subequations}
where $\psit^{\ad\Ad[IJ]_n}_{r}$ is a strand-anti-symmetric mode of the form
\begin{align} \label{eq:psi_asy_def}
    X^{[IJ]_n} \equiv X^{[I]} - n\,X^{[J]} \ ,
\end{align}
with $n$ the length of strand $I$ and strand $J$ having length 1. The various mode combinations used in \eqref{eq:genN_h=1_G1/2_states} are given by
\begin{align}
    \cO_{\{N-1,1\}}^{I} &= (N-2)\,\psi^{-\od\,[I]}_{-\frac12}\,\psi^{+\od\,[I]}_{-\frac12} \;-\;\sum_{\substack{J=1\\ J\neq I}}^{N}\Big(\psi^{-\od\,[I]}_{-\frac12}\,\psi^{+\od\,[J]}_{-\frac12} + \psi^{-\od\,[J]}_{-\frac12}\,\psi^{+\od\,[I]}_{-\frac12}\Big) \ ,\\
    \tilde{\cO}_{\{N-1,1\}}^{\It} &= (N-2)\,\psit^{\pld\od\,[\It]}_{-\frac12}\,\psit^{\pld\td\,[\It]}_{-\frac12} \;+\; \sum_{\substack{\Jt,\tilde{K}=1\\ \Jt \neq\tilde{K}\\ \Jt,\tilde{K}\neq \It}}^{N} \psit^{\pld\od\,[\Jt]}_{-\frac12}\,\psit^{\pld\td\,[\tilde{K}]}_{-\frac12} \ , \\
    \cO^{IJ}_{\{N-2,2\}} &= \psi^{-\od\,[I]}_{-\frac12}\,\psi^{+\od\,[J]}_{-\frac12} + \psi^{-\od\,[J]}_{-\frac12}\,\psi^{+\od\,[I]}_{-\frac12} 
    \notag \\*
    &- \frac{1}{N-2}\!\!\!\sum_{\substack{K=1\\ K\neq I,\,K\neq J}}^{N}\!\!\!\Big( \psi^{-\od\,[I]}_{-\frac12}\,\psi^{+\od\,[K]}_{-\frac12} + \psi^{-\od\,[K]}_{-\frac12}\,\psi^{+\od\,[I]}_{-\frac12} + \psi^{-\od\,[J]}_{-\frac12}\,\psi^{+\od\,[K]}_{-\frac12} + \psi^{-\od\,[K]}_{-\frac12}\,\psi^{+\od\,[J]}_{-\frac12}\Big)\notag\\*
    &+ \frac{2}{(N-2)(N-3)} \sum_{\substack{K,L=1\\ K\neq L\\ K,L\neq I,J}}^{N} \psi^{-\od\,[K]}_{-\frac12}\,\psi^{+\od\,[L]}_{-\frac12} \ ,\\
    \tilde{\cO}^{IJ}_{\{N-2,2\}} &= \psit^{\pld\od\,[I]}_{-\frac12}\,\psit^{\pld\td\,[J]}_{-\frac12} + \psit^{\pld\od\,[J]}_{-\frac12}\,\psit^{\pld\td\,[I]}_{-\frac12} \notag\\
    &- \frac{1}{N-2}\!\!\!\sum_{\substack{K=1\\ K\neq I,\,K\neq J}}^{N}\!\!\!\Big( \psit^{\pld\od\,[I]}_{-\frac12}\,\psit^{\pld\td\,[K]}_{-\frac12} + \psit^{\pld\od\,[K]}_{-\frac12}\,\psit^{\pld\td\,[I]}_{-\frac12} + \psit^{\pld\od\,[J]}_{-\frac12}\,\psit^{\pld\td\,[K]}_{-\frac12} + \psit^{\pld\od\,[K]}_{-\frac12}\,\psit^{\pld\td\,[J]}_{-\frac12}\Big)\notag\\
    &+ \frac{2}{(N-2)(N-3)} \sum_{\substack{K,L=1\\ K\neq L\\ K,L\neq I,J}}^{N} \psit^{\pld\od\,[K]}_{-\frac12}\,\psit^{\pld\td\,[L]}_{-\frac12} \ ,\\
    \tilde{\cO}'^{IJ}_{\{N-2,2\}} &= \psit^{\pld\od\,[I]}_{-\frac12}\,\psit^{\pld\od\,[J]}_{-\frac12}\,\psit^{\pld\td\,[I]}_{-\frac12}\,\psit^{\pld\td\,[J]}_{-\frac12}\notag\\
    &+ \frac{1}{N-1} \!\!\!\sum_{\substack{K,L=1\\ K\neq L\\ K,L\neq I,J}}^{N}\!\!\!\Bigg[ \psit^{\pld\od\,[I]}_{-\frac12}\,\psit^{\pld\od\,[K]}_{-\frac12}\,\psit^{\pld\td\,[I]}_{-\frac12}\,\psit^{\pld\td\,[L]}_{-\frac12}
    + \psit^{\pld\od\,[J]}_{-\frac12}\,\psit^{\pld\od\,[K]}_{-\frac12}\,\psit^{\pld\td\,[J]}_{-\frac12}\,\psit^{\pld\td\,[L]}_{-\frac12}\notag\\
    &\qquad - \frac{1}{N-2}\Big( \psit^{\pld\od\,[I]}_{-\frac12}\,\psit^{\pld\od\,[K]}_{-\frac12}\,\psit^{\pld\td\,[J]}_{-\frac12}\,\psit^{\pld\td\,[L]}_{-\frac12} + \psit^{\pld\od\,[J]}_{-\frac12}\,\psit^{\pld\od\,[K]}_{-\frac12}\,\psit^{\pld\td\,[I]}_{-\frac12}\,\psit^{\pld\td\,[L]}_{-\frac12}\Big)\Bigg] \nonumber\\
    & - \frac{2}{(N-1)(N-4)}\sum_{\substack{K,L,M=1\\ K\neq L\neq M\\K,L,M\neq I,J}}^{N} \psit^{\pld\od\,[K]}_{-\frac12}\,\psit^{\pld\od\,[L]}_{-\frac12}\,\psit^{\pld\td\,[K]}_{-\frac12}\,\psit^{\pld\td\,[M]}_{-\frac12} \ .
\end{align}

\subsection{$(h,j)=(1,0)$ spectrum for $N<5$}
\label{ssec:appB_N<5}

In this appendix, we provide details of the results for $N=4$, $3$, and $2$ discussed in Section~\ref{ssec:smallN_h=1_j=0}. Namely, for each value of $N$ we give the full $(h,j)=(1,0)$ multiplet spectrum, the liftable combinations (allowed by representation theory), and the remaining character contributions to the REG sectors.

\subsubsection*{$\boldsymbol{N=4}$:}
    
The relevant $\lambda$-sectors and the liftable multiplets are shown in Table~\ref{tab:N=4_combined}.
\begin{table}[htbp]
    \centering

    \begin{minipage}[t]{0.44\textwidth}
        \centering
        \vspace{0pt}
        \YTnormalsize
        \renewcommand{\arraystretch}{1.4}
        \newcommand{\hlinep}{\noalign{\vskip 2pt}\hline\noalign{\vskip 2pt}}

        \begin{adjustbox}{max width=\linewidth,center}
        \begin{tabular}{c>{\hspace{1.5em}}c>{\hspace{2em}}l}
            \hlinep
            \multicolumn{1}{c}{\textbf{$\lam$}}
            & \multicolumn{1}{c}{$\mathbf{\scrA}$\textbf{-irreps}}
            & \multicolumn{1}{l}{\textbf{Coefficient of $\Phibf^{(\ell)}_{1,0}$}} \\
            \hlinep
            $\ydiagram{4}$
            & $\vtikz[scale=0.3]{\ddiag{4,1}}$
            & $ {\color{softgreen}\bf\dot{\chi}_1} $ \\[2pt]
            $\ydiagram{3,1}$
            & $\vtikz[scale=0.3]{\ddiag{3,2}} \oplus \vtikz[scale=0.3]{\ddiag{2,1}}$
            & $ {\color{softgreen}\bf\dot{\chi}_1} $ \\[2pt]
            $\ydiagram{2,2}$
            & $\vtikz[scale=0.3]{\ddiag{2,1}} \oplus \vtikz[scale=0.3]{\ddiag{1,2}}$
            & $ {\color{softblue}\bf\dot{\chi}_1} $ \\[2pt]
            $\ydiagram{2,1,1}$
            & $\vtikz[scale=0.3]{\ddiag{2,3}} \oplus \vtikz[scale=0.3]{\ddiag{1,2}}$
            & $ {\color{softblue}\bf1} $ \\
            \hlinep
            $\ydiagram{3}$
            & $\vtikz[scale=0.3]{\ddiag{3,1}}$
            & $ - {\color{softgreen}\bf\dot{\chi}_{\frac{1}{2}}}
            - {\color{softred}\bf\chi_{\frac{1}{2}} \dot{\chi}_1} $ \\[2pt]
            $\ydiagram{2,1}$
            & $\vtikz[scale=0.3]{\ddiag{2,2}} \oplus \vtikz[scale=0.3]{\ddiag{1,1}}$
            & $ - {\color{softblue}\bf\dot{\chi}_{\frac{1}{2}}}
            - {\color{softgreen}\bf\dot{\chi}_{\frac{1}{2}}}
            - {\color{softred}\bf\chi_{\frac{1}{2}} \dot{\chi}_1} $ \\[2pt]
            $\ydiagram{1,1,1}$
            & $\vtikz[scale=0.3]{\ddiag{1,3}}$
            & $ - {\color{softblue}\bf\dot{\chi}_{\frac{1}{2}}} $ \\
            \hlinep
            $\ydiagram{2}$
            & $\vtikz[scale=0.3]{\ddiag{2,1}}$
            & $ {\color{softred}\bf\chi_{\frac{1}{2}} \dot{\chi}_{\frac{1}{2}}}
            + {\color{softred}\bf\dot{\chi}_1} $ \\[2pt]
            $\ydiagram{1,1}$
            & $\vtikz[scale=0.3]{\ddiag{1,2}}$
            & $ {\color{softblue}\bf1}
            + {\color{softred}\bf\chi_{\frac{1}{2}} \dot{\chi}_{\frac{1}{2}}}
            + {\color{softred}\bf\dot{\chi}_1} $ \\
            \hlinep
            $\ydiagram{1}$
            & $\vtikz[scale=0.3]{\ddiag{1,1}}$
            & $ -{\color{softred}\bf\dot{\chi}_{\frac{1}{2}}} $ \\
        \end{tabular}
        \end{adjustbox}
    \end{minipage}%
    %
    \begin{minipage}[t]{0.04\textwidth}
        \centering
        \vspace{0pt}
        \makebox[\linewidth][c]{%
            \hspace*{3pt}%
            \begin{tikzpicture}
                \draw[gray,dashed,thin] (0,0) -- (0,-8.1cm);
            \end{tikzpicture}%
            \hspace*{-3pt}%
        }
    \end{minipage}%
    %
    \begin{minipage}[t]{0.52\textwidth}
        \centering
        \vspace{0pt}
        \YTsize{1.2ex}

        \begin{adjustbox}{max width=\linewidth,center}
        \begin{tblr}
        {
            colspec = {cccc},
            rows = {valign=m},
            rowsep = 5pt,
            vline{2-4} = {solid},
            hline{2,4,6,8,10} = {1}{-}{solid},
            hline{2,4,6,8,10} = {2}{-}{solid},
            hline{3,5,7,9,11} = {2-4}{dashed},
            cell{2,4,6,8,10}{1} = {r=2}{c},
        }
            $(j_1, j_2; \jt, \jt_2)$ & Upper & Middle & Lower \\
            $(0, 1; 1, 0)$
            & $\vtikz[scale=0.3]{\ddiag{4,1}}$
            & $\vtikz[scale=0.3]{\ddiag{3,1}}$
            & $\vtikz[scale=0.3]{\ddiag{2,1}}$ \\
            & ${\color{softgreen}\ydiagram{4}}$
            & ${\color{softred}\ydiagram{3}}$
            & $\bigl( \,{\color{softgreen}\ydiagram{3,1}} \,,\,
                         {\color{softred}\ydiagram{2}} \,,\,
                         {\color{softblue}\ydiagram{2,2}} \,\bigr)_1$ \\
            $(0, 1; \frac{1}{2}, 0)$
            & $\vtikz[scale=0.3]{\ddiag{2,1}}$
            & $\vtikz[scale=0.3]{\ddiag{1,1}}$
            & --- \\
            & $\bigl(\,{\color{softgreen}\ydiagram{3,1}} \,,\,
                        {\color{softred}\ydiagram{2}} \,,\,
                        {\color{softblue}\ydiagram{2,2}} \,\bigr)_2$
            & ${\color{softred}\ydiagram{2,1}}$
            & --- \\
            $(0, \frac{1}{2}; \frac{1}{2}, 0)$
            & $\vtikz[scale=0.3]{\ddiag{3,1}}$
            & $\vtikz[scale=0.3]{\ddiag{2,1}}$
            & $\vtikz[scale=0.3]{\ddiag{1,1}}$ \\
            & ${\color{softgreen}\ydiagram{3}}$
            & ${\color{softred}\ydiagram{2}}$
            & $\bigl( \,{\color{softblue}\ydiagram{2,1}} \,,\,
                         {\color{softgreen}\ydiagram{2,1}} \,,\,
                         {\color{softred}\ydiagram{1}} \,\bigr)_1$ \\
            $(0, 1; \frac{1}{2}, \frac{1}{2})$
            & $\vtikz[scale=0.3]{\ddiag{3,2}}$
            & $\vtikz[scale=0.3]{\ddiag{2,2}}$
            & $\vtikz[scale=0.3]{\ddiag{1,2}}$ \\
            & ${\color{softgreen}\ydiagram{3,1}}$
            & ${\color{softred}\ydiagram{2,1}}$
            & $\bigl( \,{\color{softblue}\ydiagram{2,2}} \,,\,
                         {\color{softred}\ydiagram{1,1}}\, \bigr)_1$ \\
            $(0, \frac{1}{2}; \frac{1}{2}, \frac{1}{2})$
            & $\vtikz[scale=0.3]{\ddiag{2,2}}$
            & $\vtikz[scale=0.3]{\ddiag{1,2}}$
            & --- \\
            & $\bigl(\, {\color{softblue}\ydiagram{2,1}} \,,\,
                         {\color{softgreen}\ydiagram{2,1}} \,\bigr)_1$
            & ${\color{softred}\ydiagram{1,1}}$
            & --- \\
        \end{tblr}
        \end{adjustbox}
    \end{minipage}

    \caption{\sl The $\lambda$-sectors (left) and the liftable combinations of diamond diagrams (right) for $N=4$.}
    \label{tab:N=4_combined}
\end{table}
The remaining contributions of multiplets which cannot lift (according to representation theory) to the REG $\cE_{N=4,\jt_2}$ are given by
\begin{subequations} \label{eq:N=4_REG}
    \begin{align}
    \YTsize{0.7ex}
        \mathcal{E}_{4,0} &: \Big[\!\!\underbrace{2\left( {\color{softorange}\bf -\dot{\chi}_{1}} \right)}_{\bigl( {\color{softgreen}\ydiagram{3,1}},\,{\color{softred}\ydiagram{2}},\,{\color{softblue}\ydiagram{2,2}} \bigr)_3} + \underbrace{2 \times 1\bigl( {\color{softorange}\bf -\dot{\chi}_{\frac{1}{2}}} \bigr)}_{\bigl( {\color{softblue}\ydiagram{2,1}},\,{\color{softgreen}\ydiagram{2,1}},\,{\color{softred}\ydiagram{1}} \bigr)_2}\Big] \Phibf^{(\ell)}_{1,0}
        \xrightarrow{\eta_1=1} -2\big(\chid_1 +\chid_{\frac12}\big)\Phibf^{(\ell)}_{1,0} \ ,\label{eq:N=4_REG1}\\
        \mathcal{E}_{4,\frac12} &: \Big[\underbrace{(-2)\big({\color{softorange}\bf \dot{\chi}_{1}}\big)}_{\bigl( {\color{softblue}\ydiagram{2,2}},\,{\color{softred}\ydiagram{1,1}} \bigr)_2} + \underbrace{(-4)\big({\color{softorange}\bf- \dot{\chi}_{\frac12}}\big)}_{\bigl( {\color{softblue}\ydiagram{2,1}},\,{\color{softgreen}\ydiagram{2,1}} \bigr)_2} + \underbrace{(-2)\big({\color{softblue}\bf1}\big)}_{{\color{softblue}\ydiagram{1,1}}}
        + \underbrace{(-2)\big({\color{softblue}\bf1}\big)}_{{\color{softblue}\ydiagram{2,1,1}}}\big]\Phibf^{(\ell)}_{1,0} \xrightarrow{\eta_1=1} -2\big(\chid_1-2\chid_{\frac12}+2\big)\Phibf^{(\ell)}_{1,0} \ ,\\
        \mathcal{E}_{4,1} &: \Big[\underbrace{(+6)\big({\color{softblue}\bf1}\big)}_{{\color{softblue}\ydiagram{2,1,1}}} + \underbrace{3\big({\color{softblue}\bf- \dot{\chi}_{\frac12}}\big)}_{{\color{softblue}\ydiagram{1,1,1}}}\Big]\Phibf^{(\ell)}_{1,0} \xrightarrow{\eta_1=1} 3\big(2-\chid_{\frac12}\big)\Phibf^{(\ell)}_{1,0} \ ,\\
        \mathcal{E}_{4,\frac{3}{2}} &: 0 \ ,\label{eq:N=4_REG4}
    \end{align}
\end{subequations}
which can be checked against \eqref{eq.REG1}.

\subsubsection*{$\boldsymbol{N=3}$:}

The relevant $\lambda$-sectors and the liftable multiplets are shown in Table~\ref{tab:N=3_combined}. 
\begin{table}[htbp]
    \centering

    \begin{minipage}[t]{0.45\textwidth}
        \centering
        \vspace{0pt}
        \YTnormalsize
        \renewcommand{\arraystretch}{1.4}
        \newcommand{\hlinep}{\noalign{\vskip 2pt}\hline\noalign{\vskip 2pt}}

        \begin{adjustbox}{max width=\linewidth,center}
        \begin{tabular}{c>{\hspace{1.5em}}c>{\hspace{2em}}l}
            \hlinep
            \multicolumn{1}{c}{\textbf{$\lam$}}
            & \multicolumn{1}{c}{$\mathbf{\scrA}$\textbf{-irreps}}
            & \multicolumn{1}{l}{\textbf{Coefficient of $\Phibf^{(\ell)}_{1,0}$}} \\
            \hlinep
            $\ydiagram{3}$
            & $\vtikz[scale=0.3]{\ddiag{3,1}}$
            & $ {\color{softgreen}\bf\dot{\chi}_1} $ \\[2pt]
            $\ydiagram{2,1}$
            & $\vtikz[scale=0.3]{\ddiag{2,2}} \oplus \vtikz[scale=0.3]{\ddiag{1,1}}$
            & $ {\color{softgreen}\bf\dot{\chi}_1} $ \\[2pt]
            $\ydiagram{1,1,1}$
            & $\vtikz[scale=0.3]{\ddiag{1,3}}$
            & $ {\color{softblue}\bf1} $ \\
            \hlinep
            $\ydiagram{2}$
            & $\vtikz[scale=0.3]{\ddiag{2,1}}$
            & $ - {\color{softgreen}\bf\dot{\chi}_{\frac{1}{2}}}
            - {\color{softred}\bf\chi_{\frac{1}{2}} \dot{\chi}_1} $ \\[2pt]
            $\ydiagram{2,1}$
            & $\vtikz[scale=0.3]{\ddiag{1,2}}$
            & $ - {\color{softgreen}\bf\dot{\chi}_{\frac{1}{2}}}
            - {\color{softred}\bf\chi_{\frac{1}{2}} \dot{\chi}_1} $ \\[2pt]
            \hlinep
            $\ydiagram{1}$
            & $\vtikz[scale=0.3]{\ddiag{1,1}}$
            & $ {\color{softred}\bf\chi_{\frac{1}{2}} \dot{\chi}_{\frac{1}{2}}}
            + {\color{softred}\bf\dot{\chi}_1} $ \\
        \end{tabular}
        \end{adjustbox}
    \end{minipage}%
    %
    \begin{minipage}[t]{0.02\textwidth}
        \centering
        \vspace{0pt}
        \makebox[\linewidth][c]{%
            \hspace*{3pt}%
            \begin{tikzpicture}
                \draw[gray,dashed,thin] (0,0) -- (0,-6.8cm);
            \end{tikzpicture}%
            \hspace*{-3pt}%
        }
    \end{minipage}%
    %
    \begin{minipage}[t]{0.53\textwidth}
        \centering
        \vspace{0pt}
        \YTsize{1.2ex}

        \begin{adjustbox}{max width=\linewidth,center}
        \begin{tblr}
        {
            colspec = {cccc},
            rows = {valign=m},
            rowsep = 5pt,
            vline{2-4} = {solid},
            hline{2,4,6} = {1}{-}{solid},
            hline{2,4,6} = {2}{-}{solid},
            hline{3,5,7} = {2-4}{dashed},
            cell{2,4,6}{1} = {r=2}{c},
        }
            $(j_1, j_2; \jt, \jt_2)$ & Upper & Middle & Lower \\
            $(0, 1; \frac{1}{2}, 0)$
            & $\vtikz[scale=0.3]{\ddiag{3,1}}$
            & $\vtikz[scale=0.3]{\ddiag{2,1}}$
            & $\vtikz[scale=0.3]{\ddiag{1,1}}$ \\
            & ${\color{softgreen}\ydiagram{3}}$
            & ${\color{softred}\ydiagram{2}}$
            & $\bigl(\, {\color{softgreen}\ydiagram{2,1}} \,,\,
                         {\color{softred}\ydiagram{1}} \,\bigr)_1$ \\
            $(0, \frac{1}{2}; \frac{1}{2}, 0)$
            & $\vtikz[scale=0.3]{\ddiag{2,1}}$
            & $\vtikz[scale=0.3]{\ddiag{1,1}}$
            & --- \\
            & ${\color{softgreen}\ydiagram{2}}$
            & ${\color{softred}\ydiagram{1}}$
            & --- \\
            $(0, 1; \frac{1}{2}, \frac{1}{2})$
            & $\vtikz[scale=0.3]{\ddiag{2,2}}$
            & $\vtikz[scale=0.3]{\ddiag{1,2}}$
            & --- \\
            & ${\color{softgreen}\ydiagram{2,1}}$
            & ${\color{softred}\ydiagram{1,1}}$
            & --- \\
        \end{tblr}
        \end{adjustbox}
    \end{minipage}

    \caption{\sl The $\lambda$-sectors (left) and the liftable combinations of diamond diagrams (right) for $N=3$.}
    \label{tab:N=3_combined}
\end{table}
The remaining contributions of multiplets which cannot lift (according to representation theory) to the REG $\cE_{N=3,\jt_2}$ are given by
\begin{subequations} \label{eq:N=3_REG}
    \begin{align}
    \YTsize{0.7ex}
        \mathcal{E}_{3,0} &: \underbrace{{\color{softorange}\bf \dot{\chi}_1}\Phibf^{(\ell)}_{1,0}}_{\bigl( {\color{softgreen}\ydiagram{2,1}},\,{\color{softred}\ydiagram{1}} \bigr)_2}\ 
        \xrightarrow{\eta_1=1}\, \chid_{1}\Phibf^{(\ell)}_{1,0} \ ,\label{eq:N=3_REG1}\\
        \mathcal{E}_{3,\frac12} &:  \underbrace{(-2)\big({\color{softgreen}\bf- \dot{\chi}_{\frac12}}\big)\Phibf^{(\ell)}_{1,0}}_{{\color{softgreen}\ydiagram{1,1}}}\ \xrightarrow{\eta_1=1}\, 2\chid_{\frac12}\Phibf^{(\ell)}_{1,0} \ ,\label{eq:N=3_REG2}\\
        \mathcal{E}_{3,1} &: \underbrace{3\big({\color{softblue}\bf1}\big)\Phibf^{(\ell)}_{1,0}}_{{\color{softblue}\ydiagram{3}}} \ \xrightarrow{\eta_1=1}\, 3\Phibf^{(\ell)}_{1,0} \ ,\label{eq:N=3_REG3}\\
        \mathcal{E}_{3,\tj_2>1} &: 0 \ .\label{eq:N=3_REG4}
    \end{align}
\end{subequations}

\subsubsection*{$\boldsymbol{N=2}$:}

The relevant $\lambda$-sectors and the liftable multiplets are shown in Table~\ref{tab:N=2_combined}. In this case, all affine primary states belong to a single lifted quartet, and hence there are no remaining contributions to the REG.
\begin{table}[htbp]
    \centering
    \begin{adjustbox}{scale=0.9,center}

    \begin{minipage}[t]{0.45\textwidth}
        \centering
        \vspace{0pt}
        \YTnormalsize
        \renewcommand{\arraystretch}{1.4}
        \newcommand{\hlinep}{\noalign{\vskip 2pt}\hline\noalign{\vskip 2pt}}

        \begin{adjustbox}{max width=\linewidth,center}
        \begin{tabular}{c>{\hspace{1.5em}}c>{\hspace{2em}}l}
            \hlinep
            \multicolumn{1}{c}{\textbf{$\lam$}}
            & \multicolumn{1}{c}{$\mathbf{\scrA}$\textbf{-irreps}}
            & \multicolumn{1}{l}{\textbf{Coefficient of $\Phibf^{(\ell)}_{1,0}$}} \\
            \hlinep
            $\ydiagram{2}$
            & $\vtikz[scale=0.3]{\ddiag{2,1}}$
            & $ {\color{softgreen}\bf\dot{\chi}_1} $ \\[2pt]
            $\ydiagram{1,1}$
            & $\vtikz[scale=0.3]{\ddiag{1,2}}$
            & $ 0 $ \\
            \hlinep
            $\ydiagram{1}$
            & $\vtikz[scale=0.3]{\ddiag{1,1}}$
            & $ - {\color{softred}\bf\chi_{\frac{1}{2}} \dot{\chi}_1} $ \\[2pt]
        \end{tabular}
        \end{adjustbox}
    \end{minipage}%
    %
    \begin{minipage}[t]{0.02\textwidth}
        \centering
        \vspace{0pt}
        \makebox[\linewidth][c]{%
        \hspace*{10pt}%
        \begin{tikzpicture}
            \draw[gray,dashed,thin] (0,0) -- (0,-3.5cm);
        \end{tikzpicture}%
        \hspace*{-10pt}%
    }
    \end{minipage}%
    %
    \begin{minipage}[t]{0.53\textwidth}
        \centering
        \vspace{0pt}
        \YTsize{1.2ex}

        \begin{adjustbox}{max width=\linewidth,center}
        \begin{tblr}
        {
            colspec = {cccc},
            rows = {valign=m},
            rowsep = 4pt,
            vline{2-4} = {solid},
            hline{2} = {1}{-}{solid},
            hline{2} = {2}{-}{solid},
            hline{3} = {2-4}{dashed},
            cell{2}{1} = {r=2}{c},
        }
            $(j_1, j_2; \jt, \jt_2)$ & Upper & Middle & Lower \\
            $(0, 1; \frac{1}{2}, 0)$
            & $\vtikz[scale=0.3]{\ddiag{2,1}}$
            & $\vtikz[scale=0.3]{\ddiag{1,1}}$
            & --- \\
            & ${\color{softgreen}\ydiagram{2}}$
            & ${\color{softred}\ydiagram{1}}$
            & --- \\
        \end{tblr}
        \end{adjustbox}
    \end{minipage}%

    \end{adjustbox}
    \caption{\sl The $\lambda$-sectors (left) and the liftable combinations of diamond diagrams (right) for $N=2$.}
    \label{tab:N=2_combined}
\end{table}

\section{Details of states at $(h,j)=(\frac32, \frac12)$}
\label{app:(h,j)=(3/2,1/2)}

In this appendix we provide the explicit forms of contracted large $\cN=4$ primary states at $(h,j)=(\frac32,\frac12)$ for $N=3$ and general $N$ relevant to Section~\ref{ssec:h=3/2}. For each $\scrA$-algebra multiplet we give only the lowest-weight state, as indicated by a black dot on each diamond diagram. The generators of these $\scrA$-algebra multiplets are discussed in Section~\ref{ssec:Diam_Garn}. We have suppressed the label for $N$ on all $N=3$ states below, as well as the Young diagram label unless there is ambiguity.

\subsubsection*{$N=3$ states}

Primary states in $\scrA$-algebra representations contributing to the $\jt_2=0$ REG sector are
\begin{subequations} \label{eq:N=3_h=3/2_REG1_Lifting}
    \begin{align}
    \YTscriptsize
        \ket{\vtikz[scale=0.3]{\ddiag{3,1}[(0,0)][0.15]}}_{\frac32,\frac12}^{(0,\frac12)} &= \frac{1}{3\sqrt{6}} \Bigg[ 2\sum_{I=1}^{3} \psi^{+\od[I]}_{-\frac12} \psi^{+\td[I]}_{-\frac12} \psi^{-\Ad[I]}_{-\frac12} - \sum_{I\neq J}^{3} \Big(\psi^{+\od[I]}_{-\frac12} \psi^{+\td[I]}_{-\frac12} \psi^{-\Ad[J]}_{-\frac12} + \psi^{+\od[I]}_{-\frac12} \psi^{+\td[J]}_{-\frac12} \psi^{-\Ad[I]}_{-\frac12} \nonumber\\
        &\ + \psi^{+\od[J]}_{-\frac12} \psi^{+\td[I]}_{-\frac12} \psi^{-\Ad[I]}_{-\frac12}\Big) + 2\sum_{I\neq J\neq K}^{3} \psi^{+\od[I]}_{-\frac12} \psi^{+\td[J]}_{-\frac12} \psi^{-\Ad[K]}_{-\frac12}\Bigg] \ket*{-\mid}_1^{[1]}\ket*{-\mid}_1^{[2]}\ket*{-\mid}_1^{[3]} \ ,\label{eq:N=3_h=3/2_REG1_Lifting_1}\\[1ex]
        \ket{\vtikz[scale=0.3]{\ddiag{2,1}[(0,0)][0.15]}}_{\frac32,\frac12}^{(0,0)} &= \frac{1}{\sqrt{10}} \bigg[ \frac12 \ep_{AB}\ep_{\Ad\Bd} \alpha^{\Ad A[1]}_{-\frac12}\alpha^{\Bd B[1]}_{-\frac12} -\frac1{24} \ep_{\Ad\Bd}\ep_{\Cd\Dd} \psi^{+\Ad[12]_2}_{-\frac12} \psi^{+\Bd[12]_2}_{-\frac12} \psi^{-\Cd[1]}_{0} \psi^{-\Dd[1]}_{0} \nonumber\\
        &\qquad\quad\ + \frac12 \ep_{\Ad\Bd}\psi^{+\Ad[1]}_{-1} \psi^{-\Bd[1]}_{0} - \frac16 \ep_{\Ad\Bd} \psi^{+\Ad[12]_2}_{-\frac12} \psi^{-\Bd[12]_2}_{-\frac12}\bigg] \ket*{-\mid}_2^{[1]}\ket*{-\mid}_1^{[2]} \ , \label{eq:N=3_h=3/2_REG1_Lifting_2}\\[1ex]
        \ket{\vtikz[scale=0.3]{\ddiag{2,1}[(0,0)][0.15]}}_{\frac32,\frac12}^{(\frac12,\frac12)} &= \frac{1}{6\sqrt{2}} \ep_{\Bd\Cd} \Big[ \alpha^{\Ad A[1]}_{-\frac12} \psi^{+\Bd[12]_2}_{-\frac12} \psi^{-\Cd[1]}_0 - \alpha^{\Bd A[1]}_{-\frac12} \psi^{+\Cd[12]_2}_{-\frac12} \psi^{-\Ad[1]}_0 \Big]\ket*{-\mid}_2^{[1]}\ket*{-\mid}_1^{[2]} \ , \label{eq:N=3_h=3/2_REG1_Lifting_3}\\[1ex]
        \ket{\vtikz[scale=0.3]{\ddiag{2,1}[(0,0)][0.15]}}_{\frac32,\frac12}^{(0,1)} &= \frac{1}{12} \Big[ \psi^{+\Ad[12]_2}_{-\frac12}\psi^{-\Bd[12]_2}_{-\frac12} + \psi^{+\Bd[12]_2}_{-\frac12}\psi^{-\Ad[12]_2}_{-\frac12} \Big] \ket*{-\mid}_2^{[1]}\ket*{-\mid}_1^{[2]} \ , \label{eq:N=3_h=3/2_REG1_Lifting_4}\\[1ex]
        \ket{\vtikz[scale=0.3]{\ddiag{2,1}[(0,0)][0.15]}}_{\frac32,\frac12}^{(\frac12,\frac32)} &= \frac{1}{12\sqrt{3}} \sum_{g\in S_3} \alpha^{\Ad_{g(1)} A[1]}_{-\frac12} \psi^{+\Ad_{g(2)}[12]_2}_{-\frac12} \psi^{-\Ad_{g(3)}[1]}_0 \ket*{-\mid}_2^{[1]}\ket*{-\mid}_1^{[2]} \ , \label{eq:N=3_h=3/2_REG1_Lifting_5}\\[1ex]
        \ket{\vtikz[scale=0.3]{\ddiag{1,1}[(0,0)][0.15]}_{\ydiagram{1}}}_{\frac32,\frac12}^{(\frac12,0)} &= \frac13 \ep_{\Ad\Bd} \Big[ \alpha^{\Ad A}_{-\frac13}\, \psi^{-\Bd}_{-\frac16} - \frac12 \alpha^{\Ad A}_{-\frac23}\, \psi^{-\Bd}_{\frac16}\Big] \ket*{-\mid}_3 \ ,\label{eq:N=3_h=3/2_REG1_Lifting_6}\\[1ex]
        \ket{\vtikz[scale=0.3]{\ddiag{1,1}[(0,0)][0.15]}_{\ydiagram{1}}}_{\frac32,\frac12}^{(0,\frac12)} &= \frac16 \Big[ \ep_{\Bd\Cd}\ep_{BC}\, \alpha^{\Bd B}_{-\frac13}\,\alpha^{\Cd C}_{-\frac13}\, \psi^{-\Ad}_{\frac16} - \frac13 \ep_{\Bd\Cd} \, \psi^{+\Ad}_{-\frac56}\,\psi^{-\Bd}_{\frac16}\,\psi^{-\Cd}_{\frac16}\Big] \ket*{-\mid}_3 \ ,\label{eq:N=3_h=3/2_REG1_Lifting_7}\\[1ex]
        \ket{\vtikz[scale=0.3]{\ddiag{1,1}[(0,0)][0.15]}_{\ydiagram{1}}}_{\frac32,\frac12}^{(\frac12,1)} &= \frac1{3\sqrt{2}} \sum_{g\in S_2}\Big[ \alpha^{\Ad_{g(1)}A}_{-\frac13} \psi^{-\Ad_{g(2)}}_{-\frac16} + \frac12 \alpha^{\Ad_{g(1)}A}_{-\frac23} \psi^{-\Ad_{g(2)}}_{\frac16} \Big] \ket*{-\mid}_3 \ ,\label{eq:N=3_h=3/2_REG1_Lifting_8}\\[1ex]
        \ket{\vtikz[scale=0.3]{\ddiag{1,1}[(0,0)][0.15]}_{\ydiagram{1}}}_{\frac32,\frac12}^{(1,\frac32)} &= \frac1{12\sqrt{6}} \sum_{g\in S_2}\sum_{h\in S_3} \alpha^{\Ad_{h(1)}A_{g(1)}}_{-\frac13} \alpha^{\Ad_{h(2)}A_{g(2)}}_{-\frac13} \psi^{-\Ad_{h(3)}}_{\frac16} \ket*{-\mid}_3 \ ,\label{eq:N=3_h=3/2_REG1_Lifting_9}\\[1ex]
        \ket{\vtikz[scale=0.3]{\ddiag{1,1}[(0,0)][0.15]}_{\ydiagram{2,1}}}_{\frac32,\frac12}^{(0,\frac12)} &= \frac{1}{27\sqrt{10}} \bigg(2\sum_{I=1}^{3} \cO^{\Ad}_{\YTscriptsize\ydiagram{2,1},I} \tilde{\cO}_{\YTscriptsize\ydiagram{2,1},I} - \sum_{\substack{I,\It=1\\ I\neq\It}}^{3} \cO^{\Ad}_{\YTscriptsize\ydiagram{2,1},I} \tilde{\cO}_{\YTscriptsize\ydiagram{2,1},\It}\bigg) \ket*{-\mid}^{[1]}_1\ket*{-\mid}^{[2]}_1\ket*{-\mid}^{[3]}_1 \ ,\label{eq:N=3_h=3/2_REG1_Lifting_10}\\[1ex]
        \ddket{}{1}{1}[(0,0)]{2,1}_{\frac32,\frac12}^{(0,\frac32)} &= \frac{1}{9\sqrt{6}} \bigg(2\sum_{I=1}^{3} \cO^{\Ad_1\!\Ad_2\!\Ad_3}_{\YTscriptsize\ydiagram{2,1},I} \tilde{\cO}_{\YTscriptsize\ydiagram{2,1},I} - \sum_{\substack{I,\It=1\\ I\neq\It}}^{3} \cO^{\Ad_1\!\Ad_2\!\Ad_3}_{\YTscriptsize\ydiagram{2,1},I} \tilde{\cO}_{\YTscriptsize\ydiagram{2,1},\It} \bigg)\ket*{-\mid}^{[1]}_1\ket*{-\mid}^{[2]}_1\ket*{-\mid}^{[3]}_1 \ ,\label{eq:N=3_h=3/2_REG1_Lifting_11}
        \end{align}
\end{subequations}
where here the strand-anti-symmetric modes $X^{[12]_2}$ are defined in \eqref{eq:psi_asy_def} and where $\tilde{\cO}_{\YTscriptsize\ydiagram{2,1},\It}$ is defined in \eqref{eq:OtI_{2,1}_def} and 
\begin{subequations}
\begin{align}
    \cO^{\Ad}_{\YTscriptsize\ydiagram{2,1},I} &= \epsilon_{\!\Bd\Cd} \bigg[\!-3\psi^{+\Ad[I]}_{-\frac12}\psi^{+\Bd[I]}_{-\frac12}\psi^{-\Cd[I]}_{-\frac12} +\sum_{\substack{J=1\\J\neq I}}^3 \Big(3\psi^{+\Ad[I]}_{-\frac12}\psi^{+\Bd[I]}_{-\frac12}\psi^{-\Cd[J]}_{-\frac12} + 3\psi^{+\Ad[J]}_{-\frac12}\psi^{+\Bd[J]}_{-\frac12}\psi^{-\Cd[I]}_{-\frac12}\nonumber\\
    & -\psi^{+\Ad[I]}_{-\frac12}\psi^{+\Bd[J]}_{-\frac12}\psi^{-\Cd[I]}_{-\frac12} + \psi^{+\Ad[J]}_{-\frac12}\psi^{+\Bd[I]}_{-\frac12}\psi^{-\Cd[I]}_{-\frac12} -\psi^{+\Ad[I]}_{-\frac12}\psi^{+\Bd[J]}_{-\frac12}\psi^{-\Cd[J]}_{-\frac12} \nonumber\\
    & - 5\psi^{+\Ad[J]}_{-\frac12}\psi^{+\Bd[I]}_{-\frac12}\psi^{-\Cd[J]}_{-\frac12}\Big) + 2\!\!\sum_{\substack{J,K=1\\J\neq K\neq I}}^3\!\! \Big( \psi^{+\Ad[J]}_{-\frac12}\psi^{+\Bd[I]}_{-\frac12}\psi^{-\Cd[K]}_{-\frac12} - \psi^{+\Ad[J]}_{-\frac12}\psi^{+\Bd[K]}_{-\frac12}\psi^{-\Cd[I]}_{-\frac12}\Big)\bigg] \ ,\label{eq:cO_h=3/2_def1}\\
    \cO^{\Ad_1\!\Ad_2\!\Ad_3}_{\YTscriptsize\ydiagram{2,1},I} &= \frac1{3!} \sum_{\sigma\in S_3}\Bigg[ \sum_{\substack{J=1\\J\neq I}}^3 \Big(\psi^{+\Ad_{\sigma(1)}[I]}_{-\frac12} \psi^{+\Ad_{\sigma(2)}[J]}_{-\frac12} \psi^{-\Ad_{\sigma(3)}[I]}_{-\frac12} -2\psi^{+\Ad_{\sigma(1)}[I]}_{-\frac12}\psi^{+\Ad_{\sigma(2)}[J]}_{-\frac12} \psi^{-\Ad_{\sigma(3)}[J]}_{-\frac12}\Big) \nonumber\\
    &\hspace{2cm} + \sum_{\substack{J,K=1\\J\neq K\neq I}}^3 \psi^{+\Ad_{\sigma(1)}[I]}_{-\frac12} \psi^{+\Ad_{\sigma(2)}[J]}_{-\frac12} \psi^{-\Ad_{\sigma(3)}[K]}_{-\frac12} \Bigg] \ ,\label{eq:cO_h=3/2_def2}\\
    \tilde{\cO}_{\YTscriptsize\ydiagram{2,1},\It} &= \psit^{\pld\od[\tilde{I}]}_{-\frac12}\psit^{\pld\td[\tilde{I}]}_{-\frac12} + \sum_{\substack{\tilde{J},\tilde{K}=1\\\tilde{J}\neq \tilde{K}\neq\tilde{I}}}^3 \psit^{\pld\od[\tilde{J}]}_{-\frac12}\psit^{\pld\td[\tilde{K}]}_{-\frac12} \ .\label{eq:OtI_{2,1}_def}
\end{align}
\end{subequations}
%
Note that the choice of $\cO^{\Ad}_{\YTscriptsize\ydiagram{2,1},I}$ is not unique because it can always be redefined by $\cO^{\Ad}_{\YTscriptsize\ydiagram{2,1},I} \to \cO^{\Ad}_{\YTscriptsize\ydiagram{2,1},I} + X$ where $X$ is independent of the index $I$. Since $\sum_{\It} \tilde{\cO}_{\YTscriptsize\ydiagram{2,1},\It}=0$, $X$ will drop out of the full state of the form \eqref{eq:N=3_h=3/2_REG1_Lifting_10}. In terms of $S_3$ representation theory this stems from the fact that the index $I$ is of the 3-dimensional natural permutation representation which decomposes into the $S_3$-invariant $\YTnormalsize\ydiagram{3}$ representation and $\ydiagram{2,1}$. The $\YTnormalsize\ydiagram{3}$ representation in this case contains $S_3$-invariant terms of the form $\frac13\sum_I \cO^{\Ad}_{I}$ and so such terms can always be added to $\cO^{\Ad}_{\YTscriptsize\ydiagram{2,1},I}$. The choice of $\cO^{\Ad}_{\YTscriptsize\ydiagram{2,1},I}$ given in \eqref{eq:cO_h=3/2_def1} is such that it forms an $su(2)_2$ doublet.

Primary states in $\scrA$-algebra representations contributing to the second REG sector are
\begin{subequations} \label{eq:N=3_h=3/2_REG2_Lifting}
    \begin{align}
        \ket{\vtikz[scale=0.3]{\ddiag{2,2}[(0,0)][0.15]}}_{\!\frac32,\frac12}^{\!(0,\frac12)} &= \frac{1}{9\sqrt{30}} \bigg(2\sum_{I=1}^{3} \cO^{\Ad}_{\YTscriptsize\ydiagram{2,1},I} \psit^{\pld\td[I]}_{-\frac12} - \sum_{\substack{I,\It=1\\ I\neq\It}}^{3} \cO^{\Ad}_{\YTscriptsize\ydiagram{2,1},I} \psit^{\pld\td[\It]}_{-\frac12}\bigg) \ket*{-\mid}^{[1]}_1\ket*{-\mid}^{[2]}_1\ket*{-\mid}^{[3]}_1 \, ,\label{eq:N=3_h=3/2_REG2_Lifting_1}\\
        \ket{\vtikz[scale=0.3]{\ddiag{2,2}[(0,0)][0.15]}}_{\!\frac32,\frac12}^{\!(0,\frac32)} &= \frac{1}{9\sqrt{2}} \bigg(2\sum_{I=1}^{3} \cO^{\Ad_1\!\Ad_2\!\Ad_3}_{\YTscriptsize\ydiagram{2,1},I} \psit^{\pld\td[I]}_{-\frac12} - \sum_{\substack{I,\It=1\\ I\neq\It}}^{3} \cO^{\Ad_1\!\Ad_2\!\Ad_3}_{\YTscriptsize\ydiagram{2,1},I} \psit^{\pld\td[\It]}_{-\frac12}\bigg) \ket*{-\mid}^{[1]}_1\ket*{-\mid}^{[2]}_1\ket*{-\mid}^{[3]}_1 \ ,\label{eq:N=3_h=3/2_REG2_Lifting_2}\\
        \ket{\vtikz[scale=0.3]{\ddiag{1,2}[(0,0)][0.15]}}_{\!\frac32,\frac12}^{\!(\frac12,\frac12)} &= \frac{\ep_{\Bd\Cd}}{12\sqrt{3}}  \Big[\alpha^{\Ad A[1]}_{-\frac12} \psi^{+\Bd[12]_2}_{-\frac12} \psi^{-\Cd[1]}_0 - \alpha^{\Bd A[1]}_{-\frac12} \psi^{+\Cd[12]_2}_{-\frac12} \psi^{-\Ad[1]}_0 \Big] \psit^{\pld \td[12]_2}_{-\frac12} \ket*{-\mid}_2^{[1]}\ket*{-\mid}^{[2]}_1 \ ,\label{eq:N=3_h=3/2_REG2_Lifting_3}\\
        \ket{\vtikz[scale=0.3]{\ddiag{1,2}[(0,0)][0.15]}}_{\!\frac32,\frac12}^{\!(\frac12,\frac32)} &= \frac1{6\sqrt{2}} \frac1{3!} \sum_{g\in S_3} \alpha^{\Ad_{g(1)} A[1]}_{-\frac12} \psi^{+\Ad_{g(2)}[12]_2}_{-\frac12} \psi^{-\Ad_{g(3)}[1]}_0 \psit^{\pld \td[12]_2}_{-\frac12} \ket*{-\mid}_2^{[1]}\ket*{-\mid}^{[2]}_1 \ ,\label{eq:N=3_h=3/2_REG2_Lifting_4}
    \end{align}
\end{subequations}
where $\cO^{\Ad}_{\YTscriptsize\ydiagram{2,1},I}$ and $\cO^{\Ad_1\!\Ad_2\!\Ad_3}_{\YTscriptsize\ydiagram{2,1},I}$ are defined in \eqref{eq:cO_h=3/2_def1} and \eqref{eq:cO_h=3/2_def2} respectively and $\psi^{[12]_2}$ is defined in \eqref{eq:psi_asy_def}.

The remaining states at this level are in isolated $\scrA$-multiplets and therefore are unlifted; these states are given as follows:
\begin{subequations} \label{eq:N=3_h=3/2_UL}
\begin{align}
    \ket{\vtikz[scale=0.3]{\ddiag{1,3}[(0,0)][0.15]}}_{\!\frac32,\frac12}^{\!(0,\frac12)} &=
    \frac{\sqrt{3}}{\sqrt{2}(3!)^2} \sum_{g,h\in S_3}\sgn(g\cdot h)\ep_{\Bd\Cd} \bigg[
    \psi^{-\Ad\,[g(1)]}_{-\frac12}\, \psi^{+\Bd\,[g(1)]}_{-\frac12}\, \psi^{+\Cd\,[g(2)]}_{-\frac12}\nonumber\\
    &\quad+ \psi^{-\Ad\,[g(1)]}_{-\frac12}\, \psi^{+\Bd\,[g(2)]}_{-\frac12}\, \psi^{+\Cd\,[g(1)]}_{-\frac12} + \psi^{-\Ad\,[g(2)]}_{-\frac12}\, \psi^{+\Bd\,[g(1)]}_{-\frac12}\, \psi^{+\Cd\,[g(1)]}_{-\frac12} \bigg]\nonumber\\
    &\hspace{4cm}\times \psit^{\pld\td[h(1)]}_{-\frac12}\, \psit^{\pld\td[h(2)]}_{-\frac12} \ket*{-\mid}_1^{[1]}\ket*{-\mid}^{[2]}_1\ket*{-\mid}^{[3]}_1 \ , \label{eq:N=3_h=3/2_UL_1}\\
    \ket{\vtikz[scale=0.3]{\ddiag{1,2}[(0,0)][0.15]}}_{\!\frac32,\frac12}^{\!(0,0)} &= 
    \frac{\epsilon_{\Ad\Bd}}{4\sqrt{15}}\bigg[\epsilon_{AB}\, \alpha^{\Ad A[1]}_{-\frac12}\,\alpha^{\Bd B[1]}_{-\frac12} -\frac{1}{3}\,\psi^{+\Ad[12]_2}_{-\frac12}\,\psi^{-\Bd[12]_2}_{-\frac12} + \psi^{+\Ad[1]}_{-1}\, \psi^{-\Bd[1]}_{0} \nonumber\\
    &\qquad\qquad -\frac{1}{12}\,\epsilon_{\Cd\Dd}\; \psi^{+\Ad[12]_2}_{-\frac12}\, \psi^{+\Bd[12]_2}_{-\frac12}\, \psi^{-\Cd[1]}_{0}\, \psi^{-\Dd[1]}_{0} \bigg] \psit^{\pld\td[12]_2}_{-\frac12}\,\ket*{-\dot{-}}_2^{[1]}\,\ket*{-\dot{-}}_1^{[2]} \ , \label{eq:N=3_h=3/2_UL_2}\\
    \ket{\vtikz[scale=0.3]{\ddiag{1,2}[(0,0)][0.15]}}_{\!\frac32,\frac12}^{\!(0,1)} &= 
    \frac{1}{6\sqrt{6}}\frac1{2!}\sum_{g\in S_2} \psi^{+\Ad_{g(1)}[12]_2}_{-\frac12}\, \psi^{-\Ad_{g(2)}[12]_2}_{-\frac12}\, \psit^{\pld\td[12]_2}_{-\frac12}\,\ket*{-\mid}_2^{[1]}\ket*{-\mid}_1^{[2]} \ . \label{eq:N=3_h=3/2_UL_3}
\end{align}
\end{subequations}
We summarise the anomalous dimensions and representative states of each $\scrG$-multiplet in Table~\ref{tab:N=3_h=3/2_lift_tab}.
\begin{table}[tbh]
    \centering\YTscriptsize\YTtop
    \begin{tabular}{c|c|c|c|c}
        $\cR^{\scrG}_{\jt,j_1,\jt_2}$ & $\ket{\psi}$ & $\sim\cGt^{\pld A}\ket{\psi}$ & $\sim\cGt^{\pld 1}\cGt^{\pld 2}\ket{\psi}$ & $\delta h/(g^2\pi^2)$ \\[2pt]
        \hline
        \rule{0pt}{4ex} $\cR^{\scrG}_{0,0,0}$ & $\ket{\vtikz[scale=0.3]{\ddiag{2,1}[(0,0)][0.15]}}_{\frac32,\frac12}^{(0,0)}$ & $\ddket{}{1}{1}[(0,0)]{1}_{\frac32,\frac12}^{(\frac12,0)}$ & $\ket{\vtikz[scale=0.3]{\ddiag{2,1}[(1.15,0)][0.15]}}_{\frac32,\frac12}^{(0,0)}$ & $\frac{5}{36}$ \\[2ex]
        $\cR^{\scrG}_{0,0,0}$ & $\ket{\vtikz[scale=0.3]{\ddiag{2,1}[(0,0)][0.15]}}_{\frac32,\frac12}^{(0,1)}$ & $\ddket{}{1}{1}[(0,0)]{1}_{\frac32,\frac12}^{(\frac12,1)}$ & $\ket{\vtikz[scale=0.3]{\ddiag{2,1}[(1.15,0)][0.15]}}_{\frac32,\frac12}^{(0,1)}$ & $\frac14$ \\[2ex]
        $\cR^{\scrG}_{0,\frac12,0}$ & $\ket{\vtikz[scale=0.3]{\ddiag{2,1}[(0,0)][0.15]}}_{\frac32,\frac12}^{(\frac12,\frac32)}$ & $\ddket{}{1}{1}[(0,0)]{2,1}_{\frac32,\frac12}^{(0,\frac32)} , \ddket{}{1}{1}[(0,0)]{1}_{\frac32,\frac12}^{(1,\frac32)}$ & $\ket{\vtikz[scale=0.3]{\ddiag{2,1}[(1.15,0)][0.15]}}_{\frac32,\frac12}^{(\frac12,\frac32)}$ & $\frac14$ \\[2ex]
        $\cR^{\scrG}_{\frac12,0,0}$ & $\ket{\vtikz[scale=0.3]{\ddiag{3,1}[(0,0)][0.15]}}_{\frac32,\frac12}^{(0,\frac12)}$ & $\ket{\vtikz[scale=0.3]{\ddiag{2,1}[(0,0)][0.15]}}_{\frac32,\frac12}^{(\frac12,\frac12)}$ & $\ket{\rm top}_{\frac32,\frac12}^{(0,\frac12)}$ & $\frac3{16}$ \\[2ex]
        $\cR^{\scrG}_{0,0,\frac12}$ & $\ket{\vtikz[scale=0.3]{\ddiag{2,2}[(0,0)][0.15]}}_{\frac32,\frac12}^{(0,\frac12)}$ & $\ket{\vtikz[scale=0.3]{\ddiag{1,2}[(0,0)][0.15]}}_{\frac32,\frac12}^{(\frac12,\frac12)}$ & $\ket{\vtikz[scale=0.3]{\ddiag{2,2}[(1.15,0)][0.15]}}_{\frac32,\frac12}^{(0,\frac12)}$ & $\frac{5}{32}$ \\[2ex]
        $\cR^{\scrG}_{0,0,\frac12}$ & $\ket{\vtikz[scale=0.3]{\ddiag{2,2}[(0,0)][0.15]}}_{\frac32,\frac12}^{(0,\frac32)}$ & $\ket{\vtikz[scale=0.3]{\ddiag{1,2}[(0,0)][0.15]}}_{\frac32,\frac12}^{(\frac12,\frac32)}$ & $\ket{\vtikz[scale=0.3]{\ddiag{2,2}[(1.15,0)][0.15]}}_{\frac32,\frac12}^{(0,\frac32)}$ & $\frac{1}{4}$
        \YTcenter
    \end{tabular}
    \caption{\sl A summary of lifting at $N=3$ for $h=\frac32$, $j=\frac12$, using the $\cGt$-quartet of the state $\ket{\psi}$ in the second column. The state $\ket{\rm top}_{\frac32,\frac12}^{(0,\frac12)}$ is defined in \eqref{eq:N=3_h=3/2_Q4_lifted1}. Each row represents the corresponding row of Table~\ref{tab:N=3_h=3/2_lifting}.}
    \label{tab:N=3_h=3/2_lift_tab}
\end{table}

\subsubsection*{General-$N$ examples}

Here we give the explicit forms of general-$N$ states discussed in the $(h,j,j_2,\jt_2)=(\frac32,\frac12,\frac12,0)$ sub-sector example of Section~\ref{ssec:h=3/2}, leading to the anomalous dimension \eqref{eq:genN_h=3/2_j2=1/2_jt2=0}
\begin{align}
    \YTscriptsize
        \ddket{N}{5}{1}[(0,0)]{5}_{\frac32,\frac12;N}^{(0,\frac12)} &= \sqrt{\frac{N}{(N-1)(N-2)}}\, \sum_{I=1}^{N}
        \delta\psi^{+\dot1[I]}_{-\frac12}\,\delta\psi^{+\dot2[I]}_{-\frac12}\,\delta\psi^{-\dot A[I]}_{-\frac12} \bigotimes_{J=1}^N \ket*{-\mid}_1^{[J]} \ , \label{eq:genN_h=3/2_G1_state1} \\[1ex]
        \ddket{N-1}{4}{1}[(0,0)]{4}_{\frac32,\frac12;N}^{(\frac12,\frac12)} &= \sqrt{\frac{N-2}{24N}}\;\epsilon_{\dot B\dot C}\Big(
        \alpha^{\dot AA[1]}_{-\frac12}\,W^{+\dot B}_{2,N}\,\psi^{-\dot C[1]}_{0} \nonumber\\
        &\hspace{3cm}- \alpha^{\dot BA[1]}_{-\frac12}\,W^{+\dot C}_{2,N}\,\psi^{-\dot A[1]}_{0}\Big) \ket*{-\mid}_2^{[1]}\bigotimes_{J=2}^{N-1} \ket*{-\mid}_1^{[J]} \ , \label{eq:genN_h=3/2_G1_state2}
\end{align}
where $W^{\alpha\dot A}_{2,N,\frac12}$ and $\delta\psi^{\alpha\dot A[I]}_{-\frac12}$ are defined below in \eqref{eq:genN_mode_combos}.
\medskip

Here we give the explicit forms of general-$N$ states discussed in the $(h,j,j_2,\jt_2)=(\frac32,\frac12,0,\frac12)$ sub-sector example of Section~\ref{sssec:j2=0_jt2=1/2} relevant to the monotone sequence whose $N=3$ form is \eqref{eq:N=3_h=3/2_UL_2}. A basis of $(j_1,j_2)=(0,0)$ primaries into which \eqref{eq:N=3_h=3/2_UL_2} embeds for general $N$ is (we give states at the bottom left vertex of these diamond diagrams, i.e.~states with $\mt=1$, $\mt_2=-\frac12$)
\begin{subequations} \label{eq:genN_h=3/2_states}
    \begin{align}
        S_{1;N} &= \epsilon_{\Ad\Bd}\bigg[\epsilon_{AB}\,\alpha^{\Ad A[1]}_{-\frac12}\alpha^{\Bd B[1]}_{-\frac12}+\psi^{+\Ad[1]}_{-1}\psi^{-\Bd[1]}_{0}
        -\frac{N-2}{N}\,W^{+\Ad}_{2,N,\frac12}W^{-\Bd}_{2,N,\frac12}\nonumber\\
        &\qquad -\frac{N-2}{4N}\,\epsilon_{\dot C\dot D}\,W^{+\Ad}_{2,N,\frac12}W^{+\Bd}_{2,N,\frac12}\,\psi^{-\dot C[1]}_{0}\psi^{-\dot D[1]}_{0}\bigg]
        \tilde W^{\pld\td}_{2,N,\frac12}\,\ket*{-\mid}_2^{[1]}\bigotimes_{I=2}^{N-1}\ket*{-\mid}_1^{[I]} \ ,\label{eq:genN_h=3/2_state_1}\\
        S_{2;N} &= \epsilon_{\Ad\Bd}\bigg[(N-3)\Big(\epsilon_{AB}\,\alpha^{\Ad A[1]}_{-\frac12}\alpha^{\Bd B[1]}_{-\frac12}+\psi^{+\Ad[1]}_{-1}\psi^{-\Bd[1]}_{0}\Big)
        -\sum_{J=2}^{N-1}\Big(2\,U^{+\Ad[J]}_{2,N,\frac12}U^{-\Bd[J]}_{2,N,\frac12}\nonumber\\
        &\qquad\quad+\frac12\,\epsilon_{\dot C\dot D}\,U^{+\Ad[J]}_{2,N,\frac12}\,U^{+\Bd[J]}_{2,N,\frac12}\,\psi^{-\dot C[1]}_{0}\psi^{-\dot D[1]}_{0}\Big)\bigg]
        \tilde W^{\pld\td}_{2,N,\frac12}\,\ket*{-\mid}_2^{[1]}\bigotimes_{I=2}^{N-1}\ket*{-\mid}_1^{[I]} \ ,\label{eq:genN_h=3/2_state_2}\\
        S_{3;N} &= \epsilon_{\Ad\Bd}\sum_{J=2}^{N-1}\bigg[W^{+\Ad}_{2,N,\frac12}U^{-\Bd[J]}_{2,N,\frac12}+U^{+\Ad[J]}_{2,N,\frac12}W^{-\Bd}_{2,N,\frac12}
        \nonumber\\
        &\qquad\qquad\ \ +\frac12\,\epsilon_{\dot C\dot D}\,W^{+\Ad}_{2,N,\frac12}U^{+\Bd[J]}_{2,N,\frac12}\,\psi^{-\dot C[1]}_{0}\psi^{-\dot D[1]}_{0}\bigg]
        \tilde U^{\pld\td[J]}_{2,N,\frac12}\,\ket*{-\mid}_2^{[1]}\bigotimes_{I=2}^{N-1}\ket*{-\mid}_1^{[I]} \ ,\label{eq:genN_h=3/2_state_3}\\
        S_{4;N} &= \epsilon_{\Ad\Bd}\sum_{J=2}^{N-1}\Big[U^{+\Ad[J]}_{2,N,\frac12}W^{-\Bd}_{2,N,\frac12}-W^{+\Ad}_{2,N,\frac12}U^{-\Bd[J]}_{2,N,\frac12}\Big]
        \tilde U^{\pld\od[J]}_{2,N,\frac12}\,\ket*{-\mid}_2^{[1]}\bigotimes_{I=2}^{N-1}\ket*{-\mid}_1^{[I]} \ ,\label{eq:genN_h=3/2_state_4}\\
        S_{5;N} &= \epsilon_{\Ad\Bd}\sum_{J=2}^{N-1}\bigg[\frac14\,\epsilon_{\dot C\dot D}\,U^{+\Ad[J]}_{2,N,\frac12}\,U^{+\Bd[J]}_{2,N,\frac12}\,\psi^{-\dot C[1]}_{0}\psi^{-\dot D[1]}_{0} \nonumber\\
        &\qquad\qquad\qquad + U^{+\Ad[J]}_{2,N,\frac12}\,U^{-\Bd[J]}_{2,N,\frac12}\bigg] \tilde U^{\pld\td[J]}_{2,N,\frac12}\,\ket*{-\mid}_2^{[1]}\bigotimes_{I=2}^{N-1}\ket*{-\mid}_1^{[I]} \ ,\label{eq:genN_h=3/2_state_5}
    \end{align}
\end{subequations}
where the following mode combinations\footnote{The mode combinations $U$ and $W$ are adapted to the standard representation of $S_{N-1}$ and satisfy, for example, $\sum_{I=2}^{N-1}U^{[I]}=0$.} have been used
\begin{subequations} \label{eq:genN_mode_combos}
    \begin{align}
        W^{\alpha \Ad}_{k,N,r} &\equiv \psi^{\alpha\Ad[1]}_{-r} - \frac{k}{N-k} \sum_{I=2}^{N-k+1} \psi^{\alpha\Ad[I]}_{-r} \ ,\label{eq:W_psi_def1}\\
        U^{\alpha \Ad[J]}_{k,N,r} &\equiv \psi^{\alpha\Ad[J]}_{-r} - \frac{1}{N-k} \sum_{I=2}^{N-k+1} \psi^{\alpha\Ad[I]}_{-r} \quad,\quad 2\leq J\leq N-k+1 \ ,\label{eq:U_psi_def1}\\
        \delta\psi^{\alpha\dot A[I]}_{-\frac12} &\equiv \psi^{\alpha\dot A[I]}_{-\frac12}-\frac1N\sum_{J=1}^{N}\psi^{\alpha\dot A[J]}_{-\frac12} \quad,\quad 1\leq I\leq N \ , \label{eq:delta_psi_def}
    \end{align}
\end{subequations}
with the right-moving mode combinations $\tilde{W}^{\ad \Ad}_{k,N,r}$ and $\tilde{U}^{\ad \Ad[J]}_{k,N,r}$ defined analogously. At $N=4$ \eqref{eq:genN_h=3/2_state_5} vanishes, while at $N=3$ the states \eqref{eq:genN_h=3/2_state_2} -- \eqref{eq:genN_h=3/2_state_5} all vanish due to the fact that $U^{[2]}_{2,3,\frac12}=\tilde{U}^{[2]}_{2,3,\frac12}=0$. This leaves just $S_{1;3}\sim \ket{\vtikz[scale=0.3]{\ddiag{1,2}[(0,0)][0.15]}}_{\!\frac32,\frac12}^{\!(0,0)}$ at $N=3$ as expected.

A basis of primaries on the space of superpartners of the lifted combinations of the states in \eqref{eq:genN_h=3/2_states} is (we again quote the states at the bottom left vertex of their diamond diagrams, in this case with $\mt=\frac32$, $\mt_2=\frac12$)
\begin{subequations} \label{eq:genN_h=3/2_Ps}
    \begin{align}
        P_{1;N} &= \sqrt{\frac{N-3}{27N}}\;\epsilon_{\Ad\Bd}\Big(\alpha^{\Ad1[1]}_{-\frac13}\psi^{-\Bd[1]}_{-\frac16}
        -\frac12\,\alpha^{\Ad1[1]}_{-\frac23}\psi^{-\Bd[1]}_{\frac16}\Big) \tilde W^{\pld\td}_{3,N,\frac12}\ket*{-\mid}_3^{[1]}\bigotimes_{I=2}^{N-2}\ket*{-\mid}_1^{[I]} \ , \label{eq:genN_h=3/2_P1}\\
        P_{2;N} &= \frac{N-3}{9\sqrt2\,N}\;\epsilon_{\Ad\Bd}\,\alpha^{\Ad1[1]}_{-\frac13}\,W^{+\Bd}_{3,N,\frac12}\, \tilde{W}^{\pld\td}_{3,N,\frac12}\, \psi^{-\od[1]}_{\frac16}\psi^{-\td[1]}_{\frac16} \ket*{-\mid}_3^{[1]} \bigotimes_{I=2}^{N-2} \ket*{-\mid}_1^{[I]} \ , \label{eq:genN_h=3/2_P2}\\
        P_{3;N} &= \frac{\epsilon_{\Ad\Bd}}{3\sqrt{2(N-4)}}\,\alpha^{\Ad1[1]}_{-\frac13} \sum_{J=2}^{N-2} U^{+\Bd[J]}_{3,N,\frac12}\, \tilde{U}^{\pld\td[J]}_{3,N,\frac12}\,\psi^{-\od[1]}_{\frac16}\psi^{-\td[1]}_{\frac16} \ket*{-\mid}_3^{[1]} \bigotimes_{I=2}^{N-2} \ket*{-\mid}_1^{[I]} \ . \label{eq:genN_h=3/2_P3}
    \end{align}
\end{subequations}
At $N=4$ the state \eqref{eq:genN_h=3/2_P3} vanishes due to $U^{[2]}_{3,4,\frac12}=0$.

\section{Details of states at $(h,j)=(2,0)$}
\label{app:(h,j)=(2,0)}

\subsection{$(j_2,\jt_2)=(1,0)$ sub-sector at $N=3$}
\label{ssec:j1j2=1/2,1}

Here we provide the explicit forms of contracted large $\cN=4$ primary states at $(h,j)=(2,0)$ for $N=3$ referred to in Section~\ref{ssec:N=2_fort}. For each $\scrA$-algebra multiplet we give only the lowest-weight state, as indicated by a black dot on each diamond diagram.

Primary states in the $\scrA$-algebra representation $\vtikz[scale=0.3]{\ddiag{1,1}}$ involved in the lifting of the state \eqref{eq:N=3_h=2_Q2_1}, as well as states degenerate with \eqref{eq:N=3_h=2_Q2_1} in $\vtikz[scale=0.3]{\ddiag{2,1}}$ representations, are given by
{\allowdisplaybreaks
\begin{subequations}
    \begin{align}
    \YTscriptsize
        \ddket{}{2}{1}[(0,0)][1]{2}_{2,0;3}^{(\frac12,1)} &= \frac{1}{12\sqrt{5}}\frac{1}{2!}\sum_{h\in S_2}\bigg[\!
        -2\alpha^{\dot A_{h(1)} A[12]_2}_{-1}\,\psi^{-\dot A_{h(2)}[12]_2}_{-\frac12} \nonumber\\
        &\qquad\qquad\ + \epsilon_{\dot C\dot D}\,\alpha^{\dot A_{h(1)} A[12]_2}_{-1}\,\psi^{-\dot A_{h(2)}[1]}_{0}\,\psi^{-\dot C[1]}_{0}\,\psi^{+\dot D[12]_2}_{-\frac12}\nonumber\\
        &\qquad\qquad\ + 2\,\epsilon_{\dot C\dot D}\,\alpha^{\dot A_{h(1)} A[1]}_{-\frac12}\,\psi^{-\dot A_{h(2)}[12]_2}_{-\frac12}\,\psi^{-\dot C[1]}_{0}\,\psi^{+\dot D[12]_2}_{-\frac12}\nonumber\\
        &\qquad\qquad\ -\epsilon_{\dot C\dot D}\,\alpha^{\dot A_{h(1)} A[1]}_{-\frac12}\,\psi^{-\dot C[12]_2}_{-\frac12}\,\psi^{-\dot A_{h(2)}[1]}_{0}\,\psi^{+\dot D[12]_2}_{-\frac12}
        \bigg]\ket*{-\dot{-}}_2^{[1]}\,\ket*{-\dot{-}}_1^{[2]} \ ,\label{eq:N=3_h=2_Q2_2}\\
        \ddket{}{2}{1}[(0,0)][2]{2}_{2,0;3}^{(\frac12,1)} &= \frac{1}{12\sqrt{30}}\frac1{2!}\sum_{h\in S_2}\bigg[\!
        -4\alpha^{\dot A_{h(1)} A[12]_2}_{-1}\,\psi^{-\dot A_{h(2)}[12]_2}_{-\frac12} \nonumber\\
        &\qquad\qquad\ + 2\,\epsilon_{\dot C\dot D}\,\alpha^{\dot A_{h(1)} A[12]_2}_{-1}\,\psi^{-\dot A_{h(2)}[1]}_{0}\,\psi^{-\dot C[1]}_{0}\,\psi^{+\dot D[12]_2}_{-\frac12}\nonumber\\
        &\qquad\qquad\ -\epsilon_{\dot C\dot D}\,\alpha^{\dot A_{h(1)} A[1]}_{-\frac12}\,\psi^{-\dot A_{h(2)}[12]_2}_{-\frac12}\,\psi^{-\dot C[1]}_{0}\,\psi^{+\dot D[12]_2}_{-\frac12}\nonumber\\
        &\qquad\qquad\ +3\,\epsilon_{\dot C\dot D}\,\alpha^{\dot A_{h(1)} A[1]}_{-\frac12}\,\psi^{-\dot C[12]_2}_{-\frac12}\,\psi^{-\dot A_{h(2)}[1]}_{0}\,\psi^{+\dot D[12]_2}_{-\frac12}\nonumber\\
        &\qquad\qquad\ -5\,\epsilon_{\dot C\dot D}\,\alpha^{\dot C A[1]}_{-\frac12}\,\psi^{-\dot A_{h(1)}[12]_2}_{-\frac12}\,\psi^{-\dot A_{h(2)}[1]}_{0}\,\psi^{+\dot D[12]_2}_{-\frac12}
        \bigg]\ket*{-\dot{-}}_2^{[1]}\,\ket*{-\dot{-}}_1^{[2]} \ ,\label{eq:N=3_h=2_Q2_3}\\
        \ddket{}{1}{1}[(0,0)]{1}_{2,0;3}^{(0,1)} &= \frac{1}{63\sqrt{2}}\frac1{2!}\sum_{h\in S_2}\bigg[
        18\,\psi^{-\dot A_{h(1)}}_{-\frac56}\,\psi^{-\dot A_{h(2)}}_{-\frac16}
        +3\,\psi^{-\dot A_{h(1)}}_{-\frac76}\,\psi^{-\dot A_{h(2)}}_{\frac16}\nonumber\\
        &\quad +\,\epsilon_{\dot C\dot D}\Big(
        -\psi^{-\dot A_{h(1)}}_{-\frac16}\,\psi^{-\dot A_{h(2)}}_{\frac16}\,\psi^{-\dot C}_{\frac16}\,\psi^{+\dot D}_{-\frac76}
        -6\,\psi^{-\dot A_{h(1)}}_{-\frac16}\,\psi^{-\dot C}_{-\frac16}\,\psi^{-\dot A_{h(2)}}_{\frac16}\,\psi^{+\dot D}_{-\frac56}
        \Big)\nonumber\\
        &\quad +\,\epsilon_{AB}\,\epsilon_{\dot C\dot D}\Big(
        -3\,\alpha^{\dot A_{h(1)} A}_{-\frac23}\,\alpha^{\dot A_{h(2)} B}_{-\frac13}\,\psi^{-\dot C}_{-\frac16}\,\psi^{-\dot D}_{\frac16}\nonumber\\
        &\quad+6\,\alpha^{\dot C A}_{-\frac23}\,\alpha^{\dot A_{h(1)} B}_{-\frac13}\,\psi^{-\dot A_{h(2)}}_{-\frac16}\,\psi^{-\dot D}_{\frac16}
        \Big)\bigg]\ket*{-\dot{-}}_3 \ ,\label{eq:N=3_h=2_Q2_4}\\
        \ddket{}{1}{1}[(0,0)][1]{1}_{2,0;3}^{(0,1)} &= \frac{1}{756\sqrt{3}}\frac1{2!} \sum_{h\in S_2}\bigg[
        24\,\psi^{-\dot A_{h(1)}}_{-\frac56}\,\psi^{-\dot A_{h(2)}}_{-\frac16}
        -192\,\psi^{-\dot A_{h(1)}}_{-\frac76}\,\psi^{-\dot A_{h(2)}}_{\frac16}\nonumber\\
        &\qquad +\,\epsilon_{\dot C\dot D}\left(
        64\,\psi^{-\dot A_{h(1)}}_{-\frac16}\,\psi^{-\dot A_{h(2)}}_{\frac16}\,\psi^{-\dot C}_{\frac16}\,\psi^{+\dot D}_{-\frac76}
        -8\,\psi^{-\dot A_{h(1)}}_{-\frac16}\,\psi^{-\dot C}_{-\frac16}\,\psi^{-\dot A_{h(2)}}_{\frac16}\,\psi^{+\dot D}_{-\frac56}
        \right)\nonumber\\
        &\qquad +\,\epsilon_{AB}\,\epsilon_{\dot C\dot D}\Big(
        45\,\alpha^{\dot A_{h(1)} A}_{-\frac23}\,\alpha^{\dot A_{h(2)} B}_{-\frac13}\,\psi^{-\dot C}_{-\frac16}\,\psi^{-\dot D}_{\frac16}
        +57\,\alpha^{\dot C A}_{-\frac23}\,\alpha^{\dot A_{h(1)} B}_{-\frac13}\,\psi^{-\dot A_{h(2)}}_{-\frac16}\,\psi^{-\dot D}_{\frac16}\nonumber\\
        &\qquad-147\,\alpha^{\dot A_{h(1)} A}_{-\frac23}\,\alpha^{\dot C B}_{-\frac13}\,\psi^{-\dot A_{h(2)}}_{-\frac16}\,\psi^{-\dot D}_{\frac16}
        \Big)\bigg]\ket*{-\dot{-}}_3 \ ,\label{eq:N=3_h=2_Q2_5}\\
        \ddket{}{1}{1}[(0,0)]{1}_{2,0;3}^{(1,1)} &= \frac{1}{24\sqrt{2}}\frac1{(2!)^2} \sum_{g,h\in S_2} \epsilon_{CD}\,\epsilon_{\dot C\dot D}\,\epsilon_{\dot E\dot F}\; \alpha^{\dot A_{h(1)} A_{g(1)}}_{-\frac13}\,\alpha^{\dot A_{h(2)} A_{g(2)}}_{-\frac13}\,\alpha^{\dot C C}_{-\frac13}\nonumber\\
        &\hspace{7cm}\times\alpha^{\dot D D}_{-\frac13}\,\psi^{-\dot E}_{\frac16}\,\psi^{-\dot F}_{\frac16} \ket*{-\dot{-}}_3 \ ,\label{eq:N=3_h=2_Q2_6}\\
        \ddket{}{1}{1}[(0,0)][1]{1}_{2,0;3}^{(1,1)} &= \frac{1}{12\sqrt{122}}\frac1{(2!)^2} \sum_{g,h\in S_2}\epsilon_{\dot C\dot D}\bigg[ \alpha^{\dot A_{h(1)} A_{g(1)}}_{-\frac23}\,\alpha^{\dot A_{h(2)} A_{g(2)}}_{-\frac23}\,\psi^{-\dot C}_{\frac16}\,\psi^{-\dot D}_{\frac16} \nonumber\\
        &\ - 8\,\alpha^{\dot A_{h(1)} A_{g(1)}}_{-\frac23}\,\alpha^{\dot A_{h(2)} A_{g(2)}}_{-\frac13}\,\psi^{-\dot C}_{-\frac16}\,\psi^{-\dot D}_{\frac16} + 16\,\alpha^{\dot C A_{g(1)}}_{-\frac23}\,\alpha^{\dot A_{h(1)} A_{g(2)}}_{-\frac13}\,\psi^{-\dot A_{h(2)}}_{-\frac16}\,\psi^{-\dot D}_{\frac16}\nonumber\\
        &\ - 12\,\alpha^{\dot A_{h(1)} A_{g(1)}}_{-\frac13}\,\alpha^{\dot A_{h(2)} A_{g(2)}}_{-\frac13}\,\psi^{-\dot C}_{-\frac16}\,\psi^{-\dot D}_{-\frac16} \bigg]\ket*{-\dot{-}}_3 \ ,\label{eq:N=3_h=2_Q2_7}\\
        \ddket{}{1}{1}[(0,0)][2]{1}_{2,0;3}^{(1,1)} &= \frac{1}{18\sqrt{366}}\frac1{(2!)^2} \sum_{g,h\in S_2}\!\ep_{\dot C\dot D}\bigg[\!-\!10\,\alpha^{\dot A_{h(1)} A_{g(1)}}_{-\frac23}\,\alpha^{\dot A_{h(2)} A_{g(2)}}_{-\frac23}\,\psi^{-\dot C}_{\frac16}\,\psi^{-\dot D}_{\frac16} \nonumber\\
        &\quad + 19\,\alpha^{\dot A_{h(1)} A_{g(1)}}_{-\frac23}\,\alpha^{\dot A_{h(2)} A_{g(2)}}_{-\frac13}\,\psi^{-\dot C}_{-\frac16}\,\psi^{-\dot D}_{\frac16} + 23\,\alpha^{\dot C A_{g(1)}}_{-\frac23}\,\alpha^{\dot A_{h(1)} A_{g(2)}}_{-\frac13}\,\psi^{-\dot A_{h(2)}}_{-\frac16}\,\psi^{-\dot D}_{\frac16}\nonumber\\
        &\quad - 61\,\alpha^{\dot A_{h(1)} A_{g(1)}}_{-\frac23}\,\alpha^{\dot C A_{g(2)}}_{-\frac13}\,\psi^{-\dot A_{h(2)}}_{-\frac16}\,\psi^{-\dot D}_{\frac16} \nonumber\\
        &\ - 2\,\alpha^{\dot A_{h(1)} A_{g(1)}}_{-\frac13}\,\alpha^{\dot A_{h(2)} A_{g(2)}}_{-\frac13}\,\psi^{-\dot C}_{-\frac16}\,\psi^{-\dot D}_{-\frac16} \bigg] \ket*{-\dot{-}}_3 \ ,\label{eq:N=3_h=2_Q2_8}\\
        \ddket{}{1}{1}[(0,0)]{2,1}_{2,0;3}^{(0,1)} &= \frac{1}{54}\bigg(2\sum_{I=1}^{3} \cO^{\Ad_1\Ad_2}_{\YTscriptsize\ydiagram{2,1},I} \tilde{\cO}_{\YTscriptsize\ydiagram{2,1},I} - \sum_{\substack{I,\It=1\\ I\neq\It}}^{3} \cO^{\Ad_1\Ad_2}_{\YTscriptsize\ydiagram{2,1},I} \tilde{\cO}_{\YTscriptsize\ydiagram{2,1},\It}\bigg) \ket*{-\mid}^{[1]}_1\ket*{-\mid}^{[2]}_1\ket*{-\mid}^{[3]}_1 \ ,\label{eq:N=3_h=2_Q2_9}
    \end{align}
\end{subequations}}
where strand-anti-symmetric modes $O^{[12]_2}$ here are as defined in \eqref{eq:psi_asy_def}, $\tilde{\cO}_{\YTscriptsize\ydiagram{2,1},\It}$ is defined in \eqref{eq:OtI_{2,1}_def}, and
\begin{align}
    \cO^{\Ad_1\Ad_2}_{\YTscriptsize\ydiagram{2,1},I} &= -\frac14\frac1{2!} \sum_{g\in S_2}\epsilon_{\dot C\dot D}\Big(
    \psi^{+\dot C\,[JK]_1}_{-\frac12}\,\psi^{+\dot D\,[IJK]}_{-\frac12}\,
    \psi^{-\Ad_{g(1)}\,[JK]_1}_{-\frac12}\,\psi^{-\Ad_{g(2)}\,[IJK]}_{-\frac12} \nonumber\\*
    &\hspace{2cm}+\psi^{+\Ad_{g(1)}\,[JK]_1}_{-\frac12}\,\psi^{+\Ad_{g(2)}\,[IJK]}_{-\frac12}\,
    \psi^{-\dot C\,[JK]_1}_{-\frac12}\,\psi^{-\dot D\,[IJK]}_{-\frac12}\Big) \ ,
\end{align}
with $X^{[JK]_1}$ defined in \eqref{eq:psi_asy_def} and
\begin{align}
    %
    \psi^{\pm\dot A\,[IJK]}_{-\frac12} &\equiv 2\psi^{\pm\dot A\,[I]}_{-\frac12}-\psi^{\pm\dot A\,[J]}_{-\frac12}-\psi^{\pm\dot A\,[K]}_{-\frac12} \ .
\end{align}

\subsection{$(j_2,\jt_2)=(\frac32,\frac12)$ sub-sector for general $N$}
\label{ssec:j1j2=1/2,3/2}

Primary states in the $\scrA$-algebra representation $\vtikz[scale=0.3]{\ddiag{1,2}}$ involved in the lifting of the state \eqref{eq:genN_h=2_Fort} at $N=3$ are given by
\begin{subequations} \label{eq:N=3_h=2_Q3_12}
    \begin{align}
        \ket{\vtikz[scale=0.3]{\ddiag{1,2}[(0,0)][0.15]}}_{\!2,0;3}^{\!(0,\frac32)} &= \frac{1}{12\sqrt{3}}\frac1{3!} \sum_{g\in S_3}\Big[ \psi^{-\dot A_{g(1)}[12]_2}_{-\frac12}\,\psi^{-\dot A_{g(2)}[1]}_{0}\,\psi^{+\dot A_{g(3)}[1]}_{-1}\,\tilde\psi^{\dot+\dot1[12]_2}_{-\frac12} \nonumber\\
        &\ + \psi^{-\dot A_{g(1)}[1]}_{-1}\,\psi^{-\dot A_{g(2)}[1]}_{0}\,\psi^{+\dot A_{g(3)}[12]_2}_{-\frac12}\,\tilde\psi^{\dot+\dot1[12]_2}_{-\frac12}\nonumber\\
        &\ -\epsilon_{AB}\,\alpha^{\dot A_{g(1)} A[12]_2}_{-1}\,\alpha^{\dot A_{g(2)} B[1]}_{-\frac12}\,\psi^{-\dot A_{g(3)}[1]}_{0}\,\tilde\psi^{\dot+\dot1[12]_2}_{-\frac12} \Big]\ket*{-\dot{-}}_2^{[1]}\ket*{-\dot{-}}_1^{[2]} \ ,\label{eq:N=3_h=2_Q3_1}\\
        \ket{\vtikz[scale=0.3]{\ddiag{1,2}[(0,0)][0.15]}}_{\!2,0;3}^{\!(1,\frac32)} &= \frac{1}{12\sqrt{6}}\frac1{2!3!} \sum_{g\in S_2}\sum_{h\in S_3}\Big[ 2\,\alpha^{\dot A_{h(1)} A_{g(1)}[12]_2}_{-1}\,\alpha^{\dot A_{h(2)} A_{g(2)}[1]}_{-\frac12}\,\psi^{-\dot A_{h(3)}[1]}_{0}\,\tilde\psi^{\dot+\dot1[12]_2}_{-\frac12}\nonumber\\
        &\ +2\,\alpha^{\dot A_{h(1)} A_{g(1)}[1]}_{-\frac12}\,\alpha^{\dot A_{h(2)} A_{g(2)}[1]}_{-\frac12}\,\psi^{-\dot A_{h(3)}[12]_2}_{-\frac12}\,\tilde\psi^{\dot+\dot1[12]_2}_{-\frac12}\nonumber\\
        &\ -\epsilon_{\dot D\dot E}\,\alpha^{\dot A_{h(1)} A_{g(1)}[1]}_{-\frac12}\,\alpha^{\dot A_{h(2)} A_{g(2)}[1]}_{-\frac12}\,\psi^{-\dot A_{h(3)}[1]}_{0}\,\psi^{-\dot D[1]}_{0}\,\psi^{+\dot E[12]_2}_{-\frac12}\,\tilde\psi^{\dot+\dot1[12]_2}_{-\frac12} \Big]\ket*{-\dot{-}}_2^{[1]}\ket*{-\dot{-}}_1^{[2]} \ , \label{eq:N=3_h=2_Q3_2}
    \end{align}
\end{subequations}
where the strand-anti-symmetric modes $X^{[12]_2}$ are defined in \eqref{eq:psi_asy_def}.

For general $N$ in the same $(j_1,j_2)$ sectors the numbers of $\cR^{\scrA}_{\frac{N-3}{2},\frac12}$ multiplets (seen from the character expansions of $\lambda$-sector partition functions \eqref{eq:S_lam,N_char_expn}) are larger, as given in Table~\ref{tab:10} below.
\begin{table}[htb]
\centering
    \begin{tabular}{@{}c|c|c@{}}
        $N$ & $\chi_0\chid_{\frac32}\Phi^{(\ell)}_{2,0}$ & $\chi_1\chid_{\frac32}\Phi^{(\ell)}_{2,0}$\\
        \hline
        2 & 0 & 0\\
        3 & 1 & 1\\
        4 & 4 & 2\\
        $\geq5$ & 6 & 2\\
    \end{tabular}
    \caption{\sl Numbers of $(h,j,j_1,j_2)=(2,0,0,\frac32)$ and $(2,0,1,\frac32)$ multiplets for different values of $N$.}
    \label{tab:10}
\end{table}

There are, however, 2-dimensional subspaces of $j_1=0$ and $j_1=1$ multiplets involved in the lifting of the two states in \eqref{eq:genN_h=2_Fort_v2} for $N\geq4$. We describe the primaries of the multiplets in these 2-dimensional subspaces below.

Defining
\begin{align}
    \cO^{(0)}_{IJ} &= \frac1{12\sqrt3}\,\frac1{3!}\sum_{g\in S_3}\Big[\psi^{-\Ad_{g(1)}[1I]_2}_{-\frac12}\psi^{-\Ad_{g(2)}[1]}_{0}\psi^{+\Ad_{g(3)}[1]}_{-1} + \psi^{-\Ad_{g(1)}[1]}_{-1}\psi^{-\Ad_{g(2)}[1]}_{0}\psi^{+\Ad_{g(3)}[1I]_2}_{-\frac12} \nonumber\\
    &\qquad\qquad -\epsilon_{AB}\,\alpha^{\Ad_{g(1)}A[1I]_2}_{-1}\alpha^{\Ad_{g(2)}B[1]}_{-\frac12}\psi^{-\Ad_{g(3)}[1]}_{0}\Big]\,\psit^{\dot+\dot1[1J]_2}_{-\frac12} \ ,\label{eq:q3O0kl}\\
    \cO^{(1)}_{IJ} &= \frac1{12\sqrt6}\,\frac1{2!\,3!}\sum_{g\in S_2}\sum_{h\in S_3}\Big[2\,\alpha^{\Ad_{h(1)}A_{g(1)}[1I]_2}_{-1}\alpha^{\Ad_{h(2)}A_{g(2)}[1]}_{-\frac12}\psi^{-\Ad_{h(3)}[1]}_{0} \nonumber\\
    &\qquad\qquad +2\,\alpha^{\Ad_{h(1)}A_{g(1)}[1]}_{-\frac12}\alpha^{\Ad_{h(2)}A_{g(2)}[1]}_{-\frac12}\psi^{-\Ad_{h(3)}[1I]_2}_{-\frac12} \nonumber\\
    &\qquad\qquad -\epsilon_{\dot D\dot E}\,\alpha^{\Ad_{h(1)}A_{g(1)}[1]}_{-\frac12}\alpha^{\Ad_{h(2)}A_{g(2)}[1]}_{-\frac12}\psi^{-\Ad_{h(3)}[1]}_{0} \psi^{-\dot D[1]}_{0}\psi^{+\dot E[1I]_2}_{-\frac12}\Big]\,\psit^{\dot+\dot1[1J]_2}_{-\frac12} \ ,\label{eq:q3O1kl}
\end{align}
where $X^{[IJ]_2}$ are defined in \eqref{eq:psi_asy_def}, the 2-dimensional spaces relevant to the lifting of \eqref{eq:genN_h=2_Fort1_v2} and \eqref{eq:genN_h=2_Fort2_v2} are spanned by
\begin{subequations} \label{eq:q3P}
    \begin{align}
        P^{(j_1)}_{1;N} &= \frac3{\sqrt{(N-2)(N+6)}}\sum_{I=2}^{N-1} \cO^{(j_1)}_{II} \ket*{-\mid}_2^{[1]}\bigotimes_{K=2}^{N-1} \ket*{-\mid}_1^{[K]} \ ,\label{eq:q3P1}\\
        P^{(j_1)}_{2;N} &= \frac3{2N\sqrt{(N-2)(N-3)(N+6)}} \bigg[(N+6)\sum_{I,J=2}^{N-1}\cO^{(j_1)}_{IJ} - N^2\sum_{I=2}^{N-1}\cO^{(j_1)}_{II}\bigg] \nonumber\\
        &\hspace{6cm}\times\ket*{-\mid}_2^{[1]}\bigotimes_{K=2}^{N-1} \ket*{-\mid}_1^{[K]} \ ,\label{eq:q3P2}
    \end{align}
\end{subequations}
where $j_1$ can take values 0 and 1.
The $P^{(j_1)}_{1;N=3}$ are the states involved with the lifting of the single state \eqref{eq:genN_h=2_Fort} at $N=3$, and are equal to the states in \eqref{eq:N=3_h=2_Q3_12}, while $P^{(j_1)}_{2;N=3}=0$. The orthogonal combinations of the $\cR^{\scrA}_{\frac{N-3}{2},\frac12}$ primaries \eqref{eq:q3P} in the two lifted $\cR^{\scrG}_{\frac{N-2}{2},\frac12,\frac12}$, for which the eigenstates \eqref{eq:q3states} are the top members, are given by
\begin{align} \label{eq:q3chi}
    \chi^{(j_1)}_{\pm;N} \sim 8N(13N-22)\sqrt{N-3}\,P^{(j_1)}_{1;N} &+ \Big[\pm(N+6)\sqrt{\Delta_N} \nonumber\\
    &- (23N^3-180N^2+428N-384)\Big] P^{(j_1)}_{2;N} \ .
\end{align}

\subsection{$(j_2,\jt_2)=(2,0)$ sub-sector for general $N$}
\label{ssec:j1j2=3/2,2}

At general $N$ the states discussed in Section~\ref{ssec:Follow_Fortuity}, involved with the lifting of the state \eqref{eq:Fort1_genN_h=2_state_1}, are (here we give only the top members of $SU(2)_1\times SU(2)_2$ multiplets)
\begin{subequations} \label{eq:Fort1_genN_h=2_states}
    \begin{align}
        \ddket{N-2}{4}{1}[(0,0)]{4}_{2,0;N}^{(1,2)} &= \frac{1}{3\sqrt{2}}\, \alpha^{\od 1}_{-\frac23}\, \alpha^{\od 1}_{-\frac13}\, \psi^{-\od}_{-\frac16}\, \psi^{-\od}_{\frac16} \ket*{-\mid}_3^{[1]} \bigotimes_{I=2}^{N-2}\ket*{-\mid}_1^{[I]} \ ,\label{eq:Fort1_genN_h=2_state_2}\\
        %
        \ddket{N-2}{4}{1}[(0,0)]{4}_{2,0;N}^{(2,2)} &= \frac{1}{6\sqrt{6}}\, \alpha^{\od 1}_{-\frac13}\, \alpha^{\od 1}_{-\frac13} \alpha^{\od 1}_{-\frac13}\, \alpha^{\od 1}_{-\frac13} \psi^{-\od}_{\frac16}\, \psi^{-\td}_{\frac16} \ket*{-\mid}_3^{[1]} \bigotimes_{I=2}^{N-2}\ket*{-\mid}_1^{[I]} \ ,\label{eq:Fort1_genN_h=2_state_3}\\
        %
        %
        \ddket{N-3}{3}{1}[(0,0)]{3}_{2,0;N}^{(\frac32,2)} &= \frac{1}{16\sqrt{3}}\, \alpha^{\dot1 1[1]}_{-\frac14}\alpha^{\dot1 1[1]}_{-\frac14}\alpha^{\dot1 1[1]}_{-\frac14}\Big(\psi^{-\dot1[1]}_{0}\psi^{-\dot2[1]}_{0}\psi^{-\dot1[1]}_{\frac14} \nonumber\\
        &\hspace{3cm}+ \psi^{-\dot1[1]}_{-\frac14}\psi^{-\dot1[1]}_{\frac14}\psi^{-\dot2[1]}_{\frac14}\Big) \ket*{-\dot{-}}_4^{[1]}\bigotimes_{I=2}^{N-3}\ket*{-\mid}_1^{[I]} \ ,\label{eq:Fort1_genN_h=2_state_5}\\[1ex]
        \ddket{N-3}{3}{1}[(0,0)][1]{3}_{2,0;N}^{(\frac32,2)} &= \frac{1}{16}\,\alpha^{\dot1 1[1]}_{-\frac14}\alpha^{\dot1 1[1]}_{-\frac14}\alpha^{\dot1 1[1]}_{-\frac12}\psi^{-\dot1[1]}_{0}\psi^{-\dot1[1]}_{\frac14}\psi^{-\dot2[1]}_{\frac14}\ket*{-\dot{-}}_4^{[1]}\bigotimes_{I=2}^{N-3}\ket*{-\mid}_1^{[I]} \ ,\label{eq:Fort1_genN_h=2_state_6}\\[1ex]
        \ddket{N-3}{3}{1}[(0,0)]{4,1}_{2,0;N}^{(\frac32,2)} &= \frac{\sqrt{(N-2)(N-3)}}{4\sqrt{3}N}\,\alpha^{\dot1 1[1]}_{-\frac12}\alpha^{\dot1 1[1]}_{-\frac12}\alpha^{\dot1 1[1]}_{-\frac12}\psi^{-\dot1[1]}_{0} \tilde{R}_{(2,N)} \ket*{-\mid}_2^{[1]} \bigotimes_{I=2}^{N-1}\ket*{-\mid}_1^{[I]} \ ,\label{eq:Fort1_genN_h=2_state_7}\\
        \ddket{N-4}{4}{1}[(0,0)]{4}_{2,0;N}^{(1,2)} &= \frac{1}{75\sqrt{2}} \bigg[ \alpha^{\od 1[1]}_{-\frac15} \alpha^{\od 1[1]}_{-\frac25} \psi^{-\od[1]}_{-\frac1{10}} \psi^{-\od[1]}_{\frac1{10}} \psi^{-\od[1]}_{\frac3{10}} \psi^{-\td[1]}_{\frac3{10}} \nonumber\\
        &\hspace{1.7cm} + 2 \alpha^{\od 1[1]}_{-\frac15}\alpha^{\od 1[1]}_{-\frac15} \Big( \psi^{-\od[1]}_{-\frac1{10}} \psi^{-\od[1]}_{\frac1{10}} \psi^{-\td[1]}_{\frac1{10}} \psi^{-\od[1]}_{\frac3{10}} \nonumber\\
        &\hspace{1.7cm}+ \psi^{-\od[1]}_{-\frac3{10}} \psi^{-\od[1]}_{\frac1{10}} \psi^{-\od[1]}_{\frac3{10}} \psi^{-\td[1]}_{\frac3{10}} \Big) \bigg] \ket*{-\mid}_5^{[1]}\bigotimes_{I=2}^{N-4}\ket*{-\mid}_1^{[I]} \ ,\label{eq:Fort1_genN_h=2_state_8}\\
        \ddket{N-4}{4}{1}[(0,0)]{4}_{2,0;N}^{(2,2)} &= \frac{1}{50\sqrt{6}}\, \alpha^{\od 1[1]}_{-\frac15}\alpha^{\od 1[1]}_{-\frac15}\alpha^{\od 1[1]}_{-\frac15}\alpha^{\od 1[1]}_{-\frac15} \psi^{-\od[1]}_{\frac1{10}} \psi^{-\td[1]}_{\frac1{10}}\nonumber\\
        &\hspace{4cm}\times\psi^{-\od[1]}_{\frac3{10}} \psi^{-\td[1]}_{\frac3{10}} \ket*{-\mid}_5^{[1]}\bigotimes_{I=2}^{N-4}\ket*{-\mid}_1^{[I]} \ ,\label{eq:Fort1_genN_h=2_state_9}\\
        \ddket{N-4}{4}{1}[(0,0)]{5,1}_{2,0;N}^{(1,2)} &= \frac{\sqrt{(N-3)(N-4)}}{9\sqrt{2}N} \alpha^{\od 1[1]}_{-\frac13} \alpha^{\od 1[1]}_{-\frac23} \psi^{-\od[1]}_{-\frac16} \psi^{-\od[1]}_{\frac16} \tilde{R}_{(3,N)} \ket*{-\mid}_3^{[1]}\bigotimes_{I=2}^{N-2}\ket*{-\mid}_1^{[I]} \ ,\label{eq:Fort1_genN_h=2_state_10}\\
        \ddket{N-4}{4}{1}[(0,0)]{5,1}_{2,0;N}^{(2,2)} &= - \frac{\sqrt{(N-3)(N-4)}}{18\sqrt{6}N} \alpha^{\od 1[1]}_{-\frac13}\alpha^{\od 1[1]}_{-\frac13}\alpha^{\od 1[1]}_{-\frac13}\alpha^{\od 1[1]}_{-\frac13} \psi^{-\od[1]}_{\frac16} \psi^{-\td[1]}_{\frac16}\nonumber\\
        &\hspace{4.5cm}\times\tilde{R}_{(3,N)} \ket*{-\mid}_3^{[1]}\bigotimes_{I=2}^{N-2}\ket*{-\mid}_1^{[I]} \ ,\label{eq:Fort1_genN_h=2_state_11}\\
        \ddket{N-5}{3}{1}[(0,0)]{3}_{2,0;N}^{(\frac32,2)} &= \frac{1}{216}\, \alpha^{\od 1[1]}_{-\frac16}\alpha^{\od 1[1]}_{-\frac16}\alpha^{\od 1[1]}_{-\frac16} \psi^{-\od[1]}_{0} \psi^{-\od[1]}_{\frac16} \psi^{-\td[1]}_{\frac16} \nonumber\\
        &\hspace{4.5cm}\times\psi^{-\od[1]}_{\frac13} \psi^{-\td[1]}_{\frac13} \ket*{-\mid}_6^{[1]}\bigotimes_{I=2}^{N-5}\ket*{-\mid}_1^{[I]} \ , \label{eq:Fort1_genN_h=2_state_12}\\
        \ddket{N-5}{3}{1}[(0,0)]{4,1}_{2,0;N}^{(\frac32,2)} &= \frac{\sqrt{(N-4)(N-5)}}{128N} \bigg[ \alpha^{\od 1[1]}_{-\frac14}\alpha^{\od 1[1]}_{-\frac14}\alpha^{\od 1[1]}_{-\frac14} \Big(\psi^{-\od[1]}_{0}\psi^{-\td[1]}_{0}\psi^{-\od[1]}_{\frac14} \nonumber\\
        &\quad+ \psi^{-\od[1]}_{-\frac14}\psi^{-\od[1]}_{\frac14}\psi^{-\td[1]}_{\frac14} \Big) + \alpha^{\od 1[1]}_{-\frac14}\alpha^{\od 1[1]}_{-\frac14}\alpha^{\od 1[1]}_{-\frac12} \psi^{-\od[1]}_{0}\psi^{-\od[1]}_{\frac14}\psi^{-\td[1]}_{\frac14}\bigg]\nonumber\\
        &\quad\times\tilde{R}_{(4,N)} \ket*{-\mid}_4^{[1]}\bigotimes_{I=2}^{N-3}\ket*{-\mid}_1^{[I]} \ , \label{eq:Fort1_genN_h=2_state_13}\\
        \ddket{N-5}{3}{1}[(0,0)][1]{4,1}_{2,0;N}^{(\frac32,2)} &= \frac{\sqrt{(N-4)(N-5)}}{128\sqrt{3}N} \bigg[ \alpha^{\od 1[1]}_{-\frac14}\alpha^{\od 1[1]}_{-\frac14}\alpha^{\od 1[1]}_{-\frac14} \Big(\psi^{-\od[1]}_{0}\psi^{-\td[1]}_{0}\psi^{-\od[1]}_{\frac14} \nonumber\\
        &\quad+ \psi^{-\od[1]}_{-\frac14}\psi^{-\od[1]}_{\frac14}\psi^{-\td[1]}_{\frac14} \Big) - 3 \alpha^{\od 1[1]}_{-\frac14}\alpha^{\od 1[1]}_{-\frac14}\alpha^{\od 1[1]}_{-\frac12} \psi^{-\od[1]}_{0}\psi^{-\od[1]}_{\frac14}\psi^{-\td[1]}_{\frac14}\bigg]\nonumber\\
        &\quad\times\tilde{R}_{(4,N)} \ket*{-\mid}_4^{[1]}\bigotimes_{I=2}^{N-3}\ket*{-\mid}_1^{[I]} \ , \label{eq:Fort1_genN_h=2_state_14}\\
        \ddket{N-6}{2}{1}[(0,0)]{3,1}_{2,0;N}^{(1,2)} &= -\frac{\sqrt{(N-5)(N-6)}}{5N} \tilde{R}_{5,N} \ddket{N-4}{4}{1}[(0,0)]{4}_{2,0;N}^{(1,2)} \ ,\label{eq:Fort1_genN_h=2_state_15}\\[0.7ex]
        \ddket{N-6}{2}{1}[(0,0)]{3,1}_{2,0;N}^{(2,2)} &= -\frac{\sqrt{(N-5)(N-6)}}{5N} \tilde{R}_{5,N} \ddket{N-4}{4}{1}[(0,0)]{4}_{2,0;N}^{(2,2)} \ ,\label{eq:Fort1_genN_h=2_state_16}\\[0.7ex]
        \ddket{N-7}{1}{1}[(0,0)]{2,1}_{2,0;N}^{(\frac32,2)} &= \frac{\sqrt{(N-6)(N-7)}}{6N} \tilde{R}_{6,N} \ddket{N-5}{3}{1}[(0,0)]{3}_{2,0;N}^{(\frac32,2)} \ ,\label{eq:Fort1_genN_h=2_state_17}
    \end{align}
\end{subequations}
where the common right-moving structure for states on strand structures $(k,1^{N-k})$ is given by
\begin{align}
    \tilde{R}_{(k,N)} &\equiv \tilde{W}^{\pld\od}_{k,N,\frac12}\tilde{W}^{\pld\td}_{k,N,\frac12} - \frac{kN}{(N-k)^2(N-k-1)} \sum_{2\leq I_3<I_4}^{N-k+1} \psit^{\pld\od[I_3 I_4]_1}_{-\frac12} \psit^{\pld\td[I_3 I_4]_1}_{-\frac12} \ . \label{eq:Rt_psit_def}
\end{align}
The two types of mode combinations used above, $\tilde{W}^{\ad\Ad}_{k,N,r}$ and $X^{[IJ]_1}$ defined in \eqref{eq:genN_mode_combos1}, are orthogonal to the total mode on this strand structure and symmetric between the $N-k$ vacuum strands.

We can see from Table~\ref{tab:Fort1_genN_diagrams} that there are 8 extra multiplets that are not involved in the four $\scrG$-multiplets containing fortuitous states discussed in Section~\ref{ssec:Follow_Fortuity}. These additional multiplets are summarised below:
\begin{equation} \label{eq:Fort1_genN_extra}
    \YTnormalsize
    \renewcommand{\arraystretch}{1.8}
    \begin{array}{c@{\qquad}c@{\qquad}c@{\qquad}c}
        \lam & \scrA-\text{irrep} & \text{Contribution to } S_{\lam,N} & \text{Exist for} \\
        \hline
        \YD[][\scriptstyle]{6}{N-2}  & \overbrace{\vtikz[scale=0.3]{\ddiag{6,1}}}^{N-2} & \chi_{1}\chid_{2} \Phibf^{(\ell)}_{2,0} & N\geq4 \\
        \YD[][\scriptstyle]{4}{N-4}  & \overbrace{\vtikz[scale=0.3]{\ddiag{4,1}}}^{N-4} & \chi_{1}\chid_{2} \Phibf^{(\ell)}_{2,0} & N\geq5 \\
        \YD[][\scriptstyle]{5,1}{N-3} & \overbrace{\vtikz[scale=0.3]{\ddiag{4,1}}}^{N-4} & 3\chi_{1}\chid_{2} \Phibf^{(\ell)}_{2,0} & N\geq5 \\
        \YD[][\scriptstyle]{4,2}{N-4} & \overbrace{\vtikz[scale=0.3]{\ddiag{4,1}}}^{N-4} & \chi_{1}\chid_{2} \Phibf^{(\ell)}_{2,0} & N\geq6 \\
        \YD[][\scriptstyle]{3,1}{N-5} & \overbrace{\vtikz[scale=0.3]{\ddiag{2,1}}}^{N-6} & \chi_{1}\chid_{2} \Phibf^{(\ell)}_{2,0} & N\geq7 \\
        \YD[][\scriptstyle]{4,2}{N-4} & \overbrace{\vtikz[scale=0.3]{\ddiag{2,1}}}^{N-6} & \chi_{1}\chid_{2} \Phibf^{(\ell)}_{2,0} & N\geq7
    \end{array}
\end{equation}
and the explicit forms of their primaries (under the left-moving symmetry algebra, as well as the $\scrA$ algebra and $SU(2)_1\times SU(2)_2$) in order are\footnote{Some of these states are written only at the minimal value of $N$ for which they exist, if that is all that we require for calculations.}
\begin{align}
\YTscriptsize
    \ddket{N-2}{6}{1}[(0,0)][1]{6}_{2,0;N}^{(1,2)} &= \frac{\sqrt{N-3}}{18\sqrt{N}}\alpha^{\dot1 1[1]}_{-\frac13}\,\alpha^{\dot1 1[1]}_{-\frac13} \bigg[3\psi^{-\dot1[1]}_{\frac16} W^{-\od}_{3,N,\frac12} + W^{+\od}_{3,N,\frac12}\psi^{-\dot1[1]}_{-\frac16}\,\psi^{-\dot1[1]}_{\frac16}\,\psi^{-\dot2[1]}_{\frac16}\bigg]\nonumber\\
    &\hspace{5cm}\times\ket*{-\dot{-}}_3^{[1]} \bigotimes_{J=2}^{N-2} \ket*{-\dot{-}}_1^{[J]} \ , \label{eq:Fort1_genN_h=2_extra_1}
\end{align}%
\begin{subequations} \label{eq:Fort1_genN_h=2_extra}%
    \begin{align}
        \YTscriptsize
        \ddket{}{1}{1}[(0,0)][1]{1}_{2,0;5}^{(1,2)} &= \frac1{150} \bigg[4\alpha^{\dot11}_{-\frac15}\alpha^{\dot11}_{-\frac25}\psi^{-\dot1}_{-\frac1{10}}\psi^{-\dot1}_{\frac1{10}}\psi^{-\dot1}_{\frac3{10}}\psi^{-\dot2}_{\frac3{10}}
        -\big(\alpha^{\dot11}_{-\frac15}\big)^2\Big(\psi^{-\dot1}_{-\frac1{10}}\psi^{-\dot1}_{\frac1{10}}\psi^{-\dot2}_{\frac1{10}}\psi^{-\dot1}_{\frac3{10}} \nonumber\\*
        &\qquad\quad\ + \psi^{-\dot1}_{-\frac3{10}}\psi^{-\dot1}_{\frac1{10}}\psi^{-\dot1}_{\frac3{10}}\psi^{-\dot2}_{\frac3{10}}\Big)\bigg] \ket*{-\mid}_5 \ ,\label{eq:Fort1_genN_h=2_extra_2}\\
        \ddket{}{1}{1}[(0,0)][1]{2,1}_{2,0;5}^{(1,2)} &= \frac1{270\sqrt{5}} \big(\alpha^{\dot11[1]}_{-\frac13}\big)^2 \bigg[3\psi^{-\dot1[1]}_{\frac16}\Big(2\psi^{-\dot1[1]}_{-\frac12}-3\psi^{-\dot1[2]}_{-\frac12}-3\psi^{-\dot1[3]}_{-\frac12}\Big) + \Big(2\psi^{+\dot1[1]}_{-\frac12}\nonumber\\*
        &\quad -3\psi^{+\dot1[2]}_{-\frac12}-3\psi^{+\dot1[3]}_{-\frac12}\Big) \psi^{-\dot1[1]}_{-\frac16}\psi^{-\dot1[1]}_{\frac16}\psi^{-\dot2[1]}_{\frac16}\bigg] \tilde{R}_{(3,5)} \ket*{-\mid}_3^{[1]} \ket*{-\mid}_1^{[2]}\ket*{-\mid}_1^{[3]} \ ,\label{eq:Fort1_genN_h=2_extra_3}\\
        \ddket{}{1}{1}[(0,0)][2]{2,1}_{2,0;5}^{(1,2)} &= \frac1{36\sqrt{5}} \big(\alpha^{\dot11[1]}_{-\frac13}\big)^2 \bigg[3\psi^{-\dot1[1]}_{\frac16} \psi^{-\dot1[23]}_{-\frac12} + \psi^{+\dot1[23]}_{-\frac12} \psi^{-\dot1[1]}_{-\frac16}\psi^{-\dot1[1]}_{\frac16}\psi^{-\dot2[1]}_{\frac16}\bigg]\nonumber\\*
        &\qquad\times\tilde{R}_{(3,5)}^{(23)} \ket*{-\mid}_3^{[1]} \ket*{-\mid}_1^{[2]}\ket*{-\mid}_1^{[3]} \ ,\label{eq:Fort1_genN_h=2_extra_4}\\
        \ddket{}{1}{1}[(0,0)][3]{2,1}_{2,0;5}^{(1,2)} &= \frac1{8\sqrt{10}}\,\alpha^{\dot11[1]}_{-\frac12}\psi^{-\dot1[1]}_0 \alpha^{\dot11[2]}_{-\frac12} \psi^{-\dot1[2]}_0 \tilde{R}_{(2,2,5)} \ket*{-\mid}_2^{[1]}\ket*{-\mid}_2^{[2]} \ket*{-\mid}_1^{[3]} \ ,\label{eq:Fort1_genN_h=2_extra_5}\\
        %
        %
        \ddket{}{2}{1}[(0,0)]{2,2}_{2,0;6}^{(1,2)} &= \frac1{6\sqrt2} \sum_{J=2}^4\big(\alpha^{\dot11[1]}_{-\frac13}\big)^2 \Big[3\psi^{-\dot1[1]}_{\frac16}\, U^{-\dot1[J]}_{3,6,\frac12} + U^{+\dot1[J]}_{3,6,\frac12}\, \psi^{-\dot1[1]}_{-\frac16}\psi^{-\dot1[1]}_{\frac16}\psi^{-\dot2[1]}_{\frac16}\Big] \nonumber\\*
        &\hspace{5cm}\times \tilde U^{\dot+\dot1[J]}_{3,6,\frac12}\, \tilde U^{\dot+\dot2[J]}_{3,6,\frac12} \ket*{-\mid}_3^{[1]}\bigotimes_{I=2}^{4}\ket*{-\mid}_1^{[I]} \ ,\label{eq:Fort1_genN_h=2_extra_6}\\
        \ddket{N-6}{2}{1}[(0,0)][1]{3,1}_{2,0;N}^{(1,2)} &= \frac{\sqrt{(N-5)(N-6)}}{750\,N} \bigg[4 \alpha^{\dot11[1]}_{-\frac15}\alpha^{\dot11[1]}_{-\frac25} \psi^{-\dot1[1]}_{-\frac1{10}}\psi^{-\dot1[1]}_{\frac1{10}}\psi^{-\dot1[1]}_{\frac3{10}}\psi^{-\dot2[1]}_{\frac3{10}} \nonumber\\
        &\qquad\quad -\big(\alpha^{\dot11[1]}_{-\frac15}\big)^2 \Big(\psi^{-\dot1[1]}_{-\frac1{10}}\psi^{-\dot1[1]}_{\frac1{10}}\psi^{-\dot2[1]}_{\frac1{10}}\psi^{-\dot1[1]}_{\frac3{10}} \nonumber\\
        &\qquad\quad + \psi^{-\dot1[1]}_{-\frac3{10}}\psi^{-\dot1[1]}_{\frac1{10}}\psi^{-\dot1[1]}_{\frac3{10}}\psi^{-\dot2[1]}_{\frac3{10}}\Big)\bigg] \tilde{R}_{(5,N)} \ket*{-\mid}_5^{[1]}\bigotimes_{I=2}^{N-4}\ket*{-\mid}_1^{[I]} \ ,\label{eq:Fort1_genN_h=2_extra_7}\\
        %
        %
        \ddket{}{1}{1}[(0,0)]{3,2}_{2,0;7}^{(1,2)} &= \frac{2}{189}\sum_{J=2}^{5} \big(\alpha^{\dot11[1]}_{-\frac13}\big)^2 \Big[3\psi^{-\dot1[1]}_{\frac16}\, U^{-\dot1[J]}_{3,7,\frac12} + U^{+\dot1[J]}_{3,7,\frac12}\, \psi^{-\dot1[1]}_{-\frac16}\psi^{-\dot1[1]}_{\frac16}\psi^{-\dot2[1]}_{\frac16}\Big] \tilde U^{\dot+\dot1[J]}_{3,7,\frac12}\, \tilde U^{\dot+\dot2[J]}_{3,7,\frac12} \nonumber\\
        &\quad\times \bigg[\tilde W^{\dot+\dot1}_{3,7,\frac12}\, \tilde W^{\dot+\dot2}_{3,7,\frac12} - \frac{21}{4} \sum_{K=2}^5 \tilde U^{\dot+\dot1[K]}_{3,7,\frac12}\, \tilde U^{\dot+\dot2[K]}_{3,7,\frac12}\bigg] \ket*{-\mid}_3^{[1]}\bigotimes_{I=2}^{5}\ket*{-\mid}_1^{[I]} \ ,\label{eq:Fort1_genN_h=2_extra_8}
    \end{align}
\end{subequations}
where we have used mode combinations in \eqref{eq:genN_mode_combos1}, as well as the following right-moving combinations on strand structures $(k,1^{N-k})$ and $(k,k,1^{N-2k})$ respectively
\begin{align}
    \tilde{R}_{(k,N)}^{(rs)} &= \tilde{W}^{\pld\od}_{k,N,\frac12}\psit^{\dot+\dot2[rs]_1}_{-\frac12} + \psit^{\dot+\dot1[rs]_1}_{-\frac12} \tilde{W}^{\pld\td}_{k,N,\frac12} \ ,\label{eq:tR_psit_def2}\\
    \tilde{R}_{(k,k,N)} &= \bigg(\psit^{\dot+\dot1[1]}_{-\frac12} + \psit^{\dot+\dot1[2]}_{-\frac12} - \frac{2k}{N-2k} \sum_{I=3}^{N-2} \psit^{\dot+\dot1[I]}_{-\frac12}\bigg) \psit^{\dot+\dot2[12]_1}_{-\frac12} \nonumber\\*
    &\qquad\qquad + \psit^{\dot+\dot1[12]_1}_{-\frac12} \bigg(\psit^{\dot+\dot2[1]}_{-\frac12} + \psit^{\dot+\dot2[2]}_{-\frac12} - \frac{2k}{N-2k} \sum_{I=3}^{N-2}\psit^{\dot+\dot2[I]}_{-\frac12}\bigg) \ , \label{eq:tR_psit_def3}
\end{align}
where $\tilde{W}$ and $\psit^{[rs]_1}$ are defined in \eqref{eq:genN_mode_combos1}.
All of the states in \eqref{eq:Fort1_genN_h=2_extra_1} and \eqref{eq:Fort1_genN_h=2_extra} are lifted at the minimal value of $N$ for which they exist and so are not fortuitous, assumed to be part of lifted $\scrG$-multiplets for all $N$.
For example at $N=7$ the states \eqref{eq:Fort1_genN_h=2_extra_7} and \eqref{eq:Fort1_genN_h=2_extra_8} mix, giving the following eigenstates of the lifting matrix and anomalous dimensions
\begin{align}
    \sqrt{\tfrac{2}{7}} \ddket{}{1}{1}[(0,0)][1]{3,1}_{2,0;7}^{(1,2)} + \sqrt{\tfrac{5}{7}} \ddket{}{1}{1}[(0,0)]{3,2}_{2,0;7}^{(1,2)} \quad&:\quad \delta h = g^2\pi^2 \frac{1}{15} \ ,\\
    \sqrt{\tfrac{5}{7}} \ddket{}{1}{1}[(0,0)][1]{3,1}_{2,0;7}^{(1,2)} - \sqrt{\tfrac{2}{7}} \ddket{}{1}{1}[(0,0)]{3,2}_{2,0;7}^{(1,2)} \quad&:\quad \delta h = g^2\pi^2 \frac{1}{24} \ .
\end{align}
It is also interesting to look at one of the `always-lifted' $\scrG$-multiplets involving one of the extra states in \eqref{eq:Fort1_genN_extra} for general $N$. The simplest case to study involves the state \eqref{eq:Fort1_genN_h=2_extra_1}.
This state's $\scrA$-multiplet provides part of the middle multiplet of the lifted $\scrG$-multiplet:\vspace{4pt}\\
\begin{equation} \label{eq:Fort1_genN_h=2_G2}
    \YTscriptsize
    \begin{array}{c}
        \cR^{\scrG}_{\frac{N-3}{2},\frac12,0} \\[4ex]
        \delta h_5 = g^2 \pi^2 \frac{2}{3(N-1)}
    \end{array}
    \quad
    \garnetbrace{90pt}
    \begin{array}{c}
        \ddket{N-1}{7}{1}[]{7}_{2,0;N}^{(\frac12,2)} \\[4ex]
        \ddket{N-2}{6}{1}[]{}_{2,0;N}^{(0,2)} \ ,\ \ \ddket{N-2}{6}{1}[][1]{6}_{2,0;N}^{(1,2)} \\[4ex]
        \ddket{N-3}{5}{1}[]{}_{2,0;N}^{(\frac12,2)}
    \end{array} \ ,
\end{equation}
where the two states that are linear combinations of $\lam$-sectors (with $N$-dependent coefficients) are given by
\begin{subequations} \label{eq:Fort1_genN_h=2_G2_state1,2}
    \begin{align}
        \vphantom{\ddket{N-2}{6}{1}[]{}_{2,0;N}^{(0,2)}}\ddket{N-2}{6}{1}[]{}_{2,0;N}^{(0,2)} &\equiv \sqrt{\frac{8N-27}{8N}} \ddket{N-2}{6}{1}[]{6}_{2,0;N}^{(0,2)} + \sqrt{\frac3{2N}} \ddket{N-2}{6}{1}[][1]{6}_{2,0;N}^{(0,2)} \nonumber\\[1ex]
        &\quad\ - \sqrt{\frac{15}{8N}}\, \bigl|{\overbrace{\vtikz[scale=0.3]{\ddiag{6,1}}}^{N-2}}_{\scrG_5}\bigr>_{2,0;N}^{(0,2)} \ ,\label{eq:Fort1_genN_h=2_G2_state1}\\[2ex]
        \ddket{N-3}{5}{1}[]{}_{2,0;N}^{(\frac12,2)} &\equiv -\sqrt{\frac{2(4N-9)(N-2)}{9N(N-3)}} \ddket{N-3}{5}{1}[]{5}_{2,0;N}^{(\frac12,2)} \nonumber\\[1ex]
        &\quad\ + \sqrt{\frac{N^2+7N-36}{9N(N-3)}}\, \bigl|{\overbrace{\vtikz[scale=0.3]{\ddiag{5,1}}}^{N-3}}_{\scrG_5}\bigr>_{2,0;N}^{(\frac12,2)} \ .\label{eq:Fort1_genN_h=2_G2_state2}
    \end{align}
\end{subequations}
We can therefore conclude that the state \eqref{eq:Fort1_genN_h=2_extra_1} is lifted for all $N$.
We note that the $\scrG$-multiplet \eqref{eq:Fort1_genN_h=2_G2} exists only for $N\geq4$, despite the representation $\cR^{\scrG}_{\frac{N-3}{2},\frac12,0}$ existing at $N=3$. This is because at $N=3$ the would-be component states all vanish. There are therefore no fortuitous states in this example.
The other (normalised) primary states used in \eqref{eq:Fort1_genN_h=2_G2} and \eqref{eq:Fort1_genN_h=2_G2_state1,2} are
\begin{subequations}
    \begin{align}
        \ddket{N-1}{7}{1}[]{7}_{2,0;N}^{(\frac12,2)} &= \frac{\sqrt{(N-2)(N-3)}}{2\sqrt{2} N}\, \alpha^{\od 1[1]}_{-\frac12} \psi^{-\od[1]}_{0} R_{(2,N)} \ket*{-\mid}_2^{[1]} \bigotimes_{I=2}^{N-1} \ket*{-\mid}_1^{[I]} \ ,\label{eq:Fort1_genN_h=2_G2_Allstate1}\\[1ex]
        \ddket{N-2}{6}{1}[]{6}_{2,0;N}^{(0,2)} &= \frac13\sqrt{\frac{N-3}{8N-27}}\, \bigg[\ep_{AB}\,\alpha^{\dot1 A[1]}_{-\frac13}\alpha^{\dot1 B[1]}_{-\frac23} \psi^{-\dot1[1]}_{-\frac16}\psi^{-\dot1[1]}_{\frac16} \nonumber\\
        &\quad+ \psi^{-\dot1[1]}_{-\frac16}\psi^{-\dot1[1]}_{\frac16} \bigg(\frac{9-2N}{3N}\, W^{+\dot1}_{3,N,\frac12} W^{-\dot1}_{3,N,\frac12} \nonumber\\
        &\quad + \frac3{N-3} \sum_{J=2}^{N-2} U^{+\dot1[J]}_{3,N,\frac12}\, U^{-\dot1[J]}_{3,N,\frac12}\bigg)\bigg] \ket*{-\mid}_3^{[1]} \bigotimes_{I=2}^{N-2} \ket*{-\mid}_1^{[I]} \ ,\label{eq:Fort1_genN_h=2_G2_Allstate2}\\
        \ddket{N-2}{6}{1}[][1]{6}_{2,0;N}^{(0,2)} &= \frac1{2\sqrt{2}}\,\ep_{AB}\, \alpha^{\dot1 A[1]}_{-\frac12} \alpha^{\dot1 B[2]}_{-\frac12} \psi^{-\dot1[1]}_0\psi^{-\dot1[2]}_0 \ket*{-\mid}_2^{[1]}\ket*{-\mid}_2^{[2]} \bigotimes_{I=2}^{N-3} \ket*{-\mid}_1^{[I]} \ ,\label{eq:Fort1_genN_h=2_G2_Allstate3}\\
        \bigl|{\overbrace{\vtikz[scale=0.3]{\ddiag{6,1}}}^{N-2}}_{\scrG_5}\bigr>_{2,0;N}^{(0,2)} &= \sqrt{\frac{(N-2)(N-3)}{20N^3(N-1)}} \sum_{1\leq I<J}^{N} \psi^{+\dot1[IJ]_1}_{-\frac12} \psi^{-\dot1[IJ]_1}_{-\frac12} \nonumber\\
        &\quad\times \bigg[ V^{+\od[IJ]}_{N}V^{-\od[IJ]}_{N} - \frac{2N}{(N-2)^2(N-3)} \sum_{\substack{1\leq K<L\\K,L\neq I,J}}^{N} \psi^{+\dot1[KL]_1}_{-\frac12} \psi^{-\dot1[KL]_1}_{-\frac12} \bigg]\nonumber\\
        &\quad\times \psit^{\pld\dot1[IJ]_1}_{-\frac12} \psit^{\pld\dot2[IJ]_1}_{-\frac12} \bigotimes_{M=1}^{N} \ket*{-\mid}_1^{[M]} \ ,\label{eq:Fort1_genN_h=2_G2_Allstate4}\\
        \ddket{N-3}{5}{1}[]{5}_{2,0;N}^{(\frac12,2)} &= \frac1{32}\sqrt{\frac{N}{2(4N-9)}}\,\bigg[\alpha^{\dot11[1]}_{-\frac12}\psi^{-\dot1[1]}_{-\frac14}\psi^{-\dot1[1]}_0\psi^{-\dot1[1]}_{\frac14} \nonumber\\
        &\quad+ 3\epsilon_{AB}\,\alpha^{\dot11[1]}_{-\frac14}\alpha^{\dot1A[1]}_{-\frac12}\alpha^{\dot1B[1]}_{-\frac14} \psi^{-\dot1[1]}_0\psi^{-\dot1[1]}_{\frac14}\psi^{-\dot2[1]}_{\frac14} \nonumber\\
        &\quad+ \frac{3(N-4)}{2N} \,\alpha^{\dot11[1]}_{-\frac14}\Big(4\psi^{-\dot1[1]}_0\psi^{-\dot1[1]}_{\frac14} W^{-\od}_{4,N,\frac12} \nonumber\\
        &\quad + W^{+\od}_{4,N,\frac12} \psi^{-\dot1[1]}_{-\frac14}\psi^{-\dot1[1]}_0\psi^{-\dot1[1]}_{\frac14}\psi^{-\dot2[1]}_{\frac14}\Big)\bigg] \ket*{-\mid}_4^{[1]} \bigotimes_{I=2}^{N-3} \ket*{-\mid}_1^{[I]} \ ,\label{eq:Fort1_genN_h=2_G2_Allstate5}\\
        \bigl|{\overbrace{\vtikz[scale=0.3]{\ddiag{5,1}}}^{N-3}}_{\scrG_5}\bigr>_{2,0;N}^{(\frac12,2)} &= \frac{(N-2)(N-3)^{\frac32}}{4\sqrt{2}N^{\frac32}\sqrt{N^2+7N-36}}\, \alpha^{\dot11[1]}_{-\frac12}\psi^{-\dot1[1]}_0 \Bigg[ R_{(2,N)} \tilde{R}_{(2,N)} \nonumber\\
        &\hspace{-1cm} + 2 \bigg(\frac{2N}{(N-2)(N-3)}\bigg)^{\!2}\, \sum_{I=2}^{N-1} U^{+\od[I]}_{2,N,\frac12}\, U^{-\od[I]}_{2,N,\frac12} \sum_{\It=2}^{N-1} \tilde{U}^{\pld\od[\It]}_{2,N,\frac12}\, \tilde{U}^{\pld\td[\It]}_{2,N,\frac12} \nonumber\\
        &\hspace{-1cm} + \frac{N}{(N-2)(N-3)^2} \sum_{J=2}^{N-1} \Big[4N\, U^{+\od[J]}_{2,N,\frac12}\, U^{-\od[J]}_{2,N,\frac12} + (N-6) \ep_{\alpha\beta} W^{\alpha \od}_{2,N,\frac12} U^{\beta\od[J]}_{2,N,\frac12} \Big] \nonumber\\
        &\hspace{-1cm}\times \ep_{\!\Ad\Bd} \Big( \tilde{W}^{\pld \Ad}_{2,N,\frac12} - \tilde{U}^{\pld \Ad[J]}_{2,N,\frac12} \Big) \tilde{U}^{\pld \Bd[J]}_{2,N,\frac12}  \Bigg] \ket*{-\mid}_2^{[1]} \bigotimes_{I=2}^{N-1} \ket*{-\mid}_1^{[I]} \ ,\label{eq:Fort1_genN_h=2_G2_Allstate6}
    \end{align}
\end{subequations}
where $X^{[IJ]_1}$ is defined in \eqref{eq:psi_asy_def} and
\begin{subequations} \label{eq:genN_mode_combos1}
    \begin{align}
        R_{(k,N)} &\equiv W^{+ \od}_{k,N,\frac12} W^{- \od}_{k,N,\frac12} - \frac{kN}{(N-k)^2(N-k-1)} \sum_{2\leq I_1<I_2}^{N-k+1} \psi^{+\od[I_1 I_2]_1}_{-\frac12}\, \psi^{-\od[I_1 I_2]_1}_{-\frac12} \ , \label{eq:R_psi_def}\\
        W^{\alpha \Ad}_{k,N,r} &\equiv \psi^{\alpha\Ad[1]}_{-r} - \frac{k}{N-k} \sum_{I=2}^{N-k+1} \psi^{\alpha\Ad[I]}_{-r} \ ,\label{eq:W_psi_def2}\\
        \tilde{W}^{\ad \Ad}_{k,N,r} &\equiv \psit^{\ad\Ad[1]}_{-r} - \frac{k}{N-k} \sum_{I=2}^{N-k+1} \psit^{\ad\Ad[I]}_{-r} \ ,\label{eq:tW_psit_def}\\
        U^{\alpha \Ad[J]}_{k,N,r} &\equiv \psi^{\alpha\Ad[J]}_{-r} - \frac{1}{N-k} \sum_{I=2}^{N-k+1} \psi^{\alpha\Ad[I]}_{-r} \quad,\quad 2\leq J\leq N-k+1 \ ,\label{eq:U_psi_def2}\\
        \tilde{U}^{\ad \Ad[J]}_{k,N,r} &\equiv \psit^{\ad\Ad[J]}_{-r} - \frac{1}{N-k} \sum_{I=2}^{N-k+1} \psit^{\ad\Ad[I]}_{-r} \quad,\quad 2\leq J\leq N-k+1 \ ,\label{eq:Ut_psit_def}\\
        V^{\alpha\Ad[IJ]}_{N} &\equiv \psi^{\alpha\Ad[I]}_{-\frac12} + \psi^{\alpha\Ad[J]}_{-\frac12} - \frac{2}{N-2} \sum_{\substack{K=1\\K\neq I,J}}^{N} \psi^{\alpha\Ad[K]}_{-\frac12} \ .\label{eq:V_psi_def}
    \end{align}
\end{subequations}
Note that the states \eqref{eq:Fort1_genN_h=2_G2_Allstate4} and \eqref{eq:Fort1_genN_h=2_G2_Allstate6} are combinations of two different $\lam$-sectors each ($\lam=\{N-1,1\}, \{N-2,2\}$ and $\lam=\{N-2,1\}, \{N-3,2\}$ respectively) which we were not able to disentangle (though this does not affect any of our conclusions).
We presume that the other extra states in \eqref{eq:Fort1_genN_extra} are similarly part of always-lifted $\scrG$-multiplets.

\begin{landscape}
\newcommand{\FortHead}{%
  \lam & \scrA\text{-irrep} & \text{Contribution to } S_{\lam,N} \\
  \hline\hline\noalign{\vskip 3pt}}
\newcommand{\FortRule}{\hline\noalign{\vskip 3pt}}
\newenvironment{FortPanel}{%
  \begin{tabular}[t]{>{$}c<{$}>{$}c<{$}@{\quad}>{$}l<{$}}\FortHead}%
  {\end{tabular}}
\begin{table}
\centering
\caption{\sl $\lambda$-sectors contributing to the discussion of fortuitous states with $(h,j,\jt_2)=(2,0,0)$ in Section~\ref{sssec:j2=2_jt2=0}. Only characters with $(j_1,j_2)=(\frac32,2),(1,2),(2,2)$ contributing to the partition functions are shown and $0^{*}$ denotes sectors containing no primaries at all with $h=2$. Characters for multiplets not involved in the fortuitous multiplets of Section~\ref{ssec:Follow_Fortuity} have been greyed out.}
\label{tab:Fort1_genN_diagrams}
\begin{adjustbox}{width=\linewidth, max totalheight=\dimexpr\textheight-4\baselineskip\relax}
{\ytableausetup{boxsize=0.6em,aligntableaux=bottom}%
\renewcommand{\arraystretch}{1.2}\setlength{\extrarowheight}{6pt}%
\begin{FortPanel}
  \YD[][\scriptstyle]{7}{N-1}    & \overbrace{\vtikz[scale=0.3]{\ddiag{7,1}}}^{N-1} & -\chi_{\frac32}\,\chid_{2}\, \Phibf^{(\ell)}_{2,0} \\
  \FortRule
  \YD[][\scriptstyle]{6}{N-2}    & \overbrace{\vtikz[scale=0.3]{\ddiag{6,1}}}^{N-2} & (\underbrace{\color{Gray}\chi_{1}}_{N\geq4}+\chi_{1}+\chi_{2})\,\chid_{2}\, \Phibf^{(\ell)}_{2,0} \\
  \YD[][\scriptstyle]{7,1}{N-1}  & \overbrace{\vtikz[scale=0.3]{\ddiag{6,1}}}^{N-2} & 0 \\
  \YD[][\scriptstyle]{6,2}{N-2}  & \overbrace{\vtikz[scale=0.3]{\ddiag{6,1}}}^{N-2} & 0 \\
  \FortRule
  \YD[][\scriptstyle]{5}{N-3}    & \overbrace{\vtikz[scale=0.3]{\ddiag{5,1}}}^{N-3} & -2\chi_{\frac32}\,\chid_{2}\, \Phibf^{(\ell)}_{2,0} \\
  \YD[][\scriptstyle]{6,1}{N-2}  & \overbrace{\vtikz[scale=0.3]{\ddiag{5,1}}}^{N-3} & -\chi_{\frac32}\,\chid_{2}\, \Phibf^{(\ell)}_{2,0} \\
  \YD[][\scriptstyle]{5,3}{N-3}  & \overbrace{\vtikz[scale=0.3]{\ddiag{5,1}}}^{N-3} & 0 \\
  \FortRule
  \YD[][\scriptstyle]{4}{N-4}    & \overbrace{\vtikz[scale=0.3]{\ddiag{4,1}}}^{N-4} & ({\color{Gray}\chi_{1}} + \chi_1 +\chi_{2})\,\chid_{2}\, \Phibf^{(\ell)}_{2,0} \\
  \YD[][\scriptstyle]{5,1}{N-1}  & \overbrace{\vtikz[scale=0.3]{\ddiag{4,1}}}^{N-4} & ({\color{Gray}3\chi_{1}}+\chi_1+\chi_{2})\,\chid_{2}\, \Phibf^{(\ell)}_{2,0} \\
  \YD[][\scriptstyle]{4,2}{N-4}  & \overbrace{\vtikz[scale=0.3]{\ddiag{4,1}}}^{N-4} & {\color{Gray}\chi_1} \chid_2 \Phibf_{2,0}^{(\ell)} \\
  \YD[][\scriptstyle]{6,2}{N-2}  & \overbrace{\vtikz[scale=0.3]{\ddiag{4,1}}}^{N-4} & 0 \\
  \YD[][\scriptstyle]{5,3}{N-3}  & \overbrace{\vtikz[scale=0.3]{\ddiag{4,1}}}^{N-4} & 0 \\
  \YD[][\scriptstyle]{5,2,1}{N-3}& \overbrace{\vtikz[scale=0.3]{\ddiag{4,1}}}^{N-4} & 0 \\
  \YD[][\scriptstyle]{4,2,2}{N-4}& \overbrace{\vtikz[scale=0.3]{\ddiag{4,1}}}^{N-4} & 0 \\
\end{FortPanel}%
\hspace{1.5em}\vrule\hspace{1.5em}%
\begin{FortPanel}
  \YD[][\scriptstyle]{3}{N-5}    & \overbrace{\vtikz[scale=0.3]{\ddiag{3,1}}}^{N-5} & -\chi_{\frac32}\,\chid_{2}\, \Phibf^{(\ell)}_{2,0} \\
  \YD[][\scriptstyle]{4,1}{N-4}  & \overbrace{\vtikz[scale=0.3]{\ddiag{3,1}}}^{N-5} & -2\chi_{\frac32}\,\chid_{2}\, \Phibf^{(\ell)}_{2,0} \\
  \YD[][\scriptstyle]{3,2}{N-5}  & \overbrace{\vtikz[scale=0.3]{\ddiag{3,1}}}^{N-5} & 0 \\
  \YD[][\scriptstyle]{5,2}{N-3}  & \overbrace{\vtikz[scale=0.3]{\ddiag{3,1}}}^{N-5} & 0 \\
  \YD[][\scriptstyle]{4,3}{N-4}  & \overbrace{\vtikz[scale=0.3]{\ddiag{3,1}}}^{N-5} & 0 \\
  \YD[][\scriptstyle]{4,2,1}{N-4}& \overbrace{\vtikz[scale=0.3]{\ddiag{3,1}}}^{N-5} & 0 \\
  \YD[][\scriptstyle]{3,2,2}{N-5}& \overbrace{\vtikz[scale=0.3]{\ddiag{3,1}}}^{N-5} & 0 \\
\end{FortPanel}%
\hspace{1.5em}\vrule\hspace{1.5em}%
\begin{FortPanel}
  \YD[][\scriptstyle]{2}{N-6}    & \overbrace{\vtikz[scale=0.3]{\ddiag{2,1}}}^{N-6} & 0 \\
  \YD[][\scriptstyle]{3,1}{N-5}  & \overbrace{\vtikz[scale=0.3]{\ddiag{2,1}}}^{N-6} & ({\color{Gray}\chi_{1}}+\chi_1+\chi_{2})\,\chid_{2}\, \Phibf^{(\ell)}_{2,0} \\
  \YD[][\scriptstyle]{2,2}{N-6}  & \overbrace{\vtikz[scale=0.3]{\ddiag{2,1}}}^{N-6} & 0 \\
  \YD[][\scriptstyle]{4,2}{N-4}  & \overbrace{\vtikz[scale=0.3]{\ddiag{2,1}}}^{N-6} & {\color{Gray}\chi_1}\chid_2\Phibf^{(\ell)}_{2,0} \\
  \YD[][\scriptstyle]{3,3}{N-5}  & \overbrace{\vtikz[scale=0.3]{\ddiag{2,1}}}^{N-6} & 0 \\
  \YD[][\scriptstyle]{3,2,1}{N-5}& \overbrace{\vtikz[scale=0.3]{\ddiag{2,1}}}^{N-6} & 0 \\
  \YD[][\scriptstyle]{2,2,2}{N-6}& \overbrace{\vtikz[scale=0.3]{\ddiag{2,1}}}^{N-6} & 0 \\
  \YD[][\scriptstyle]{5,3}{N-3}     & \overbrace{\vtikz[scale=0.3]{\ddiag{2,1}}}^{N-6} & 0 \\
  \YD[][\scriptstyle]{4,3,1}{N-6}   & \overbrace{\vtikz[scale=0.3]{\ddiag{2,1}}}^{N-6} & 0 \\
  \YD[][\scriptstyle]{4,2,2}{N-4}   & \overbrace{\vtikz[scale=0.3]{\ddiag{2,1}}}^{N-6} & 0 \\
  \YD[][\scriptstyle]{3,2,2,1}{N-5} & \overbrace{\vtikz[scale=0.3]{\ddiag{2,1}}}^{N-6} & 0^{*} \\
  \YD[][\scriptstyle]{4,4}{N-4}     & \overbrace{\vtikz[scale=0.3]{\ddiag{2,1}}}^{N-6} & 0 \ (N\geq8) \\
  \YD[][\scriptstyle]{3,3,2}{N-5}   & \overbrace{\vtikz[scale=0.3]{\ddiag{2,1}}}^{N-6} & 0^{*}\ (N\geq8) \\
  \YD[][\scriptstyle]{2,2,2,2}{N-7} & \overbrace{\vtikz[scale=0.3]{\ddiag{2,1}}}^{N-6} & 0^{*}\ (N\geq8) \\
\end{FortPanel}%
\hspace{1.5em}\vrule\hspace{1.5em}%
\begin{FortPanel}
  \YD[][\scriptstyle]{1}{N-7}    & \overbrace{\vtikz[scale=0.3]{\ddiag{1,1}}}^{N-7} & 0 \\
  \YD[][\scriptstyle]{2,1}{N-6}  & \overbrace{\vtikz[scale=0.3]{\ddiag{1,1}}}^{N-7} & -\chi_{\frac32}\,\chid_{2}\, \Phibf^{(\ell)}_{2,0} \\
  \YD[][\scriptstyle]{2,2}{N-7}   & \overbrace{\vtikz[scale=0.3]{\ddiag{2,1}}}^{N-7} & 0\ (N\geq9) \\
  \YD[][\scriptstyle]{3,2}{N-5}   & \overbrace{\vtikz[scale=0.3]{\ddiag{1,1}}}^{N-7} & 0 \\
  \YD[][\scriptstyle]{2,2,1}{N-6} & \overbrace{\vtikz[scale=0.3]{\ddiag{1,1}}}^{N-7} & 0 \\
  \YD[][\scriptstyle]{3,3}{N-6}   & \overbrace{\vtikz[scale=0.3]{\ddiag{2,1}}}^{N-7} & 0\ (N\geq9) \\
  \YD[][\scriptstyle]{2,2,2}{N-7} & \overbrace{\vtikz[scale=0.3]{\ddiag{2,1}}}^{N-7} & 0\ (N\geq9) \\
  \YD[][\scriptstyle]{4,3}{N-4}     & \overbrace{\vtikz[scale=0.3]{\ddiag{1,1}}}^{N-7} & 0 \\
  \YD[][\scriptstyle]{3,3,1}{N-5}   & \overbrace{\vtikz[scale=0.3]{\ddiag{1,1}}}^{N-7} & 0 \\
  \YD[][\scriptstyle]{3,2,2}{N-5}   & \overbrace{\vtikz[scale=0.3]{\ddiag{1,1}}}^{N-7} & 0 \\
  \YD[][\scriptstyle]{2,2,2,1}{N-6} & \overbrace{\vtikz[scale=0.3]{\ddiag{1,1}}}^{N-7} & 0^{*} \\
  \YD[][\scriptstyle]{4,4}{N-5}     & \overbrace{\vtikz[scale=0.3]{\ddiag{2,1}}}^{N-7} & 0 \ (N\geq9) \\
  \YD[][\scriptstyle]{3,3,2}{N-6}   & \overbrace{\vtikz[scale=0.3]{\ddiag{2,1}}}^{N-7} & 0^{*}\ (N\geq9) \\
  \YD[][\scriptstyle]{2,2,2,2}{N-7} & \overbrace{\vtikz[scale=0.3]{\ddiag{2,1}}}^{N-7} & 0^{*}\ (N\geq9) \\
\end{FortPanel}%
}
\end{adjustbox}
\end{table}
\end{landscape}

\bibliographystyle{JHEP}
\bibliography{bib.bib}

\end{document}